\documentclass{aa}  

\usepackage{graphicx}
\usepackage{subcaption}
\usepackage{txfonts}
\usepackage{colortbl}
\usepackage[section,above,below]{placeins}
\usepackage[colorlinks=true, linkcolor=blue, citecolor=blue, urlcolor=blue]{hyperref}
\newcommand{\gmag}{$G$}

\newcommand{\gaia}{\textit{Gaia~}}
\newcommand{\feh}{${\rm [Fe/H]}$}
\begin{document}

   \title{Gaia Data Release 4: Specific processing and validation of all-sky RR Lyrae and Cepheid stars - The RR Lyrae sample}


   \author{G. Clementini$^{1}$,
          A. Garofalo\inst{1},
          R. Molinaro\inst{2},
          V. Ripepi\inst{2}, 
          S. Leccia\inst{2},
          L. Monti\inst{1}, 
          T. Muraveva\inst{1},
          P. Sartoretti\inst{3},
          M. Marconi\inst{2},
          L. Szabados\inst{4},
          M. Audard\inst{5},
          C. Chaudet\inst{6},
          N. Chornay\inst{6},
          B. Holl\inst{5},
          G. Jevardat de Fombelle\inst{6},
          N. Mowlavi\inst{5},
          K. Nienartowicz\inst{6,7},
          L. Rimoldini\inst{6},
          P. Garc\'ia-Lario\inst{8},
          P. Gavras\inst{9},
          D.~W. Evans\inst{10},
          M. Riello\inst{10},
         and L. Eyer\inst{5}
                        }

  \institute{$^{1}$ INAF,
Osservatorio di Astrofisica e Scienza dello Spazio, via Piero Gobetti 93/3, 40129 Bologna, Italy\\ 
            \email{ gisella.clementini@inaf.it}\\
            $^{2}$ INAF-Osservatorio Astronomico di Capodimonte, Via Moiariello 16, I-80131 Naples, Italy\\
             $^{3}$ UNIDIA, Observatoire de Paris, Universit\'e PSL, CNRS, 5 place Jules Janssen, 92190 Meudon, France\\ 
             $^{4}$ HUN-REN CSFK Konkoly Observatory, Konkoly Thege Mikl\'os \'ut 15-17, 1121 Budapest,  Hungary\\
             $^{5}$Department of Astronomy, University of Geneva, Chemin Pegasi 51, 1290 Versoix, Switzerland\\
             $^{6}$Department of Astronomy, University of Geneva, Ch. d'Ecogia 16,  1290 Versoix, Switzerland\\  $^{7}$ Sednai S\`arl, 4 Rue de Marbiers, 1204 Geneva, Switzerland\\
             $^{8}$ European Space Agency (ESA), European Space Astronomy Centre (ESAC), Camino bajo del Castillo, s/n, Urbanizaci\'on Villafranca ~~del Castillo, E-28692 Villanueva de la Ca\~nada, Madrid, Spain\\
             $^{9}$ Starion for European Space Agency (ESA), Camino bajo del Castillo, s/n, Urbanizaci\'on Villafranca del Castillo, Villanueva de la Ca\~nada, E-28692 Madrid, Spain\\            
             $^{10}$ Institute of Astronomy, University of Cambridge, Madingley Road, Cambridge CB3 0HA, UK
             }

   \date{Received Month day, year; accepted Month day, year}
  \abstract
{\textit{Gaia} Data Release 4 (DR4), doubling the time baseline of Data Release 3 (DR3), provides an updated all-sky RR Lyrae (RRL) star catalogue based on observations collected by \textit{Gaia} over 66 months, from 25 July 2014 to 20 January 2020.}  
{We present the processing, characterization, and validation of the 
confirmed RRL stars published 
in the $Gaia$ DR4 \texttt{vari\_rrlyrae} table.}
{Candidate RRL stars identified by the the general variability pipeline classifiers were processed through the Specific Object Study for Cepheid and RR Lyrae (SOS Cep\&RRL) pipeline, combining multiband ($G$, $G_\mathrm{BP}$, $G_\mathrm{RP}$, and, for the first time, $G_\mathrm{RVS}$) photometric time series with epoch radial (line-of-sight) velocities from the Radial Velocity Spectrometer (RVS) on board \textit{Gaia}. An ad hoc automated classification procedure was implemented downstream to validate the RRL candidates and verify their classification in types according to their pulsation mode(s).}
{The DR4 catalogue contains 246\,380 
confirmed RRL stars, comprising 168\,024 
fundamental-mode (RRab), 69\,832 
first-overtone (RRc), 7355  
double-mode (RRd), and 1169 anomalous double-mode (aRRd) pulsators, with 
36\,033  
sources flagged as possibly exhibiting amplitude and phase/shape modulation of  their light curves (the Blazhko effect). 
Photometric interstellar extinction estimates and Fourier-based metallicities are provided for 140\,262  
and 190\,193 targets, respectively. Cross-matching with RRL catalogues in the literature confirms 228\,288  
sources as known RRL stars, while 18\,092 
represent new candidate RRL stars discovered by {\it Gaia}.}
{The extended time baseline of DR4, combined with the automated validation procedure operating alongside traditional manual checks, yields a homogeneous and clean RRL sample spanning the magnitude range from $\langle G \rangle = \mathrm{7.652}$ to $\langle G \rangle = \mathrm{21.080}$\,mag.
 This sample includes \textrm{2068} RRL stars distributed across \textrm{99} Galactic globular clusters, \textrm{35\,246} belonging to the Large Magellanic Cloud (LMC) and \textrm{4970} to the Small Magellanic Cloud (SMC), as well as \textrm{1187} in \textrm{5} dwarf spheroidal galaxies and \textrm{108} in \textrm{16} ultra-faint dwarf galaxies surrounding the Milk Way (MW).}


\titlerunning{Gaia Data Release 4. The RR Lyrae sample}
\authorrunning{Clementini et al.}
   \maketitle
%



\section{Introduction}
\label{sec:intro}
RR Lyrae (RRL) variables are low-mass, ancient ($\gtrsim 9$--$10$\,Gyr) radially pulsating stars, that serve as fundamental tools for Galactic archaeology, tracing old stellar populations and measuring their distances within and beyond the Local Universe 
\citep[see, e.g.,][for comprehensive reviews]{1995CAS....27.....S, Catelan-2015}. 
They pulsate in the fundamental mode (RRab; typical periods between $\sim$0.42 and 1 d), the first overtone (RRc; periods between $\sim$0.2 and $\sim$0.42 d), 
in both modes simultaneously the classical double-mode (RRd, hereafter), or in two modes simultaneously, but with lower period-ratios than  
RRd, the anomalous RRd (aRRd; 
\citealt{2017EPJWC.16004008M,2022ApJS..258....8M}). 
However, metal-rich RRab stars can pulsate with periods 
lower than 0.42 d, making  
it challenging to distinguish between types based solely on the pulsation period (see Sect.~\ref{sec:refactoring} and Fig.~\ref{fig:taglio_silvio}).  
Well-defined near- and mid-infrared period–luminosity–metallicity ($PLZ$) and optical luminosity–metallicity ($LZ$) relations, combined with multi-filter Period–Wesenheit ($PW$) relations, 
make RRL stars a powerful tool for mapping the distant halo, satellite systems, and substructures of the Milky Way 
\citep[MW; e.g.,][and references therein]{Pietrukowicz-2015,Martinez-et-al-2019, 2021ApJ...909..200B}. 
A detailed summary of the RRL pulsation properties and discussion of their role in astrophysics, in the context of the {\it Gaia} releases, is presented in 
\citet[][see also \citealt{Clementini-et-al-2016, Clementini-et-al-2019}]{Clementini-2023}.

The multi-epoch, all-sky nature of the \gaia\ mission has progressively transformed the study of classical pulsating stars. While \gaia\ Data Release 1 \citep[DR1;][]{2016A&A...595A...2G} provided a first sample of a few thousand RRL stars and Cepheids in an external region of the LMC \citep{Clementini-et-al-2016}, Data Release 2 \citep[DR2;][]{2018A&A...616A...1G} expanded the coverage to all-sky, identifying over half a million candidate variable sources \citep{DR2-DPACP-49} among which 
$\sim 140\,000$ were confirmed to be RRL stars and $\sim$ 9500 Cepheids \citep{Clementini-et-al-2019}, based on 22 months of observations. Most recently, \gaia\ Data Release 3 (DR3; \citealt{DR3-DPACP-185})  published multiband ($G$, $G_\mathrm{ BP}$, $G_\mathrm{RP}$) photometry time series and detailed pulsation parameters for 270\,905 
RRL stars \citep{Clementini-2023}, alongside epoch $RV$s  
from the Radial Velocity Spectrometer (RVS) on board {\it Gaia}, for a sub-sample comprising  1096 of them,  
based on 34 months of science data. Both the quantity and quality of these data, alongside machine learning algorithms tailored for tabular data, have driven major advances in studies exploiting \gaia\ DR3 RRLs to uncover the Galactic structure, sub-structures, and stellar populations \citep[e.g.,][]{Cristi-Cambiaso-2026,Monti-2026}.\par
Building upon the framework established by the 
Specific Objects Study (SOS) pipeline developed to validate and characterize Cepheids and RR Lyrae stars observed by {\it Gaia} \citep[SOS Cep\&RRL;][]{Clementini-et-al-2016}, 
and its further developments for DR2  \citep{Clementini-et-al-2019} and DR3 \citep{Clementini-2023, DR3-DPACP-169}, the catalogues of confirmed Cepheids and RRL stars in the 
fourth {\it Gaia} Data Release (DR4) 
benefit from an extended operational baseline of 66 months and a increasingly specialized version of the SOS Cep\&RRL pipeline.
\par
On 2 December 2026, \textit{Gaia}~Data Release 4 \citep[DR4;][]{DR4-DPACP-297} makes 
multiband ($G$, $G_{\mathrm{BP}}$, and $G_{\mathrm{RP}}$) time-series photometry 
collected by {\it Gaia} over 66 months, from 25 July 2014 to 20 January 2020, publicly available for all sources in the entire \textit{Gaia} DR4 catalogue. 
Over 26 million\footnote{This figure includes $\sim$ 3 million extended galaxies producing spurious variability.} 
of these sources are classified as variables by the DR4 supervised classification module the of variability analysis pipeline, with each assigned a best-class variability type \citep{DR4-DPACP-258,DR4-DPACP-255}. Within this dataset, a sample of 246\,380 RRL stars and 19\,339 Cepheids 
was confirmed, fully characterized, and validated through the DR4 version of the SOS Cep\&RRL pipeline.  
Furthermore, DR4 delivers spectroscopic radial velocity ($RV$) time series and $G_\mathrm{RVS}$ time series photometry \citep{DR4-DPACP-241, DR4-DPACP-240}  obtained with the RVS \citep
{DR2-DPACP-46} for a dedicated subset of 
\textrm{7645} 
RRL stars and 
\textrm{3513 Cepheids} 
(with \texttt{num\_clean\_epochs\_rvs} $\ge 12$) 
validated by the SOS Cep\&RRL pipeline.\par
In this paper, we describe changes and additions to the SOS Cep\&RRL pipeline implemented in order to process the DR4 photometry and $RV$ time series of  Cepheid and RRL candidates identified by the supervised classification module of the general variability pipeline \citep{DR4-DPACP-258}. We then present the catalogue of RRL stars published in the DR4 \texttt{vari\_rrlyrae} table, focusing on the refined characterization, improved parameter precision, and a validation strategy, that 
combining automated checks with traditional analysis 
has allowed us to 
produce an increasingly clean and homogeneous all-sky RRL sample. A companion paper \citep{DR4-DPACP-275} presents details and results from the SOS processing of the confirmed Cepheid sample published in the DR4 \texttt{vari\_cepheid} table. 

The paper is organized as follows. 
In Sect.~\ref{sec:sos-pip_genover}, we provide a general overview of the SOS Cep\&RRL pipeline, focusing on the refactoring and new developments implemented for processing \textit{Gaia} DR4 data. In Sect.~\ref{sec:app_to_sos}, we present the DR4 input dataset of candidate RR~Lyrae stars and define a new Gold Sample, revised with respect to DR3. 
Section~\ref{sec:s_rvs} is dedicated to the processing, validation, and consolidation of the spectroscopic $RV$s 
derived from the RVS observations. 
In Sect.~\ref{sec:s_astro-par}, we present the 
astrophysical parameters derived from pulsation properties, including metallicities for both RRab and RRc stars, $G$-band interstellar absorption for RRab stars, and mass and metallicity estimates for RRd stars. 
Section~\ref{sec:consolidated_photometry} describes the methodology and selection thresholds used to consolidate the RRL stars whose mean magnitudes are published directly in the DR4 primary \texttt{gaia\_source} catalogue. 
The final cleaning procedures, reclassifications, and contaminant removals, along with the final accounting of the DR4 RR~Lyrae catalogue, are presented in Sect.~\ref{sec:s_vali}, followed by an assessment of the sample completeness and purity in Sect.~\ref{sec:completeness}.  
Finally, Sect.~\ref{sec:conclusions} provides a summary of our results and outlines directions for future work in light of upcoming \textit{Gaia} data releases. 
Complementary analyses, including overlaps,  
misclassifications, and comparative assessments with other modules processing the {\it Gaia} DR4 data, are provided in the Appendices.

\section{SOS Cep\&RRL pipeline: General overview and changes implemented for DR4} 
\label{sec:sos-pip_genover}
\par\noindent
A comprehensive description of the SOS Cep\&RRL pipeline, from its initial DR1 implementation to subsequent updates for DR2 and DR3, is given in \citet{Clementini-et-al-2016, Clementini-et-al-2019, Clementini-2023} and \citet{DR3-DPACP-169}. The pipeline consists of a main trunk common to both Cepheid and RRL candidates, alongside dedicated Cepheid and RRL branches \citep[see][Figs~1 and~2]{Clementini-2023}.
The steps of the main trunk, as well as those of the Cepheid and RRL branches, are described in sect.~2 of \citet{Clementini-2023}, to which we refer the reader for details. Briefly, the main trunk includes:
\begin{itemize}
\item[-] Period derivation from the analysis of the $G$-band time series—which has the highest signal-to-noise ratio (S/N) and the largest number of epochs for Cepheids and RRL stars;
\item[-] Non-linear Fourier modelling with a Fourier expansion in cosine functions of the light and $RV$ curves;  
\item[-]Derivation of intensity-averaged magnitudes, mean RVs, peak-to-peak amplitudes—such as $\mathrm{Amp}(G)$, $\mathrm{Amp}(G_{\mathrm{BP}})$, and $\mathrm{Amp}(G_{\mathrm{RP}})$—epochs of maximum light, epochs of minimum RV, etc., from the Fourier-modelled light and $RV$ curves; 
\item[-] Fourier decomposition of the $G$-band light curve and derivation of the 
$\phi_{21}$, $\phi_{31}$, $R_{21}$, $R_{31}$ and higher order Fourier parameters \citep[see e.g.][]{1981ApJ...248..291S};   
\item[-] Search for secondary periodicities. 
\end{itemize} 
The diagnostic tools used in the RRL branch to classify confirmed RRL stars into RRab, RRc, RRd and aRRd types consist of:
\begin{itemize}
\item[-] the period--amplitude (Bailey) diagram;
\item[-] the Fourier parameters ($\phi_{21}$, $R_{21}$, $\phi_{31}$, $R_{31}$) versus $P$ diagrams.
\end{itemize} 
Photometric metallicities ($\mathrm{[Fe/H]}$) and $G$-band absorption values ($A_G$) are then computed for the confirmed RRL stars. Specifically, an individual $\mathrm{[Fe/H]}$ value is derived for each RRL star   from relations linking metallicity to the pulsation period $P$ and Fourier parameters—defined separately for RRab and RRc stars—whereas individual $A_G$ values are estimated for RRab stars only, from  $\mathrm{Amp}(G)$, $P$, and the $(G - G_{\mathrm{RP}})$ colour. For DR4, the SOS Cep\&RRL pipeline underwent a general revision, summarized in its main aspects in Sect.~\ref{sec:refactoring}. 

\subsection{Refactoring of the SOS Cep\&RRL pipeline}\label{sec:refactoring} 
A general refactoring of the SOS Cep\&RRL pipeline was initiated shortly after {\it Gaia} DR3. Over successive {\it Gaia} releases, the pipeline codebase had accumulated modules and features in a somewhat disjointed manner, either by adding new parameters or activating pre-existing parts. Although the core architecture and data flow remain unchanged, the refactoring implemented the following key updates: 
\begin{itemize}
    \item[-] Simplification of the overall pipeline architecture;
    \item[-] Removal of obsolete modules and redundant code;
    \item[-] Code cleanup and resolution of minor bugs and anomalies;
    \item[-] Optimization of computational performance and processing speed.
\end{itemize}
In preparation for DR4, the refactored SOS Cep\&RRL pipeline was enriched with new functionalities and parameters, which are described in Sect.~\ref{sec:softwar-changes}. 

\subsection{Software developments and new parameters}\label{sec:softwar-changes}
Modifications and new parameters implemented in the SOS Cep\&RRL pipeline that apply to both Cepheids and RRL stars belong to the main trunk of the pipeline and are described in Sects.~\ref{3-peaks},~\ref{lc-rv-modelling},~\ref{sec:quality-flags},~\ref{phi-rise},~\ref{sky-regions},~\ref{amp-ratios}, and~\ref{sec:binarity}.\\ 
Modifications and new features implemented in the RRL branch of the SOS Cep\&RRL pipeline are presented in Sects.~\ref{sec:aRRd},~\ref{sec:blazhko},~\ref{sec:met-single},  and ~\ref{mass-metallicity-rrd}. 
Changes 
implemented in the Cepheid branch 
are presented in \citep{DR4-DPACP-275}.

\subsubsection{Three-peak algorithm}\label{3-peaks}
For DR3, we found that in many cases, particularly for RRL stars, when the SOS Cep\&RRL pipeline derives the period of candidate RRL and Cepheid stars using the Lomb--Scargle algorithm \citep{1976Ap&SS..39..447L,1982ApJ...263..835S}, 
a number of peaks in the periodogram exhibited nearly identical power, and the highest peak does not always correspond to the correct period. To reduce the number of spurious period 
detections  
we implemented an approach that we refer to as the `three-peak method'. This procedure is based on the Lomb--Scargle periodogram but differs from the standard approach in that it does not merely select the dominant frequency (the highest peak). Instead, the algorithm extracts the top three candidate frequencies in order of significance and tests them individually by fitting a Fourier series model to the phase-folded data for each frequency. The final pulsation frequency is ultimately established by selecting the one that minimises the scatter around the fitted Fourier model. 
Although the increased number of $G$-band epochs in DR4 may have significantly helped  alleviate this issue, the adoption of the three-peak algorithm remains especially beneficial for sources whose power spectra continue to display multiple peaks of similar power. 

\subsubsection{Test of light/RV curves modelling}\label{lc-rv-modelling} 
The refactored SOS Cep\&RRL code implements an updated approach in the  processing of light and $RV$ curves. If the Fourier modelling process fails to converge, or if the calculated peak-to-peak amplitude exceeds the parameter's configured limits (specifically, 2.2 mag for light and $100~\text{km}\,\text{s}^{-1}$ for $RV$ curves, respectively), the model is discarded. When a model is rejected, the system reports only the standard deviation and the mean (computed in  intensity for photometric data) of the observed data points. The user can easily flag sources with failed Fourier models by filtering for objects where the peak-to-peak amplitude of the light curve (\texttt{peak\_to\_peak\_x}, with \texttt{x = g, bp,
rp, grvs}), is empty (\texttt{NULL}) while the average magnitude (\texttt{int\_average\_x}) contains a valid entry. The identical logic applies to RVs: search for a  \texttt{NULL} value in \texttt{peak\_to\_peak\_rv} alongside an existing \texttt{average\_rv} value. For all such rejected cases, the reported 
\texttt{int\_average\_x} magnitude values 
are simply intensity-averages  
of the epoch photometric  
observations, just as the reported \texttt{average\_rv} value is the straightforward mean of the collected radial velocity 
measurements. The same approch is applied also to Cepheids \citep[see][Sect.~2.9]{DR4-DPACP-275}.

\subsubsection{Quality flags}\label{sec:quality-flags} 
Within the framework of DR4, we introduced two key metrics to assess the reliability of the light and $RV$ curves \citep[see][Sect.~2.7]{DR4-DPACP-275}. 

The first parameter, denoted as the Uniformity Index ($UI$), quantifies the quality of the curve's temporal sampling.
Adopting the mathematical formalism introduced by \citet{madore2005nonuniform},  
this index  is larger than zero and approaches unity when the phase coverage is perfectly distributed and free of redundant measurements.  This metric was computed for the four photometric bands as well as for the $RV$s, 
adopting specific nomenclature (e.g., \texttt{uniformity\_index\_x}, with 
\texttt{x = g, bp, rp, grvs} and \texttt{uniformity\_index\_rv}).

The second parameter is the light curve quality indicator, which essentially serves as an empirical S/N estimate. It is defined as the ratio of the standard deviation of the original time series to the root mean square (rms) of the Fourier fit residuals. The larger this ratio, the higher the quality of the light curves, with values lower than 3 typically identifying increasingly noisy light or $RV$ curves. Similarly, this  parameter follows a dedicated nomenclature for both photometric and $RV$ data (e.g., \texttt{lc\_quality\_flag\_x}, \texttt{rv\_quality\_flag}).
These flags are defined at SOS level to decide whether proceeding or not with some specific parts
of the pipeline, such as the search for secondary periodicities, multimode pulsation,
Blazhko modulation \citep{1907AN....175..325B}, etc.

\subsubsection{Rise time to maximum light parameter}\label{phi-rise}
Based on the Fourier fit of the $G$-band light curve, we also computed the rise time to maximum of the light curve, \texttt{phi\_rise}. Following \citet{schmidt1991AJ....102.1766S}, this parameter is defined as the phase interval between minimum light and the immediately following maximum. The \texttt{phi\_rise} metric provides a straightforward way to separate highly asymmetric light curves (\texttt{phi\_rise}$\sim 0.1-0.2$) from those exhibiting a more sinusoidal profile (\texttt{phi\_rise}$>0.2$).
This parameter, alongside the position in the Period-Amplitude ($PA$) diagram, may help 
distinguishing RRab from RRc stars, particularly in the short-period regime ($P < 0.4\text{ d}$)
provided an optimal fine-tuning of the parameter limits is adopted (see 
Sect.~\ref{sec:Short-P-RRab}). The \texttt{phi\_rise} parameter may also help disentangling the different Cepheid types (classical, anomalous, and BL Herculis) in the period range from 1 to 2.5 d. 

\subsubsection{Revised sky-subregions}\label{sky-regions}
In the last module of the main trunk sources are partitioned into distinct regions of the sky before sending them to the RRL and Cepheid branches. This regional partitioning 
is needed for the SOS analysis and validation procedures to capitalise on the distinct observational signatures of Cepheids and RRL stars across different regions of the sky \citep[see][]{Clementini-et-al-2019, Clementini-2023}. Five distinct spatial domains were adopted  in  DR3. Four of them were centered on external systems, namely, the LMC, the  SMC,  M31, and M33, and the fifth, designated as the All-Sky region, encompassing all remaining sources, predominantly situated within the MW. 
The LMC and SMC harbor significant populations  of Cepheids and RRL stars accessible down to the \textit{Gaia} photometric limit, whereas M31 and M33 host classical Cepheids also within {\it Gaia}'s limiting magnitude.
Target pulsators within a given external galaxy can be approximated as sharing a common distance, enabling the use of apparent magnitudes directly to evaluate their membership to the system and positions relative to canonical Period--Luminosity ($PL$) or 
$PW$ relations. Conversely, MW sources require conversion to absolute magnitudes via \textit{Gaia} parallaxes prior to placement on $PL$/$PW$ diagrams. These methodological distinctions necessitated tailored processing workflows within the SOS framework.
For DR4, the regions centered on the four  external systems remained unchanged\footnote{In particular the region for the LMC is a box centred on the galaxy at RA$_{\rm LMC}$(J2000)= $82.5^{\circ}$, 
    Dec$_{\rm LMC}$(J2000)=$-68.25^{\circ}$ and extending from $67.50^{\circ}$ to $97.50^{\circ}$ in RA and from $-75.00^{\circ}$ to $-62.00^{\circ}$ in Dec. Similarly, the region for the SMC is a box centred at RA$_{\rm SMC}$(J2000)= $16^{\circ}$, 
    Dec$_{\rm SMC}$(J2000)=$-73^{\circ}$ and extending from $0.00^{\circ}$ to $30.00^{\circ}$ in RA and from $-76.00^{\circ}$ to $-70.00^{\circ}$ in Dec.}, however, a sixth subregion targeting the Local Group dwarf galaxy NGC~6822, was  added, since this galaxy harbors a significant population of classical Cepheids accessible to \textit{Gaia} \citep[see][sect.~2.1 and table~1, for further details]{DR4-DPACP-275}. 
    
\subsubsection{Calculation of amplitude ratios}\label{amp-ratios}
Based on the Fourier models of the $G$, $G_\mathrm{ BP}$, $G_\mathrm{RP}$, and $G_\mathrm{ RVS}$ light curves, the SOS pipeline internally calculates the amplitude ratios: 
$\mathrm{Amp}(G)$/$\mathrm{Amp}(G_{\mathrm{BP}})$,
$\mathrm{Amp}(G)$/$\mathrm{Amp}(G_{\mathrm{RP}})$,
$\mathrm{Amp}(G_{\mathrm{BP})}$/$\mathrm{Amp}(G_{\mathrm{RP}})$,
and
$\mathrm{Amp}(G)$/$\mathrm{Amp}(G_{\mathrm{RVS}})$.
Using amplitude ratios across distinct photometric passbands provides an effective diagnostic to discriminate sinusoidal pulsators, such as RRc stars, from contact eclipsing binaries. The latter constitute a primary source of contamination, given the strong morphological similarity between their light curves and those of first-overtone RRL stars. 

\subsubsection{Binarity analysis}\label{sec:binarity}
In DR4, the SOS Cep\&RRL  pipeline was enhanced with a dedicated module specifically developed to detect and characterise binary systems using epoch $RV$ time series. Binary identification and orbital parameter estimation follow a multi-stage workflow, whose complete analytical formulation is described in detail in the companion paper on Cepheids \citep{DR4-DPACP-275}; here, we briefly outline  
the key steps of the binarity module, which are applied to all sources with more than 30 $RV$ measurements. 
\begin{itemize}
    \item \textbf{Trend analysis}: A first, computationally efficient hint regarding the presence of a companion is obtained by analysing the $RV$ residuals around a pulsation model based on a truncated Fourier series. By fitting these residuals with a  
    linear regression as a function of the observation time, we calculate the signal-to-noise ratio (S/N) of the resulting slope. Sources exhibiting S/N $> 3.5$ are preliminarily flagged as binaries. We note that this threshold was specifically calibrated on control samples of Cepheids, as a statistically significant number of confirmed binary and single sources is available in the literature for this class. In contrast, binarity in RR Lyrae stars remain largely unexplored, lacking a similarly robust reference sample. 
    
    \item \textbf{Simultaneous fit of orbit and pulsation}: For candidates with S/N $> 3.5$, the $RV$ time series is subsequently modelled using a global function that simultaneously accounts for both stellar pulsation and orbital motion. To circumvent the numerical instabilities of a direct fit, we employ a linearized formulation \citep{Gallenne_2018ApJ...867..121G} of the combined model, from which the physical orbital parameters (semi-amplitude $K$, eccentricity $e$, argument of periastron $\omega$, and orbital period $P_{\mathrm{orb}}$) are reconstructed. 
    
    \item \textbf{Orbital solution validation}: An orbital solution is validated and exported by the pipeline only if the derived parameters satisfy highly conservative empirical limits ($200.0 \le P_{\mathrm{orb}} \le 2000.0$~d, $0.015 \le e \le 0.85$, $10.0 \le K \le 20.0$~km~s$^{-1}$, and $S/N_K \ge 3$). The final uncertainties on the derived parameters are estimated through a standard non-parametric bootstrap procedure.
\end{itemize}
\noindent
Results from the analysis of RRL stars with the binarity module 
are presented in Sect.~\Ref{sec:binary-RRLs}. 

\subsubsection{Anomalous double-mode RRL stars}\label{sec:aRRd}
Increasing numbers of pulsation modes and modulations at millimagnitude level  have been detected in RRL stars thanks to space-based missions like MOST, CoRoT, Kepler (and K2) and, most recenly, TESS. They have filled with additional modes specific portions of the Petersen diagram for RRL stars 
\citep[see e.g.][]
{2017EPJWC.15206003S,2022ApJS..258....8M}. Additionally, a distinct group of anomalous double-mode RR Lyrae stars (aRRd variables) has been identified. These objects have different period ratios than classical RRd stars. They include:
\begin{itemize}
\item [i)] RR$_{0.68}$ stars (hereafter aRR68), which are RRL sources with a dominant radial first-overtone mode and an additional longer-period variability mode, clustering in the Petersen diagram around $P_{1\mathrm{O}}/P_X \sim 0.686$ (where $P_{1\mathrm{O}}$ and $P_X$ are the periods of the radial first overtone and the additional longer-period mode, respectively), discovered by \citet{2015MNRAS.451L..25N};
\item [ii)] RR$_{0.61}$ stars (hereafter aRR61), which are RRL sources pulsating in the radial first-overtone mode with an additional longer-period variability mode, showing a period ratio $P_X/P_{1\mathrm{O}}$ in the range 0.60--0.64, discovered by \citet{2019MNRAS.487.5584N};
\item [iii)] RR$_{0.59}$ stars (hereafter aRR59), which are RRL sources possibly pulsating in the second radial overtone mode ($P_2$), with an additional longer-period variability mode ($P_0$) and a period ratio $P_2/P_0$ in the range 0.58--0.60 \citep{2017EPJWC.16004008M,2022ApJS..258....8M}\footnote{
For aRR59 sources, whose shorter period 
is identified as the second overtone pulsation 
 mode ($P_2$), 
this shorter period is nevertheless reported under the \texttt{p1\_o} column in the DR4  \texttt{vari\_rrlyrae table}.  
This is due to the current pipeline lacking a dedicated \texttt{p2\_o} field for RRL stars, a structural limitation that will be addressed in Data Release 5 (DR5).}.
\end{itemize}
\begin{table}[h!]
\caption{Period and period ratio boundaries used in the SOS Cep\&RRL pipeline for RRd and aRRd stars.}
\label{tab:rrd_criteria}
\centering
\begin{tabular}{lcc}
\hline\hline
\noalign{\smallskip}
Class & Period ratio 
& Reference period  \\
& & (d)\\
\noalign{\smallskip}
\hline
\noalign{\smallskip}
RRd  & $0.724 < P_{1\mathrm{o}}/P_{\mathrm{f}} < 0.752$ & $0.30 < P_{\mathrm{f}} < 0.62$ \\
aRR59 &$0.58 < P_{1\mathrm{o}}/P_{\mathrm{f}} <0.60$& $0.35 < P_{\mathrm{f}} < 0.65$ \\
aRR61 & $0.61 < P_{\mathrm{X}}/P_{1\mathrm{o}} < 0.62$ & $0.25 < P_{1\mathrm{o}} < 0.35$  \\
aRR68 & $0.66 < P_{1\mathrm{o}}/P_{\mathrm{f}} < 0.69$ & $0.35 < P_{\mathrm{f}} < 0.65$ \\
\noalign{\smallskip}
\hline
\end{tabular}
\end{table}
For DR4, the SOS Cep\&RRL pipeline module handling double-mode RRL sources was updated to enable the detection of both classical RRd and aRRd stars.  
The conditions applied to identify the different double-mode RRL types are summarized in Table~\ref{tab:rrd_criteria}. For classical RRd stars, they are the same as in DR3. 
For the aRR59 and aRR68  classes, they were taken from fig.~12, and for aRR61 from fig.~13 of   \citep{2022ApJS..258....8M}.  The aRR61 stars appear to define separate sequences at $\sim$0.615 and $\sim$0.63 in the Petersen diagram \citep[see fig.~13 in][]{2022ApJS..258....8M}. However, we restricted our analysis to the  most populated sequence at: $0.61 < P_{\mathrm{X}}/P_{1\mathrm{o}} < 0.62$.   
Results from the identification of RRd and aRRd stars are presented in Sect.~\ref{RRd-aRRd}.

\subsubsection{RRL stars affected by the Blazhko effect}\label{sec:blazhko} 
The Blazhko effect \citep{1907AN....175..325B} is a quasi-periodic modulation of the amplitude and phase of the light curve in RRL stars, occurring on time scales ranging from a few days\footnote{The shortest Blazhko period observed so far is for RRLYR-24030, an RRc star with $P_{\text{Blazhko}} = 2.23$~d \citep{2018MNRAS.480.1229N}.} to thousands of days. Although the Blazhko effect has been known for more than a century, a complete theoretical explanation of its physical mechanism remains elusive \citep[][and references therein]{2016CoKon.105...61K}. Table~1 in \citet{2016CoKon.105...61K} reports incidence rates of the Blazhko effect for RRab stars observed across a variety of surveys. Incidence rates as high as 30--60\% are reported for the Galactic field based on ground-based \citep{2009MNRAS.400.1006J,2014A&A...562A..90S} and space-based photometry from \textit{CoRoT} and \textit{Kepler} \citep{2014IAUS..301..241S,2014A&A...570A.100S}, as well as rates in the Galactic bulge from 30\%  \citep[][based on OGLE III data]{2011AcA....61....1S} up to 40.3\% \citep[][based on OGLE IV data]{2017MNRAS.466.2602P}, 20\% in the LMC \citep{2009AcA....59....1S}, and 22\% in the SMC \citep{2010AcA....60..165S}. More recently, \citet{2025AJ....169..310D} reported a lower limit of $11.4 \pm 0.4\%$ for the Blazhko incidence rate, based on a sample of $\sim$3000 RRL stars with LINEAR \citep{Palaversa-et-al-2013} and Zwicky Transient Facility \citep[ZTF;][]{2019PASP..131a8002B} light curves.

With a temporal baseline exceeding 2000 days, $G$-band light curves averaging over 70 data points, and millimag-level single-epoch photometric uncertainties for bright RRL stars, \textit{Gaia}~DR4 enables a systematic search for candidate Blazhko RRL stars based on a homogeneous, all-sky, space-based photometric dataset.
To establish our detection procedure, we adopted as a reference and training set a sample comprising 462 known bright Blazhko stars in the Galactic field from the compilations of  \citet{2013A&A...549A.101S}\footnote{\url{https://www.physics.muni.cz/~blasgalf/}}, \citet{2014A&A...562A..90S} and \citet{2016A&A...592A.144S}, along with a subset of 
the Blazhko RRL stars in the Galactic bulge from \citet{2020MNRAS.494.1237S}, which were 
counter-identified by cross-matching in coordinates with the DR4 RRL stars. Visual inspection of the $G$-band DR4 light curves for the 
bright Galactic field Blazhko stars and of a randomly selected subsample of the 
bulge stars was used to define an identification criterion based on the \texttt{lc\_quality\_flag\_g} metric  (Sect.~\ref{sec:quality-flags}). 
Sources exhibiting residual variability and a significant secondary periodicity, after removing RRd and aRRd variables and filtering for \texttt{lc\_quality\_flag\_g}$< 3.0$, are flagged as Blazhko candidates. This information is provided in the Boolean field \texttt{blazhko\_flag}.
Candidate Blazhko RRL stars identified via this procedure are discussed in Sect.~\ref{Blazhko-RRLs}. 

\subsubsection{Metallicity of single-mode RRL stars}\label{sec:met-single}
In DR3, individual photometric metallicities for RRL stars were estimated with the SOS Cep\&RRL pipeline using the \citet{Nemec-et-al-2013} relations. These relations were derived using the $\phi_{31}$ Fourier parameters of a sample of RRL stars observed in the \textit{Kepler} photometric system, that we transformed to the {\it Gaia} photometric system, 
and metal abundances from high-resolution spectroscopy spanning a limited [Fe/H] range \citep[see][for details]{Clementini-2023}. 
For DR4, we adopted new empirical relations derived by \citet{2025MNRAS.536.2749M} using machine-learning techniques. 
These new relations were obtained using periods and $\phi_{31}$, $A_2$ Fourier parameters derived directly from the {\it Gaia} $G$-band light curves of RRL stars, along with spectroscopic metallicities covering the entire [Fe/H] range typically spanned by RRL stars (see Sect.~\ref{sec:sos-met} for details). 
Final uncertainties of the photomeric metallicity values were determined by adding in quadrature the error estimated from Monte Carlo simulations 
and the intrinsic rms scatter of the \citet{2025MNRAS.536.2749M} relations, 
thus revising the overestimated metallicity errors computed in DR3.
The photometric metal abundances derived for the DR4 RRL stars are presented in Sect.~\ref{sec:sos-met} for RRab and RRc variables, and in Sect.~\ref{mass-metallicity-rrd} below for the RRd stars. 

\subsubsection{Mass and metallicity of RRd stars}\label{mass-metallicity-rrd}
For sources classified as RRd variables, the SOS pipeline computes the metallicity, [Fe/H], using the relations provided by \citet{2024MNRAS.529..296N}. Based on their work, we derive the [Fe/H] value from the fundamental-mode period ($P_\mathrm{f}$) via the following equation:
\begin{equation}
    \rm [Fe/H] = 7.59 -13.25 \sqrt{P_\mathrm{f}}
\end{equation}
This equation is valid provided that the fundamental-mode period ($P_\mathrm{f}$) and the first-overtone period ($P_\mathrm{1O}$) satisfy the following conditions:
\begin{equation}
    0.7418 \leq P_\mathrm{1O}/P_\mathrm{f} \leq 0.7477 \quad \text{and} \quad 0.45 \leq P_\mathrm{f} \leq 0.59.
\end{equation}
To estimate the uncertainty on the derived [Fe/H] values, we adopted the r.m.s. scatter of the employed relation, which is equal to 0.17 dex.
The pipeline accepts the resulting [Fe/H] estimates as valid only if they fall within the predefined metallicity range $[-3.0, 0.5]$ dex.
Furthermore, for all RRd sources with a successfully-derived [Fe/H] value, a mass estimate is also computed using the relation from \citet{2015ApJ...808...50M}:
\begin{equation}
\rm    M = -0.85 -2.8 \log(P_\mathrm{1O}/P_\mathrm{f}) -0.097 \, (\mathrm{[Fe/H]} + \log Z_\odot)
\end{equation}
where we adopted a solar metallicity value of $Z_\odot = 0.0139$ \citep{2021A&A...653A.141A}. The uncertainty on the mass estimate was derived from the intrinsic dispersion of this relation ($\sigma_{\log M}=0.004$ dex). Because the equation yields the mass in a logarithmic scale, the linear uncertainty was computed via standard error propagation as $\sigma_M = M \ln(10) \sigma_{\log M}$.\\
\par\noindent
A summary of new parameters and flags provided by the SOS pipeline, which represent novel entries of the \textit{Gaia}~DR4 \texttt{vari\_rrlyrae} table, is presented in Table~\ref{table:4aRRL_new}. The parameters 
already available for DR3 
were omitted.  
For a detailed description of those standard quantities, we refer the reader to  
\citet[][table~12]{Clementini-2023} and the \textit{Gaia}~DR4 documentation {\bf [LINK to be provided here after Dec. 2nd, 2026 (DR4 day)]}. Finally, we remind the reader that, unless stated otherwise, errors for all parameters and quantities computed by the SOS Cep\&RRL pipeline for confirmed RRL stars (and Cepheids) have been estimated since DR3 via a bootstrap technique, following the procedure described in \citet[Sect.~2]{Clementini-2023}. 
 
\subsection{Source  Consolidation}\label{sec:consolidation}
\par\noindent
A novel feature of \textit{Gaia}~DR4 is the direct incorporation into the primary \texttt{Gaia\_source} table of consolidated source parameters selected across multiple processing modules, ensuring that each consolidated source is assigned the most appropriate parameter values (see \url{https://www.cosmos.esa.int/web/gaia/dr4}). In practice, data products derived from specific pipelines (such as the SOS Cep\&RRL) were promoted to the main catalogue whenever they offered a superior determination compared to standard processing. 

 For RRL stars, and pulsating stars in general, the intensity-averaged magnitudes computed by the SOS Cep\&RRL pipeline \citep[see][]{Clementini-et-al-2016} from the Fourier-modelled light curves (or directly from the photometric observations when Fourier modelling fails) represent a significantly better estimate of the static magnitude the star would have in the absence of pulsation than the arithmetic mean in magnitudes, making them eligible for promotion to \texttt{Gaia\_source}. 
Similarly, mean $RV$ values derived from the Fourier-modelled $RV$ curves are preferred over a simple arithmetic average of the observations.
However, within the framework of validating the RRL stars to release in DR4, we applied stringent quality-control constraints to the intensity-averaged $G$, $G_{\mathrm{BP}}$, and $G_{\mathrm{RP}}$ magnitudes\footnote{For DR4, the $G_{\mathrm{RVS}}$ photometry was not consolidated.} and the mean $RV$ values computed by the SOS Cep\&RRL pipeline to ensure the reliability of the consolidated RRL stars. These criteria are described in Sects.~\ref{sec:RV-SOS-processing} and \ref{sec:consolidated_photometry}.
 
\section{Application of the SOS Cep\&RRL pipeline to the
DR4 dataset: Input data and source selections}
\label{sec:app_to_sos}
Similarly to \textit{Gaia} DR3,
the variability processing for DR4 (see \textit{Gaia} DR4 Documentation, \citealt{2026gdr4.reptE..15A}) is based on the analysis of Field-of-View (FoV) transit 
integrated  $G$, $G_{\mathrm{BP}}$, and $G_{\mathrm{RP}}$ time series photometry 
\citep{DR4-DPACP-281}, along with $RV$ time series from the RVS \citep{DR4-DPACP-241, DR4-DPACP-240}. 
For DR4, epoch photometry in the $G_{\mathrm{RVS}}$ band, a magnitude computed from the {\it Gaia} DR3 $G$ and $G_\mathrm{RP}$ mean magnitudes through the transformation of \citet[Sect.~5]{DR3-DPACP-155}, was also  included in the processing\footnote{Epoch $RV$s and  $G_{\mathrm{RVS}}$ magnitudes
can be retrieved from the \texttt{rvs\_epoch\_parameters\_single} and
\texttt{rvs\_epoch\_parameters\_double} tables of the DR4 archive. The former are extracted only for sources with \texttt{external\_apparent\_grvs}~$\leq 14$, corresponding to $G \lesssim 15$ for RRL  stars.}. A chain of operators applied sequentially transform and filter from outliers the input photometric and $RV$ 
time series, before feeding them to the general variability pipeline. They are summarized in fig.~15.2 and described in detail in sect. 15.2.3.2 of {\it Gaia} DR4 Documentation \citep{2026gdr4.reptE..15A}. Among them, the \texttt{MultibandOutlierRemovalOperator --MORO}, 
which identifies outliers from
comparing the measurements in the three  main {\it Gaia} photometric
bands and, particularly, the  \texttt{RemoveOutliersFaintAndBrightOperator -- ROFABO},  
whose configuration 
parameters we 
specifically tailored to RRL stars (and Cepheids),   
and the  \texttt{RvsMadOutlierRemovalToPhotometricOperator}, which applies a similar approach as the ROFABO to clean the $RV$S time-series, 
were of relevance to remove 
poor measurements from the time-series processed through the SOS Cep\&RRL pipeline.
\par 
Candidate variable sources are first identified and classified by the modules of the general variability pipeline described in \citet{DR1-DPACP-15, DR3-DPACP-162} and \citet{DR4-DPACP-255} for DR4.
In particular, all-sky
variable sources detected  by the General Variability Detection (GVD) module \citep{DR4-DPACP-244} 
are classified 
by the  Supervised Classification module (\citealt{DR4-DPACP-258}) 
\citep[see fig.~15.1 of {\it Gaia} DR4 Documentation,][and \citealt{DR4-DPACP-255}]{2026gdr4.reptE..15A}, 
which assigned to each source a probability of belonging to a given class. Those classified as  RRL (and Cepheid) candidates, are then fed into the specialized SOS  Cep\&RRL pipeline for validation and the subsequent derivation of characteristic parameters for the confirmed Cepheids and RRL stars.
\par
The following criteria were applied to select the RRL candidates to be processed with the SOS Cep\&RRL pipeline: 
\begin{itemize}
    \item candidates already known in the literature as RRL stars were retained independently of the probability assigned by the Supervised Classification module. For new sources, we adopted a minimum probability threshold of 0.8; but no probability threshold was applied to new sources used as the training set for validation with our newly developed Machine Learning pipeline \texttt{MACCHININOS} \citep[][see Sect.~\ref{sec:vali_criteria}]{DR4-DPACP-304}, provided they possessed at least the $\phi_{21}$ and $R_{21}$ Fourier parameters;   
     \item sources were processed through the SOS pipeline only if they had at least 12 valid phase points in the $G$ band (\texttt{number\_of\_clean\_epoch\_g}) after the removal of outliers by the \texttt{MORO} and \texttt{ROFABO} operators. Similarly, for the other photometric bands ($G_{\mathrm{BP}}$, $G_{\mathrm{RP}}$, and $G_{\mathrm{RVS}}$) and the $RV$ observations, a given passband or data type was included in the source processing only if it contained at  least 12 phase points—the minimum number required to compute Fourier models. Otherwise, that specific band or time series was excluded from the processing of the source;    
    \item a peak-to-peak amplitude $> 0.05$~mag in the \gmag\ band (lowered from the 0.1~mag threshold used in DR3 thanks to the improved photometry in DR4), enabling an increased recovery of known RRL stars; 
    \item periods in the range of 0.2 $\leq P < $ 1.0 d.
   \end{itemize} 
\par\noindent
Furthermore, as in DR3, the module searching for secondary periodicities in the time-series photometry of RR Lyrae stars was applied exclusively to sources with over 40 $G$-band measurements (FoV transits). Additionally, it required the residual scatter from the primary-period Fourier model to exceed a specific threshold. While this cutoff was set to 0.05~mag in DR3, the overall quality enhancement of the DR4 $G$-band light curves allowed us to lower it to 0.038~mag, thereby maximizing the recovery of known RRd stars. 

\begin{figure}[!htbp]
   \centering
\includegraphics[scale=0.40]{ 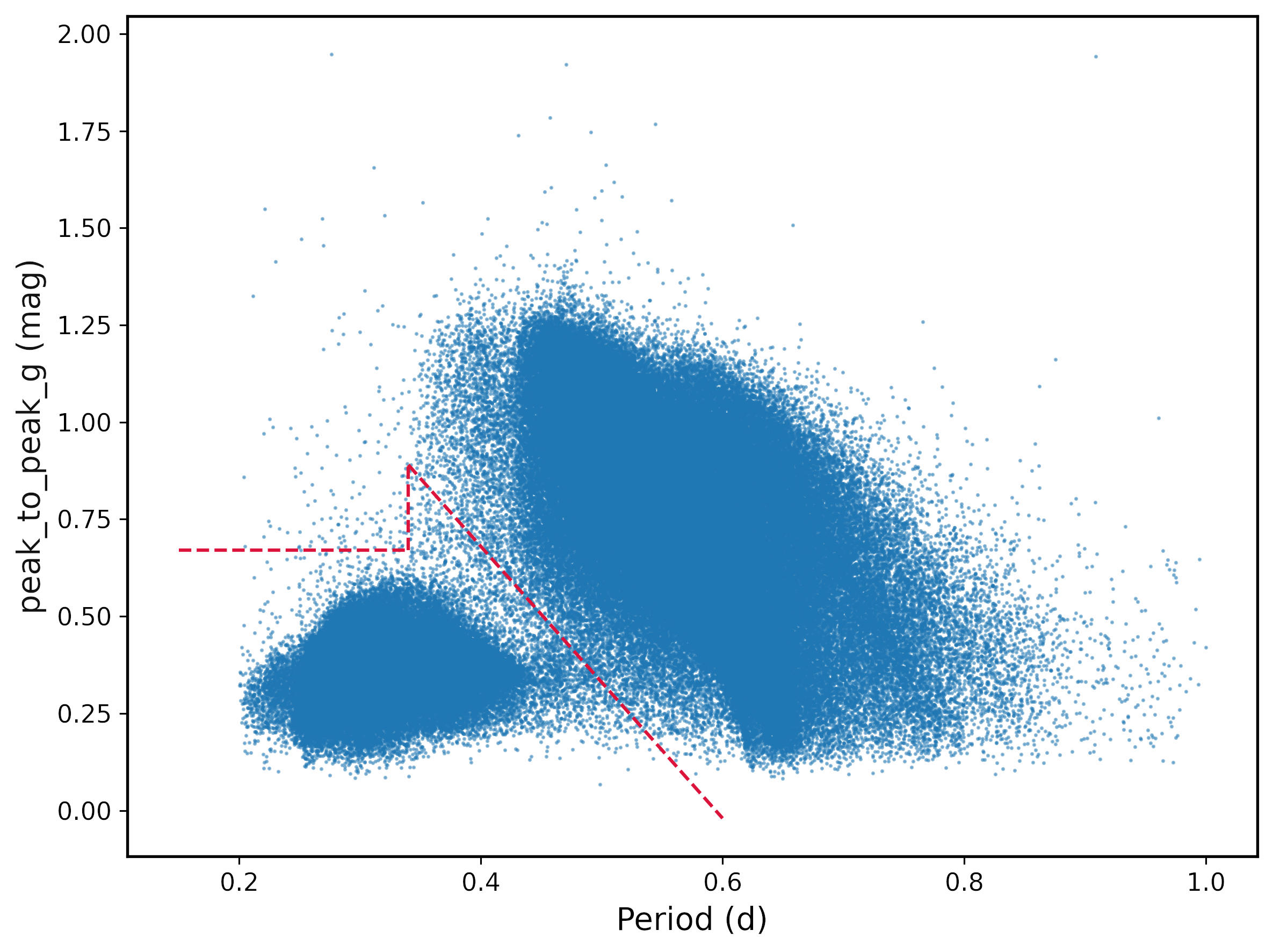}
   \caption{Period--amplitude in the $G$-band (\texttt{peak\_to\_peak\_g}) diagram of the {\it Gaia} DR4 RRL sample published in the  \texttt{dr4\_vari\_rrlyrae} table. A red dashed 
   line shows the empirical boundaries adopted to discriminate between RRab and RRc stars (see sect.~2 of \citealt[][for details]{Clementini-2023}).}
\label{fig:taglio_silvio}
\end{figure}

Fundamental-mode and first-overtone RRL stars were separated in the $PA$ diagram adopting the new boundaries derived in DR3 \citep[see][sect.~2]{Clementini-2023} to distinguish high-amplitude short-period RRab from RRc stars. The new boundaries are indicated in Fig.~\ref{fig:taglio_silvio} by a red dashed line overlaid on the $PA$ diagram of the confirmed DR4 RRL stars. 

The $\phi_{\mathrm{rise}}$ parameter introduced in DR4, which explicitly accounts for the steeper brightness rise to maximum light in RRab stars relative to RRc stars by measuring the fraction of the pulsation cycle spent from minimum to maximum brightness, is one of the key features used to train the ML models in \texttt{MACCHININOS} \citep{DR4-DPACP-304} and further facilitated the distinction between the two RRL subtypes during validation. 
However, as discussed in Sect.~\ref{sec:Short-P-RRab}, a fraction of these short-period RRab stars was not captured by this procedure. 
\par
Finally, the SOS Cep\&RRL routine computing amplitude ratios was activated for the processing of the DR4 RRL candidates. This module calculated the $\text{Amp}(G)/\text{Amp}(G_{\mathrm{BP}})$, $\text{Amp}(G)/\text{Amp}(G_{\mathrm{RP}})$, and $\text{Amp}(G_{\mathrm{BP}})/\text{Amp}(G_{\mathrm{RP}})$ amplitude ratios, which were subsequently used during validation to identify eclipsing binary contamination within the RR Lyrae sample (see Sect.s~\ref{sec:vali_criteria} and 
 ~\ref{sec:s_vali}). 

In total, 18.5~M sources were processed by the Cep\&RRL SOS pipeline (this number includes  RR~Lyrae and Cepheid candidates). Within this sample, approximately 7.3~M 
candidates were assigned a membership score of \texttt{fmembershipscore}=1 in the RR~Lyrae branch of the pipeline (see \citealt{Clementini-et-al-2019, Clementini-2023} for details on the Cep\&RRL SOS pipeline classification scheme). This exceptionally large number stems from the absence of a selection on probability, or the low minimum probability threshold adopted when feeding candidate sources from the Supervised Classification module into the SOS pipeline.
   \begin{figure*}[!htbp]
   \centering
   \includegraphics[scale=0.50]{ 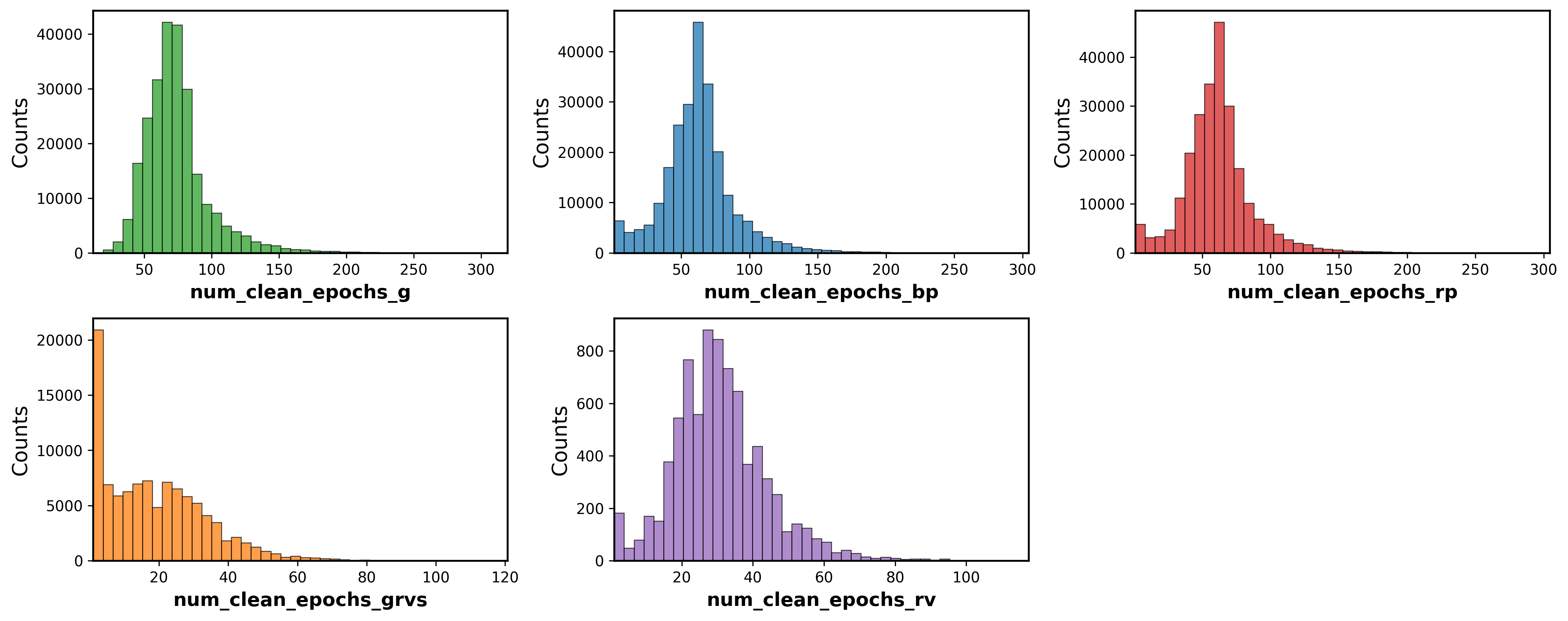}
   \caption{Distributions in number of clean epochs available for the {\rm 246\,380} confirmed RRL stars in the {\it Gaia} photometric passbands and in the $RV$ data.
{\it Top panels}: distributions for the   
$G$ (left; mean = {\rm 74}, median = {\rm 
70}), 
$G_\mathrm{BP}$  
(centre; mean = {\rm 63}, median = {\rm 62}), and  
$G_\mathrm{RP}$  
(right; mean = {\rm 62}, median = {\rm 60}) photometry.
{\it Bottom panels}: distributions for the  
$G_\mathrm{RVS}$ 
photometry (left; mean = {\rm 19}, median = {\rm 17}) and the 
$RV$ measurements (centre; mean = {\rm 31}, median = {\rm 29}).}
\label{fig:nepoch-Phot}
\end{figure*}
\begin{figure*}[!htbp]
   \centering
\includegraphics[scale=0.47]{ 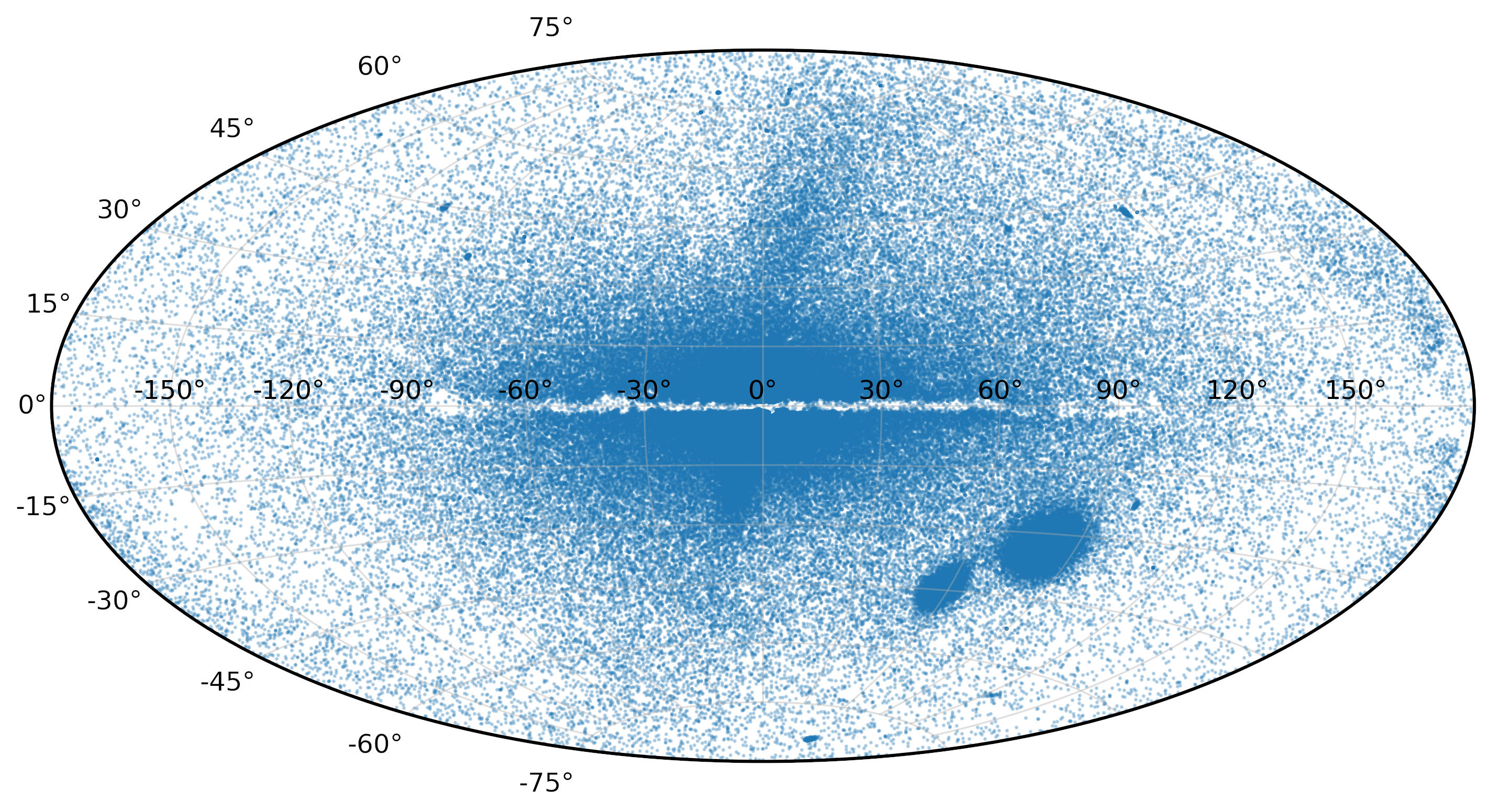}
\includegraphics[scale=0.55]{ 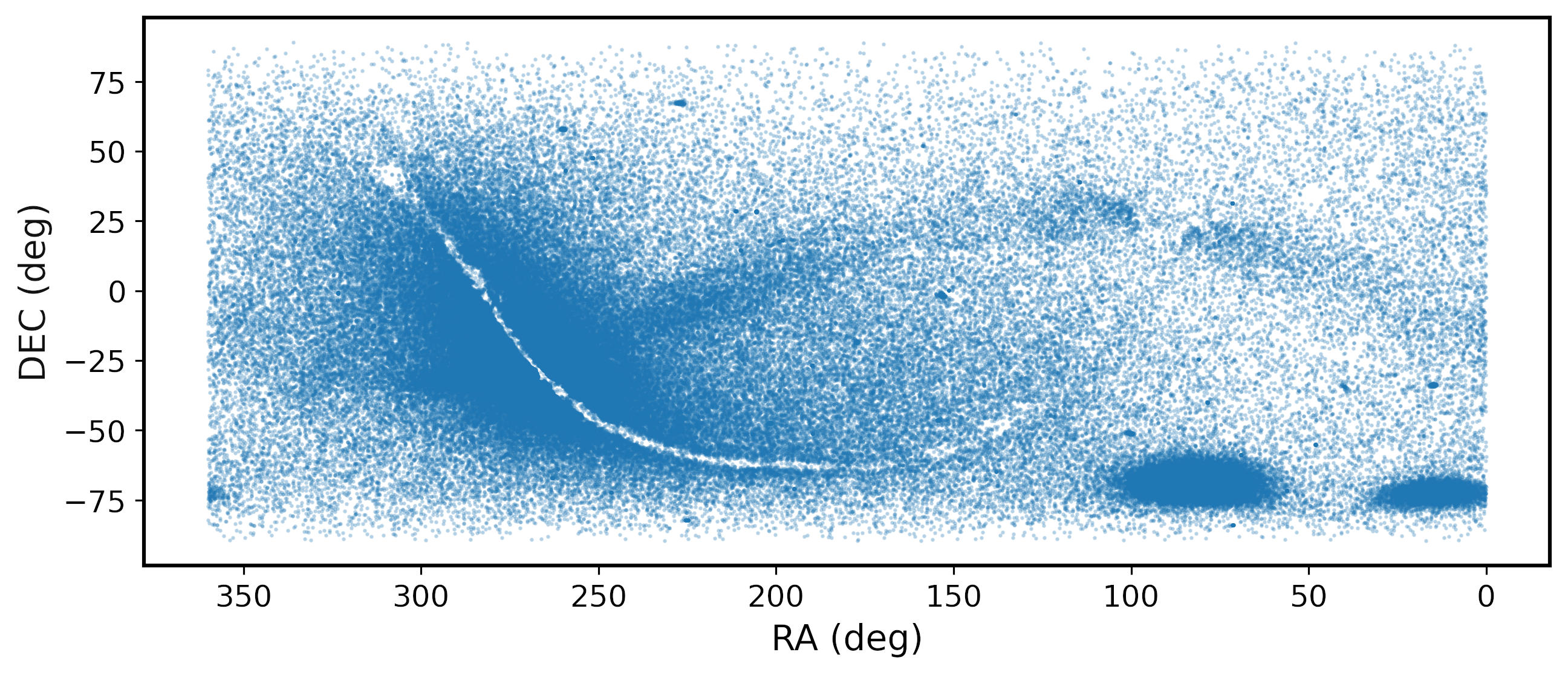}
     \caption{Sky distributions in Galactic coordinates (top panel) and equatorial coordinates (bottom panel) of {\rm 246\,380} DR4 RRL stars included in the \texttt{vari\_rrlyrae} table.}
     \label{fig:skymap_all}
    \end{figure*}

 \begin{figure*}[!htbp]
   \centering
\includegraphics[scale=0.68]{ 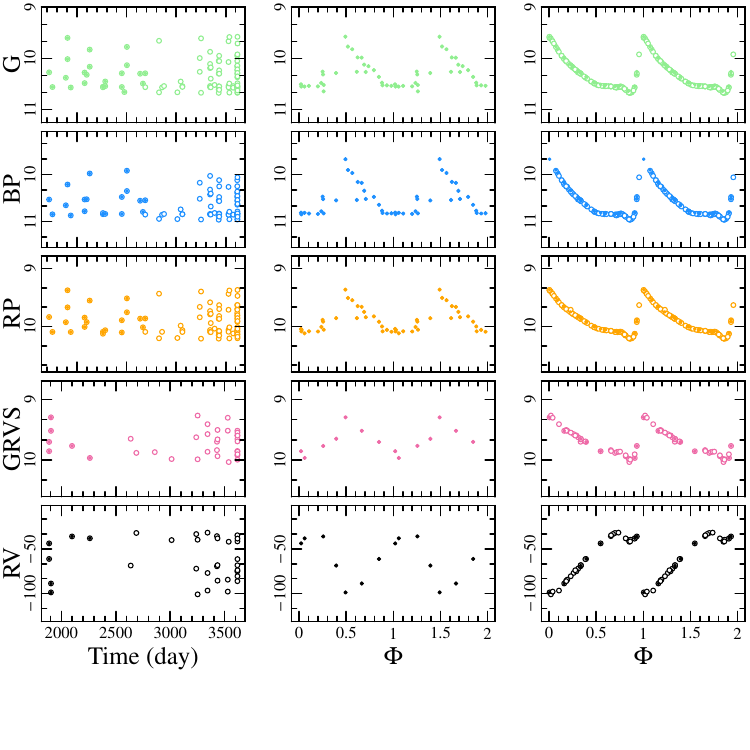}~\includegraphics[scale=0.68]{ 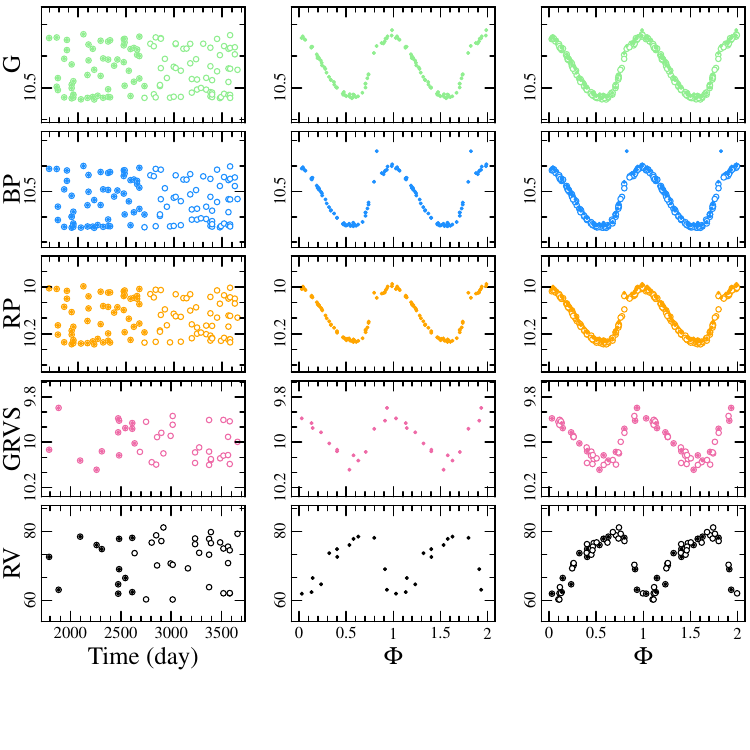} 
      \caption{Examples of light and $RV$ 
      curves for SOS-confirmed RRab (left panels) and RRc (right panels) stars included in the {\it Gaia} DR4 \texttt{vari\_rrlyrae} table. For each star, the panels display (from top to bottom and left to right): the $G$, $G_\mathrm{BP}$, $G_\mathrm{RP}$, $G_\mathrm{RVS}$, and 
      $RV$ time-series data as a function of Time=($\text{BJD} - 2455197.5$), the folded light and $RV$ curves using  the {\it Gaia} DR3 data and period, and the folded light and $RV$ curves based on {\it Gaia} DR4 data and period. Notably, the noisy DR3 curves for the RRab star are due to an incorrect period assigned in DR3.} 
    \label{fig:light-curves-DR4}
    \end{figure*}

\subsection{Revised reference sample for DR4 and validation criteria}\label{sec:vali_criteria}
To validate known sources, we adopted the general approach applied to \textit{Gaia}~DR3 data \citep{Clementini-2023}. 
For \textit{Gaia}~DR4, our reference sample consists of a dataset of 188\,126 sources, described in Sect.~2.1 of the paper presenting the MACCHININOS ML pipeline \citep{DR4-DPACP-304}. This reference sample comprises a combination of confirmed DR3 \texttt{vari\_rrlyrae} sources, RRLs exhibiting the Blazhko effect and anomalous double-mode pulsation, and a selected sub-sample of known literature RRLs identified by the \textit{Gaia}~DR3 general variability classifier \citep{Rimoldini-2023}. Among these $188\,126$ reference sources, $188\,042$ were successfully retrieved within the $7.3$~million candidates assigned \texttt{fmembershipscore}=1 as RRL stars by the SOS pipeline. 
Using the validation procedures outlined  
in Sect.~3.2 of  
\citet{Clementini-2023} we recovered  \textrm{228\,288} 
known RRL stars with literature counterparts by  cross-matching in coordinates (RA, Dec) with the updated compilation of known RRLs described in \citet{Clementini-2023}.

To evaluate and validate new candidates lacking literature counterparts, we deployed our dedicated ML pipeline (\texttt{MACCHININOS}), which exploits the full suite of pulsation and photometric parameters provided by the updated DR4 SOS Cep\&RRL pipeline. 
However, as a sanity check and performance test, we also fed into \texttt{MACCHININOS} a fraction of known literature RRL stars, previously confirmed through standard procedures.  
In total, the ML pipeline successfully confirmed 
{\rm 29\,828} sources. Specifically:
\begin{itemize}
\item {\rm 
23\,063} 
sources coinciding  with known literature RRL stars that had been already validated using classic methods; and
\item {\rm 
6765} 
sources that are newly discovered RRL candidates;
\item then an additional {\rm 
11\,327} 
new RRL stars were recovered using a streamlined variant of the model (\texttt{MACCHININOS} Ultralight  \citep{DR4-DPACP-304}, configured without Fourier parameters). 
\end{itemize}
Combining the  
sample of newly discovered 
and literature-confirmed RRL sources brings to {\rm 246\,380} the total number of validated 
RRL stars published in the DR4 
\texttt{vari\_rrlyrae} table. 
They have \texttt{lc\_qualiy\_flag\_g} and \texttt{uniformity\_index\_g} ranging from {\rm 0.04} to {\rm 158.58} and from {\rm 0.79} to {\rm 1.00}, respectively. 
Among them, {\rm 168\,024} are fundamental mode (RRab), {\rm 69\,832} are first overtone (RRc), {\rm 8524} are double-mode (RRd and aRRd; see Sect.~\ref{RRd-aRRd}) pulsators, and a total of {\rm 36\,033} are  RRL stars flagged as
potentially being affected by the Blazhko effect (see Sect.~\ref{Blazhko-RRLs}). 
This total represents the final count of confirmed DR4 RRL stars after removing a number of  eclipsing binaries, by far the main source of contamination, which were identified using amplitude ratios \citep[following the procedure in Sect.~6.9 of][]{Clementini-2023} and by resolving overlaps with the SOS eclipsing binary catalogue \citep{DR4-DPACP-264}, alongside a few AGNs, long-period variables, rotational modulation sources, and flare stars. 
However, it  still includes 364 RRL stars that overlap with Cepheid candidates in the \texttt{vari\_cepheid} table \citep{DR4-DPACP-275}.
It was not possible to achieve an unambiguous classification for these 364 sources. We list them in Table~\ref{tab:doubleMembership} along with their alternative classifications (RRL star, ACEP\_1O, or DCEP\_1O). 

For both the known RRL stars and the new ones validated through the ML pipeline, individual distances were estimated using the RRL $PW$ relation. Specifically, we applied an all-sky $PW$ relation calibrated  on sources brighter than $G \sim 15$~mag. The calibration and implementation of the all-sky $PW$ followed the methodology described in \citet[][sect.~3.2]{DR4-DPACP-277}, where the RRL distances were utilized to study the MW structure. 
For fainter RRL stars located in high-density environments, such as the Magellanic Clouds, the same all-sky $PW$ relation was applied, with zero-point anchored to the LMC distance modulus from \citet{Pietrzynski-2019} and the SMC modulus from \citet{Graczyk-2020}, respectively. 

Figure~\ref{fig:nepoch-Phot} shows the distribution of the number of clean epoch observations available across the different \textit{Gaia} photometric bands ($G_{\mathrm{BP}}$, $G$, $G_{\mathrm{RP}}$, $G_{\mathrm{RVS}}$) and the $RV$,   time series for the entire sample of $246\,380$ confirmed RR~Lyrae stars, whereas Fig.~\ref{fig:skymap_all} displays their sky distribution in both Galactic and equatorial ($\mathrm{RA}, \mathrm{Dec}$) coordinates. 
The top panel shows an Aitoff projection in Galactic coordinates, highlighting the smooth, isotropic distribution of the halo sources as well as the two dominant overdensities in the southern Galactic hemisphere tracing the LMC and SMC, alongside the prominent tidal stream of the disrupting Sagittarius dwarf galaxy crossing the Galactic disc just below the Galactic centre. Beyond these major systems, the visible density enhancements trace about a hundred globular clusters as well as more than 20 dwarf spheroidal and ultra-faint dwarf galaxies, accounting for a total of approximately $3200$ known RRL members. The bottom panel displaying the sky coverage in equatorial coordinates, confirms the homogeneous all-sky sampling provided by \textit{Gaia} DR4.

Figure~\ref{fig:light-curves-DR4} shows examples of light and $RV$ curves for SOS-confirmed RRab and RRc stars in the \textit{Gaia}~DR4 \texttt{vari\_rrlyrae} table. For each subtype, the figure presents time series and folded curves across four photometric pass-bands ($G$, $G_{\rm{BP}}$, $G_{\rm{RP}}$, and $G_{\mathrm{RVS}}$) and the $RV$ measurements (Sect.~\ref{sec:s_rvs}), 
comparing the unfolded data with the phase-folded light and $RV$ curves from \textit{Gaia}~DR3 and \textit{Gaia}~DR4.
   
\subsection{DR4 versus DR3 RR Lyrae stars} \label{sec:missing}
Based on a cross-match in coordinates, {\rm 202\,415} 
of the 246\,380 RRL stars published in the DR4 \texttt{vari\_rrlyrae} table are RRL sources previously included in the \textit{Gaia}~DR3 \texttt{vari\_rrlyrae} table. 
Thus, although approximately 25\% of the DR3 RRL stars were not recovered in DR4, we identified about $44\,000$ RRL stars that were absent from the DR3 \texttt{vari\_rrlyrae} table. Among these, $23\,000$ are previously cataloged in the literature, while more than $18\,000$ represent new discoveries by \textit{Gaia}. The reasons for this non-recovery of a fraction of the DR3 RRL stars are manifold.  
As for each previous \textit{Gaia} releases, \textit{Gaia}~DR4 involves a complete reprocessing of the raw data collected over the 66~months of observations since the mission start. Ongoing enhancements to the astrometric, photometric, and spectroscopic pipelines mean that the resulting time series are improved and not directly comparable to those of earlier releases. Crucially, astrometric refinements and the identification of new sources led to updated \texttt{source\_id} assignments, with some single DR3 sources being resolved into multiple objects in DR4.
Cross-matching between DR3 and DR4 using positional coordinates rather than source identifiers is recommended, as it can help recover DR3 sources. However, for DR3 sources that have been split into multiple components in DR4, there is no guarantee that the DR4 source closest to the original DR3 coordinates is indeed the primary counterpart of the DR3 source. 
Furthermore, improved photometric handling of faint and blended sources alters the photometry between releases, leading to source completeness variations.
   \begin{figure}[!htbp]
   \centering
   \includegraphics[scale=0.24]{ 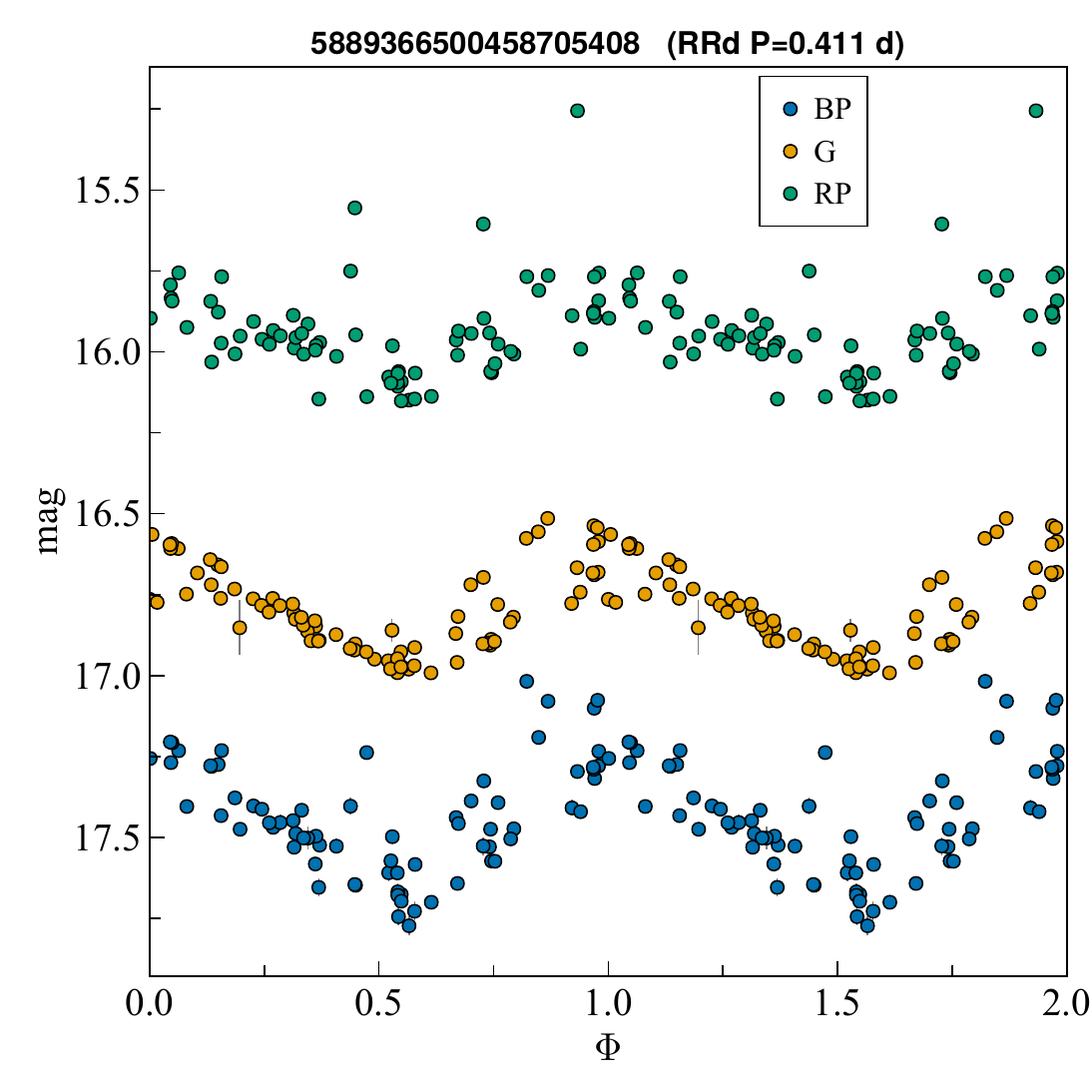}
   \includegraphics[scale=0.24]{ 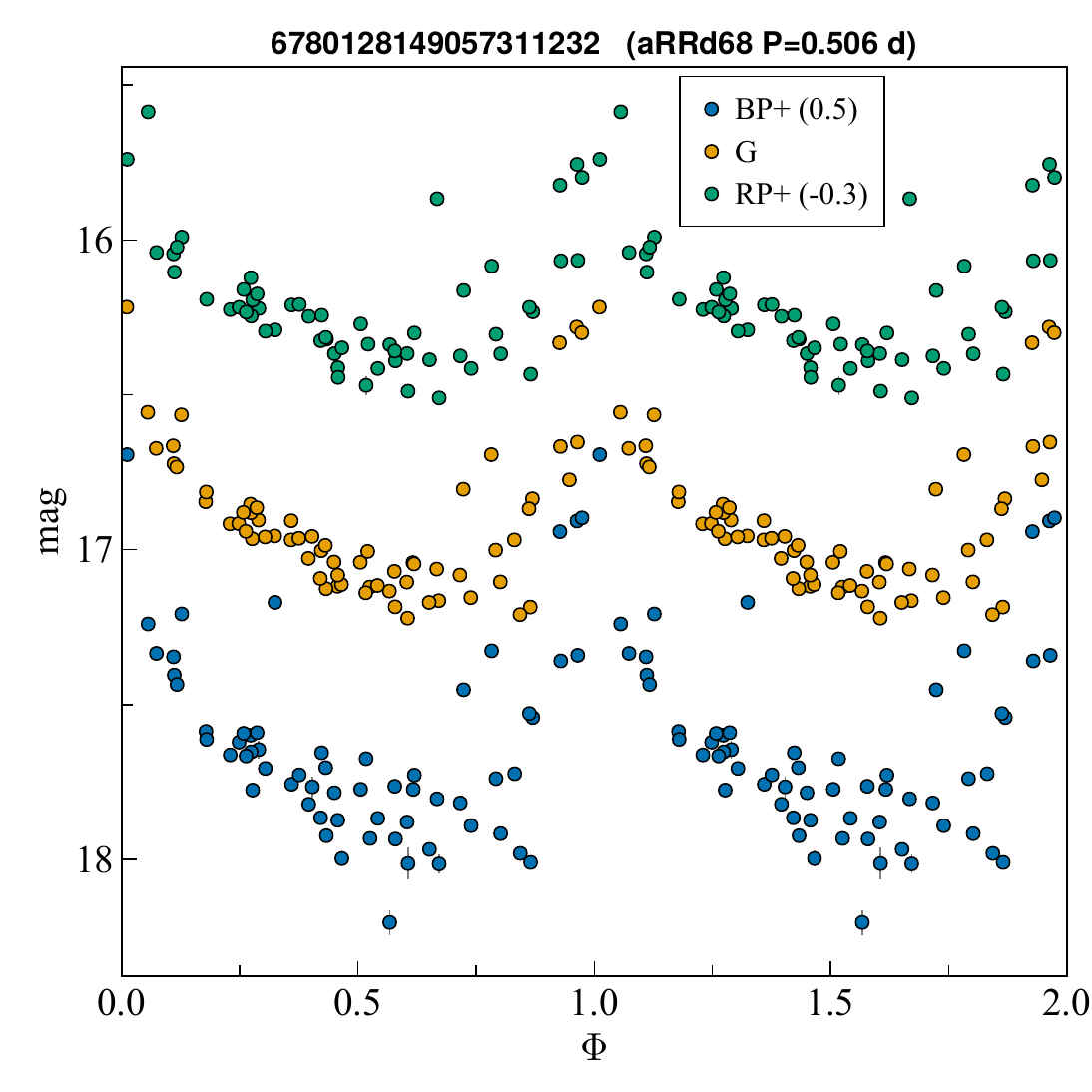}
   \caption{DR4 light curves in $G_{\mathrm{RP}}$ (top), $G$ (middle), and $G_{\mathrm{BP}}$ (bottom) for a classical RRd star (left panel) and an aRR68 star (right panel).}
  \label{fig:Classical-rrd}
  \end{figure}
\begin{figure*}[!htbp]
\centering
   \includegraphics[scale=0.42]{ 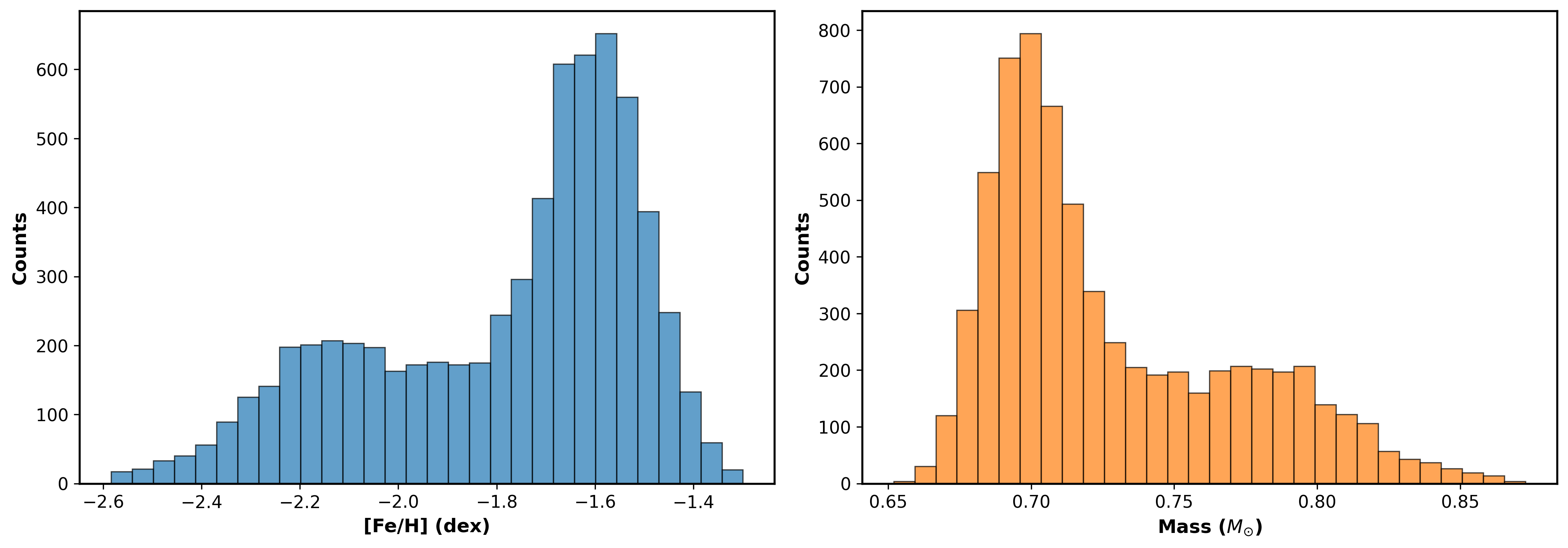}
   \caption{Distributions of physical parameters derived by the SOS Cep\&RRL pipeline for 6634 classical RRd stars. 
    \textit{Left panel:} Histogram of photometric metallicities ($[\mathrm{Fe/H}]$; mean $-1.78$~dex, median $-1.69$~dex, $\sigma = 0.27$~dex). 
    \textit{Right panel:} Histogram of stellar masses ($M/M_\odot$; mean $0.73~M_\odot$, median $0.71~M_\odot$, $\sigma = 0.04~M_\odot$).}
    \label{fig:mm_plot_rrd}
    \end{figure*}  
\subsection{Results for RRd and aRRd stars }\label{RRd-aRRd}
The DR4 \texttt{vari\_rrlyrae} table contains 8524 double-mode RRL stars, comprising 7355 classical RRd stars 
and 1169 anomalous RRd (aRRd) stars. The latter are divided into 750 aRR68 and 419 aRR59 sources. No aRR61 stars were detected, likely because a too 
narrow range 
in period ratio was adopted ($0.61 < P_{X}/P_{1\mathrm{O}} < 0.62$) rather than the full $0.60\text{--}0.64$ range characteristic of this subtype. Figure~\ref{fig:Classical-rrd} displays the DR4 $G$, $G_\mathrm{BP}$,  and $G_\mathrm{RP}$ light curves of a classical RRd star and an aRR68 star. 

\subsubsection{Metallicity and mass estimates}\label{MMrrd}
Thanks to the simultaneous measurement of both pulsation periods for classical RRd stars, two fundamental physical parameters—specifically metallicity ($[\mathrm{Fe/H}]$) and stellar mass ($M/M_\odot$)—can be estimated from the relations provided by \citet{2024MNRAS.529..296N} for the metallicity, and by \citet{2015ApJ...808...50M} for the mass. These relations were implemented in the SOS Cep\&RRL pipeline according to the procedure described in Sect.~\ref{mass-metallicity-rrd}. 
The distributions of these two astrophysical parameters are shown in Fig.~\ref{fig:mm_plot_rrd} for the $6634$ RRd stars in our sample that satisfy the conditions on fundamental period ($P_{\mathrm{f}}$) and metal abundance reliability defined in Sect.~\ref{mass-metallicity-rrd}.  The metallicity distribution (left panel) peaks in the metal-poor regime, with mean and median values of $-1.78$~dex and $-1.69$~dex ($\sigma = 0.27$~dex), respectively, consistent with the metal-poor halo population, and shows an extended tail towards lower metal abundances with a secondary, less pronounced and much broader peak around [Fe/H]$\sim-2.1$ dex. Similarly, the mass distribution (right panel) exhibits  a main narrow peak centered around a mean value of $0.73~M_\odot$ (median $0.71~M_\odot$, $\sigma = 0.04~M_\odot$), and a secondary less pronounced and much broader peak around $\sim0.77~M_\odot$. Main and secondary peaks in the two distributions roughly correspond to Oosterhoff I and Oosterhoff II RRL stars \citep[see, e.g.][]{1997A&AS..121..327B,2001AJ....122..207B,2014MNRAS.444.1862S}.

\begin{figure}[!htbp]
   \centering
   \includegraphics[scale=0.45]{ 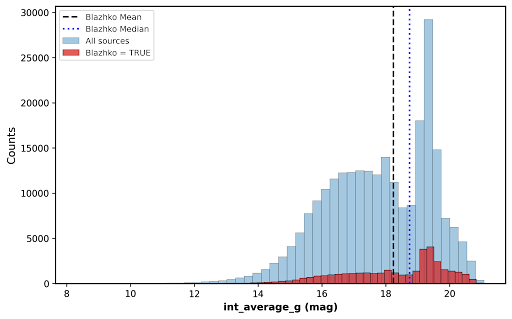}
   \caption{$G$-band magnitude distribution of the 36\,033 Blazhko RRL candidates (red), overlaid on the total sample of  246\,380 DR4 RRL stars (light blue).
   The dashed and doted lines indicate mean and median $G$ magnitudes of the Blazhko RRL candidate, corresponding to $G$= 18.24 and 18.75 mag, respectively. Clearly visible is the peak between $\sim$19.2 and $\sim$19.8 mag corresponding to Blazhko RRL candidates in the Magellanic Clouds.}
   \label{fig:G-histogram-Blazhko-RRLs}
   \end{figure}
\subsection{Candidate Blazhko RR Lyrae stars}\label{Blazhko-RRLs}
\begin{figure}[!htbp]
   \centering
   \includegraphics[scale=0.24]{ 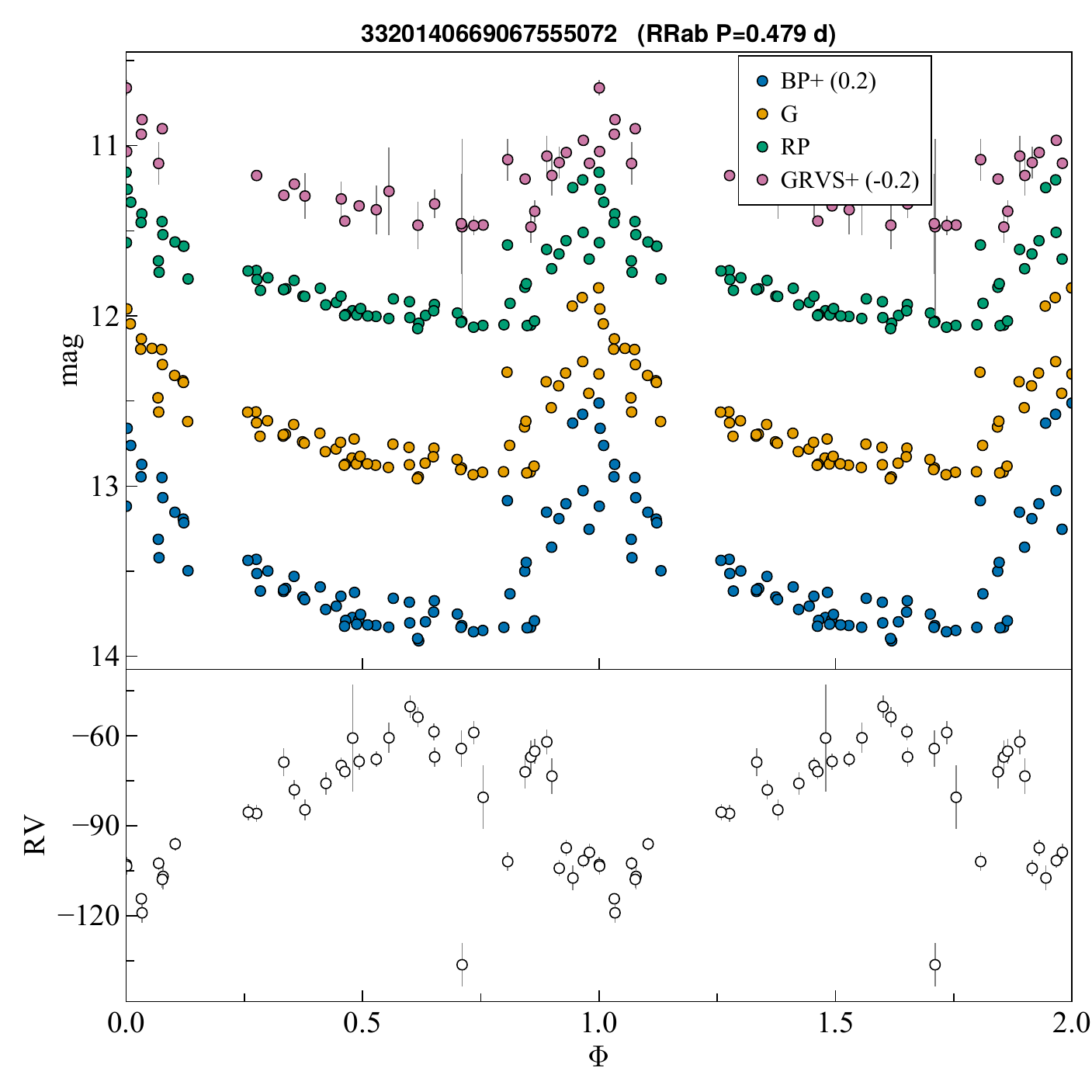}
   \caption{\textit{Gaia} DR4 light curves in $G_{\mathrm{RVS}}$, $G_{\mathrm{RP}}$, $G$, and $G_{\mathrm{BP}}$ (from top to bottom; top panel) and $RV$ curve (bottom panel) of the Blazhko RRab star 
   V1820 Ori, which exhibits  
   multiple Blazhko periods ($P_{\mathrm{Bl}}$=27.917 and 34.72 days, \citep[][ https://www.physics.muni.cz/\textasciitilde blasgalf/]{2013A&A...549A.101S}.   
      The star has a \texttt{lc\_quality\_flag\_g} value of 1.9. The \textit{Gaia} DR4 source\_id and the star's pulsation period are given in the label at the top of the figure.}
   \label{fig:BLazhko-RRab}
   \end{figure}

\begin{figure}[!htbp]
   \centering
   \includegraphics[trim=0cm 4.2cm 5.5cm 0cm, clip, scale=1.0]{ 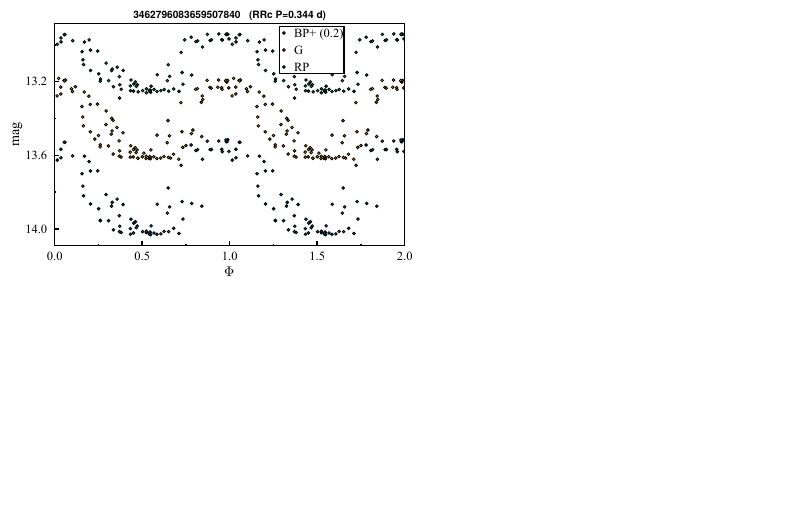}
   \caption{\textit{Gaia} DR4 light curves in  $G_{\mathrm{RP}}$, $G$, and $G_{\mathrm{BP}}$ (from top to bottom)
   of the Blazhko RRc star 
   EL Hya, which has a Blazhko period of 1611.6 d   (\citealt{2013A&A...549A.101S}). The star has a \texttt{lc\_quality\_flag\_g} value of 2.8.} 

   \label{fig:BLazhko-RRc}
   \end{figure}

In the DR4 \texttt{vari\_rrlyrae} catalogue, $36\,033$ RRL stars are flagged as Blazhko candidates (\texttt{blazhko\_flag}=true). Figure~\ref{fig:G-histogram-Blazhko-RRLs} shows the distribution in $G$-band magnitude of these $36\,033$ sources overlaid on the total sample of $246\,380$ confirmed DR4 RRL stars. Examples of the 
\textit{Gaia} DR4 light an $RV$ curves of RRL stars flagged as Blazhko candidates are presented in Figs~\ref{fig:BLazhko-RRab} and \ref{fig:BLazhko-RRc} for an RRab and an RRc star, respectively. 

\begin{figure}[!htbp]
   \centering
   \includegraphics[scale=0.4]{ 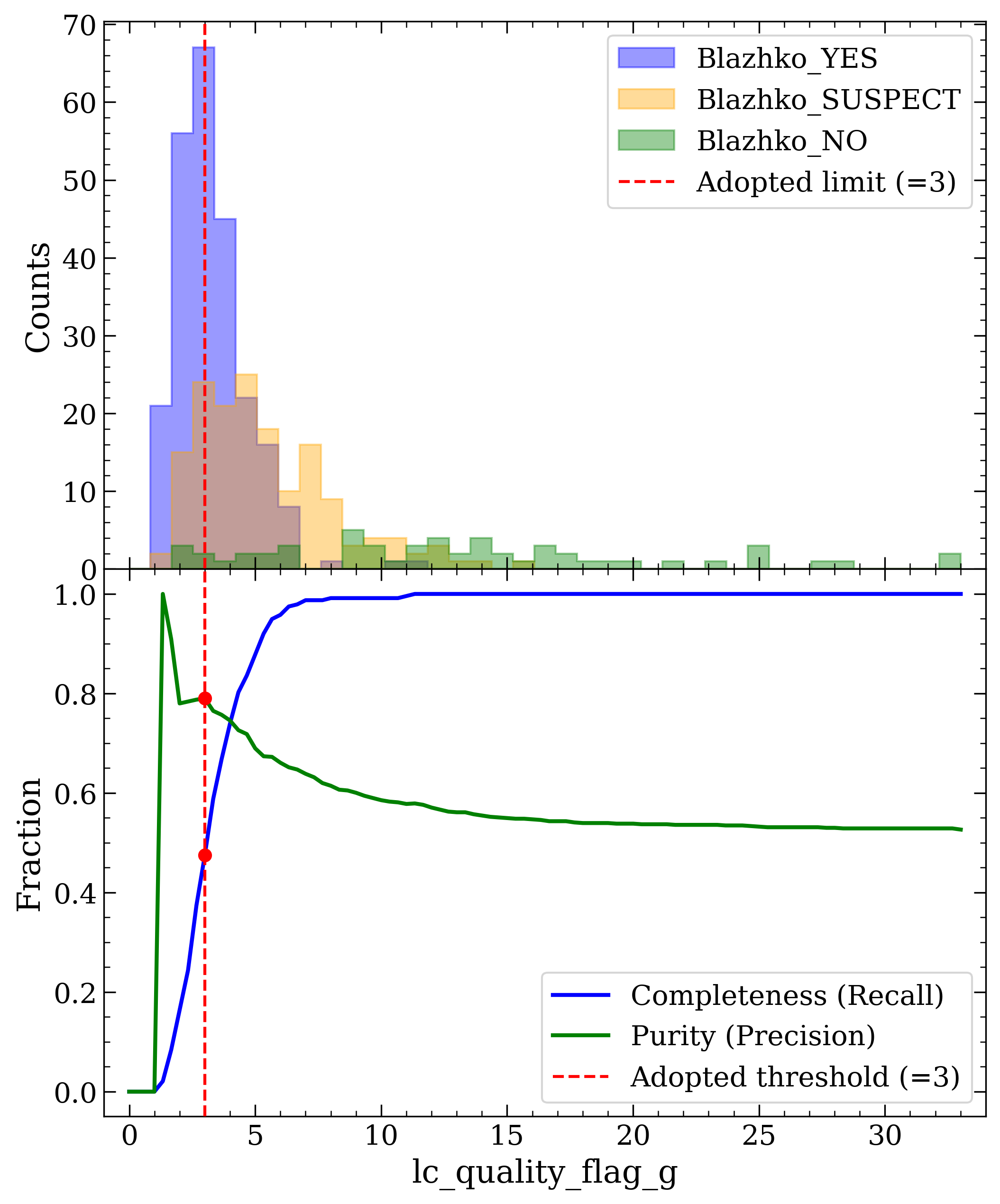}    \caption{Top panel: Distribution of the lc\_quality\_flag\_g parameter for the three sub-groups of RRL stars in the bright control sample: confirmed Blazhko variables (Blazhko\_YES, blue), suspected Blazhko variables (Blazhko\_SUSPECT, orange), and non-Blazhko stars (Blazhko\_NO, green). Bottom panel: Completeness (blue line, defined as the fraction of recovered true Blazhko\_YES stars) and Purity (green line, defined as the fraction of true Blazhko\_YES stars within the selected sample) as a function of the upper threshold applied to the lc\_quality\_flag\_g. A red dashed line marks our adopted conservative limit (lc\_quality\_flag\_g = 3), which offers an optimal compromise by maximizing the sample purity before the steep inclusion of spurious or non-Blazhko sources.}  \label{fig:Histo_lcqualityflag}
  \end{figure}

As discussed in Sect.~\ref{sec:blazhko}, we relied on the \texttt{lc\_quality\_flag\_g} metric to identify Blazhko candidates, adopting a  conservative threshold of \texttt{lc\_quality\_flag\_g} $< 3.0$ to minimize spurious detections. To validate this procedure, we used as control sample the 462 bright stars with known Blazhko periods compiled from the literature described in  Sect.~\ref{sec:blazhko}. Out of this initial list, 447 targets were correctly classified as RRL stars by the SOS Cep\&RRL pipeline. Applying our automated criterion, 136 of these 447 stars were flagged as Blazhko candidates, and visual inspection  of the \textit{}{G}-band light curves confirmed that 109 of them exhibit a very clear evidence of light-curve modulations, 23 have a suspect modulation and only 4 exhibit no evident modulations. Visual inspection of the light curves for the remaining 311 unflagged RR Lyrae stars revealed that 122 show obvious Blazhko features, 133 are suspected Blazhko variables, and 56 display no apparent modulations in the \textit{Gaia} light curves. 
Although our stringent threshold results in the omission of approximately 50\% of the genuine Blazhko sources in this sample, it was a deliberate, conservative choice aimed at maximizing the purity of our Blazhko candidate sample and preventing severe contamination by false positives, as confirmed by Fig.~\ref{fig:Histo_lcqualityflag}. 

In addition to the bright control sample, we tested our method on 3141 bulge sources affected by Blazhko  listed in Table~1 of \citet{2020MNRAS.494.1237S}. The SOS Cep\&RRL pipeline 
recovered 2919 of these sources as RRL stars, of which 714 were 
subsequently flagged as Blazhko candidates.  
Unlike the bright sample, due to the very limited time available for validation (three weeks) only a few tens of these targets were 
visually inspected. Considering both datasets, we achieve an overall detection rate of 25.3\% (850 automatically flagged Blazhko candidates out of 3366 recovered RRL stars), 
and rates of 30.4\% and 24.5\%, for the bright and bulge samples separately.

The 36\,033 RRL stars flagged as Blazhko candidates over the total sample of 246\,380
confirmed RRL stars provide an all-sky-averaged  Blazhko incidence rate of
14.6\% (lower limit). This number compares favorably with \citet{2025AJ....169..310D} lower limit of $11.4 \pm 0.4\%$  
based on RRL stars in the   
 LINEAR \citep{Palaversa-et-al-2013} and ZTF \citep{2019PASP..131a8002B} surveys.
We also estimate Blazhko incidence rates of 21\% and 20\% 
for the LMC and SMC in good agreement with values from \citet{2009AcA....59....1S} and 
\citet{2010AcA....60..165S}, adopting for the two galaxies the regions defined in Sect.~\Ref{sky-regions}, which coincides with those in \citet{Clementini-2023} and are used in Sect.~\ref{sec:completeness} to estimate the completeness and purity of the DR4 RRL sample. We find instead incidence rates of 12\% and 11\% in the Bulge-up and Bulge-down regions, adopting for these two areas the same contours as in fig.~D.1 of  
\citet{Clementini-2023}.  Finally, we estimate a Blazhko incidence rate of $\sim$ 13.5\% by subtracting from the 246\,380 RRL total sample the sources in the above-defined 4 regions.

A rough estimate was also obtained of the Blazhko period ($P_{Bl}$) recovery based on literature  $P_{Bl}$ values for the bright control sample. We find on average a $P_{Bl}$ recovery rate of  46\% which increases to 63,2\% if we restrict only to sources firmly confirmed to be Blazhko by the visual inspection, and $P_{\rm Bl}$ values mainly in the range from 25 to 49 days.

\section{RVS radial velocity time series and $G_\mathrm{RVS}$ time series photometry for RR Lyrae stars}\label{sec:s_rvs}

\begin{figure*}[!htbp]
   \centering
    \includegraphics[scale=0.33]{ 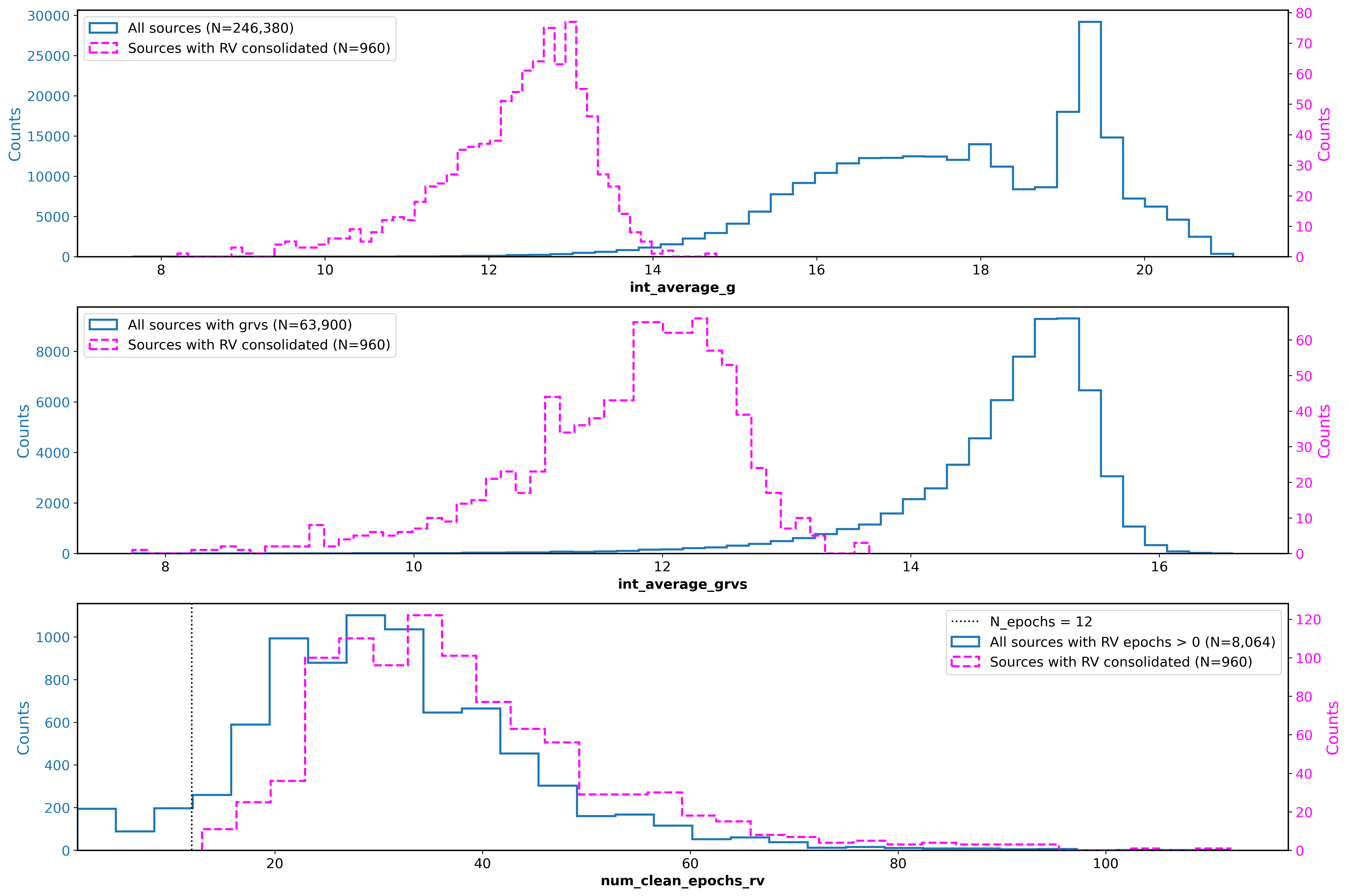}
   \caption{Distribution in photometric and $RV$ properties of the {\it Gaia} DR4 RRL stars consolidated in $RV$. 
  From top to bottom, the panels show the $G$ magnitude distribution, the $G_{\rm{RVS}}$ magnitude distribution, 
  and the number of available individual measurements in the $RV$ time-series. 
  In each panel the magenta histogram represents the {\rm 960} RRL stars with $RV$ consolidated during the validation process 
  and published in the DR4 {\tt gaia\_source} table, compared with the whole sample of DR4 {\tt vari\_rrlyrae} sources (teal histogram).}
   \label{Fig:Gdist-RV}
    \end{figure*}

An $RV$ value is available in the DR4 \texttt{gaia\_source}  table for a total number of 
 16\,452 RRL stars, however, epoch $RV$s are extracted only for sources with \texttt{external\_apparent\_grvs} $\leq$ 14 \citep{DR4-DPACP-241}, corresponding to 
$G \leq 15$ for RRL stars. In particular, $RV$ time series with \texttt{num\_clean\_epochs\_rv}$\ge$ 12 (the minimum number of valid phase points required for a source to be processed by the SOS 
pipeline, see Sect.~\ref{sec:app_to_sos}) are available only for 7263 RRL stars 
confirmed by the SOS Cep\&RRL pipeline. 

The quality of the epoch $RV$s depends on several factors \citep[see sect.~4.1 of][for an exhaustive discussion]{Clementini-2023}. In this regard, 
an important novelty of the spectroscopic processing for DR4 is that the 
epoch $RV$s for bright RRLs (and Cepheids) were derived by cross-correlating the epoch RVS spectra 
against synthetic reference templates with atmospheric parameters ($T_{\mathrm{eff}}$, $\log g$, $\mathrm{[Fe/H]}$) specifically derived for these types of pulsating variables 
from \citet{LL:GC-003} for RRL stars, and 
from \citet{LL:VR-002} for Cepheids, hence overall improving the epoch $RV$ estimations. 
Finally, $G_\mathrm{RVS}$ time series magnitudes with \texttt{num\_clean\_epochs\_grvs}$\ge$ 12 are available for 63\,900 confirmed RRL stars. 

 \begin{figure*}[!htbp]
 \centering
\includegraphics[scale=0.33]{ 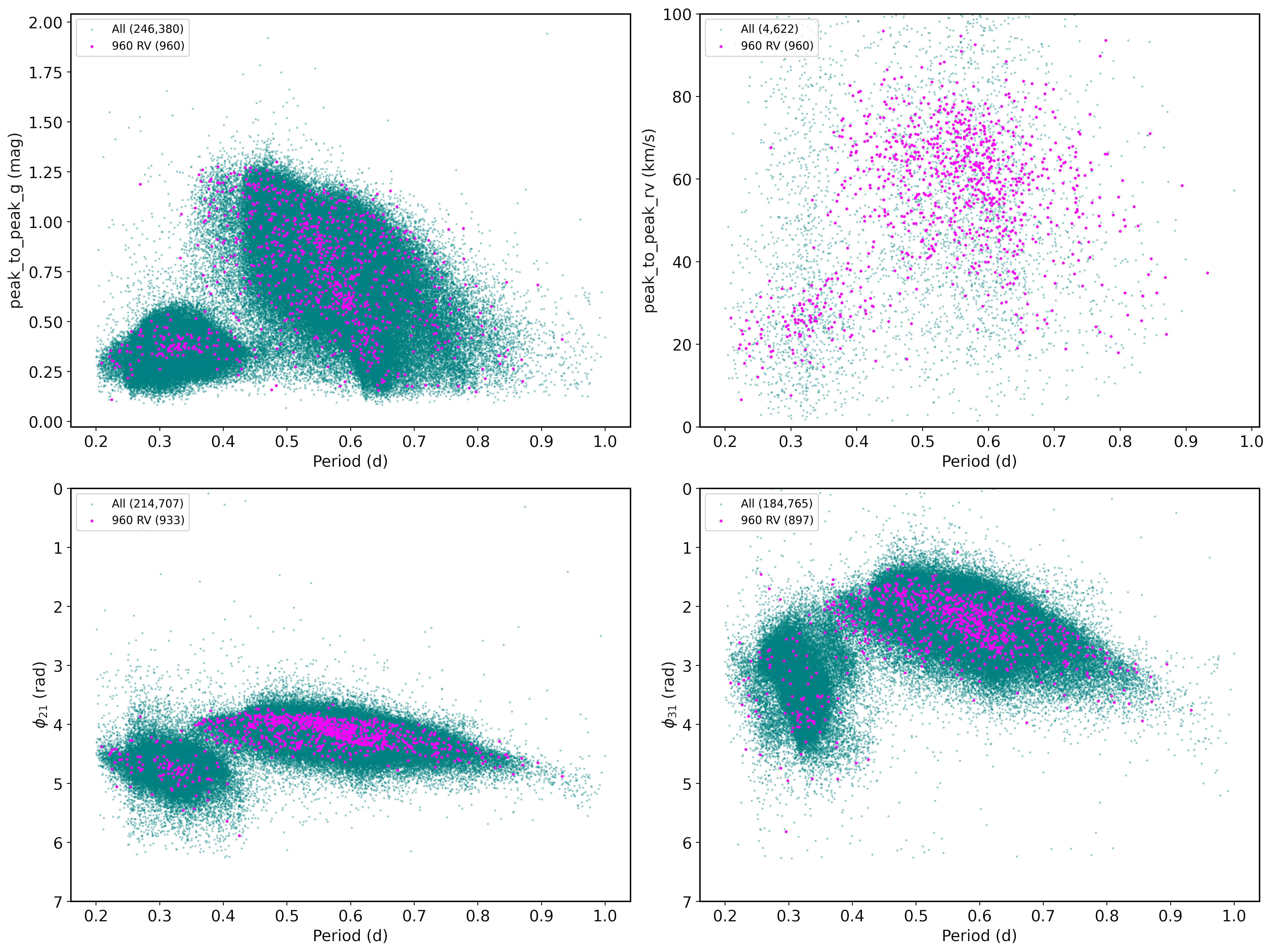}
   \caption{Position in the RRL diagnostics 
   of the \textit{Gaia} DR4 RRL sample confirmed by the SOS Cep\&RRL pipeline as a function of the primary pulsation period. The subset of 960 RRL stars with consolidated $RV$ data (magenta dots) is compared to the full sample of DR4 RRL stars (cyan dots). \textit{Top left:} $G$-band peak-to-peak amplitude. \textit{Top right:} $RV$ peak-to-peak amplitude. \textit{Bottom left and right:} Fourier phase parameters $\phi_{21}$ and $\phi_{31}$ 
   of the $G$-band light curves.}
\label{Fig:P-ampRV}%
\end{figure*}

 \begin{figure}[!htbp]
\includegraphics[scale=0.33
]{ 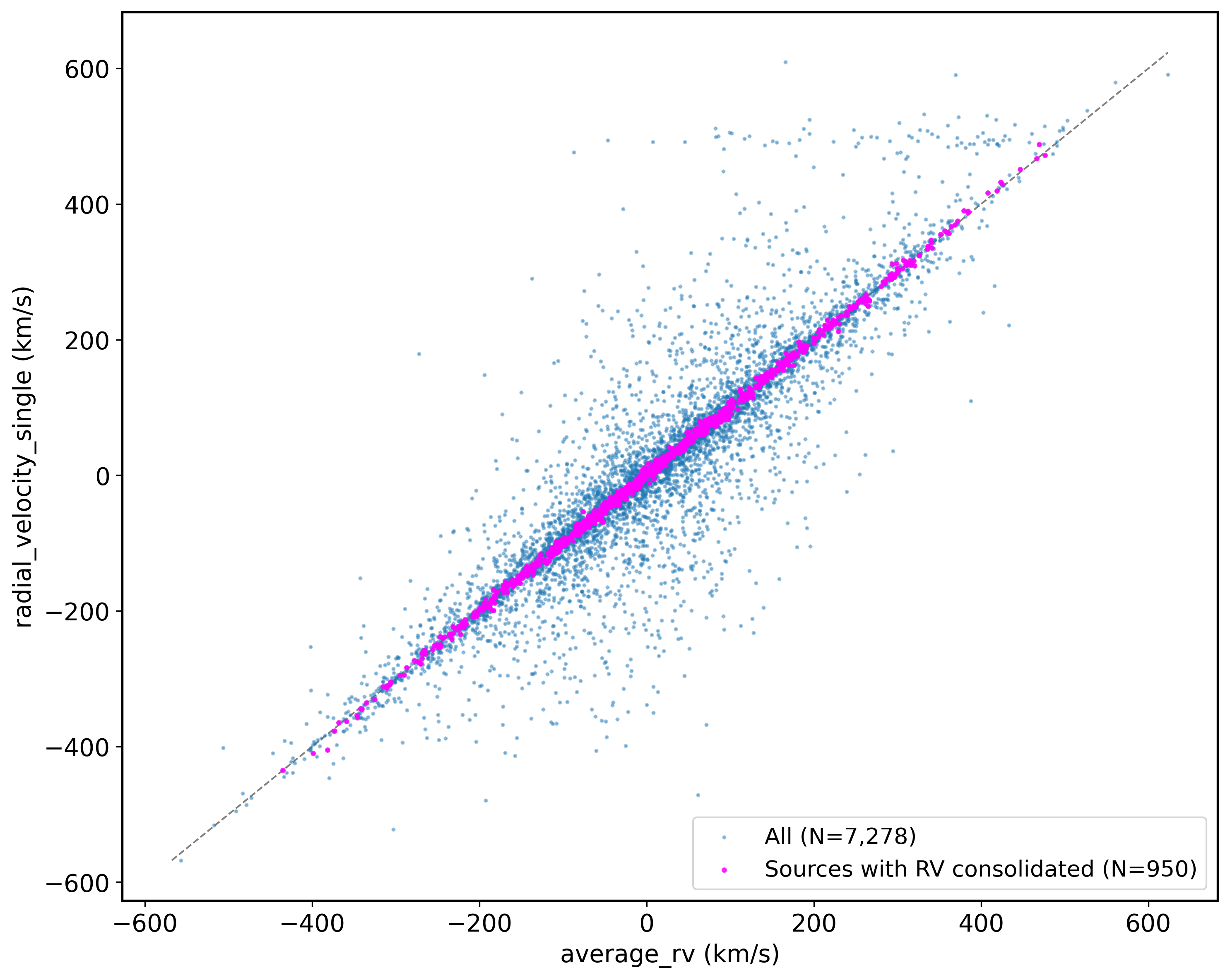}
   \caption{Comparison of the mean 
   $RV$ values ($\mathrm{average\_rv}$) in the \textit{Gaia}~DR4 \texttt{vari\_rrlyrae} table with the valid combined $RV$ values (\texttt{radial\_velocity\_single}) in the \texttt{all\_source\_rvs} table of the spectroscopic processing pipeline, for 7278 RRL stars for which both values are available. Magenta points highlight 
   950 $RV$ consolidated sources in this sample. The black dashed line represents the 1:1 identity line.
  }
              \label{Fig:RVcompRR}%
\end{figure} 
\subsection{Validation and consolidation of the $RV$ data}\label{sec:RV-SOS-processing}
The SOS Cep\&RRLs pipeline processed the $G_{\mathrm{RVS}}$ time series of the 63\,900 RRL stars 
computing \texttt{int\_average\_grvs} magnitudes and 
\texttt{peak\_to\_peak\_grvs} amplitudes, that are published in the \textit{Gaia} DR4 \texttt{vari\_rrlyrae} table, from the $G_{\mathrm{RVS}}$ light curves modelled with truncated Fourier series for 63\,369 of them. The modelled  $G_{\mathrm{RVS}}$ light curves have 
\texttt{lc\_quality\_flag\_grvs} and \texttt{uniformity\_index\_grvs} ranging from 0.179 to 18.206 and from 0.518 to 0.994, respectively. For 531 RRL stars with unreliable modelling of the $G_{\mathrm{RVS}}$ light curves,  \texttt{int\_average\_grvs} magnitudes were computed as   the simple mean (computed in intensity) of the observed photometric measurements (see Sect.~\ref{lc-rv-modelling}.).
  
In a similar way, the SOS Cep\&RRLs pipeline processed the $RV$ time series of the 7645 RRL stars obtaining 
\texttt{average\_rv} values, \texttt{peak\_to\_peak\_rv} amplitudes and the reference epochs of minimum $RV$ 
that are published in the \textit{Gaia}~DR4 \texttt{vari\_rrlyrae} table, from the modelled $RV$ curves for 4622 of them\footnote{Due to a mapping error during the export of the final tables for RRL stars and Cepheids, the parameters providing the number of harmonics used to model the $RV$ curves (\texttt{num\_harmonic\_for\_p1\_rv, num\_harmonic\_for\_p2\_rv}) and the $G_{\rm{RVS}}$ light curves (\texttt{num\_harmonics\_for\_p1\_grvs, num\_harmonics\_for\_p2\_grvs}) were exported only for the 960 RRL stars and 838 Cepheids with consolidated $RV$s; consequently, they appear as \texttt{null} for all other sources, including those with Fourier-modelled $RV$ curves and $G_{\rm{RVS}}$ light curves.}. 
These modelled $RV$ curves have \texttt{rv\_quality\_flag} and \texttt{uniformity\_index\_rvs} ranging from 0.147 to 86.275 and from 0.762 to 0.994, respectively. 
Conversely,  \texttt{average\_rv} values from the simple mean of the observed $RV$ measurements were derived for the 3012 RRLs with failing models of the $RV$ curves. Example of $G_{\mathrm{RVS}}$ light curves and $RV$ curves for DR4 RRab and RRc stars are shown in the two rows of panels at the bottom of Fig.~\ref{fig:light-curves-DR4}.
\par
To select the most reliable mean $RV$s   
for promotion to the main \textit{Gaia}~DR4 catalogue (\texttt{gaia\_source}), a dedicated two-step validation procedure was executed. First, sources were filtered by applying conditions on specific $RV$ light-curve properties and quality indicators, as detailed in Table~\ref{tab:rv_consolidation_cuts}. Following this preliminary screening, an individual visual inspection of each candidate's 
$RV$ curve was conducted (following the approach adopted in \textit{Gaia}~DR3). Through this rigorous selection, we successfully consolidated the \texttt{average\_rv} for $960$ RRL stars, which are published as the official reference values in the primary \texttt{gaia\_source} table. 
Figure~\ref{Fig:Gdist-RV} compares the photometric and spectroscopic properties of these 960 consolidated sources (magenta histogram) against the full \texttt{vari\_rrlyrae} sample (teal histogram). From top to bottom, the figure illustrates the distribution in $G$ magnitude, $G_{\mathrm{RVS}}$ magnitude, and the total number of epoch measurements available in the $RV$ time-series. As expected, the $RV$ consolidated sources are predominantly brighter stars with a larger number of individual $RV$ measurements, which ensures reliable mean $RV$ determinations.
To further 
check the physical reliability 
of the consolidated $RV$  
sample, Figure~\ref{Fig:P-ampRV} presents the 960 $RV$ consolidated sources (magenta dots) overlaid on the  diagnostics of the full \textit{Gaia} DR4 RRL sample confirmed by the SOS Cep\&RRL pipeline as a function of the primary pulsation period. 
The top panels show the period--amplitude distribution in the $G$ band (top left) and for the $RV$ 
variations (top right). The consolidated $RV$ sample spans the expected ranges for fundamental-mode and first-overtone 
pulsators, tracing the characteristic Bailey diagram sequence. In particular, the $RV$ peak-to-peak amplitudes display a tight correlation with period, in agreement with the behavior observed for the photometric $G$-band.
The bottom panels display the Fourier phase parameters $\phi_{21}$ (bottom left) and $\phi_{31}$ (bottom right) derived from the $G$-band light curves. The 960 consolidated stars follow the main sequences of the background distribution without systematic offsets or anomalies. This confirms the high reliability of the consolidated $RV$ dataset, showing that these sources not only pass quality checks, but also represent the most robust and well-behaved subset of RRL stars from a physical and diagnostic standpoint. We compared the SOS \texttt{average\_rv} values with the single $RV$  
measurements (\texttt{radial\_velocity\_single}) provided in the \textit{Gaia}~DR4 \texttt{all\_source\_rvs} table for sources marked with \texttt{radial\_velocity\_single\_is\_valid = TRUE} by the spectroscopic processing pipeline. Out of the 7634 stars with SOS $RV$ data, 7278 have valid single-epoch $RV$ measurements, with 950 belonging to the consolidated sub-sample. 

Figure~\ref{Fig:RVcompRR} 
illustrates this comparison. For the full sample of 7\,278 sources, the mean and median differences ($\mathrm{average\_rv} - \texttt{radial\_velocity\_single}$) are $1.74~\mathrm{km\,s^{-1}}$ and $-0.04~\mathrm{km\,s^{-1}}$, respectively, with a standard deviation of $67.95~\mathrm{km\,s^{-1}}$. 
For the 950 consolidated sources, these differences drop to $-0.78~\mathrm{km\,s^{-1}}$ (mean) and $-0.77~\mathrm{km\,s^{-1}}$ (median), with a drastically reduced standard deviation of $5.28~\mathrm{km\,s^{-1}}$, confirming the high quality of the consolidated mean $RV$ 
 values. 
 A thorough, point-by-point comparison between the mean $RV$ 
 values (\texttt{average\_rv}) in the \textit{Gaia} DR4 \texttt{vari\_rrlyrae} table and the valid combined $RV$ values (\texttt{radial\_velocity\_single}) in the \texttt{all\_source\_rvs} table for the 7278 RRL stars with both parameters available, is presented in 
 Sect.~\ref{sec:comparison-SOS-CU6-RV}.
\begin{table}[!htbp]
\centering
\caption{Parameter thresholds adopted for $RV$  consolidation (960 RRL stars)}
\label{tab:rv_consolidation_cuts}
\begin{tabular}{lc}
\hline\hline
\textbf{Parameter} & \textbf{Range} \\
\hline
\texttt{average\_rv\_error}      & $[0.0, 10.0]~\mathrm{km\,s^{-1}}$ \\
\texttt{peak\_to\_peak\_rv}       & $[0.0, 100.0]~\mathrm{km\,s^{-1}}$ \\
\texttt{peak\_to\_peak\_rv\_error} & $[0.0, 15.0]~\mathrm{km\,s^{-1}}$ \\
\texttt{rv\_quality\_flag}      & $[1.5, 1000.0]$ \\
\texttt{uniformity\_index\_rvs}  & $[0.95, 1.00]$ \\
\hline
\end{tabular}
\end{table}
\begin{table*}[!htbp]
\centering
\tiny
\caption{RRL stars already known to have companions, or flagged as non-sigle objects in the DR4 
NSS tables, which were analysed with the binarity module of the SOS Cep\&RRL pipeline.}
\label{tab:known-binary-rrls}
\begin{tabular}{lcrccrccc}
\hline\hline
\noalign{\smallskip}
\textbf{Name} & \textbf{\textit{Gaia} DR4 sourceid}&$\langle G \rangle$~~~&$P$&Type
&\textbf{Blazhko($^{*}$)~~~}& \textbf{P$\rm _{orb}$}&
\textbf{Binarity reference}&\textbf{S/N}\\
& &(mag)~& (day)& &(SOS)~~~~~~ &(SOS; day)& & \\
\noalign{\smallskip}
\hline                       
\noalign{\smallskip}
TU~UMa&4022618712476736896& 9.723 & 0.558& RRab& 22.318~~~~~~~~& -- &Wade et al. (1999)&1.7\\
      &                   & & & & & -- &Li{\v{s}}ka et al. (2016)&\\
IK~Hya&3486473757325180032&9.426 & 0.650& RRab&3.004~~~~~~~~& -- & Salinas et al. (2026)&0.6\\
TT~Cnc&603291108060958848& 10.611~& 0.563& RRab &3.349~~~~~~~~& -- &Salinas et al. (2026)&0.3\\  
WZ~Hya&3765574712337027456& 10.783~&0.538 &RRab & 18.507~~~~~~~~& -- &Salinas et al. (2026)&0.4\\
      &                   & &  & & & &\textit{Gaia} DR4 NSS& \\
\hline                       
\noalign{\smallskip}
RY~Lep & 2966129192287164544 &8.200 &0.225 & RRc& 6.443~~~~~~~~& 1423.96$\pm$10.36 &\textit{Gaia} DR4 NSS&1.9\\
CRTS~J034338.1-250411 & 5082275006547809536 & 13.478&0.560 &RRab & 6.372~~~~~~~~&204.26$\pm$4.80&\textit{Gaia} DR4 NSS&1.8\\
\textit{Gaia}~DR3~5536810124179315072 & 5536810124179315072 &14.233~& 0.618& RRab&8.626~~~~~~~~&244.20$\pm$0.87 & \textit{Gaia} DR4 NSS&3.3\\
\noalign{\smallskip}
\hline
\end{tabular}
\tablefoot{($^{*}$) In this column, we report the value of the \texttt{lc\_quality\_flag\_g} parameter and recall that only sources with \texttt{lc\_quality\_flag\_g}~$<$~3 are flagged as Blazhko candidates by the SOS Cep\&RRL pipeline. According to the \texttt{lc\_quality\_flag\_g} values in Column~6, none of the sources has been flagged as a Blazhko candidate; however, IK~Hya and TT~Cnc lie only slightly above the threshold. Indeed, both stars are reported in the literature as exhibiting a Blazhko effect with multiple modulation periods: $P_{\mathrm{Bl, IK~Hya}} = 71.81 \pm 2$ and $1403 \pm 2$~d the former \citep{2013A&A...549A.101S}, and $P_{\mathrm{Bl, TT~Cnc}} = 88.8 \pm 2$~d the latter \citep{2014A&A...562A..90S}.}
\end{table*}

Some of the RRL stars 
  for which $RV$ time series are published in {\textit{Gaia} DR4 have previously 
 been analysed using the Baade-Wesselink (B-W) method (e.g. \citealt[and references therein]{1992ApJ...396..219C}). Hence, high-accuracy literature $RV$ curves are available for them. 
A detailed comparison between the literature $RV$ curves 
and  
\textit{Gaia} DR3 $RV$ curves of these RRL stars was presented in sect.~4.3 of \citet{Clementini-2023}. This comparison is presented here for 4 of these RRL stars 
(see Fig.~\ref{fig:RRlyr-curves-DX-AV}) and confirms, once again, the excellent quality of the epoch $RV$ measurements for bright RRL stars published in \textit{Gaia} DR4.

\subsection{Candidate binary RR Lyrae stars}\label{sec:binary-RRLs}  
RRL stars in binary systems are  
very elusive. Currently, only TU~UMa (\textit{Gaia} DR4 4022618712476736896), has been confirmed  via spectroscopy, to be a bona fide RRL star in a binary system with an orbital period of $\sim$ 23 yr \citep{1999AJ....118.2442W,2016A&A...589A..94L}. OGLE-BLG-RRLYR-02792 (\textit{Gaia} DR4 4041059755864398592), the only other RRL star besides TU~UMa spectroscopically confirmed to be in a binary system, was shown to be a `false' RRL star and the prototype of a new class, named Binary Evolution Pulsators, based on a mass estimate of 0.26 M$_\odot$, which is too low for the star to be undergoing core He-burning \citep{2012Natur.484...75P}. 
Most recently, companions were detected  
around 10 RRL stars using speckle imaging by \citet{2026A&A...711A.102S}, 
who estimated the binary incidence rate among RRL stars to be between 12\% and 25\%, much higher than previously thought. 
During the final run producing the results published in \textit{Gaia} DR4, the binarity analysis module (Sect.~\ref{sec:binarity}) of the SOS Cep\&RRL pipeline was not activated to search for companions the RRL candidates. This decision was made due to insufficient time to validate the output and because a technical glitch prevented the finalisation of the parameter definitions required to export the binary analysis results for RRL stars. Nonetheless, as a proof of concept and to demonstrate the effectiveness of the binarity analysis module in identifying binary RRL stars, we present below the results obtained by running the module on a selected sample of RRL stars. These stars are either known from the literature to have companions (Table~\ref{tab:known-binary-rrls}, first 4 rows) or have been flagged as non-single sources by the \textit{Gaia} DR4 Non-Single-Star (NSS) processing pipeline \citep{DR4-DPACP-216}. 

In total, 82 RRL stars in the \texttt{vari\_rrlyrae} table are flagged as non-single objects in the DR4 NSS tables. However, 18 of them lack $RV$ time-series data and another 7 have fewer than 12 $RV$ measurements, reducing the sample of DR4 NSS RRL stars that can be analysed with the binarity module to 57 sources. As described in Sect.~\ref{sec:binarity}, detecting a significant trend (S/N $> 3.5$) in the $RV$ residuals ($\Delta RV$) after subtracting the Fourier pulsation model from the $RV$ curve provides a preliminary indication of binarity. 

The trend analysis plots for the four RRL stars already known to have companions are presented in Fig.~\ref{fig:residuals_trend_best_2_harmonics_12_pts}. Note that HZ Hya (\textit{Gaia} DR4 3765574712337027456) is also included among the 57 RRL sources in the DR4 NSS tables; Figs.~\ref{fig:trends-32} and~\ref{fig:trends-23} show the trend analysis for the remaining 55 RRL stars in the NSS list. 
The S/N values are shown in the top label of each panel in Figs~\ref{fig:residuals_trend_best_2_harmonics_12_pts},~\ref{fig:trends-32}, and~\ref{fig:trends-23}, and are also listed in the last column of Table~\ref{tab:known-binary-rrls} for the RRL stars included therein.

The three sources in the bottom part of Table~\ref{tab:known-binary-rrls} have higher S/N values than those in the top part. The trend analysis plot for RY Lep (\textit{Gaia} DR4 2966129192287164544), also included among the 57 sources in the NSS list, is shown in Fig.~\ref{fig:trend-2966129192287164544}. It clearly reveals a secondary orbital modulation when the data are folded with the pulsation period of the RRL star. RTS J034338.1-250411 (\textit{Gaia} DR4 5082275006547809536) and \textit{Gaia} DR3 5536810124179315072 have less than 30 $RV$ measurements (specifically, 17 the former, and 13 the latter),  
still they show linear trends  with steep slopes in the trend analysis plots  (see the top two panels of Fig.~\ref{fig:trends-23}). For these three stars, we continued the analysis by modelling the $RV$ time series using a global function that simultaneously accounts for both
stellar pulsation and orbital motion  \citep{Gallenne_2018ApJ...867..121G}. 

The results of this analysis are presented in 
Fig.~\ref{fig:tre_png} which  shows, from top to bottom for each RRL star, the $RV$ curve obtained by phase-folding the $RV$ measurements with the star's pulsation period, which exhibits large scatter, particularly for RY Lep, due to the coupling of pulsation and orbital motion; the middle panel shows the orbital $RV$ curve phase-folded with the orbital period; and the bottom panel shows the pulsation $RV$ curve, which is much cleaner after subtracting the orbital motion component. The orbital periods we derived for the three stars are listed in Column 7 of Table~\ref{tab:known-binary-rrls}.

Finally, we note that, based on the S/N $>$ 3.5 criterion (see Sect.~\ref{sec:binarity}), for none of the sources in Table~\ref{tab:known-binary-rrls} and only for one 
source in Fig.~\ref{fig:trends-32} (\textit{Gaia} DR4 2156534144822785792, S/N=5.2) we would have proceeded to the step of simultaneously fitting the orbit and the pulsation. However, we remind the reader that the 
S/N $>$ 3.5 threshold was empirically derived for Cepheids, and it may therefore not be suitable for RRL stars. Indeed, a comparison of the S/N values in Figs~\ref{fig:residuals_trend_best_2_harmonics_12_pts}, ~\ref{fig:trend-2966129192287164544}, 
~\ref{fig:trends-32} and ~\ref{fig:trends-23} suggests that searching for RRL stars in binary systems from the trend analysis of the $RV$ residuals requires considering S/N values
much lower than for Cepheids, as indicated in Column 9 of Table~\ref{tab:known-binary-rrls}. 
   \begin{figure*}[!htbp]
   \centering
   \includegraphics[trim=0cm 3.5cm 0.0cm 0cm, clip, scale=0.8]{ 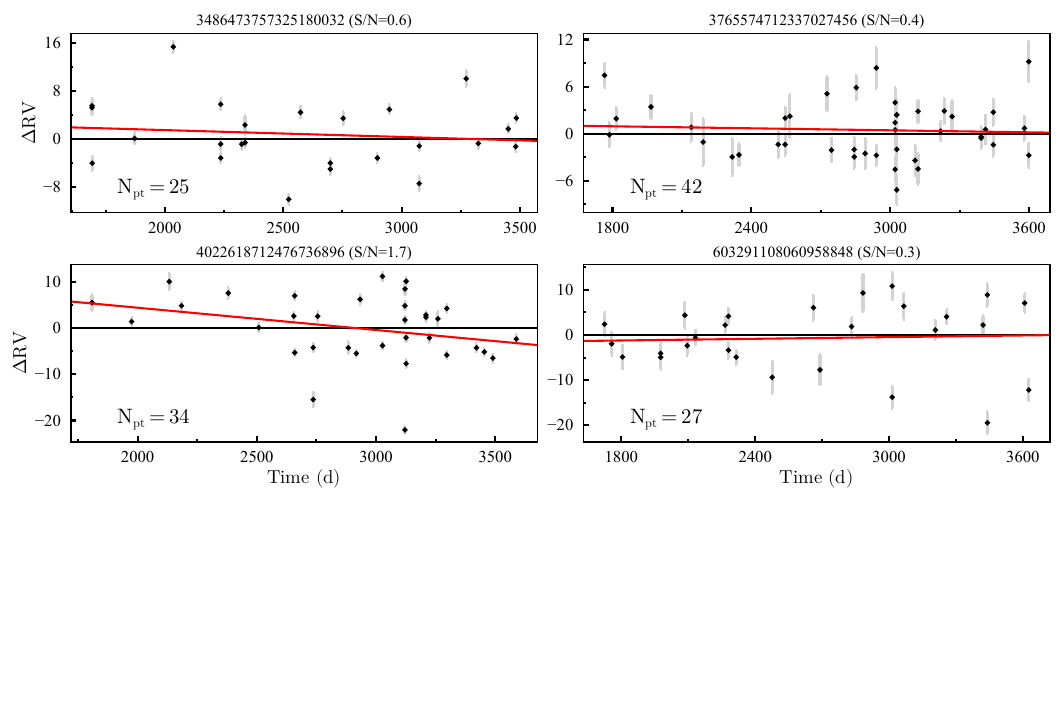}
   \caption{Trend analysis of the 4 RRL stars in the upper portion of Table~\ref{tab:known-binary-rrls}, which are known
to have companions from the literature. In each panel the residuals with respect to the $RV$ curve modelled with a truncated Fourier series with 2 harmonics are plotted against 
   time, with Time=(BJD$-$2455197.5). In each panel, we report the number of $RV$ measurements ($N_{\mathrm{pt}}$) available for the source.  
The star in the bottom-left panel is TU~UMa (\textit{Gaia} DR4 4022618712476736896), which is so far the only bona fide RRL star spectroscopically confirmed to belong to a binary system with a $23$~yr orbital period   \citep{1999AJ....118.2442W,2016A&A...589A..94L}.}
\label{fig:residuals_trend_best_2_harmonics_12_pts}
    \end{figure*}

   \begin{figure}[!htbp]
   \centering
   \includegraphics[trim=0cm 7.0cm 7.0cm 0cm, clip, scale=0.8]{ 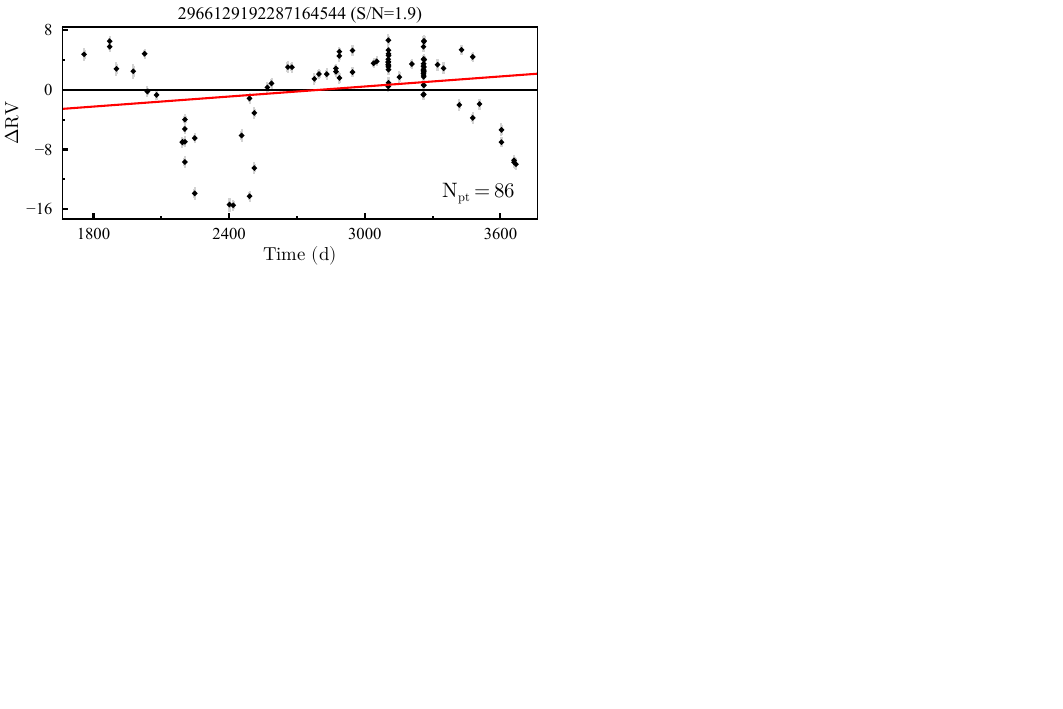}
   \caption{Trend analysis of RY Lep (\textit{Gaia} DR4  2966129192287164544), that clearly shows the presence of a secondary component in the residuals of the $RV$ curve modelled according to the RRL star pulsation period.}   
   \label{fig:trend-2966129192287164544} 
    \end{figure}

\begin{figure*}[!htbp]
    \centering
    \begin{subfigure}{0.29\textwidth}
        \centering
        \includegraphics[trim=0cm 0.0cm 6.0cm 0cm, clip, width=\textwidth]{ 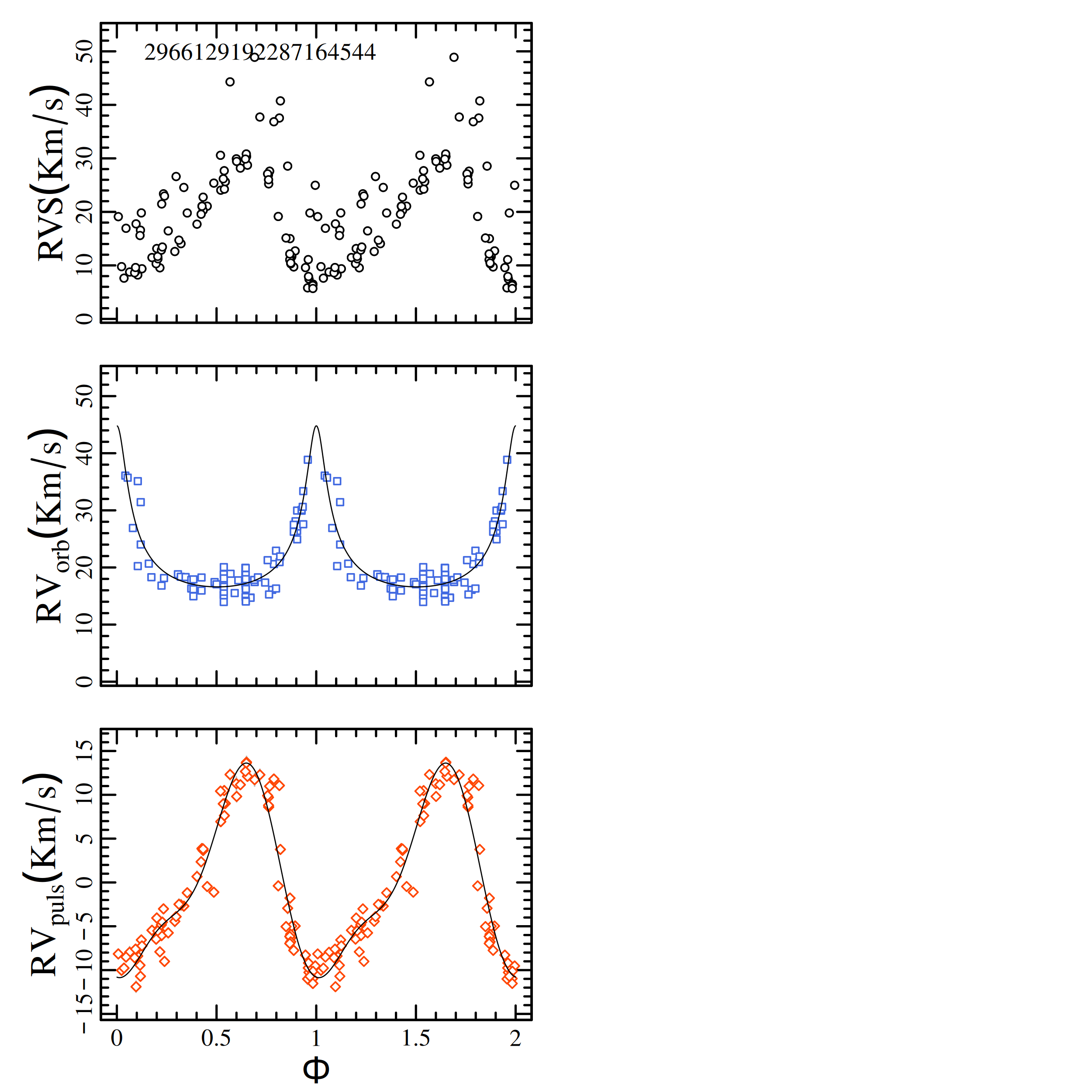}
    \end{subfigure}%
    \hfill
    \begin{subfigure}{0.29\textwidth}
        \centering
        \includegraphics[trim=0cm 0.0cm 6.0cm 0cm, clip, width=\textwidth]{ 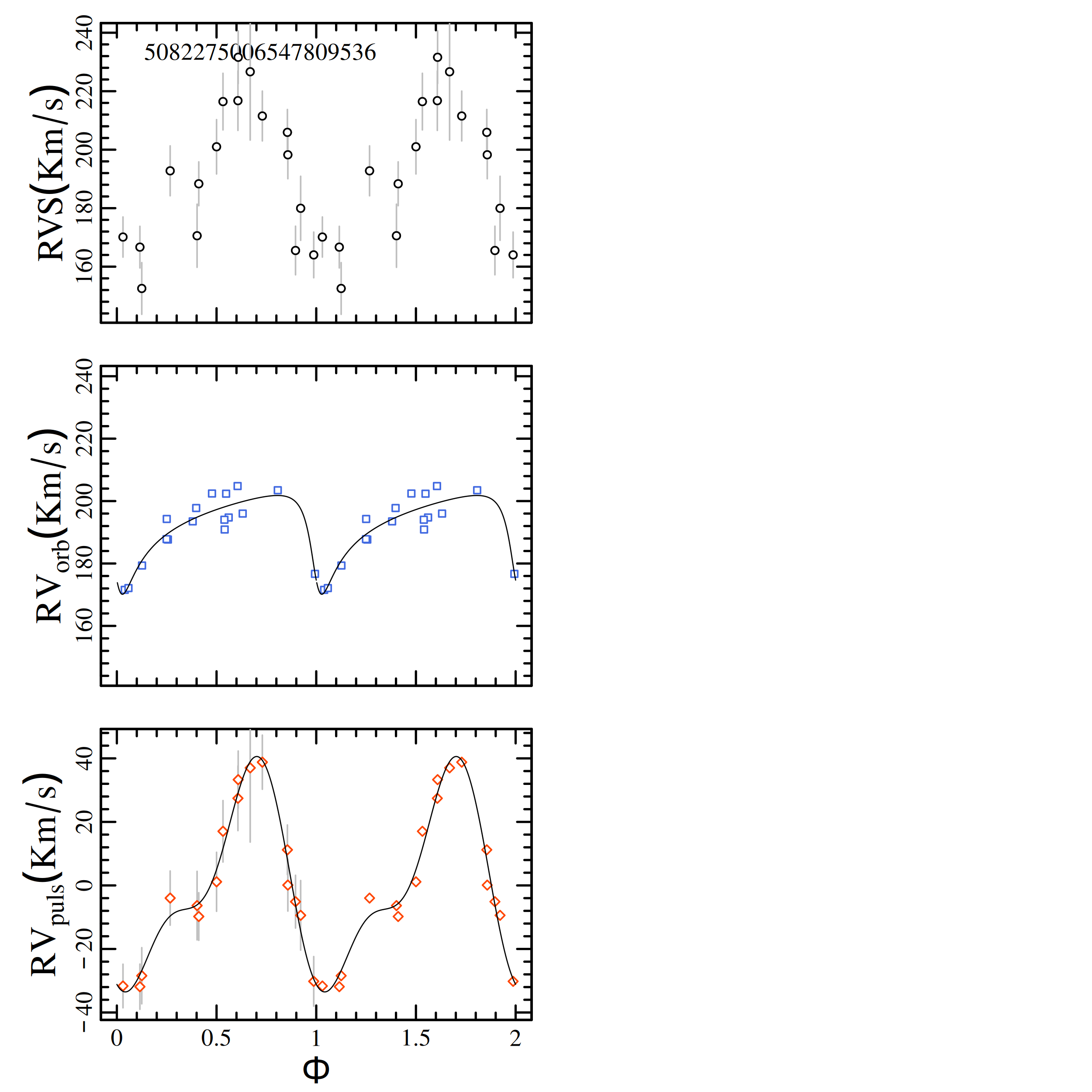}
    \end{subfigure}%
    \hfill
    \begin{subfigure}{0.29\textwidth}
        \centering
        \includegraphics[trim=0cm 0.0cm 6.0cm 0cm, clip, width=\textwidth]{ 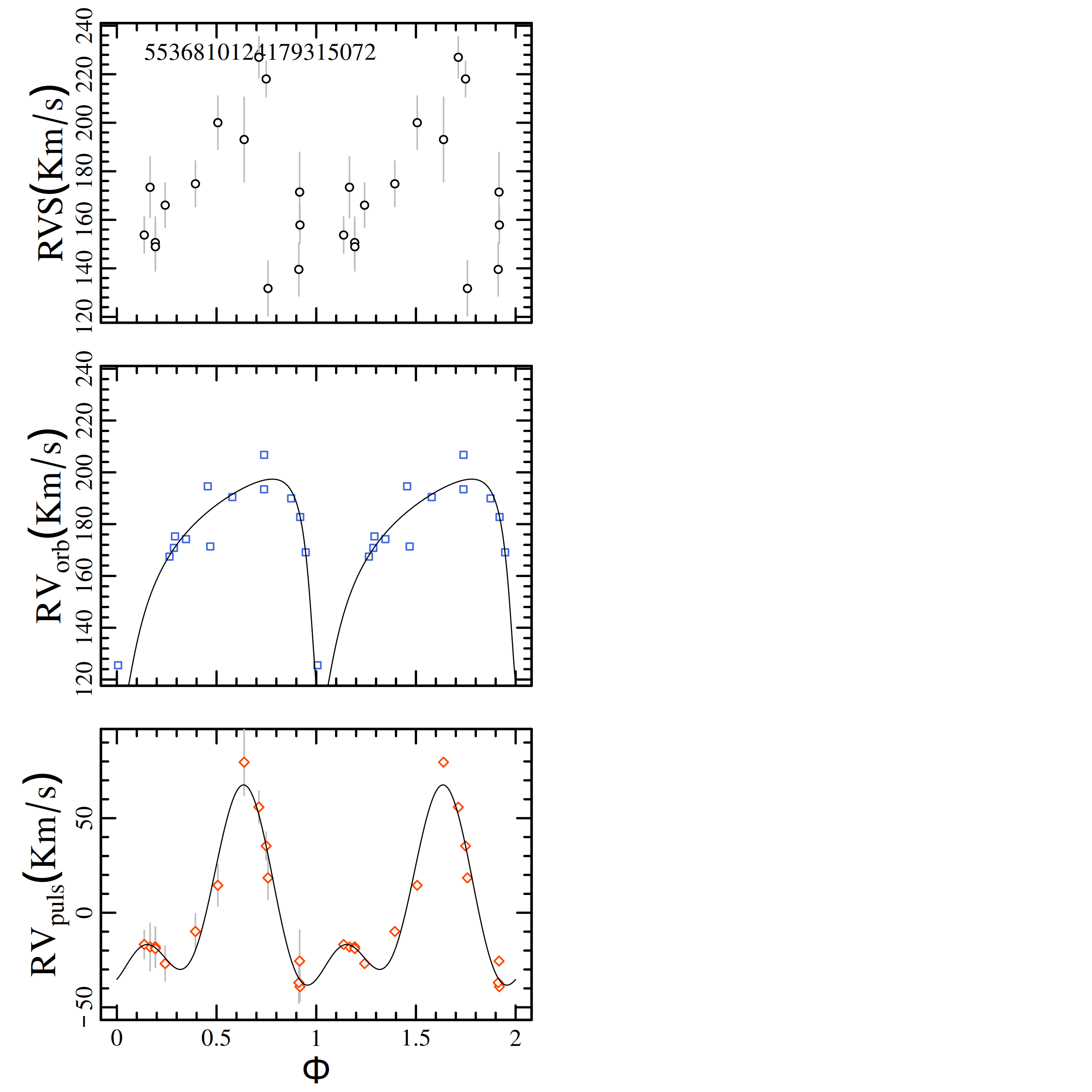}
    \end{subfigure}
    \caption{Decoupling of pulsation and orbital motion for the RRL stars: \textit{Gaia} 
DR4 2966129192287164544 (left panels), 5082275006547809536 (middle panels) and 5536810124179315072 (right panels). 
For each star, the top panel shows the $RV$ curve obtained by phase-folding the $RV$ measurements with the star’s pulsation period; the middle panel shows the orbital $RV$ component ($RV_{\rm orb}$)
phase-folded with the orbital period; and the bottom panel shows
the pulsation $RV$ component ($RV_{\rm puls}$), which is much cleaner after subtracting
the orbital motion component. Solid black lines in the middle and bottom panels represent the best-fit Keplerian model and Fourier pulsation model, respectively.}
    \label{fig:tre_png}
\end{figure*}

\subsection{RR Lyr}\label{sec:protoype}
RR~Lyr, the prototype, as well as the brightest and most extensively studied member of the RRL class, is an RRab star with pulsation period of $P_{\rm puls}$=0.56677 d. The star is known to be affected by the Blazhko modulation occurring with a Blazhko period initially of $P_{\rm BL}$=40.8 days, which over the years has decreased to $P_{\rm BL}$=38.8 days \citep[see][table~6]{2006A&A...459..577K}, whereas the pulsation period has remained roughly unchanged. 
\citet{1973ASSL...36...31D} showed that the  
Blazhko modulation of RR Lyr also has 
a long-term variability cycle with a period ranging from 3.8 to 4.8 years, and that at end of each $\sim$ 4 year cycle the strength of the Blazhko amplitude and phase modulation almost disappears and then recovers at the beginning of a new 4-year cycle. 

We summarize in Table~\ref{tab:rrlyr-parameters} the values of the metrics introduced for DR4 (see Sect.~\ref{sec:quality-flags}) to assess the quality of RR Lyr light curves, 
whereas the star $G$, $G_\mathrm{BP}$, $G_\mathrm{RP}$ and $G_\mathrm{RVS}$ light and $RV$ curves are presented in Fig.~\ref{fig:RRlyr-curves}. No clear sign of the Blazhko modulation are seen in the DR4 light curves of RR Lyr, as also confirmed by the high values of the \texttt{lc\_quality\_flag\_x} (and  \texttt{uniformity\_index\_x}) parameters, as if the \textit{Gaia} data of RR Lyr 
captured only the portions of 
the star $\sim$ 4 year cycle when the Blazhko modulation had  almost disappeared. 
\begin{table}[htbp]
\centering
\caption{Characteristic parameters and metrics of RR Lyr light curves}
\label{tab:rrlyr-parameters}
\begin{tabular}{lcc}
\hline\hline
\textbf{Parameter} & \textbf{Value} \\
\hline
Period & 0.56677$\pm 1.99624\times10^{-6}$d\\
\texttt{int\_average\_g}& 7.652$\pm 0.004$ mag\\ 
\texttt{int\_average\_gbp}& 7.860$\pm 0.004$ mag\\ 
\texttt{int\_average\_grp}& 7.728$\pm 0.003$ mag\\ 
\texttt{lc\_quality\_flag\_g}      & 15.73\\
\texttt{lc\_quality\_flag\_gbp}    & 14.71\\
\texttt{lc\_quality\_flag\_grp}    & 6.89\\
\texttt{uniformity\_index\_g}      & 0.98 \\
\texttt{uniformity\_index\_gbp}    & 0.98 \\
\texttt{uniformity\_index\_grp}    & 0.98 \\
\hline
\end{tabular}
\end{table}
\par\noindent

Three different plots of the RR~Lyr $RV$ curve are shown in Fig.~\ref{fig:RRlyr-curves}, because in 14 of the 44 RVS transits of the star, two distinct $RV$ values ($RV1$ and $RV2$) were measured by the spectroscopic processing pipeline, as if the dispersed light from two separate stars had been captured in those spectra. Since more than 10 transits were flagged as double-lined, RR~Lyr was classified as a double-lined spectroscopic binary (SB2) candidate and assigned the \texttt{rv\_assumed\_sb2} flag in the \texttt{gaia\_source} and \texttt{all\_source\_rvs} tables \citep{DR4-DPACP-241}; 
consequently, no combined RVS products are published for this star. The detection is, however, spurious. The 14
 transits are the brightest ones — the ten brightest transits of RR~Lyr are all flagged
 as double-lined — and the separation of the two components increases with brightness,
 from 9 to 27 $\mathrm{km\,s^{-1}}$, being largest at maximum light, where the effective temperature ($T_{\rm eff}$) is highest. At that 
phase the hydrogen Paschen lines strengthen markedly and make the Ca~II triplet
profiles strongly asymmetric and resolved into two components \citep[see fig.~5 of][]{DR4-DPACP-241}; 
the pipeline associates a single, time-independent template pair with each source, which cannot follow these variations, and the resulting phase-dependent template mismatch is absorbed by the double-lined model. Consistently, RR~Lyr is not confirmed as an SB2 by the \textit{Gaia} DR4
 NSS pipeline. For these 14 transits, we hence 
 recommend adopting the $RV$ values derived under the single-star hypothesis, which are  computed with a slightly different method  
 \citep[TodCorLight;][]{DR4-DPACP-241}, and are used to construct the RR~Lyr $RV$ curve 
 in the bottom panel of Fig.~\ref{fig:RRlyr-curves}.    

\section{Astrophysical parameters}
\label{sec:s_astro-par}
   \begin{figure*}[!htbp]
   \centering
   \includegraphics[scale=0.6]{ 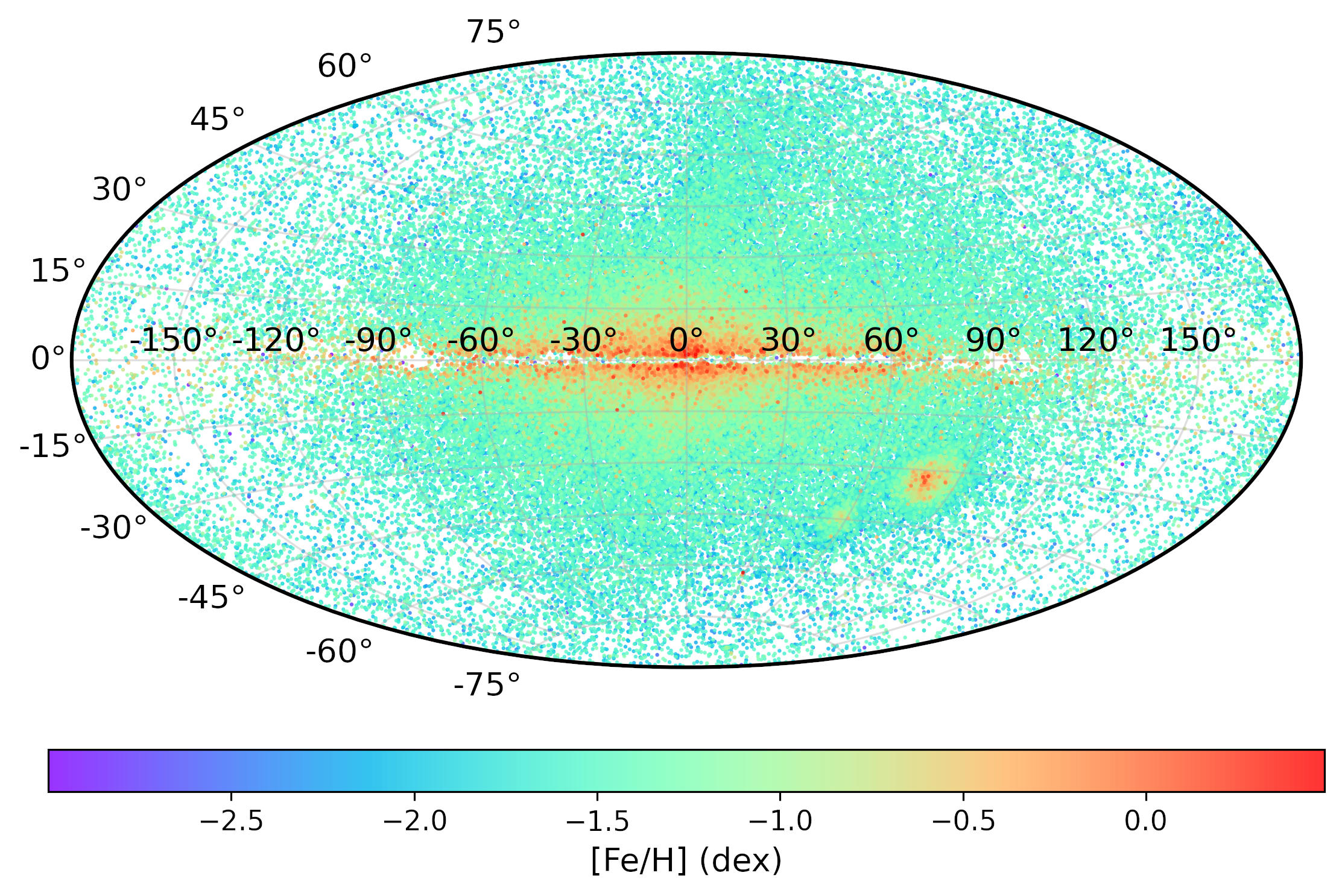}
   \caption{Map in Galactic coordinates of {\rm 190\,193} 
   RRL (RRab, RRc and RRd) stars in the DR4 catalogue for which individual photometric  metallicity  estimates obtained with the SOS pipeline are published in the {\it Gaia} DR4  {\tt vari\_rrlyrae} table. The sources are colour-coded according to their
metallicity ([Fe/H]) as encoded in the colour bar  at the bottom. 
}
              \label{MET-all-map}%
    \end{figure*}
\begin{figure*}[!htbp]
   \centering
   \includegraphics[scale=0.42]{ 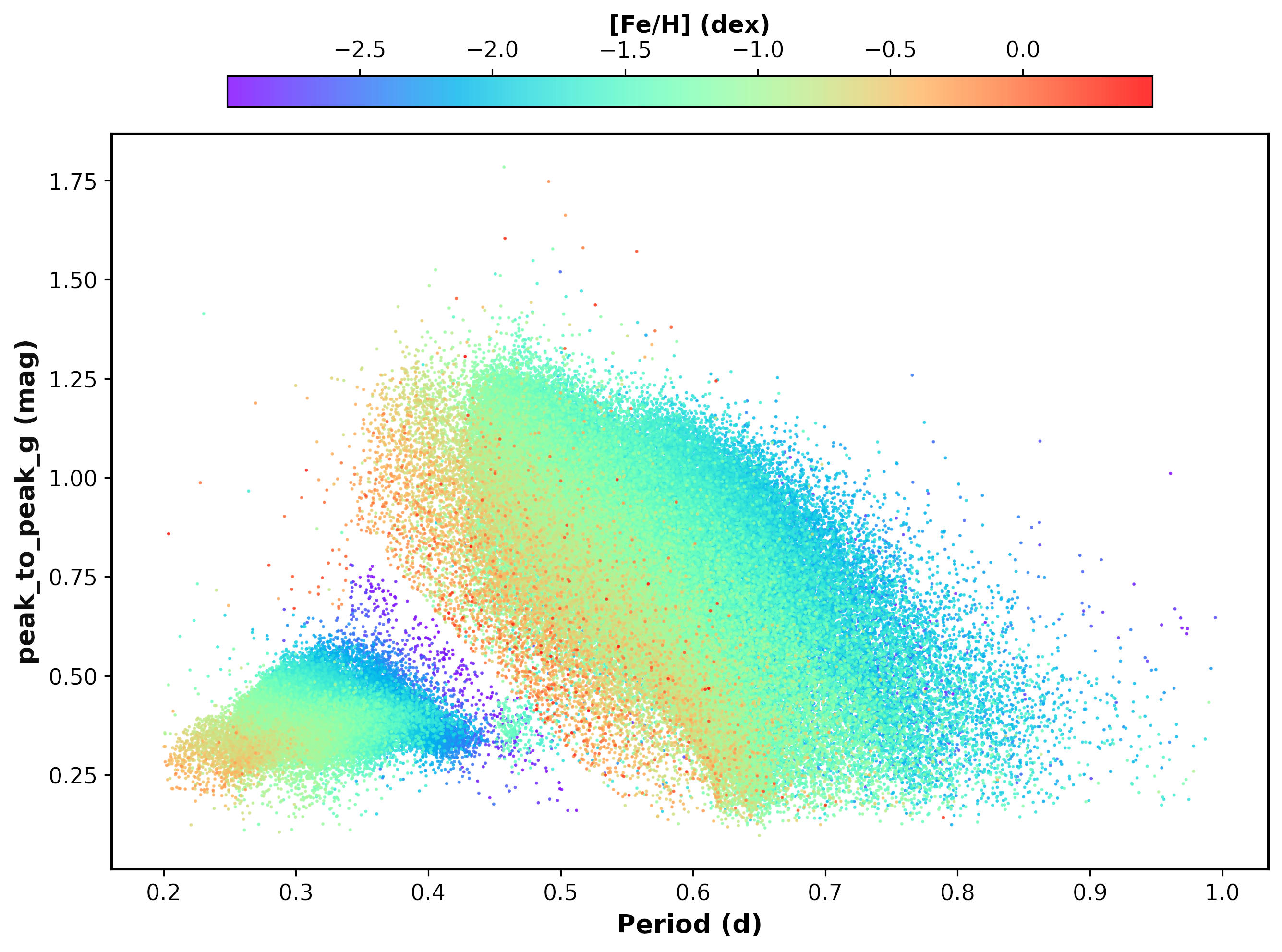}
   \caption{$PA$ diagram of the  {\rm 190\,193} RRL (RRab, RRc and RRd) stars with a metallicity estimate.  
   The sources are colour-coded according to their metal abundance ([Fe/H]) as  indicated by the colour bar at the top.}
              \label{fig:pamv1}%
    \end{figure*}   
The \texttt{StellarParametersDerivation} module of the SOS Cep\&RRL pipeline computes the following key astrophysical parameters for the confirmed RRL stars listed in the \textit{Gaia}~DR4 \texttt{vari\_rrlyrae} table: 
\begin{enumerate}
    \item A photometric estimate of individual metal abundance ([Fe/H]) for single-mode RRab and RRc stars using the updated empirical relations from \citet{Muraveva2025} (see Sect.~\ref{sec:sos-met});
    \item Estimates of both metallicity ([Fe/H]) and stellar mass for classical double-mode (RRd) stars, as detailed in Sect.~\ref{MMrrd};
    \item Interstellar absorption in the $G$ band [$A(G)$] for RRab stars with available ($G - G_{\mathrm{RP}}$) colour, adopting the same formulation used in previous data releases (DR2 and DR3).
\end{enumerate}
As described in Sect.~\ref{sec:refactoring}, the core structure of the \texttt{StellarParametersDerivation} module was refined for DR4. In particular, a specific revision was applied to the computation of metallicity uncertainties: while DR3 errors estimated via bootstrap were systematically overestimated, the revised pipeline in DR4 delivers more realistic and reliable uncertainty estimates (see Sect.~\ref{sec:met-single}). In the following, we present the derived metallicities for RRab and RRc stars (Sect.~\ref{sec:sos-met}), the $G$-band absorption values (Sect.~\ref{sec:sos-A(G)}), whereas metallicities and stellar masses for RRd pulsators have been presented in Sect.~\ref{MMrrd}.
A detailed comparison with the  metallicity and extinction values derived by the \texttt{GSP\_Spec} and \texttt{GSP\_Phot} modules of the Astrophysical Parameter pipeline APSIS
(\citealt{Apsis2013,DR2-DPACP-43,DR3-DPACP-157,DR3-DPACP-160,DR3-DPACP-158}, and \citealt{DR4-DPACP-237,DR4-DPACP-245},  specifically for DR4) 
is presented in Sects.~\ref{Apsis-metallicity} and ~\ref{c_gphot}.
\begin{figure*}[!htbp]
   \centering
\includegraphics[scale=0.30]{ 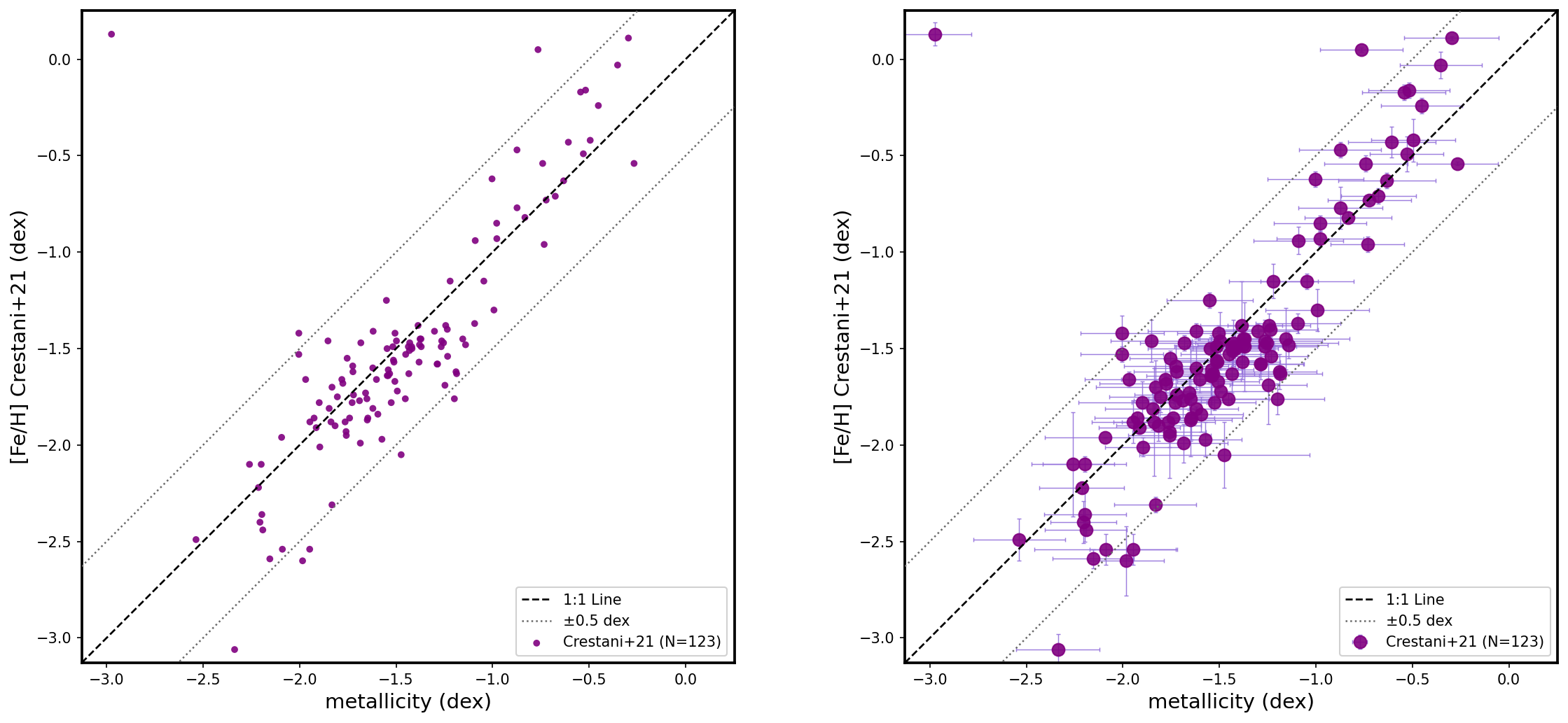}
 \caption{Comparison between the photometric metallicities derived for the DR4 RRL stars by the SOS Cep\&RRL pipeline and high-resolution spectroscopic metal abundances from \citet{Crestani-et-al-2021} for 123 RRL stars in common. \textit{Left panel}: \textit{Left panel}: Comparison without error bars. \textit{Right panel}: Same comparison including observational uncertainties. In both panels, the solid line shows the 1:1 relation, while the dashed lines represent the $\pm 0.5$ dex boundaries.}
\label{fig:feh_comparison_dr4}
\label{fig:crestani}
\end{figure*}

\subsection{Metallicity for RRab and RRc stars}\label{sec:sos-met}
Photometric estimates of individual metal abundance ([Fe/H]) in \textit{Gaia}~DR4 are published in the \texttt{vari\_rrlyrae} table for a total of 190\,193 RRL stars across all pulsation modes (RRab, RRc and RRd). 
For RRab and RRc pulsators, which constitute the vast majority of the sample (183\,559 sources), [Fe/H] values are derived using the updated empirical relations from \citet{Muraveva2025}. These relations were calibrated using periods and Fourier parameters
directly derived from the {\it Gaia} DR3 $G$-band light curves of RRL stars, alongside spectroscopic metallicities on the \citet{Crestani-et-al-2021} metallicity scale and covering the entire [Fe/H] range spanned by RRL stars. 
The optimal Fourier combination was selected through cross-validation, resulting to consist of the $\phi_{31}$, $A_2$ parameters, and the coefficients were derived via a Bayesian fitting approach that accounts for parameter uncertainties and intrinsic scatter. The relations achieve a root mean square error (RMSE) of $0.28$~dex for RRab  
and $0.21$~dex for RRc  
stars on the training sample, comparable to the typical uncertainties of low-resolution spectroscopic measurements.
Figure~\ref{MET-all-map} shows the sky distribution in Galactic coordinates of all 190\,193 RR Lyrae stars with an SOS photometric metallicity estimate. The map clearly reflects the spatial metallicity gradients of the MW, displaying a more metal-rich population toward the Galactic bulge and disk, and a metal-poor halo.
The relationship between pulsation properties and metal content for the 183\,559 RRab and RRc stars is illustrated in the $PA$, or Bailey diagram presented in Figure~\ref{fig:pamv1}. Sources are colour-coded according to their [Fe/H] abundance. The distribution highlights the expected trend of increasing metallicity with decreasing pulsation period within each RRL subtype, in agreement with predictions of theoretical pulsation models 
\citep[see, e.g.,][]{2021MNRAS.500.5009M}. This confirms the physical soundness of the photometric metallicities derived by the SOS pipeline.  
To further test the reliability of the RRL photometric metal abundances computed with the SOS pipeline, we compared them with the metallicities  derived from high-resolution spectra  (R$\sim$35\,000)  
by \citet{Crestani-et-al-2021}. This comparison is shown in Fig.~\ref{fig:crestani} for 123 RRL stars in common between the two datasets, with the abundance values shown without error bars in the left panel and including observational uncertainties in the right panel. Overall, the photometric metallicities show remarkable agreement with the high-resolution spectroscopic values, with the vast majority of sources clustering tightly along the 1:1 identity line and lying well within the $\pm 0.5~\mathrm{dex}$ limits.  
Only three clear outliers deviate significantly from the 1:1 relation:
\begin{itemize}
    \item \textbf{RW~TrA 5815008831122635520} (top left): This star exhibits the most significant discrepancy ($\mathrm{[Fe/H]}_{\mathrm{phot}} \approx -3.0~\mathrm{dex}$ vs. $\mathrm{[Fe/H]}_{\mathrm{spec}} \approx +0.13~\mathrm{dex}$). This offset is caused by the SOS misclassifying the source as RRc pulsator, whereas it is a short period metal-rich RRab star. Consequently, the RRc metallicity relation was applied, that provided a false, 
    extremely metal-poor metallicity estimate for the star. 
     As it will be discussed in Sect.~\ref{sec:Short-P-RRab} and detailed in Appendix~\ref{sec:missclass}, such misclassifications affect a small fraction of the SOS RRL stars published in DR4. 
     Applying the correct RRab relation yields a metal-rich abundance, in agreement with the spectroscopic value from \citet{Crestani-et-al-2021}.
    \item \textbf{DO~Hya 3465394126556301056} (bottom left) and \textbf{AN~Ser 1191510003353849472} (top right): These two sources (correctly classified by the pipeline) show differences slightly exceeding the $\pm 0.5~\mathrm{dex}$ thresholds, but remaining within a moderate regime ($\Delta [\mathrm{Fe/H}] \sim 0.6\text{--}0.8~\mathrm{dex}$). These milder deviations can be attributed to subtle light-curve features affecting the Fourier parameter determination.  
\end{itemize}
Excluding the misclassified source RW~TrA, the scatter remains very low, further confirming the robust performance of the DR4 SOS photometric metallicities.
   \begin{figure}[!htbp]
   \centering
   \includegraphics[scale=0.31]{ 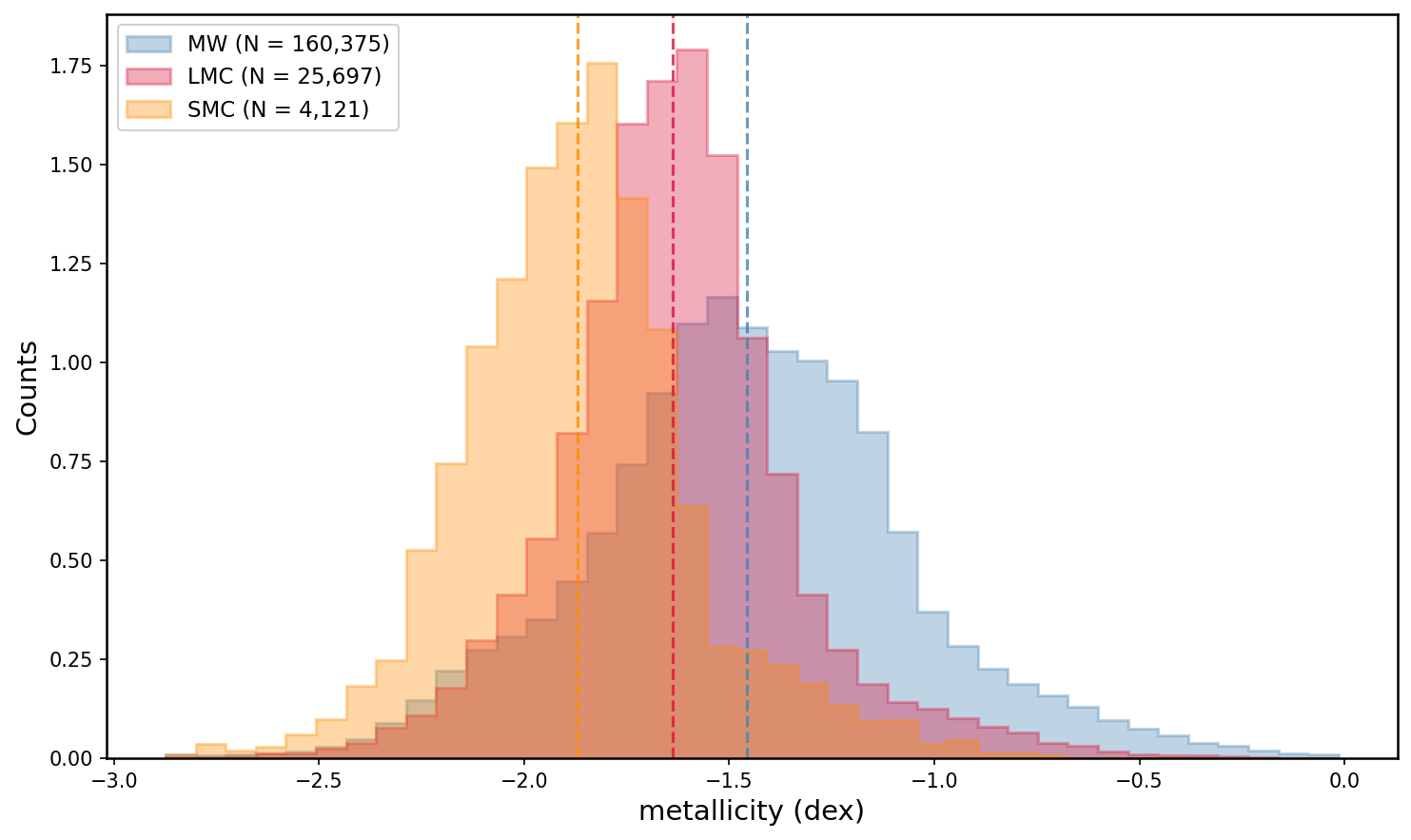}
   \caption{Normalised metallicity distribution of the 190\,193 RR Lyrae stars with photometric metallicities computed with the SOS pipeline. The sources are divided into the three separate regions (all-sky, LMC, and SMC) defined in sect. 2 of \citet{Clementini-2023}. Blue, red, and orange histograms represent all-sky, LMC, and SMC variables, respectively. The three distributions peak at mean values of \feh $=-1.45  \pm$ 0.40, $-1.63 \pm$ 0.29, and $-1.87 \pm  0.29$ dex for the all-sky, LMC, and SMC variables, respectively.
}
    \label{MET-isto}%
    \end{figure}
\begin{table*}[!htbp]
  \centering
  \caption{Metallicity and $G$-band absorption values for a sample of GCs and dSphs, derived by the DR4 SOS pipeline from the 
  RRL stars in these systems. $A(G)$ values with the R21 subscript were calculated using only the sources whose photometry 
  satisfies the quality filtering defined for DR3 by  \citet{Riello-2021}.
  }
  \label{tab:metal-abs}
  \small
  \setlength{\tabcolsep}{3.5pt} 
  \begin{tabular}{l c c c c c c c c c c c c}
    \hline\hline
    Name & [Fe/H]$_{\rm C09}$ & $N_1$ & [Fe/H]$_{Gaia}$ & $\sigma_{\rm [Fe/H]}$ & $N_2$ & $A(G)$ & $\sigma_{A(G)}$ & $N_3$ & $A(G)_{\rm R21}$ & $\sigma_{\rm R21}$ & $A(G)^*$ & Ref. \\
         & (dex)              &       & (dex)           & (dex)                 &       & (mag)  & (mag)           &       & (mag)            & (mag)              & (mag)    &      \\
    \hline
    NGC~1261     & $-$1.27 & 10  & $-$1.52 & 0.18 & 7  & 1.25 & 1.27 & 1  & 0.09 & 0.06 & 0.02 & (1)  \\ 
    NGC~1851     & $-$1.18 & 15  & $-$1.50 & 0.14 & 12 & 1.43 & 2.44 & 5  & 0.13 & 0.10 & 0.05 & (2)  \\ 
    NGC~288      & $-$1.32 & 1   & $-$2.01 & 0.22 & 1  & 0.06 & 0.04 & 1  & 0.06 & 0.04 & 0.08 & (3)  \\ 
    NGC~3201     & $-$1.59 & 61  & $-$1.52 & 0.13 & 58 & 0.71 & 0.17 & 52 & 0.68 & 0.15 & 0.60 & (4)  \\ 
    NGC~5024     & $-$2.10 & 24  & $-$1.94 & 0.14 & 15 & 0.49 & 0.58 & 4  & 0.04 & 0.05 & 0.05 & (5)  \\ 
    NGC~5139-$\omega$~Cen & $-$1.53 & 88 & $-$1.75 & 0.32 & 78 & 0.85 & 0.86 & 27 & 0.30 & 0.06 & 0.30 & (6)  \\ 
    NGC~5272-M3  & $-$1.50 & 75  & $-$1.62 & 0.16 & 38 & 0.28 & 0.66 & 29 & 0.05 & 0.04 & 0.01 & (7)  \\ 
    NGC~6266-M62 & $-$1.18 & 14  & $-$1.20 & 0.25 & 15 & 3.79 & 2.55 & 4  & 1.46 & 0.03 & 1.19 & (8)  \\ 
    IC~4499      & $-$1.53 & 79  & $-$1.65 & 0.15 & 56 & 0.62 & 0.15 & 23 & 0.59 & 0.10 & 0.58 & (9)  \\ 
    NGC~7078-M15 & $-$2.37 & 42  & $-$2.10 & 0.17 & 25 & 1.60 & 1.66 & 2  & 0.18 & 0.05 & 0.24 & (10) \\ 
    \hline
    Sculptor     & $-$1.68 & 394 & $-$1.84 & 0.23 & 70 & 0.32 & 0.73 & 43 & 0.10 & 0.07 & 0.05 & (11) \\ 
    Draco        & $-$1.93 & 205 & $-$2.04 & 0.25 & 88 & 0.17 & 0.21 & 57 & 0.12 & 0.11 & 0.08 & (12) \\ 
    Ursa Minor   & $-$2.13 & 85  & $-$2.10 & 0.26 & 35 & 0.12 & 0.13 & 24 & 0.12 & 0.15 & 0.07 & (13) \\ 
    Ursa Major I & $-$2.18 & 7   & $-$2.16 & 0.11 & 3  & 0.19 & 0.11 & 2  & 0.25 & 0.09 & 0.02 & (14) \\ 
    Ursa Major II& $-$2.47 & 3   & $-$2.01 & 0.22 & 2  & 0.22 & 0.04 & 2  & 0.22 & 0.04 & 0.25 & (15) \\ 
    \hline
  \end{tabular}
  \tablefoot{Metallicities in Column 2 are on the  \citet[][C09]{2009A&A...508..695C}, metallicity scale.
    $^{*}$ $A_{G}$ values obtained by converting $A_{V}$ values into $A_{G}$ adopting $R_G = 2.516 \pm 0.036$ \citep{Huang-2021}.
    $N_1$, $N_2$, and $N_3$ are the number of RR Lyrae stars used for [Fe/H]$_{Gaia}$, $A(G)$, and $A(G)_{\rm R21}$, respectively. 
    $\sigma$ denotes the standard deviation of the mean for each respective quantity.
  }
  \tablebib{
    (1)~\citet{Salinas-et-al-2016}; (2)~\citet{Walker-1998}; (3)~\citet{Kaluzny-et-al-1997}, \citet{Arellano-et-al-2013};
    (4)~\citet{Layden-et-al-2003}, \citet{Arellano-et-al-2014}; (5)~\citet{Cuffey-1966}, \citet{Goranskij-1976}, \citet{Arellano-et-al-2011};
    (6)~\citet{Braga-et-al-2018}; (7)~\citet{Benko-et-al-2006}; (8)~\citet{Contreras-et-al-2010}; (9)~\citet{Wlaker-et-al-1996AJ};
    (10)~\citet{Corwin-et-al-2008}; (11)~\citet{Martinez-et-al-2016}; (12)~\citet{Muraveva-et-al-2020}; (13)~\citet{Garofalo-2025};
    (14)~\citet{Garofalo-et-al-2013}; (15)~\citet{Vivas-et-al-2020}.
  }
\end{table*}

Finally, the metallicity distributions of RRL  stars in the all-sky, LMC, and SMC regions are shown with different colours in Figure~\ref{MET-isto}. 
A photometric metallicity estimate is available for 160\,375 RR Lyrae stars in the MW region, for 25\,697 in the LMC region, and for 4\,121 in the SMC region. The metallicity distributions peak at mean values of $\mathrm{[Fe/H]} = -1.45 \pm 0.40$, $-1.63 \pm 0.29$, and $-1.87 \pm 0.29$~dex for the MW, LMC, and SMC variables, respectively (with corresponding median values of $-1.46$, $-1.64$, and $-1.87$~dex). 
Compared to \textit{Gaia}~DR3, the sample of stars with published photometric metallicities is 
significantly enlarged across all three environments, increasing by about 40\% to 55\% (from 114\,653 to 160\,375 in the MW, from 16\,295 to 25\,697 in the LMC, and from 2\,634 to 4\,121 in the SMC). Furthermore, in comparison with DR3, (where the mean metallicities were $-1.07$, $-1.31$, and $-1.66$~dex with dispersions of $\sigma \approx 0.62\text{--}0.66$~dex), the DR4 distributions exhibit a systematic shift toward lower metallicities driven by the updated calibration from \citet{Muraveva2025}, alongside a drastic reduction in internal scatter ($\sigma = 0.29$~dex for the Magellanic Clouds). The progression towards lower metal content when moving from the MW field to the LMC and SMC aligns with physical expectations for these systems, confirming that our photometric metallicities reliably trace the chemical signatures of these distinct environments. 
\subsection{$G$-band absorption for RRab stars}\label{sec:sos-A(G)}
In \textit{Gaia}~DR4, individual interstellar absorption values in the $G$ band [$A(G)$] for RRab stars are derived using the same formulation adopted in DR2 and DR3 \citep{Clementini-et-al-2019, Clementini-2023}. Figure~\ref{fig:AGmap} shows the absorption map obtained from the 140\,262 
RRab stars for which individual \texttt{g\_absorption} values are available in the DR4 \texttt{vari\_rrlyrae} table. 

To evaluate the reliability of the astrophysical parameters derived by the SOS Cep\&RRL pipeline for RRL stars in challenging observational regimes such as high spatial crowding and reddening, or low S/N ratios at faint magnitudes, we compared our photometric determinations with literature values for a sample of Globular Clusters (GCs) and dwarf Spheroidal galaxies (dSphs), as presented in Table~\ref{tab:metal-abs}. 
   \begin{figure*}[!htbp]
   \centering
\includegraphics[scale=0.6]{ 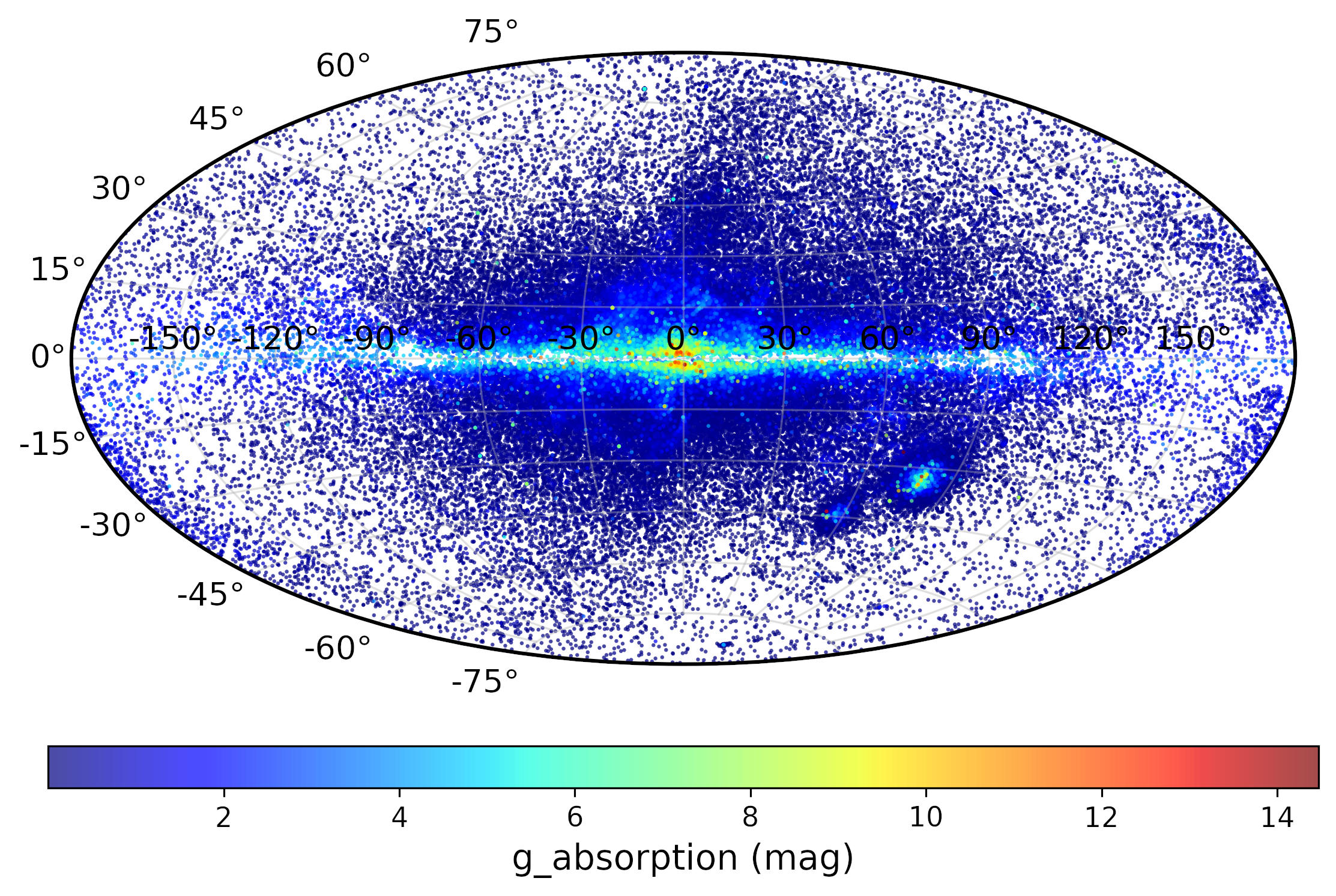}
   \caption{Map in Galactic coordinates of {\rm 140\,262 }
   RRab stars  with individual $G$ absorption (\texttt{g\_absorption}; $A(G)$) values estimated with the SOS pipeline. The sources are colour-coded according to their $A(G)$ values as indicated by the colour bar at the bottom.}
\label{fig:AGmap}%
    \end{figure*}
 \begin{figure}[!htbp]
     \centering
     \includegraphics[scale=0.50
     ]{ 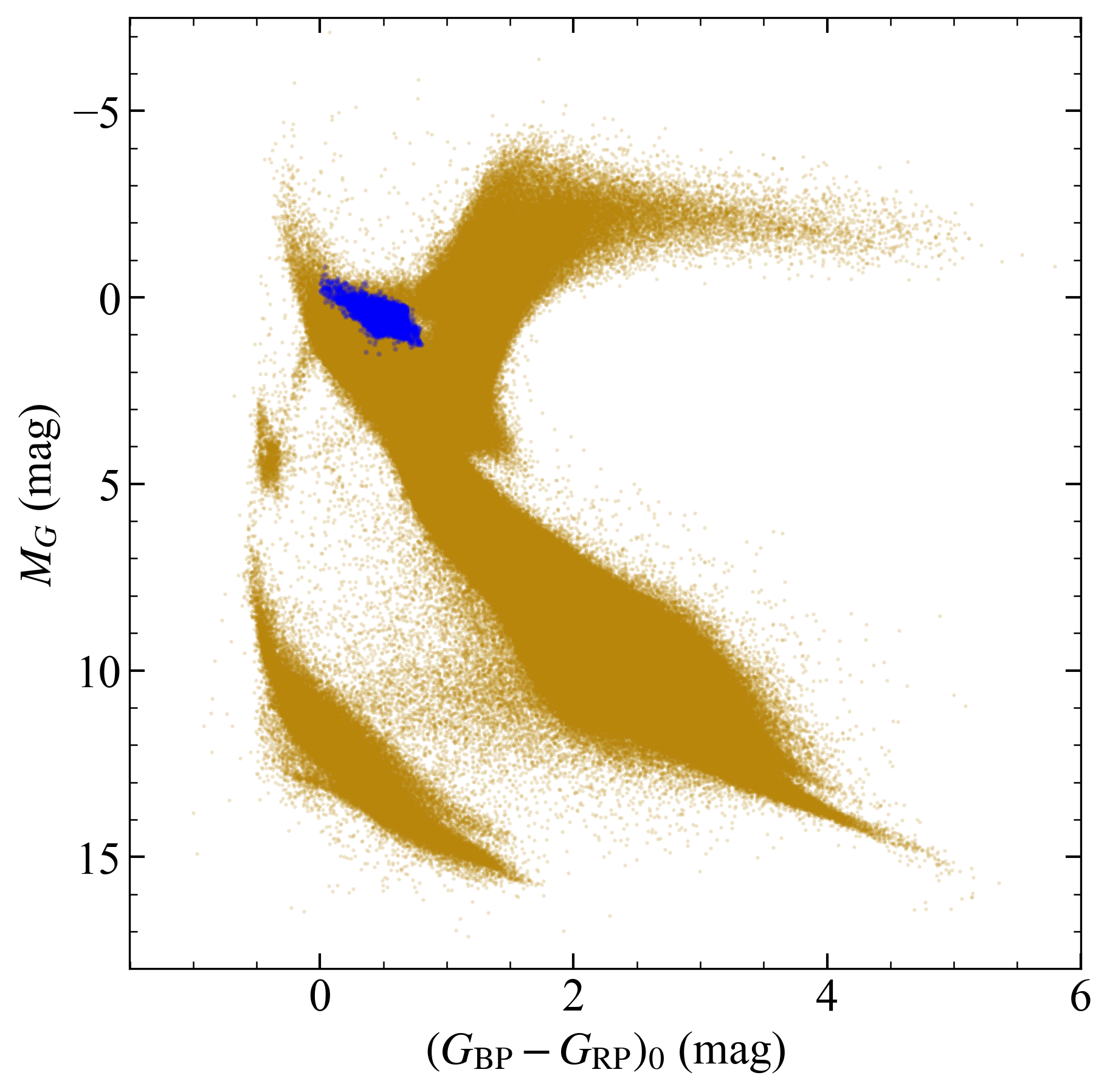}
     \caption{The \textit{Gaia}~DR4 Hertzsprung–Russell (HR) diagram of low-extinction sources with $\sigma_{\varpi}/\varpi < 10\%$ \citep[see Fig.~30 in][for the analogous HR diagram based on DR3 data]{2023A&A...674A..32B}, with $\sim 31\,000$ RRL stars from the \textit{Gaia}~DR4 \texttt{vari\_rrlyrae} table overlaid in light blue. These RRL stars lie within a distance of 10~kpc and have dereddened colours $(G_{\mathrm{BP}} - G_{\mathrm{RP}})_0 < 1$~mag. Their observed magnitudes and colours were corrected for reddening using the $A(G)$ values 
     in the \texttt{vari\_rrlyrae} table, whereas  the $G$-band absolute magnitudes ($M_G$) were inferred from distances inferred from the $PW$ relation in \citet[][section 3.2]{DR4-DPACP-277}.
    }  
     \label{fig:HR_diagram}
 \end{figure}
 
The SOS photometric metallicities show good overall consistency across the different environments. Compared to {\it Gaia} DR3, the internal metallicity dispersion within individual systems is reduced to typical values of $\sigma_{[\mathrm{Fe/H}]} \approx 0.11\text{--}0.26$~dex. The pipeline derives systemic metal abundances generally consistent with literature values across the dSph sample (Draco, Ursa~Minor, and Ursa~Major~I), though small systematic offsets are visible in specific systems. For instance, Sculptor shows a slight shift towards lower metallicities ($\mathrm{[Fe/H]}_{Gaia} = -1.84 \pm 0.23$~dex vs. $-1.68$~dex in the literature), whereas Ursa~Major~II displays a larger discrepancy ($\mathrm{[Fe/H]}_{Gaia} = -2.01 \pm 0.22$~dex vs. $-2.47$~dex in the literature, 
based on only 3 stars), where the literature value falls outside the $1\sigma$ error margin. Higher internal scatter is present in systems with intrinsic metallicity spreads, such as $\omega$~Centauri ($\sigma = 0.32$~dex).
The right portion of Table~\ref{tab:metal-abs} compares the literature $A(V)$ values—converted into $A(G)^*$ using the total-to-selective extinction ratio $R_G = 2.516 \pm 0.036$ from \citet{Huang-2021}—with the mean $A(G)$ estimates computed by the SOS pipeline.The derived $G$-band absorption [$A(G)$] values show specific limitations depending on the environment:
\begin{itemize}
    \item Dense GC cores: crowding in cluster centres affects the $G_{\mathrm{RP}}$ magnitudes, increasing the uncertainty of the reddening calculations and leading to higher $A(G)$ estimates and larger scatters (e.g., M62 and M15). However, removing sources located inside the cluster half-light radius ($r_h$) yields a closer match to the converted literature values [$A(G)^*$] and lowers the internal scatter by up to 50\%. 
    \item Faint sources: low S/N ratios in $G_{\mathrm{RP}}$ introduce higher uncertainties in individual absorption determinations \citep{Clementini-2023}. Nevertheless, in low-extinction environments, the pipeline can still retrieve acceptable average absorption values even for faint systems, as demonstrated by Ursa~Minor ($A(G) = 0.12 \pm 0.13$~mag) and Ursa~Major~II ($A(G) = 0.22 \pm 0.04$~mag), which remain consistent with literature estimates.
\end{itemize} 
In summary, photometric metallicities remain usable across a broad range of magnitudes and spatial densities. However, for $A(G)$, we recommend applying spatial cuts (excluding $r < r_h$ in cluster cores) and using individual values for faint targets ($G > 18.5$ mag) or sources in high reddening regions with caution.
As an example of the reliability of the $A(G)$ values derived for 
DR4 RRL stars in moderate reddening conditions, we show in Fig.~\ref{fig:HR_diagram} the {\it Gaia} DR4 $M_G$ vs ($G_{\rm BP} - G_{\rm RP}$)$_0$ HR diagram for low extinction sources, with overlaid $\sim$ 31\,000 RRL stars from the DR4 \texttt{vari\_rrlyrae} table. 
 The observed magnitudes and colours of the RRL stars were corrected for reddening based on the SOS $A(G)$ values in the \texttt{vari\_rrlyrae} table. $G$-band absolute magnitudes ($M_G$) for the RRL stars were inferred from the distances derived by applying the $PW$  
 relation \citep[see][for details]{DR4-DPACP-277}. 
The RRL stars nicely 
trace the horizontal branch of the MW old stars within 10 kpc.   
\section{Selection criteria for the consolidation of the RRL \texttt{intensity\_average} magnitudes} 
\label{sec:consolidated_photometry}
While the consolidation of the mean $RV$ (\texttt{average\_rv}) for the 960 consolidated RRL stars relied on the visual inspection of the $RV$ curves along with individual validation of the $RV$ curve parameters against specific quality limits (see Sect.~\ref{sec:RV-SOS-processing} 
and Table~\ref{tab:rv_consolidation_cuts}), a fully automated strategy was adopted for the mean 
magnitudes. 
The photometric consolidation procedure followed a similar methodology applied  to both RRL stars and Cepheids. This approach evaluated each source against a set of threshold conditions on specific light-curve parameters and quality flags. Those applied to  
RRL stars are summarized in Table~\ref{tab:phot_consolidation_cuts}  \citep[see][for the conditions applied to Cepheids]{DR4-DPACP-275}:
\begin{itemize}
    \item \textbf{Full consolidation ($G$, $G_{\mathrm{BP}}$, $G_{\mathrm{RP}}$):} RRL stars satisfying the complete set of quality thresholds across all three passbands (\texttt{eligibilityFlagPhotAll}) have their intensity-averaged magnitudes in $G$, $G_{\mathrm{BP}}$, and $G_{\mathrm{RP}}$  exported to the main \texttt{gaia\_source} catalogue. This high-quality subset comprises $78\,948$ stars ($\sim 32.0\%$ of the total RRL sample in the DR4 \texttt{vari\_rrlyrae} table).
    \item \textbf{Partial consolidation} ($G$ band only): Sources meeting the light-curve quality criteria only in the $G$ band (\texttt{eligibilityFlagPhot}) receive consolidated values solely for their $G$-band mean magnitude. This group accounts for 
    $160\,135$ stars ($\sim 65.0\%$)\footnote{This number includes 507 sources that have only $G$-band photometry in DR4. Five of these sources were not included in the \texttt{gaia\_source} table, as they were rejected based on astrometric criteria; however, at the time of writing, they are still listed in the DR4 \texttt{vari\_rrlyrae} table.}
    \item \textbf{Unconsolidated sources:} The remaining $7297$ stars ($\sim 3.0\%$ of the sample) failed the minimum quality or sampling requirements in one or more bands. These sources were excluded from the consolidation scheme and retain the standard default photometry in the \texttt{gaia\_source} table.
\end{itemize}
Overall, over $96.8\%$ of the SOS processed RRL sample benefits from consolidated $G$-band intensity-averaged magnitudes in the \textit{Gaia}~DR4 main catalogue, with nearly a third of the entire catalogue achieving full three-band photometric consolidation. 
\section{Cleaning and final accounting of the DR4 RR Lyrae catalogue}
\label{sec:s_vali}
\par\noindent
The catalogue of 246\,380 \textit{Gaia} DR4 SOS-confirmed RRL stars described in this paper contributed to defining the RRL sample 
\begin{table}[!htbp]
\centering
\caption{Selection thresholds for partial (\texttt{eligibilityFlagPhot}) and full (\texttt{eligibilityFlagPhotAll}) photometric consolidation of SOS RRL stars in the \textit{Gaia}~DR4 main catalogue.}
\tiny
\label{tab:phot_consolidation_cuts}
\begin{tabular}{lcc}
\hline\hline
\textbf{Parameter} & \textbf{$G$-band only} & \textbf{Full ($G$, $G_\mathrm{BP}, G_\mathrm{RP}$)} \\
\hline
\texttt{int\_average\_g}   & $[0.0, 23.0]$ & $[0.0, 23.0]$ \\
\texttt{int\_average\_bp}  & \dots        & $[0.0, 22.5]$ \\
\texttt{int\_average\_rp}  & \dots        & $[0.0, 22.0]$ \\
\hline
\texttt{int\_average\_g\_error}  & $[0.0, 0.03]$ & $[0.0, 0.03]$ \\
\texttt{int\_average\_bp\_error} & \dots        & $[0.0, 0.30]$ \\
\texttt{int\_average\_rp\_error} & \dots        & $[0.0, 0.10]$ \\
\hline
\texttt{peak\_to\_peak\_g}       & $[0.0, 2.00]$ & $[0.0, 2.00]$ \\
\texttt{peak\_to\_peak\_bp}      & \dots        & $[0.0, 2.00]$ \\
\texttt{peak\_to\_peak\_rp}      & \dots        & $[0.0, 1.50]$ \\
\texttt{peak\_to\_peak\_g\_error} & $[0.0, 0.15]$ & $[0.0, 0.15]$ \\
\texttt{peak\_to\_peak\_bp\_error}& \dots        & $[0.0, 0.30]$ \\
\texttt{peak\_to\_peak\_rp\_error}& \dots        & $[0.0, 0.30]$ \\
\hline
\texttt{lc\_quality\_flag\_g}     & $[1.0, 1000.0]$ & $[1.0, 1000.0]$ \\
\texttt{lc\_quality\_flag\_bp/rp}  & \dots           & $[1.0, 1000.0]$ \\
\texttt{uniformity\_index\_g}     & $[0.96, 1.00]$  & $[0.96, 1.00]$ \\
\texttt{uniformity\_index\_bp/rp} & \dots           & $[0.95, 1.00]$ \\
\hline
\texttt{r21}   & \dots & $[0.0, 0.60]$ \\
\texttt{er21}  & \dots & $[0.0, 0.20]$ \\
\texttt{ephi21}& \dots & $[0.0, 0.60]$ \\
\texttt{r31}   & \dots & $[0.0, 0.50]$ \\
\texttt{er31}  & \dots & $[0.0, 0.15]$ \\
\texttt{ephi31}& \dots & $[0.0, 0.70]$ \\
\hline
\end{tabular}
\end{table}
adopted in the \textit{Gaia} DR4 Performance Verification Paper (PVP) which uses classical pulsating stars to probe the MW structure \citep{DR4-DPACP-277}. Anomalies identified during the PVP analysis, made it possible to pinpoint sources confirmed as RRL stars by the SOS Cep\&RRL pipeline, that nevertheless exhibited misclassifications, uncertain characterisations, and  other issues  
in the published DR4 tables—thereby helping to refine the final DR4 RRL sample. These anomalies and the affected RRL sources are detailed below. 
A final statistics of the SOS confirmed DR4 RRL stars, corrected for the issues described in the following sections, is presented  in column 3 of Table~\ref{table:RRLtypes}.

\subsection{Mode identification for short-period RR Lyrae stars}\label{sec:Short-P-RRab} 
Short-period RRab stars with $P\lesssim 0.4$ d overlap with RRc stars in the $PA$ diagram. 
New boundaries of the  RRab and RRc regions in the  $PA$ diagram were defined in DR3  
to separate the fundamental-mode from the first-overtone RRL stars. 
Figure~\ref{fig:taglio_silvio} shows these new boundaries overlaid on the $PA$ diagram of the \textit{Gaia} DR4 RRL sample in the \texttt{vari\_rrlyrae} table. 
However, a number of the DR4 short period RRab stars were not captured by the new boundaries and have been incorrectly classified as RRc stars. We list them in the upper portion of Table~\ref{tab:combined_sample} along with their \texttt{phi\_rise} parameter values.  These sources were identified during the RRL catalogue validation and the work for the \citet{DR4-DPACP-277} paper, however, we caution the reader that there may be a few more cases like these in the DR4 {\tt vari\_rrlyrae} table.  
We also note that the adoption of the literature-based limits for the \texttt{phi\_rise} parameter (see Sect.~\ref{phi-rise}) would have allowed us to identify and correct only three sources with incorrect type classifications, among those listed in the upper portion of Table~\ref{tab:combined_sample}. This highlights the need for a revision and better fine-tuning of the \texttt{phi\_rise} limits in the $G$-band to adopt for \textit{Gaia} DR5.  
Finally, we point out that the photometric metallicities (\text{[\rm{Fe/H}]}) published in the \textit{Gaia}~DR4 \texttt{vari\_rrlyrae} table for sources with incorrect type classifications should not be used. 
\subsection{RR Lyrae stars with large or null errors for the main parameters} 
A number of issues were identified in the DR4 \texttt{vari\_rrlyrae} table, most of which can be traced back to mapping errors in the export code for parameters produced by the SOS Cep\&RRL pipeline, and in a few cases likely to bugs within the pipeline itself that will require code updates for DR5.
The mapping issues include: instances of null error values for valid non-null parameters, such as \texttt{int\_average\_grvs\_error}, which is set to zero while \texttt{int\_average\_grvs} is non-null; cases where the parameters defining the number of harmonics used to model the $RV$ curves (\texttt{num\_harmonic\_for\_p1\_rv}, \texttt{num\_harmonic\_for\_p2\_rv}) and the $G_{\mathrm{RVS}}$ light curves (\texttt{num\_harmonics\_for\_p1\_grvs}, \texttt{num\_harmonics\_for\_p2\_grvs}) are listed as null despite the curves having been modelled with Fourier series (as described in footnote~8 in Sect.~\ref{sec:RV-SOS-processing}); and cases of identical values assigned to distinct parameters, such as \texttt{r21\_rv} vs. \texttt{r21\_grvs} or \texttt{r21\_rv\_error} vs. \texttt{r21\_grvs\_error}. 
These issues are documented in the \textit{Gaia} DR4 online documentation and known issues page.
Furthermore, after DR4 we plan to make those null parameters available as an addendum to the paper.

Finally, the Fourier amplitude ratio {\tt r21\_g} was found to exceed the physical range of $[0,1]$ for 10 sources. In particular, for \textit{Gaia} DR4 \object{4113704665237748864} the {\tt r21\_g} parameter exhibits an anomalous value of $6.78$ with an unphysical associated  error of $1907.84$, and a corresponding anomalous {\tt r31\_g} ($1.39$). This could due to period aliasing: with the pipeline assigning $P \approx 0.9089$~d based on the DR4 data, whereas with DR3 data found the true period as $P \approx 0.454$~d.

\subsection{RR Lyrae stars rejected during the final validation}\label{sec:reclassifications}
Randomly selected small sub-samples of the 246\,380 DR4 RRL stars in the \texttt{vari\_rrlyrae} table underwent visual inspection during validation, leading to the rejection of one source \textit{Gaia} DR4 4063441109747065472. 
However, due to the extremely tight DR4 schedule, it was not possible to systematically inspect the 7297 unconsolidated RRL sources. These comprise the faintest RRL stars in the catalogue, which often lack $G_{\mathrm{BP}}$ and $G_{\mathrm{RP}}$ photometry and have $G$-band light curves frequently modelled with only a single harmonic, allowing the use of the $PA$ diagram as the sole diagnostic. Therefore, these 7297 sources should be treated with caution, as they may contain misclassifications and contamination from other variability types. 

\begin{table*}[!htbp]
\caption{Statistics of the 
RRL stars confirmed by the SOS Cep\&RRL pipeline that are published in \textit{Gaia} DR4 \texttt{vari\_rrlyrae} table.\label{table:RRLtypes}}
\centering 
\tiny
\begin{tabular}{l r r }       
\hline\hline                 
\noalign{\smallskip}
\footnotesize
Sample & N~~~~~~~~~~~~~&N($-$3)~~~~~~~\\
& \texttt{vari\_rrlyrae}& \texttt{vari\_rrlyrae}$_{clean}$\\
\hline                          
\noalign{\smallskip}
Literature & 228\,288~~~~~~~&{\bf 228\,287}~~~~~~~\\  
New discoveries$^{\rm (a)}$& 18\,092~~~~~~~&{\bf 18\,090}~~~~~~~\\
\hline                          
\noalign{\smallskip}
Total number of RR Lyrae stars&  246\,380~~~~~~~&{\bf 246\,377}~~~~~~~\\
\hline                          
LMC region$^{\rm (b)}$&  35\,246~~~~~~~&35\,246~~~~~~~\\
SMC region$^{\rm (b)}$&  4\,970~~~~~~~&4\,970~~~~~~~\\ 
All-Sky region$^{\rm (b)}$& 206\,164~~~~~~~&{\bf 206\,162}~~~~~~~\\
\hline                       
\noalign{\smallskip}
Fundamental mode (RRab)$^{\rm (c)}$ & 168\,024~~~~~~~&{\bf 168\,048}~~~~~~~\\ 
First overtone (RRc)$^{\rm (c)}$ & 69\,832~~~~~~~&{\bf 69\,805}~~~~~~~\\
Double mode (RRd) & 7\,355~~~~~~~& 7\,355~~~~~~~\\
Double mode (aRR59) & 419~~~~~~~& 419~~~~~~~\\
Double mode (aRR61) & 0~~~~~~~& 0~~~~~~~\\
Double mode (aRR68) & 750~~~~~~~& 750~~~~~~~\\
Blazhko candidates & 36\,033~~~~~~&{\bf 36\,031}~~~~~~~\\
\hline                        
\noalign{\smallskip}
[Fe/H] values  (RRab, RRc and RRd)   & 190\,193~~~~~~~&{\bf 190\,192}$^{(d)}$~~~~\\
$A(G)$ values (RRab only)     & 140\,262~~~~~~~&{\bf 140\,261}~~~~~~~\\
\hline                        
\noalign{\smallskip}
$RV$ time series with \texttt{num\_clean\_epochs\_rv}$\ge$ 12 & {\rm 7645}~~~~~~~&{\bf 7644}~~~~~~~\\
$RV$ time series with~ 0 $<$ \texttt{num\_clean\_epochs\_rv}$<$ 12
& {\rm 419}~~~~~~~&419~~~~~~~\\
Number of RRL stars with \texttt{average\_rv} from Fourier-modelled $RV$ curves & {\rm 4622}~~~~~~~&{\rm 4622}~~~~~~~\\
Number of RRL stars with \texttt{average\_rv} from
the simple mean of the observed $RV$ measurements  & {\rm 3012}~~~~~~~&{\rm 3012}~~~~~~~\\
$G_\mathrm{RVS}$ time series  with \texttt{num\_clean\_epochs\_grvs}$\ge$ 12 & {\rm 63\,900}~~~~~~~& {\bf 63\,899}~~~~~~~\\
$G_\mathrm{RVS}$ time series  with~   0 $<$ \texttt{num\_clean\_epochs\_grvs}$<$ 12
& {\rm 37\,810}~~~~~~~&{\rm 37\,810}~~~~~~~\\
\hline                          
\noalign{\smallskip}
Total number of RR Lyrae stars consolidated in $G$, $G_\mathrm{BP}$ and  $G_\mathrm{RP}$
&78\,948~~~~~~~&{\bf 78\,946}~~~~~~~\\
Total number of RR Lyrae stars consolidated only in $G$
&160\,135~~~~~~~& 160\,135~~~~~~~\\
Total number of RR Lyrae stars consolidated in 
RV&960~~~~~~~&{\bf 959}~~~~~~~\\
\hline  
\noalign{\smallskip}
\end{tabular}
\tablefoot{The numbers in Columns 2 and 3 correspond, respectively, to the samples before and after the validation and cleaning described in Sect.~\ref{sec:s_vali}. Numbers that have undergone changes are shown in bold.\\
$^{(a)}$``New''  means ``new to the best of our knowledge''.\\ 
$^{(b)}$Regions for the LMC, SMC, and all-sky are as defined in Sect.~\ref{sky-regions}.\\ 
$^{(c)}$Numbers of RRab and RRc stars in column N($-$3) are corrected for the reclassifications in Sect.~\ref{sec:Short-P-RRab}.\\
$^{(d)}$ A reliable photometric metallicity estimate,  
requires a correct subtype classification of the RRL stars. Twenty-seven (out of the 28 RRL sources listed in the upper part of Table~\ref{tab:combined_sample}) have a misclassified subtype and, in turn an unreliable metallicity. Consequently, only $190\,165$ RRL stars have a reliable photometric metallicity estimate ($190\,192 - 27 = 190\,165$) in the DR4 \texttt{vari\_rrlyrae} table.
}
\end{table*}

\subsection{RR Lyrae stars whose \textit{Gaia} DR4 parallaxes are inconsistent with their expected location on the horizontal branch}\label{sec:HB-RRLs}
Twelve RRL stars in the {Gaia} DR4 \texttt{vari\_rrlyrae} table have parallaxes that would place them  
significantly below the horizontal branch (HB), hence challenging their classification as bona fine RRL stars. We list these 12 sources in the middle portion of Table~\ref{tab:combined_sample} along with their DR4 parallaxes, their DR4 main characteristics derived by the SOS Cep\&RRL pipeline, and references to the existing literature information. We also provide in the table, photometric distances and corresponding photometric parallaxes of the 12 stars, inferred from the $PW$ relation of RRL stars in sect.~3.2 of \citet{DR4-DPACP-277}. 
Furthermore, for the five sources highlighted in boldface,  absolute magnitudes were inferred from the photometric distances in Table~\ref{tab:combined_sample} and used to plot the five sources in the HR diagram in Fig.~\ref{fig:HR_diagram}, where they are found to nicely fall on the HB, as expected for bona fine RRL stars. 

\subsection{Final accounting of the DR4 RR Lyrae 
  stars}\label{sec:results}
The validation process described in the previous sections allowed us to identify misclassifications and other issues affecting the catalogue of 246,380 RRL stars published in the DR4 \texttt{vari\_rrlyrae} table. 
Two sources were definitively rejected: \textit{Gaia}~DR4 4063441109747065472 (see Sect.~\ref{sec:reclassifications}) and \textit{Gaia}~DR4 4041059755864398592 (see Sect.~\ref{sec:binary-RRLs}), the latter known from the literature to be a false RRL star. Both sources are listed in the lower section of Table~\ref{tab:combined_sample}. Their removal leaves the total number of SOS-confirmed RRL stars published in DR4 virtually unchanged. Additionally, a number of RRL stars underwent type reclassification (see Sect.~\ref{sec:Short-P-RRab} and the upper section of  Table~\ref{tab:combined_sample}).
However, we emphasize once again that misclassifications, contamination by other types of variable stars (most notably eclipsing binaries), and residual overlap with Cepheids (see Sect.~\ref{sec:vali_criteria} and Table~\ref{tab:doubleMembership}) may still affect the final DR4 RRL catalogue. Caution is therefore required when dealing with both the faintest sources, which often lack colour information and are most susceptible to binary contamination, and the bright sources, owing to potential residual contamination from Cepheids.  

Column~3 in Table~\ref{table:RRLtypes} provides final  statistics of the SOS-confirmed DR4 RRL stars, after accounting for the various issues described in the previous sections. 
The new parameters computed by the SOS Cep\&RRL pipeline for DR4 are listed in Table~\ref{table:4aRRL_new}. Together with the parameters already available in DR3 \citep[][Table~12]{Clementini-2023}, they form the complete set of data products, along with their associated uncertainties, released in the \textit{Gaia}~DR4 \texttt{vari\_rrlyrae} table for the entire sample of 246\,380 RRL stars. 
\section{Completeness and purity of the DR4 RR Lyrae sample}\label{sec:completeness} 
   \begin{figure*}[!htbp]
   \centering
   \includegraphics[scale=0.35]{ 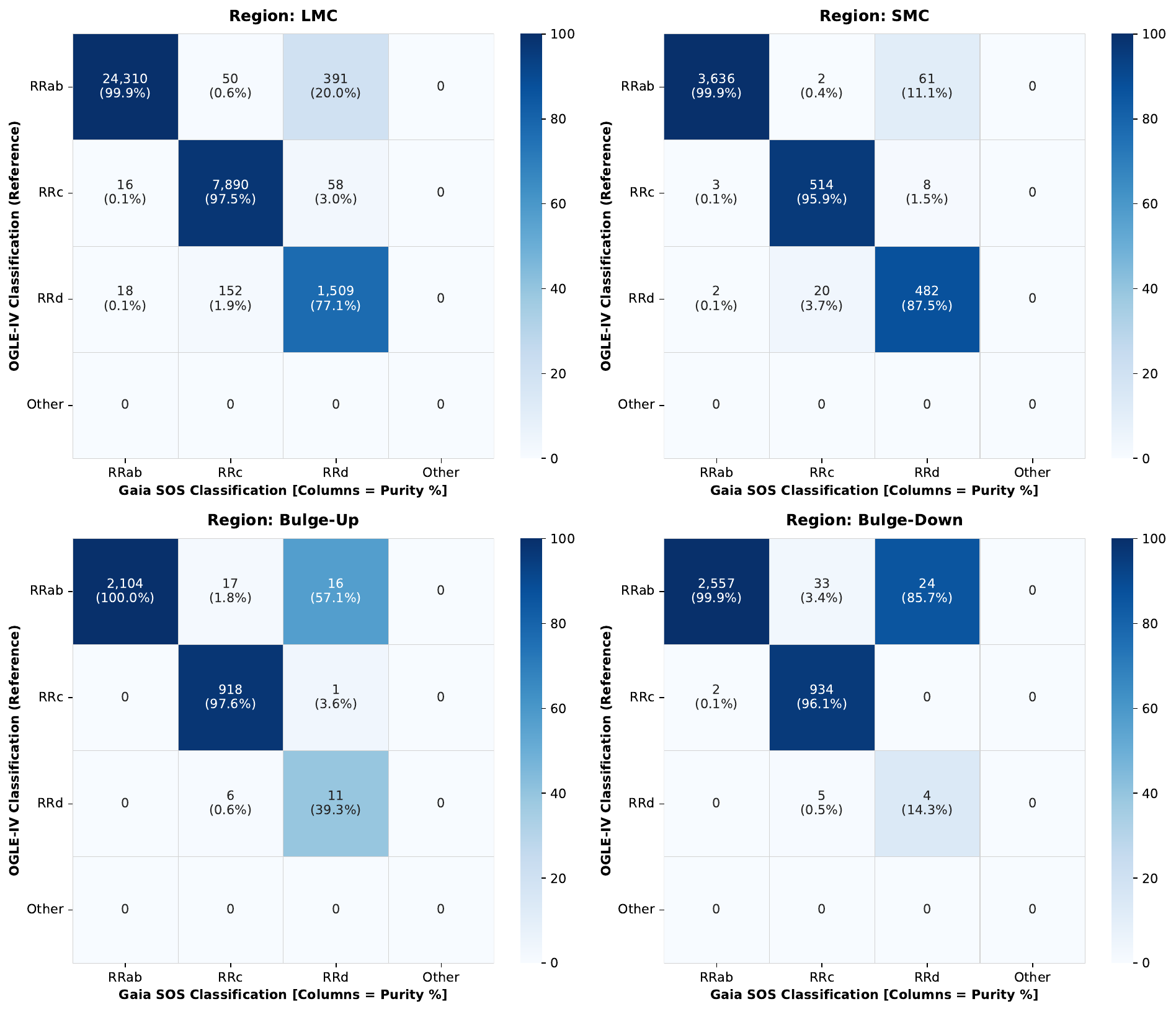}
   \caption{Confusion matrices and classification Purity ($\%$) of DR4 SOS RR Lyrae subtypes compared to OGLE-IV reference classes for the LMC, SMC, Bulge-Up, and Bulge-Down regions. Values in cells report absolute object counts and column-normalized Purity (in parentheses). Color shading represents purity levels from 0\% to 100\%.}
              \label{fig:purity_matrix}%
   \end{figure*}
To measure the completeness of the {\it Gaia} DR4 SOS RR~Lyrae catalogue, we focused on specific high-density regions where OGLE-IV provides a complete benchmark within comparable limiting magnitudes, as evaluating overall all-sky completeness is limited by the lack of a homogeneous global reference catalogue. Specifically, we cross-matched our sample across the four spatial 
regions adopted in \citet{Clementini-2023}: the 
LMC, the SMC, and two circular fields of $3^{\circ}$ radius in the Galactic Bulge (Bulge-Up centered at $\mathrm{RA}=274.7^{\circ}, \mathrm{Dec}=-31.8^{\circ}$ and Bulge-Down centered at $\mathrm{RA}=261.2^{\circ}, \mathrm{Dec}=-24.9^{\circ}$), adopting a matching radius of $1.0\arcsec$. The spatial completeness and the fraction of sources without an OGLE counterpart across the four selected regions are summarized in Table~\ref{tab:completeness_ogle}. Overall, the recovery rate of the SOS pipeline shows a clear improvement compared to the values reported for the same spatial regions in \textit{Gaia}~DR3 \citep[][see their Table~11]{Clementini-2023}. Specifically, the completeness reaches $93.46\%$ ($34\,393$ matched stars out of $36\,800$ OGLE sources) in the LMC, $98.19\%$ ($4\,728$ matched out of $4\,815$) in the SMC, $94.15\%$ ($3\,073$ matched out of $3\,264$) in Bulge-Up, and $93.61\%$ ($3\,559$ matched out of $3\,802$) in Bulge-Down.
 \begin{table}[t]
\caption{Completeness of the SOS RR~Lyrae catalogue relative to OGLE-IV and percentage of 
the sources without an OGLE counterpart across 4 specific spatial 
regions defined in \citet{Clementini-2023}.}
\label{tab:completeness_ogle}
\centering
\tiny
\setlength{\tabcolsep}{3.5pt} 
\begin{tabular}{l c c c c}
\hline\hline
\noalign{\smallskip}
Region\tablefootmark{a} & $N_{\mathrm{OGLE}}$ & $N_{\mathrm{Gaia}}$ & Completeness\tablefootmark{b} & Unmatched in OGLE\tablefootmark{c} \\
 & & & (\%) & (\%) \\
\noalign{\smallskip}
\hline
\noalign{\smallskip}
LMC        & 36\,800 & 35\,246 & 93.46 &  2.42 \\
SMC        &  4\,815 &  4\,970 & 98.19 &  4.87 \\
Bulge-Up   &  3\,264 &  3\,419 & 94.15 & 10.12 \\
Bulge-Down &  3\,802 &  4\,241 & 93.61 & 16.08 \\
\noalign{\smallskip}
\hline
\end{tabular}
\tablefoot{
Matching performed adopting a maximum cross-match radius of $1.0\arcsec$ against the OGLE-IV Collection of Variable Stars (\url{http://ogle.astrouw.edu.pl/}). 
\tablefoottext{a}{Spatial regions defined according to \citet{Clementini-2023}; the boundaries for the LMC and SMC are given in Sect.~\ref{sky-regions}}.
\tablefoottext{b}{Percentage of OGLE-IV RR~Lyrae stars recovered by the Gaia SOS pipeline ($N_{\mathrm{matched}} / N_{\mathrm{OGLE}}$).}
\tablefoottext{c}{Percentage of Gaia SOS sources without a counterpart in OGLE-IV within $1.0\arcsec$ ($N_{\mathrm{unmatched}} / N_{\mathrm{Gaia}}$).}
}
\end{table}  
Column~5 of Table~\ref{tab:completeness_ogle} lists the percentage of \textit{Gaia} SOS sources that do not cross-match with OGLE-IV within the adopted $1.0\arcsec$ radius. These unmatched sources represent additional candidate RRL stars identified by the SOS pipeline. While the majority of them likely correspond to genuine new detections, a fraction may be affected by pipeline misclassifications or observational artifacts. The fraction of unmatched candidates accounts for $2.42\%$ of the \textit{Gaia} sample in the LMC and $4.87\%$ in the SMC, whereas higher values are observed in the Galactic Bulge fields ($10.12\%$ in Bulge-Up and $16.08\%$ in Bulge-Down), where spatial crowding and variable extinction present major challenges for both ground-based surveys like OGLE and \textit{Gaia}. We computed the classification Purity, defined as the column-normalized fraction of true variable stars relative to the total number of sources assigned to a given class by \textit{Gaia}, using the OGLE-IV catalogue as reference. The resulting confusion matrices and purity percentages across the four target regions are presented in Fig.~\ref{fig:purity_matrix} and show that 
the classification of fundamental-mode 
RRL stars exhibits satisfying performance, achieving Purity values exceeding $99.8\%$ in all regions (e.g., $99.86\%$ in LMC and SMC, reaching $100.00\%$ in Bulge-Up). This high accuracy is driven by the prominent amplitude and characteristic asymmetric light-curve morphology of RRab stars. First-overtone pulsators 
also demonstrate high and consistent Purity levels across all sub-fields, ranging between $95.90\%$ and $97.56\%$. Conversely, the Purity of double-mode RRL stars exhibits a strong spatial dependence. While remaining satisfactory in the Magellanic Clouds ($77.07\%$ in the LMC and $87.48\%$ in the 
SMC), the RRd purity drops significantly in the Galactic Bulge fields, down to $39.29\%$ in Bulge-Up and $14.29\%$ in Bulge-Down. As highlighted by the off-diagonal entries in Fig.~\ref{fig:purity_matrix}, this degradation is mainly due to a significant number of RRab stars, according to OGLE's classification, misclassified 
as RRd pulsators by 
the SOS pipeline (e.g., 391 sources in the LMC, and 16 and 24 sources in the Bulge-Up and Bulge-Down regions, respectively). Furthermore,
given the small intrinsic population of OGLE's RRd stars in the Bulge (11 in Bulge-Up and 4 in Bulge-Down in our matched sample), even a small number of RRab stars potentially misclassified as RRd stars by the SOS pipeline severely degrades the overall Purity of the \textit{Gaia} DR4 RRd selection. 
However, while 
the severe crowding and reddening in the Bulge fields can inflate the light curve residuals beyond the 0.038~mag threshold adopted by the SOS pipeline to identify double-mode pulsators, it is unlikely to falsely trigger the detection of two periodicities with the characteristic period ratio of RRd stars (see Table~\ref{tab:rrd_criteria} in Sect.~\ref{sec:aRRd}).

\section{Conclusions and future developments}
\label{sec:conclusions}
In this paper, we have presented the processing, characterization, and validation of the all-sky RR~Lyrae (RRL) star catalogue published in the \textit{Gaia} DR4 \texttt{vari\_rrlyrae} table, carried out using the Specific Object Study for Cepheids and RR~Lyrae (SOS Cep\&RRL) pipeline. Based on 66~months of observations, \textit{Gaia} DR4 nearly doubles the time baseline of \textit{Gaia} DR3 (34~months), increasing the average number of clean epochs per source to 74 in the $G$~band and 31 in radial velocity ($RV$). This extended coverage significantly improves the phase sampling, parameter accuracy, and overall purity of the RRL sample.

The SOS Cep\&RRL pipeline was substantially refactored and upgraded for DR4 through the addition of new parameters and functionalities, including the detection of anomalous double-mode pulsators (aRRd)  and candidate Blazhko RRL stars. Alongside multiband $G$, $G_{\rm BP}$, and $G_{\rm RP}$ photometry and epoch $RV$s from the Radial Velocity Spectrometer (RVS), the pipeline incorporated $G_{\rm RVS}$ photometric time series for the first time. Downstream of the SOS processing, a dedicated automated machine-learning validation procedure (MACCHININOS), complemented by targeted visual inspection, was implemented to confirm genuine RRL pulsators and verify their pulsation-mode classifications.

The resulting clean and validated \textit{Gaia} DR4 SOS-based RRL catalogue comprises 246\,377 sources (18\,090 of which are new RRL stars discovered by \textit{Gaia}), including 168\,048 RRab, 69\,805 RRc, 7355 RRd, 419 aRR59, and 750 aRR68 variables, as well as 36\,031 RRL stars exhibiting light-curve modulation attributable to the Blazhko effect. Alongside pulsation parameters, the catalogue provides photometric interstellar extinction estimates for 140\,261 stars and photometric metallicities derived from new Fourier-based calibrations for 190\,192 targets. The sample spans the Milky Way (MW) field, 99 Galactic globular clusters, the Large and Small Magellanic Clouds, and 21 classical and ultra-faint MW dwarf satellites.

Overall, the clean \textit{Gaia} DR4 SOS-based RRL catalogue delivers a remarkably homogeneous, high-purity all-sky sample with enhanced astrophysical characterization compared to DR3. Its scientific potential is already demonstrated by its use as a foundational dataset for tracing the structure of the MW in the accompanying \textit{Gaia} DR4 performance verification paper \citep{DR4-DPACP-277}. Looking ahead to \textit{Gaia} DR5, the longer observational baseline and the full deployment of new modules —such as the RRL binarity analysis— will further expand the scientific reach and return of the \textit{Gaia} RRL sample. 

\begin{acknowledgements}
This work presents results from the European Space Agency (ESA) space mission {\it Gaia}. {\it Gaia} data are being processed by the {\it Gaia} Data Processing and Analysis Consortium (DPAC). Funding for the DPAC is provided by national institutions, in particular the institutions participating in the {\it Gaia} Multilateral Agreement (MLA). In particular, the Italian participation in DPAC has been supported by Istituto Nazionale di
Astrofisica (INAF) and the Agenzia Spaziale Italiana (ASI) through grants I/037/08/0,  I/058/10/0,  2014-025-R.0, 2014-025-R.1.2015, 2018-24-HH.0 and 2025-10-HH.0 (PI M.G. Lattanzi), and grant 2025-10-HH.0 (PI M.G. Lattanzi to June 2026; PI R. Drimmel from June 2026 on) to INAF. The {\it Gaia} mission website is \url{https://www.cosmos.esa.int/gaia}. The {\it Gaia} archive website is \url{https://archives.esac.esa.int/gaia}. The detailed list of acknowledgements for the {\it Gaia} mission and data processing can be found in \citet{DR4-DPACP-297} and at \url{https://gea.esac.esa.int/archive/documentation/GDR4/Miscellaneous/sec_acknowl}. Instructions for how to acknowledge the use of {\it Gaia} data are given at \url{https://www.cosmos.esa.int/web/gaia-users/credits}.
We thank O. Creevey for assistance in comparing the RR Lyrae metallicities from the SOS Cep\&RRL pipeline with those from APSIS, and M. Cruz Reyes for pointing out the presence of RR Lyrae stars in the DR4 NSS tables. In this study we have largely made use of TOPCAT,  Taylor, M. B. (2005), ``TOPCAT \& STIL: Starlink Table/VOTable Processing Software", in Astronomical Data Analysis Software and Systems XIV, eds. P. Shopbell et al., ASP Conf. Ser. 347, p. 29.
\end{acknowledgements}
%
 \bibliographystyle{aa} 
  \bibliography{p-v2}

@ARTICLE{2021MNRAS.500.5009M,
       author = {{Marconi}, M. and {Molinaro}, R. and {Ripepi}, V. and {Leccia}, S. and {Musella}, I. and {De Somma}, G. and {Gatto}, M. and {Moretti}, M.~I.},
        title = "{A theoretical scenario for Galactic RR Lyrae in the Gaia data base: constraints on the parallax offset}",
      journal = {\mnras},
         year = 2021,
        month = jan,
       volume = {500},
       number = {4},
        pages = {5009-5023},
          doi = {10.1093/mnras/staa3558},
archivePrefix = {arXiv},
       eprint = {2011.06675},
 primaryClass = {astro-ph.SR},
       adsurl = {https://scixplorer.org/abs/2021MNRAS.500.5009M}
}

@ARTICLE{1997A&AS..121..327B,
       author = {{Bono}, G. and {Caputo}, F. and {Castellani}, V. and {Marconi}, M.},
        title = "{Nonlinear investigation of the pulsational properties of RR Lyrae variables}",
      journal = {\aaps},
         year = 1997,
        month = feb,
       volume = {121},
        pages = {327-342},
          doi = {10.1051/aas:1997289},
archivePrefix = {arXiv},
       eprint = {astro-ph/9606030},
 primaryClass = {astro-ph},
       adsurl = {https://scixplorer.org/abs/1997A&AS..121..327B}
}

@ARTICLE{2014MNRAS.444.1862S,
       author = {{Sollima}, A. and {Cassisi}, S. and {Fiorentino}, G. and {Gratton}, R.~G.},
        title = "{A stellar population synthesis approach to the Oosterhoff dichotomy}",
      journal = {\mnras},
         year = 2014,
        month = oct,
       volume = {444},
       number = {2},
        pages = {1862-1872},
          doi = {10.1093/mnras/stu1564},
archivePrefix = {arXiv},
       eprint = {1407.8434},
 primaryClass = {astro-ph.SR},
       adsurl = {https://scixplorer.org/abs/2014MNRAS.444.1862S}
}

@ARTICLE{2001AJ....122..207B,
       author = {{Bragaglia}, A. and {Gratton}, R.~G. and {Carretta}, E. and {Clementini}, G. and {Di Fabrizio}, L. and {Marconi}, M.},
        title = "{Metallicities for Double-Mode RR Lyrae Stars in the Large Magellanic Cloud}",
      journal = {\aj},
         year = 2001,
        month = jul,
       volume = {122},
       number = {1},
        pages = {207-219},
          doi = {10.1086/321116},
archivePrefix = {arXiv},
       eprint = {astro-ph/0103515},
 primaryClass = {astro-ph},
       adsurl = {https://scixplorer.org/abs/2001AJ....122..207B}
}

@ARTICLE{1995CAS....27.....S,
       author = {{Smith}, H.~A.},
        title = "{RR Lyrae stars.}",
      journal = {Cambridge Astrophysics Series},
         year = 1995,
        month = jan,
       volume = {27},
       adsurl = {https://scixplorer.org/abs/1995CAS....27.....S}
}

@INPROCEEDINGS{2017EPJWC.16004008M,
       author = {{Moln{\'a}r}, L{\'a}szl{\'o} and {Plachy}, Emese and {Klagyivik}, P{\'e}ter and {Juh{\'a}sz}, {\'A}ron L. and {Szab{\'o}}, R{\'o}bert and {D'Alessandro}, Zachary and {Kratz}, Benjamin and {Ortega}, Justin and {Kanbur}, Shashi},
        title = "{The additional-mode garden of RR Lyrae stars}",
    booktitle = {European Physical Journal Web of Conferences},
         year = 2017,
       series = {European Physical Journal Web of Conferences},
       volume = {160},
        month = oct,
    publisher = {EDP},
          eid = {04008},
        pages = {04008},
          doi = {10.1051/epjconf/201716004008},
archivePrefix = {arXiv},
       eprint = {1703.02420},
 primaryClass = {astro-ph.SR},
       adsurl = {https://scixplorer.org/abs/2017EPJWC.16004008M}
}

@ARTICLE{1976Ap&SS..39..447L,
       author = {{Lomb}, N.~R.},
        title = "{Least-Squares Frequency Analysis of Unequally Spaced Data}",
      journal = {\apss},
         year = 1976,
        month = feb,
       volume = {39},
       number = {2},
        pages = {447-462},
          doi = {10.1007/BF00648343},
       adsurl = {https://scixplorer.org/abs/1976Ap&SS..39..447L}
}

@ARTICLE{1981ApJ...248..291S,
       author = {{Simon}, N.~R. and {Lee}, A.~S.},
        title = "{The structural properties of cepheid light curves.}",
      journal = {\apj},
         year = 1981,
        month = aug,
       volume = {248},
        pages = {291-297},
          doi = {10.1086/159153},
       adsurl = {https://scixplorer.org/abs/1981ApJ...248..291S}
}

@ARTICLE{2009A&A...508..695C,
       author = {{Carretta}, E. and {Bragaglia}, A. and {Gratton}, R. and {D'Orazi}, V. and {Lucatello}, S.},
        title = "{Intrinsic iron spread and a new metallicity scale for globular clusters}",
      journal = {\aap},
         year = 2009,
        month = dec,
       volume = {508},
       number = {2},
        pages = {695-706},
          doi = {10.1051/0004-6361/200913003},
archivePrefix = {arXiv},
       eprint = {0910.0675},
 primaryClass = {astro-ph.GA},
       adsurl = {https://ui.adsabs.harvard.edu/abs/2009A&A...508..695C}
}

@ARTICLE{2023A&A...674A..32B,
       author = {{Babusiaux}, C. and {Fabricius}, C. and {Khanna}, S. and {Muraveva}, T. and {Reyl{\'e}}, C. and {Spoto}, F. and {Vallenari}, A. and {Luri}, X. and {Arenou}, F. and {{\'A}lvarez}, M.~A. and {Anders}, F. and {Antoja}, T. and {Balbinot}, E. and {Barache}, C. and {Bauchet}, N. and {Bossini}, D. and {Busonero}, D. and {Cantat-Gaudin}, T. and {Carrasco}, J.~M. and {Dafonte}, C. and {Diakit{\'e}}, S. and {Figueras}, F. and {Garcia-Gutierrez}, A. and {Garofalo}, A. and {Helmi}, A. and {Jim{\'e}nez-Arranz}, {\'O}. and {Jordi}, C. and {Kervella}, P. and {Kostrzewa-Rutkowska}, Z. and {Leclerc}, N. and {Licata}, E. and {Manteiga}, M. and {Masip}, A. and {Mongui{\'o}}, M. and {Ramos}, P. and {Robichon}, N. and {Robin}, A.~C. and {Romero-G{\'o}mez}, M. and {S{\'a}ez}, A. and {Santove{\~n}a}, R. and {Spina}, L. and {Torralba Elipe}, G. and {Weiler}, M.},
        title = "{Gaia Data Release 3. Catalogue validation}",
      journal = {\aap},
         year = 2023,
        month = jun,
       volume = {674},
          eid = {A32},
        pages = {A32},
          doi = {10.1051/0004-6361/202243790},
archivePrefix = {arXiv},
       eprint = {2206.05989},
 primaryClass = {astro-ph.SR},
       adsurl = {https://ui.adsabs.harvard.edu/abs/2023A&A...674A..32B}
}

@ARTICLE{2013ApJ...763...32D,
       author = {{Drake}, A.~J. and {Catelan}, M. and {Djorgovski}, S.~G. and {Torrealba}, G. and {Graham}, M.~J. and {Belokurov}, V. and {Koposov}, S.~E. and {Mahabal}, A. and {Prieto}, J.~L. and {Donalek}, C. and {Williams}, R. and {Larson}, S. and {Christensen}, E. and {Beshore}, E.},
        title = "{Probing the Outer Galactic Halo with RR Lyrae from the Catalina Surveys}",
      journal = {\apj},
         year = 2013,
        month = jan,
       volume = {763},
       number = {1},
          eid = {32},
        pages = {32},
          doi = {10.1088/0004-637X/763/1/32},
archivePrefix = {arXiv},
       eprint = {1211.2866},
 primaryClass = {astro-ph.GA},
       adsurl = {https://ui.adsabs.harvard.edu/abs/2013ApJ...763...32D}
}

@ARTICLE{2008ATel.1734....1D,
       author = {{Drake}, A.~J. and {Mahabal}, A. and {Djorgovski}, S.~G. and {Williams}, R. and {Graham}, M.~J. and {Beshore}, E.~C. and {Larson}, S.~M. and {Hill}, R. and {Catelan}, M. and {Christensen}, E.},
        title = "{Twelve CRTS Optical Transients}",
      journal = {The Astronomer's Telegram},
         year = 2008,
        month = sep,
       volume = {1734},
        pages = {1},
       adsurl = {https://ui.adsabs.harvard.edu/abs/2008ATel.1734....1D}
}

@ARTICLE{2018AJ....156..241H,
       author = {{Heinze}, A.~N. and {Tonry}, J.~L. and {Denneau}, L. and {Flewelling}, H. and {Stalder}, B. and {Rest}, A. and {Smith}, K.~W. and {Smartt}, S.~J. and {Weiland}, H.},
        title = "{A First Catalog of Variable Stars Measured by the Asteroid Terrestrial-impact Last Alert System (ATLAS)}",
      journal = {\aj},
         year = 2018,
        month = nov,
       volume = {156},
       number = {5},
          eid = {241},
        pages = {241},
          doi = {10.3847/1538-3881/aae47f},
archivePrefix = {arXiv},
       eprint = {1804.02132},
 primaryClass = {astro-ph.SR},
       adsurl = {https://ui.adsabs.harvard.edu/abs/2018AJ....156..241H}
}

@article{DR4-DPACP-245,
	author = {{Heiter}, U. },
	title = "{Gaia Data Release 4: Scientific validation of the astrophysical parameters}",
	year = 2026,
	journal = {in prep.}
}

@article{DR4-DPACP-237,
	author = {{Creevey}, O. and others},
	title = "{Gaia Data Release 4: The astrophysical parameters}",
	year = 2026,
	journal = {in prep.}
}

@ARTICLE{DR3-DPACP-158,
	author = {{Delchambre}, L. and {Bailer-Jones}, C.~A.~L. and {Bellas-Velidis}, I. and {Drimmel}, R. and {Garabato}, D. and {Carballo}, R. and {et al.}},
	title = "{Gaia Data Release 3. Apsis. III. Non-stellar content and source classification}",
	journal = {\aap},
	year = 2023,
	month = jun,
	volume = {674},
	eid = {A31},
	pages = {A31},
	doi = {10.1051/0004-6361/202243423},
	archivePrefix = {arXiv},
	eprint = {2206.06710},
	primaryClass = {astro-ph.GA},
	adsurl = {https://ui.adsabs.harvard.edu/abs/2023A&A...674A..31D}
}

@ARTICLE{DR3-DPACP-160,
	author = {{Fouesneau}, M. and {Fr{\'e}mat}, Y. and {Andrae}, R. and {Korn}, A.~J. and {Soubiran}, C. and {et al.}},
	title = "{Gaia Data Release 3. Apsis. II. Stellar parameters}",
	journal = {\aap},
	year = 2023,
	month = jun,
	volume = {674},
	eid = {A28},
	pages = {A28},
	doi = {10.1051/0004-6361/202243919},
	archivePrefix = {arXiv},
	eprint = {2206.05992},
	primaryClass = {astro-ph.SR},
	adsurl = {https://ui.adsabs.harvard.edu/abs/2023A&A...674A..28F}
}

@ARTICLE{DR3-DPACP-157,
	author = {{Creevey}, O.~L. and {Sordo}, R. and {Pailler}, F. and {Fr{\'e}mat}, Y. and {Heiter}, U. and {et al.}},
	title = "{Gaia Data Release 3. Astrophysical parameters inference system (Apsis). I. Methods and content overview}",
	journal = {\aap},
	year = 2023,
	month = jun,
	volume = {674},
	eid = {A26},
	pages = {A26},
	doi = {10.1051/0004-6361/202243688},
	archivePrefix = {arXiv},
	eprint = {2206.05864},
	primaryClass = {astro-ph.GA},
	adsurl = {https://ui.adsabs.harvard.edu/abs/2023A&A...674A..26C}
}

@article{DR2-DPACP-43,
	Adsurl = {https://ui.adsabs.harvard.edu/abs/2018A&A...616A...8A},
	Archiveprefix = {arXiv},
	Author = {{Andrae}, Ren{\'e} and {Fouesneau}, Morgan and {Creevey}, Orlagh and {Ordenovic}, Christophe and {Mary}, Nicolas and {Burlacu}, Alexandru and {Chaoul}, Laurence and {Jean-Antoine-Piccolo}, Anne and {Kordopatis}, Georges and {Korn}, Andreas and {Lebreton}, Yveline and {Panem}, Chantal and {Pichon}, Bernard and {Th{\'e}venin}, Fr{\'e}d{\'e}ric and {Walmsley}, Gavin and {Bailer-Jones}, Coryn A.~L.},
	Doi = {10.1051/0004-6361/201732516},
	Eid = {A8},
	Eprint = {1804.09374},
	Journal = {\aap},
	Month = aug,
	Pages = {A8},
	Primaryclass = {astro-ph.SR},
	Title = {{Gaia Data Release 2. First stellar parameters from Apsis}},
	Volume = {616},
	Year = 2018}

@article{Apsis2013,
	Author = {{Bailer-Jones}, C.A.L. and {Andrae}, R. and {Arcay}, B. and {Astraatmadja}, T. and {Bellas-Velidis}, I. and {Berihuete, A.} and {Bijaoui, A.} and {Carri\'{o}n, C.} and {Dafonte, C.} and {Damerdji, Y.} and {Dapergolas, A.} and {de Laverny, P.} and {Delchambre, L.} and {Drazinos, P.} and {Drimmel, R.} and {Fr\`{e}mat, Y.} and {Fustes, D.} and {Garc\`{i}a-Torres, M.} and {Gu\`{e}d\`{e}, C.} and {Heiter, U.} and {Janotto, A.-M.} and {Karampelas, A.} and {Kim, D.-W.} and {Knude, J.} and {Kolka, I.} and {Kontizas, E.} and {Kontizas, M.} and {Korn, A. J.} and {Lanzafame, A. C.} and {Lebreton, Y.} and {Lindstr\"{o}m, H.} and {Liu, C.} and {Livanou, E.} and {Lobel, A.} and {Manteiga, M.} and {Martayan, C.} and {Ordenovic, Ch.} and {Pichon, B.} and {Recio-Blanco, A.} and {Rocca-Volmerange, B.} and {Sarro, L. M.} and {Smith, K.} and {Sordo, R.} and {Soubiran, C.} and {Surdej, J.} and {Th\`{e}venin, F.} and {Tsalmantza, P.} and {Vallenari, A.} and {Zorec, J.}},
	Doi = {10.1051/0004-6361/201322344},
	Journal = {A\&A},
	Pages = {A74},
	Title = {{The Gaia astrophysical parameters inference system (Apsis)}},
	Url = {http://dx.doi.org/10.1051/0004-6361/201322344},
	Volume = 559,
	Year = 2013}

@INPROCEEDINGS{1973ASSL...36...31D,
       author = {{Detre}, L. and {Szeidl}, B.},
        title = "{On the Nature of the 41-DAY Cycle of RR Lyrae}",
    booktitle = {IAU Colloquium 21: Variable Stars in Globular Clusters and in Related Systems},
         year = 1973,
       editor = {{Fernie}, J.~D.},
       series = {Astrophysics and Space Science Library},
       volume = {36},
        month = jan,
        pages = {31},
          doi = {10.1007/978-94-010-2590-4_6},
       adsurl = {https://ui.adsabs.harvard.edu/abs/1973ASSL...36...31D}
}

@ARTICLE{2006A&A...459..577K,
       author = {{Kolenberg}, K. and {Smith}, H.~A. and {Gazeas}, K.~D. and {Elmasl{\i}}, A. and {Breger}, M. and {Guggenberger}, E. and {van Cauteren}, P. and {Lampens}, P. and {Reegen}, P. and {Niarchos}, P.~G. and {Albayrak}, B. and {Selam}, S.~O. and {{\"O}zavc{\i}}, I. and {Aksu}, O.},
        title = "{The Blazhko effect of RR Lyrae in 2003-2004}",
      journal = {\aap},
         year = 2006,
        month = nov,
       volume = {459},
       number = {2},
        pages = {577-588},
          doi = {10.1051/0004-6361:20054415},
       adsurl = {https://ui.adsabs.harvard.edu/abs/2006A&A...459..577K}
}

@article{DR4-DPACP-216,
	author = {{Arenou}, F.},
	title = "{Gaia Data Release 4: Astrometric binaries}",
	year = 2026,
	journal = {in prep.}
}

@ARTICLE{2026A&A...711A.102S,
       author = {{Salinas}, R. and {Kalari}, V. and {Hajdu}, G. and {Prudil}, Z. and {S{\'a}ez-Carvajal}, C. and {Narloch}, W. and {Catelan}, M. and {Howell}, S.~B. and {B{\k{a}}kowska}, K. and {Chini}, R. and {Ga{\l}an}, C. and {G{\'o}rski}, M. and {Kaluszynski}, M. and {Karczmarek}, P. and {Kicia}, M. and {Kiviaho}, W. and {Kotysz}, K. and {Marcadon}, F. and {Mo{\'z}dzierski}, D. and {Netzel}, H. and {Pietrzy{\'n}ski}, G. and {Pych}, W. and {Radziwonowicz}, M. and {Romaniuk}, P. and {Smolec}, R. and {Wielg{\'o}rski}, P. and {Zgirski}, B. and {{\.Z}uk}, P.},
        title = "{Finding the elusive RR Lyrae companions via speckle imaging}",
      journal = {\aap},
         year = 2026,
        month = jul,
       volume = {711},
          eid = {A102},
        pages = {A102},
          doi = {10.1051/0004-6361/202659481},
archivePrefix = {arXiv},
       eprint = {2603.28684},
 primaryClass = {astro-ph.SR},
       adsurl = {https://ui.adsabs.harvard.edu/abs/2026A&A...711A.102S}
}

@ARTICLE{2016A&A...589A..94L,
       author = {{Li{\v{s}}ka}, J. and {Skarka}, M. and {Mikul{\'a}{\v{s}}ek}, Z. and {Zejda}, M. and {Chrastina}, M.},
        title = "{New analysis of the light time effect in TU Ursae Majoris}",
      journal = {\aap},
         year = 2016,
        month = may,
       volume = {589},
          eid = {A94},
        pages = {A94},
          doi = {10.1051/0004-6361/201525870},
archivePrefix = {arXiv},
       eprint = {1502.03331},
 primaryClass = {astro-ph.SR},
       adsurl = {https://ui.adsabs.harvard.edu/abs/2016A&A...589A..94L}
}

@ARTICLE{1999AJ....118.2442W,
       author = {{Wade}, Richard A. and {Donley}, J. and {Fried}, Robert and {White}, Raymond E. and {Saha}, A.},
        title = "{A Timing Model for the RR Lyrae Variable Star TU Ursae Majoris, a Probable Member of a Binary System}",
      journal = {\aj},
         year = 1999,
        month = nov,
       volume = {118},
       number = {5},
        pages = {2442-2450},
          doi = {10.1086/301109},
       adsurl = {https://ui.adsabs.harvard.edu/abs/1999AJ....118.2442W}
}

@ARTICLE{2012Natur.484...75P,
       author = {{Pietrzy{\'n}ski}, G. and {Thompson}, I.~B. and {Gieren}, W. and {Graczyk}, D. and {St{\k{e}}pie{\'n}}, K. and {Bono}, G. and {Moroni}, P.~G. Prada and {Pilecki}, B. and {Udalski}, A. and {Soszy{\'n}ski}, I. and {Preston}, G.~W. and {Nardetto}, N. and {McWilliam}, A. and {Roederer}, I.~U. and {G{\'o}rski}, M. and {Konorski}, P. and {Storm}, J.},
        title = "{RR-Lyrae-type pulsations from a 0.26-solar-mass star in a binary system}",
      journal = {\nat},
         year = 2012,
        month = apr,
       volume = {484},
       number = {7392},
        pages = {75-77},
          doi = {10.1038/nature10966},
archivePrefix = {arXiv},
       eprint = {1204.1872},
 primaryClass = {astro-ph.SR},
       adsurl = {https://ui.adsabs.harvard.edu/abs/2012Natur.484...75P}
}

@ARTICLE{Gallenne_2018ApJ...867..121G,
       author = {{Gallenne}, A. and {Kervella}, P. and {Evans}, N.~R. and {Proffitt}, C.~R. and {Monnier}, J.~D. and {M{\'e}rand}, A. and {Nelan}, E. and {Winston}, E. and {Pietrzy{\'n}ski}, G. and {Schaefer}, G. and {Gieren}, W. and {Anderson}, R.~I. and {Borgniet}, S. and {Kraus}, S. and {Roettenbacher}, R.~M. and {Baron}, F. and {Pilecki}, B. and {Taormina}, M. and {Graczyk}, D. and {Mowlavi}, N. and {Eyer}, L.},
        title = "{A Geometrical 1\% Distance to the Short-period Binary Cepheid V1334 Cygni}",
      journal = {\apj},
         year = 2018,
        month = nov,
       volume = {867},
       number = {2},
          eid = {121},
        pages = {121},
          doi = {10.3847/1538-4357/aae373},
archivePrefix = {arXiv},
       eprint = {1809.07486},
 primaryClass = {astro-ph.SR},
       adsurl = {https://ui.adsabs.harvard.edu/abs/2018ApJ...867..121G}
}

@ARTICLE{2016A&A...592A.144S,
       author = {{Skarka}, M. and {Li{\v{s}}ka}, J. and {Auer}, R.~F. and {Prudil}, Z. and {Jur{\'a}{\v{n}}ov{\'a}}, A. and {S{\'o}dor}, {\'A}.},
        title = "{The SERMON project: 48 new field Blazhko stars and an investigation of modulation-period distribution}",
      journal = {\aap},
         year = 2016,
        month = aug,
       volume = {592},
          eid = {A144},
        pages = {A144},
          doi = {10.1051/0004-6361/201628855},
archivePrefix = {arXiv},
       eprint = {1606.09114},
 primaryClass = {astro-ph.SR},
       adsurl = {https://ui.adsabs.harvard.edu/abs/2016A&A...592A.144S}
}

@article{DR4-DPACP-244,
	author = {{Gavras}, P. and {Rimoldini}, L. and {Chornay}, N. and {Holl}, B. and {Nienartowicz}, K. and {Jevardat de Fombelle}, G. and {Audard}, M. and {Chaudet}, C. and {Garc{\'i}a-Lario}, P. and {Mowlavi}, N. and {Huijse}, P. and {Lecoeur-Ta{\"i}ibi}, I. and {Evans}, D.~W. and {Eyer}, L.},
	title = "{Gaia Data Release 4: General variability detection}",
	year = 2026,
	  journal = {\aap},
    volume = {submitted}
}

@UNPUBLISHED{LL:GC-003,
	author = {G.~Clementini and A.~Garofalo and V.~Ripepi and others},
	title={{S}{O}{S} -- {C}epheids and {R}{R} {L}yrae stars. {A}strophysical parameters of template spectra to measure {R}{V}{S} radial velocities of {R}{R} {L}yrae stars},
	institution={Osservatorio di Astrofisica e Scienza dello Spazio di Bologna (INAF), Italy},
	year={2023b},
	month={September},
	url={https://dms.cosmos.esa.int/COSMOS/doc_fetch.php?id=1653338},
	note={GAIA-C6-TN-OAS-GC-003},
	type={Technical Note}
}

@UNPUBLISHED{LL:VR-002,
	author = {V.~Ripepi and G.~Clementini and P.~Sartoretti and others},
	title={{S}{O}{S} -- {C}epheids and {R}{R} {L}yrae stars. {S}tellar parameters for template {R}{V}{S} radial velocities of {G}aia {D}{R}3 {C}epheids.},
	institution={Osservatorio Astronomico di Capodimonte, Naples},
	year={2023b},
	month={October},
	url={https://dms.cosmos.esa.int/COSMOS/doc_fetch.php?id=1655591},
	note={GAIA-C6-TN-OACN-VR-002},
	type={Technical Note}
}

@article{DR4-DPACP-264,
	author = {{Holl}, B. and {Palaversa}, L. and {Ceraj}, L. },
	title = "{Gaia Data Release 4:  The second Gaia catalogue of eclipsing binary candidates - identification and geometric modelling}",
	year = 2026,
	  journal = {\aap},
    volume = {in prep}
}

@ARTICLE{DR3-DPACP-162,
	author = {{Eyer}, L. and {Audard}, M. and {Holl}, B. and {Rimoldini}, L. and {Carnerero}, M.~I. and {et al.}},
	title = "{Gaia Data Release 3. Summary of the variability processing and analysis}",
	journal = {\aap},
	year = 2023,
	month = jun,
	volume = {674},
	eid = {A13},
	pages = {A13},
	doi = {10.1051/0004-6361/202244242},
	archivePrefix = {arXiv},
	eprint = {2206.06416},
	primaryClass = {astro-ph.SR},
	adsurl = {https://ui.adsabs.harvard.edu/abs/2023A&A...674A..13E}
}

@ARTICLE{2019MNRAS.487.5584N,
       author = {{Netzel}, H. and {Smolec}, R.},
        title = "{The census of non-radial pulsation in first-overtone RR Lyrae stars of the OGLE Galactic bulge collection}",
      journal = {\mnras},
         year = 2019,
        month = aug,
       volume = {487},
       number = {4},
        pages = {5584-5592},
          doi = {10.1093/mnras/stz1626},
archivePrefix = {arXiv},
       eprint = {1908.07251},
 primaryClass = {astro-ph.SR},
       adsurl = {https://ui.adsabs.harvard.edu/abs/2019MNRAS.487.5584N}
}

@ARTICLE{2015MNRAS.451L..25N,
       author = {{Netzel}, H. and {Smolec}, R. and {Dziembowski}, W.},
        title = "{Discovery of a new group of double-periodic RR Lyrae stars in the OGLE-IV photometry.}",
      journal = {\mnras},
         year = 2015,
        month = jul,
       volume = {451},
        pages = {L25-L29},
          doi = {10.1093/mnrasl/slv062},
archivePrefix = {arXiv},
       eprint = {1504.05765},
 primaryClass = {astro-ph.SR},
       adsurl = {https://ui.adsabs.harvard.edu/abs/2015MNRAS.451L..25N}
}

@ARTICLE{2022ApJS..258....8M,
       author = {{Moln{\'a}r}, L. and {B{\'o}di}, A. and {P{\'a}l}, A. and {Bhardwaj}, A. and {Hambsch}, F.-J. and {Benk{\H{o}}}, J.~M. and {Derekas}, A. and {Ebadi}, M. and {Joyce}, M. and {Hasanzadeh}, A. and {Kolenberg}, K. and {Lund}, M.~B. and {Nemec}, J.~M. and {Netzel}, H. and {Ngeow}, C.-C. and {Pepper}, J. and {Plachy}, E. and {Prudil}, Z. and {Siverd}, R.~J. and {Skarka}, M. and {Smolec}, R. and {S{\'o}dor}, {\'A}. and {Sylla}, S. and {Szab{\'o}}, P. and {Szab{\'o}}, R. and {Kjeldsen}, H. and {Christensen-Dalsgaard}, J. and {Ricker}, G.~R.},
        title = "{First Results on RR Lyrae Stars with the TESS Space Telescope: Untangling the Connections between Mode Content, Colors, and Distances}",
      journal = {\apjs},
         year = 2022,
        month = jan,
       volume = {258},
       number = {1},
          eid = {8},
        pages = {8},
          doi = {10.3847/1538-4365/ac2ee2},
archivePrefix = {arXiv},
       eprint = {2109.07329},
 primaryClass = {astro-ph.SR},
       adsurl = {https://ui.adsabs.harvard.edu/abs/2022ApJS..258....8M}
}

@ARTICLE{2020MNRAS.494.1237S,
       author = {{Skarka}, M. and {Prudil}, Z. and {Jurcsik}, J.},
        title = "{Blazhko effect in the Galactic bulge fundamental mode RR Lyrae stars - II. Modulation shapes, amplitudes, and periods}",
      journal = {\mnras},
         year = 2020,
        month = may,
       volume = {494},
       number = {1},
        pages = {1237-1249},
          doi = {10.1093/mnras/staa673},
archivePrefix = {arXiv},
       eprint = {2001.00754},
 primaryClass = {astro-ph.SR},
       adsurl = {https://ui.adsabs.harvard.edu/abs/2020MNRAS.494.1237S}
}

@ARTICLE{2013A&A...549A.101S,
       author = {{Skarka}, M.},
        title = "{Known Galactic field Blazhko stars}",
      journal = {\aap},
         year = 2013,
        month = jan,
       volume = {549},
          eid = {A101},
        pages = {A101},
          doi = {10.1051/0004-6361/201220398},
archivePrefix = {arXiv},
       eprint = {1210.7120},
 primaryClass = {astro-ph.SR},
       adsurl = {https://ui.adsabs.harvard.edu/abs/2013A&A...549A.101S}
}

@ARTICLE{2017MNRAS.466.2602P,
       author = {{Prudil}, Z. and {Skarka}, M.},
        title = "{Blazhko effect in the Galactic bulge fundamental mode RR Lyrae stars - I. Incidence rate and differences between modulated and non-modulated stars}",
      journal = {\mnras},
         year = 2017,
        month = apr,
       volume = {466},
       number = {3},
        pages = {2602-2613},
          doi = {10.1093/mnras/stw3231},
archivePrefix = {arXiv},
       eprint = {1701.00782},
 primaryClass = {astro-ph.SR},
       adsurl = {https://ui.adsabs.harvard.edu/abs/2017MNRAS.466.2602P}
}

@ARTICLE{2019PASP..131a8002B,
       author = {{Bellm}, Eric C. and {Kulkarni}, Shrinivas R. and {Graham}, Matthew J. and {Dekany}, Richard and {Smith}, Roger M. and {Riddle}, Reed and {Masci}, Frank J. and {Helou}, George and {Prince}, Thomas A. and {Adams}, Scott M. and {Barbarino}, C. and {Barlow}, Tom and {Bauer}, James and {Beck}, Ron and {Belicki}, Justin and {Biswas}, Rahul and {Blagorodnova}, Nadejda and {Bodewits}, Dennis and {Bolin}, Bryce and {Brinnel}, Valery and {Brooke}, Tim and {Bue}, Brian and {Bulla}, Mattia and {Burruss}, Rick and {Cenko}, S. Bradley and {Chang}, Chan-Kao and {Connolly}, Andrew and {Coughlin}, Michael and {Cromer}, John and {Cunningham}, Virginia and {De}, Kishalay and {Delacroix}, Alex and {Desai}, Vandana and {Duev}, Dmitry A. and {Eadie}, Gwendolyn and {Farnham}, Tony L. and {Feeney}, Michael and {Feindt}, Ulrich and {Flynn}, David and {Franckowiak}, Anna and {Frederick}, S. and {Fremling}, C. and {Gal-Yam}, Avishay and {Gezari}, Suvi and {Giomi}, Matteo and {Goldstein}, Daniel A. and {Golkhou}, V. Zach and {Goobar}, Ariel and {Groom}, Steven and {Hacopians}, Eugean and {Hale}, David and {Henning}, John and {Ho}, Anna Y.~Q. and {Hover}, David and {Howell}, Justin and {Hung}, Tiara and {Huppenkothen}, Daniela and {Imel}, David and {Ip}, Wing-Huen and {Ivezi{\'c}}, {\v{Z}}eljko and {Jackson}, Edward and {Jones}, Lynne and {Juric}, Mario and {Kasliwal}, Mansi M. and {Kaspi}, S. and {Kaye}, Stephen and {Kelley}, Michael S.~P. and {Kowalski}, Marek and {Kramer}, Emily and {Kupfer}, Thomas and {Landry}, Walter and {Laher}, Russ R. and {Lee}, Chien-De and {Lin}, Hsing Wen and {Lin}, Zhong-Yi and {Lunnan}, Ragnhild and {Giomi}, Matteo and {Mahabal}, Ashish and {Mao}, Peter and {Miller}, Adam A. and {Monkewitz}, Serge and {Murphy}, Patrick and {Ngeow}, Chow-Choong and {Nordin}, Jakob and {Nugent}, Peter and {Ofek}, Eran and {Patterson}, Maria T. and {Penprase}, Bryan and {Porter}, Michael and {Rauch}, Ludwig and {Rebbapragada}, Umaa and {Reiley}, Dan and {Rigault}, Mickael and {Rodriguez}, Hector and {van Roestel}, Jan and {Rusholme}, Ben and {van Santen}, Jakob and {Schulze}, S. and {Shupe}, David L. and {Singer}, Leo P. and {Soumagnac}, Maayane T. and {Stein}, Robert and {Surace}, Jason and {Sollerman}, Jesper and {Szkody}, Paula and {Taddia}, F. and {Terek}, Scott and {Van Sistine}, Angela and {van Velzen}, Sjoert and {Vestrand}, W. Thomas and {Walters}, Richard and {Ward}, Charlotte and {Ye}, Quan-Zhi and {Yu}, Po-Chieh and {Yan}, Lin and {Zolkower}, Jeffry},
        title = "{The Zwicky Transient Facility: System Overview, Performance, and First Results}",
      journal = {\pasp},
         year = 2019,
        month = jan,
       volume = {131},
       number = {995},
        pages = {018002},
          doi = {10.1088/1538-3873/aaecbe},
archivePrefix = {arXiv},
       eprint = {1902.01932},
 primaryClass = {astro-ph.IM},
       adsurl = {https://ui.adsabs.harvard.edu/abs/2019PASP..131a8002B}
}

@ARTICLE{2010AcA....60..165S,
       author = {{Soszy{\'n}ski}, I. and {Udalski}, A. and {Szyma{\'n}ski}, M.~K. and {Kubiak}, J. and {Pietrzy{\'n}ski}, G. and {Wyrzykowski}, {\L}. and {Ulaczyk}, K. and {Poleski}, R.},
        title = "{The Optical Gravitational Lensing Experiment. The OGLE-III Catalog of Variable Stars. IX. RR Lyr Stars in the Small Magellanic Cloud}",
      journal = {\actaa},
         year = 2010,
        month = sep,
       volume = {60},
       number = {3},
        pages = {165-178},
          doi = {10.48550/arXiv.1009.0528},
archivePrefix = {arXiv},
       eprint = {1009.0528},
 primaryClass = {astro-ph.SR},
       adsurl = {https://ui.adsabs.harvard.edu/abs/2010AcA....60..165S}
}

@ARTICLE{2009AcA....59....1S,
       author = {{Soszy{\'n}ski}, I. and {Udalski}, A. and {Szyma{\'n}ski}, M.~K. and {Kubiak}, M. and {Pietrzy{\'n}ski}, G. and {Wyrzykowski}, {\L}. and {Szewczyk}, O. and {Ulaczyk}, K. and {Poleski}, R.},
        title = "{The Optical Gravitational Lensing Experiment. The OGLE-III Catalog of Variable Stars. III. RR Lyrae Stars in the Large Magellanic Cloud}",
      journal = {\actaa},
         year = 2009,
        month = mar,
       volume = {59},
       number = {1},
        pages = {1-18},
          doi = {10.48550/arXiv.0903.2482},
archivePrefix = {arXiv},
       eprint = {0903.2482},
 primaryClass = {astro-ph.SR},
       adsurl = {https://ui.adsabs.harvard.edu/abs/2009AcA....59....1S}
}

@ARTICLE{2011AcA....61....1S,
       author = {{Soszy{\'n}ski}, I. and {Dziembowski}, W.~A. and {Udalski}, A. and {Poleski}, R. and {Szyma{\'n}ski}, M.~K. and {Kubiak}, M. and {Pietrzy{\'n}ski}, G. and {Wyrzykowski}, {\L}. and {Ulaczyk}, K. and {Koz{\l}owski}, S. and {Pietrukowicz}, P.},
        title = "{The Optical Gravitational Lensing Experiment. The OGLE-III Catalog of Variable Stars. XI. RR Lyrae Stars in the Galactic Bulge}",
      journal = {\actaa},
         year = 2011,
        month = mar,
       volume = {61},
       number = {1},
        pages = {1-23},
          doi = {10.48550/arXiv.1105.6126},
archivePrefix = {arXiv},
       eprint = {1105.6126},
 primaryClass = {astro-ph.SR},
       adsurl = {https://ui.adsabs.harvard.edu/abs/2011AcA....61....1S}
}

@ARTICLE{2014A&A...562A..90S,
       author = {{Skarka}, M.},
        title = "{Bright Blazhko RRab Lyrae stars observed by ASAS and the SuperWASP surveys}",
      journal = {\aap},
         year = 2014,
        month = feb,
       volume = {562},
          eid = {A90},
        pages = {A90},
          doi = {10.1051/0004-6361/201322491},
archivePrefix = {arXiv},
       eprint = {1402.3111},
 primaryClass = {astro-ph.SR},
       adsurl = {https://ui.adsabs.harvard.edu/abs/2014A&A...562A..90S}
}

@ARTICLE{2009MNRAS.400.1006J,
       author = {{Jurcsik}, J. and {S{\'o}dor}, {\'A}. and {Szeidl}, B. and {Hurta}, Zs. and {V{\'a}radi}, M. and {Posztob{\'a}nyi}, K. and {Vida}, K. and {Hajdu}, G. and {K{\H{o}}v{\'a}ri}, Zs. and {Nagy}, I. and {Moln{\'a}r}, L. and {Belucz}, B.},
        title = "{The Konkoly Blazhko Survey: is light-curve modulation a common property of RRab stars?}",
      journal = {\mnras},
         year = 2009,
        month = dec,
       volume = {400},
       number = {2},
        pages = {1006-1018},
          doi = {10.1111/j.1365-2966.2009.15515.x},
archivePrefix = {arXiv},
       eprint = {0908.1015},
 primaryClass = {astro-ph.SR},
       adsurl = {https://ui.adsabs.harvard.edu/abs/2009MNRAS.400.1006J}
}

@ARTICLE{2014A&A...570A.100S,
       author = {{Szab{\'o}}, R. and {Benk{\H{o}}}, J.~M. and {Papar{\'o}}, M. and {Chapellier}, E. and {Poretti}, E. and {Baglin}, A. and {Weiss}, W.~W. and {Kolenberg}, K. and {Guggenberger}, E. and {Le Borgne}, J.-F.},
        title = "{Revisiting CoRoT RR Lyrae stars: detection of period doubling and temporal variation of additional frequencies}",
      journal = {\aap},
         year = 2014,
        month = oct,
       volume = {570},
          eid = {A100},
        pages = {A100},
          doi = {10.1051/0004-6361/201424522},
archivePrefix = {arXiv},
       eprint = {1408.0653},
 primaryClass = {astro-ph.SR},
       adsurl = {https://ui.adsabs.harvard.edu/abs/2014A&A...570A.100S}
}

@INPROCEEDINGS{2014IAUS..301..241S,
       author = {{Szab{\'o}}, R{\'o}bert},
        title = "{Blazhko effect in Cepheids and RR Lyrae stars}",
    booktitle = {Precision Asteroseismology},
         year = 2014,
       editor = {{Guzik}, Joyce A. and {Chaplin}, William J. and {Handler}, Gerald and {Pigulski}, Andrzej},
       series = {IAU Symposium},
       volume = {301},
        month = feb,
        pages = {241-248},
          doi = {10.1017/S1743921313014397},
archivePrefix = {arXiv},
       eprint = {1309.3969},
 primaryClass = {astro-ph.SR},
       adsurl = {https://ui.adsabs.harvard.edu/abs/2014IAUS..301..241S}
}

@INPROCEEDINGS{2017EPJWC.15206003S,
       author = {{Smolec}, Radoslaw and {Dziembowski}, Wojciech and {Moskalik}, Pawel and {Netzel}, Henryka and {Prudil}, Zdenek and {Skarka}, Marek and {Soszynski}, Igor},
        title = "{Petersen diagram revolution}",
    booktitle = {European Physical Journal Web of Conferences},
         year = 2017,
       series = {European Physical Journal Web of Conferences},
       volume = {152},
        month = sep,
    publisher = {EDP},
          eid = {06003},
        pages = {06003},
          doi = {10.1051/epjconf/201715206003},
archivePrefix = {arXiv},
       eprint = {1703.03029},
 primaryClass = {astro-ph.SR},
       adsurl = {https://ui.adsabs.harvard.edu/abs/2017EPJWC.15206003S}
}

@ARTICLE{2025AJ....169..310D,
       author = {{Donev}, Ema and {Ivezi{\'c}}, {\v{Z}}eljko},
        title = "{Search for the Blazhko Effect in Field RR Lyrae Stars Using LINEAR and ZTF Light Curves}",
      journal = {\aj},
         year = 2025,
        month = jun,
       volume = {169},
       number = {6},
          eid = {310},
        pages = {310},
          doi = {10.3847/1538-3881/adccc2},
archivePrefix = {arXiv},
       eprint = {2504.05434},
 primaryClass = {astro-ph.SR},
       adsurl = {https://ui.adsabs.harvard.edu/abs/2025AJ....169..310D}
}

@ARTICLE{2016CoKon.105...61K,
       author = {{Kovacs}, G.},
        title = "{The Blazhko phenomenon}",
      journal = {Communications of the Konkoly Observatory Hungary},
         year = 2016,
        month = may,
       volume = {105},
        pages = {61-68},
          doi = {10.48550/arXiv.1512.05722},
archivePrefix = {arXiv},
       eprint = {1512.05722},
 primaryClass = {astro-ph.SR},
       adsurl = {https://ui.adsabs.harvard.edu/abs/2016CoKon.105...61K}
}

@ARTICLE{2025MNRAS.536.2749M,
       author = {{Muraveva}, Tatiana and {Giannetti}, Andrea and {Clementini}, Gisella and {Garofalo}, Alessia and {Monti}, Lorenzo},
        title = "{Metallicity of RR Lyrae stars from the Gaia Data Release 3 catalogue computed with Machine Learning algorithms}",
      journal = {\mnras},
         year = 2025,
        month = jan,
       volume = {536},
       number = {3},
        pages = {2749-2769},
          doi = {10.1093/mnras/stae2679},
archivePrefix = {arXiv},
       eprint = {2407.05815},
 primaryClass = {astro-ph.SR},
       adsurl = {https://ui.adsabs.harvard.edu/abs/2025MNRAS.536.2749M}
}

@ARTICLE{2018MNRAS.480.1229N,
       author = {{Netzel}, H. and {Smolec}, R. and {Soszy{\'n}ski}, I. and {Udalski}, A.},
        title = "{Blazhko effect in the first overtone RR Lyrae stars of the OGLE Galactic bulge collection}",
      journal = {\mnras},
         year = 2018,
        month = oct,
       volume = {480},
       number = {1},
        pages = {1229-1246},
          doi = {10.1093/mnras/sty1883},
archivePrefix = {arXiv},
       eprint = {1812.05409},
 primaryClass = {astro-ph.SR},
       adsurl = {https://ui.adsabs.harvard.edu/abs/2018MNRAS.480.1229N}
}

@ARTICLE{2021A&A...653A.141A,
       author = {{Asplund}, M. and {Amarsi}, A.~M. and {Grevesse}, N.},
        title = "{The chemical make-up of the Sun: A 2020 vision}",
      journal = {\aap},
         year = 2021,
        month = sep,
       volume = {653},
          eid = {A141},
        pages = {A141},
          doi = {10.1051/0004-6361/202140445},
archivePrefix = {arXiv},
       eprint = {2105.01661},
 primaryClass = {astro-ph.SR},
       adsurl = {https://ui.adsabs.harvard.edu/abs/2021A&A...653A.141A}
}

@ARTICLE{2024MNRAS.529..296N,
       author = {{Nemec}, James M. and {Linnell Nemec}, Amanda F. and {Moskalik}, Pawel and {Moln{\'a}r}, L{\'a}szl{\'o} and {Plachy}, Emese and {Szab{\'o}}, R{\'o}bert and {Kolenberg}, Katrien},
        title = "{Double-mode RR Lyrae stars observed by K2: analysis of high-precision Kepler photometry}",
      journal = {\mnras},
         year = 2024,
        month = mar,
       volume = {529},
       number = {1},
        pages = {296-319},
          doi = {10.1093/mnras/stae424},
archivePrefix = {arXiv},
       eprint = {2402.06997},
 primaryClass = {astro-ph.SR},
       adsurl = {https://ui.adsabs.harvard.edu/abs/2024MNRAS.529..296N}
}

@article{DR4-DPACP-277,
 	author = {{Clementini}, G. and {Garofalo}, A. and {Ripepi}, V. and  {Trabucchi}, M.},
	title = "{Gaia Data Release 4: Classical pulsating stars, a gold mine for exploring the Milky Way in space and time}",
	year = 2026,
	  journal = {\aap},
    volume = {in prep}
}

@article{madore2005nonuniform,
  title={Nonuniform sampling and periodic signal detection},
  author={Madore, Barry F and Freedman, Wendy L},
  journal={\apj},
  volume={630},
  number={2},
  pages={1054},
  year={2005},
  publisher={IOP Publishing}
}

@ARTICLE{schmidt1991AJ....102.1766S,
       author = {{Schmidt}, Edward G.},
        title = "{The Behlen Observatory Variable Star Survey: First Results}",
      journal = {\aj},
         year = 1991,
        month = nov,
       volume = {102},
        pages = {1766},
          doi = {10.1086/115999},
       adsurl = {https://ui.adsabs.harvard.edu/abs/1991AJ....102.1766S}
}

@article{DR4-DPACP-255,
	author = {{Eyer}, L. and {Audard}, M. and {Chaudet}, C. and {Chornay}, N.},
	title = "{Gaia Data Release 4: Summary of the variability processing and analysis}",
	year = 2026,
	  journal = {\aap},
    volume = {in prep}
}

@article{DR1-DPACP-15,
	Adsurl = {http://adsabs.harvard.edu/abs/2017arXiv170203295E},
	Archiveprefix = {arXiv},
	Author = {{Eyer}, L. and {Mowlavi}, N. and {Evans}, D.~W. and {Nienartowicz}, K. and {Ordonez}, D. and {Holl}, B. and {Lecoeur-Taibi}, I. and {Riello}, M. and {Clementini}, G. and {Cuypers}, J. and {De Ridder}, J. and {Lanzafame}, A.~C. and {Sarro}, L.~M. and {Charnas}, J. and {Guy}, L.~P. and {Jevardat de Fombelle}, G. and {Rimoldini}, L. and {S{\"u}veges}, M. and {Mignard}, F. and {Busso}, G. and {De Angeli}, F. and {van Leeuwen}, F. and {Dubath}, P. and {Beck}, M. and {Aguado}, J.~J. and {Debosscher}, J. and {Distefano}, E. and {Fuchs}, J. and {Koubsky}, P. and {Lebzelter}, T. and {Leccia}, S. and {Lopez}, M. and {Moitinho}, A. and {Regibo}, S. and {Ripepi}, V. and {Roelens}, M. and {Szabados}, L. and {Tingley}, B. and {Votruba}, V. and {Zucker}, S. and {Aerts}, C. and {Barblan}, F. and {Blanco-Cuaresma}, S. and {Grenon}, M. and {Jan}, A. and {Lorenz}, D. and {Miranda}, B. and {Morgenthaler}, S. and {Ordenovic}, C. and {Palaversa}, L. and {Prsa}, A. and {Ruiz-Fuertes}, M.~I. and {Anderson}, R.~I. and {Delgado}, H.~E. and {Dzigan}, Y. and {Hudec}, R. and {Jonckheere}, A. and {Klagyivik}, P. and {Kutka}, A. and {Moniez}, M. and {Nicoletti}, J.-M. and {Park}, P. and {Van Hemelryck}, E. and {Varadi}, M. and {Kochoska}, A. and {Lanza}, A.~F. and {Marconi}, M. and {Marschalko}, G. and {Messina}, S. and {Musella}, I. and {Pagano}, I. and {Sadowski}, G. and {Schultheis}, M.},
	Eprint = {1702.03295},
	Journal = {ArXiv e-prints},
	Month = feb,
	Primaryclass = {astro-ph.IM},
	Title = {{Gaia Data Release 1. The variability processing \& analysis and its application to the south ecliptic pole region}},
	Year = 2017}

@MISC{2026gdr4.reptE..15A,
       author = {{Audard}, M. and {Eyer}, L. and {et al.}},
        title = "{Gaia DR4 documentation Chapter 15: Variability}",
 howpublished = {Gaia DR4 documentation, European Space Agency; Gaia Data Processing and Analysis Consortium. Online at \url{https://gea.esac.esa.int/archive/documentation/GDR4/index.html}, id. 15},
         year = 2026,
        month = dec,
          eid = {15},
        pages = {15},
       adsurl = {https://ui.adsabs.harvard.edu/abs/2026gdr4.reptE..15A},
}

@ARTICLE{DR3-DPACP-155,
	author = {{Sartoretti}, P. and {Marchal}, O. and {Babusiaux}, C. and {Jordi}, C. and {Guerrier}, A. and {et al.}},
	title = "{Gaia Data Release 3. G$_{RVS}$ photometry from the RVS spectra}",
	journal = {\aap},
	year = 2023,
	month = jun,
	volume = {674},
	eid = {A6},
	pages = {A6},
	doi = {10.1051/0004-6361/202243615},
	archivePrefix = {arXiv},
	eprint = {2206.05725},
	primaryClass = {astro-ph.GA},
	adsurl = {https://ui.adsabs.harvard.edu/abs/2023A&A...674A...6S}
}

@article{DR4-DPACP-281,
	author = {{Evans}, D.W. and others},
	title = "{Gaia Data Release 4: Photometric calibrations and catalogue}",
	year = 2026,
	journal = {in prep.}
}

@article{DR4-DPACP-240, 
	author = {{Blomme}, R. and others},
	title = "{Gaia Data Release 4: Epoch RVS spectra and radial
velocities}",
	year = 2026,
	journal = {in prep.}
}

@article{DR4-DPACP-241,
	author = {{Sartoretti}, P. and {Blomme}, R. and {Guerrier}, A. and {Katz}, D. },
	title = "{Gaia Data Release 4: Derivation and publication of RVS data products}",
	year = 2026,
	journal = {submitted}
}

@article{DR4-DPACP-258,
	author = {{Chornay}, N. and {Holl}, B. and {Rimoldini}, L.},
	title = "{Gaia Data Release 4: Supervised classification of variable sources}",
	year = 2026,
	journal = {in prep.}
}

@article{DR4-DPACP-297,
	author = {{Gaia Collaboration} and others},
	title = "{Gaia Data Release 4: content and properties}",
	year = 2026,
	journal = {in prep.}
}

@ARTICLE{DR3-DPACP-169,
	author = {{Ripepi}, V. and {Clementini}, G. and {Molinaro}, R. and {Leccia}, S. and {Plachy}, E. and {et al.}},
	title = "{Gaia Data Release 3. Specific processing and validation of all sky RR Lyrae and Cepheid stars: The Cepheid sample}",
	journal = {\aap},
	year = 2023,
	month = jun,
	volume = {674},
	eid = {A17},
	pages = {A17},
	doi = {10.1051/0004-6361/202243990},
	archivePrefix = {arXiv},
	eprint = {2206.06212},
	primaryClass = {astro-ph.SR},
	adsurl = {https://ui.adsabs.harvard.edu/abs/2023A&A...674A..17R}
}

@article{DR2-DPACP-49,
	Adsurl = {https://ui.adsabs.harvard.edu/abs/2018A&A...618A..30H},
	Archiveprefix = {arXiv},
	Author = {{Holl}, B. and {Audard}, M. and {Nienartowicz}, K. and {Jevardat de Fombelle}, G. and {Marchal}, O. and {Mowlavi}, N. and {Clementini}, G. and {De Ridder}, J. and {Evans}, D.~W. and {Guy}, L.~P. and {Lanzafame}, A.~C. and {Lebzelter}, T. and {Rimoldini}, L. and {Roelens}, M. and {Zucker}, S. and {Distefano}, E. and {Garofalo}, A. and {Lecoeur-Ta{\"\i}bi}, I. and {Lopez}, M. and {Molinaro}, R. and {Muraveva}, T. and {Panahi}, A. and {Regibo}, S. and {Ripepi}, V. and {Sarro}, L.~M. and {Aerts}, C. and {Anderson}, R.~I. and {Charnas}, J. and {Barblan}, F. and {Blanco-Cuaresma}, S. and {Busso}, G. and {Cuypers}, J. and {De Angeli}, F. and {Glass}, F. and {Grenon}, M. and {Juh{\'a}sz}, {\'A}. L. and {Kochoska}, A. and {Koubsky}, P. and {Lanza}, A.~F. and {Leccia}, S. and {Lorenz}, D. and {Marconi}, M. and {Marschalk{\'o}}, G. and {Mazeh}, T. and {Messina}, S. and {Mignard}, F. and {Moitinho}, A. and {Moln{\'a}r}, L. and {Morgenthaler}, S. and {Musella}, I. and {Ordenovic}, C. and {Ord{\'o}{\~n}ez}, D. and {Pagano}, I. and {Palaversa}, L. and {Pawlak}, M. and {Plachy}, E. and {Pr{\v{s}}a}, A. and {Riello}, M. and {S{\"u}veges}, M. and {Szabados}, L. and {Szegedi-Elek}, E. and {Votruba}, V. and {Eyer}, L.},
	Doi = {10.1051/0004-6361/201832892},
	Eid = {A30},
	Eprint = {1804.09373},
	Journal = {\aap},
	Month = oct,
	Pages = {A30},
	Primaryclass = {astro-ph.SR},
	Title = {{Gaia Data Release 2. Summary of the variability processing and analysis results}},
	Volume = {618},
	Year = 2018}

@ARTICLE{2016A&A...595A...2G,
       author = {{Gaia Collaboration} and {Brown}, A.~G.~A. and {Vallenari}, A. and {Prusti}, T. and {de Bruijne}, J.~H.~J. and {Mignard}, F. and {Drimmel}, R. and {Babusiaux}, C. and {Bailer-Jones}, C.~A.~L. and {Bastian}, U. and {Biermann}, M. and {Evans}, D.~W. and {Eyer}, L. and {Jansen}, F. and {Jordi}, C. and {Katz}, D. and {Klioner}, S.~A. and {Lammers}, U. and {Lindegren}, L. and {Luri}, X. and {O'Mullane}, W. and {Panem}, C. and {Pourbaix}, D. and {Randich}, S. and {Sartoretti}, P. and {Siddiqui}, H.~I. and {Soubiran}, C. and {Valette}, V. and {van Leeuwen}, F. and {Walton}, N.~A. and {Aerts}, C. and {Arenou}, F. and {Cropper}, M. and {H{\o}g}, E. and {Lattanzi}, M.~G. and {Grebel}, E.~K. and {Holland}, A.~D. and {Huc}, C. and {Passot}, X. and {Perryman}, M. and {Bramante}, L. and {Cacciari}, C. and {Casta{\~n}eda}, J. and {Chaoul}, L. and {Cheek}, N. and {De Angeli}, F. and {Fabricius}, C. and {Guerra}, R. and {Hern{\'a}ndez}, J. and {Jean-Antoine-Piccolo}, A. and {Masana}, E. and {Messineo}, R. and {Mowlavi}, N. and {Nienartowicz}, K. and {Ord{\'o}{\~n}ez-Blanco}, D. and {Panuzzo}, P. and {Portell}, J. and {Richards}, P.~J. and {Riello}, M. and {Seabroke}, G.~M. and {Tanga}, P. and {Th{\'e}venin}, F. and {Torra}, J. and {Els}, S.~G. and {Gracia-Abril}, G. and {Comoretto}, G. and {Garcia-Reinaldos}, M. and {Lock}, T. and {Mercier}, E. and {Altmann}, M. and {Andrae}, R. and {Astraatmadja}, T.~L. and {Bellas-Velidis}, I. and {Benson}, K. and {Berthier}, J. and {Blomme}, R. and {Busso}, G. and {Carry}, B. and {Cellino}, A. and {Clementini}, G. and {Cowell}, S. and {Creevey}, O. and {Cuypers}, J. and {Davidson}, M. and {De Ridder}, J. and {de Torres}, A. and {Delchambre}, L. and {Dell'Oro}, A. and {Ducourant}, C. and {Fr{\'e}mat}, Y. and {Garc{\'\i}a-Torres}, M. and {Gosset}, E. and {Halbwachs}, J. -L. and {Hambly}, N.~C. and {Harrison}, D.~L. and {Hauser}, M. and {Hestroffer}, D. and {Hodgkin}, S.~T. and {Huckle}, H.~E. and {Hutton}, A. and {Jasniewicz}, G. and {Jordan}, S. and {Kontizas}, M. and {Korn}, A.~J. and {Lanzafame}, A.~C. and {Manteiga}, M. and {Moitinho}, A. and {Muinonen}, K. and {Osinde}, J. and {Pancino}, E. and {Pauwels}, T. and {Petit}, J. -M. and {Recio-Blanco}, A. and {Robin}, A.~C. and {Sarro}, L.~M. and {Siopis}, C. and {Smith}, M. and {Smith}, K.~W. and {Sozzetti}, A. and {Thuillot}, W. and {van Reeven}, W. and {Viala}, Y. and {Abbas}, U. and {Abreu Aramburu}, A. and {Accart}, S. and {Aguado}, J.~J. and {Allan}, P.~M. and {Allasia}, W. and {Altavilla}, G. and {{\'A}lvarez}, M.~A. and {Alves}, J. and {Anderson}, R.~I. and {Andrei}, A.~H. and {Anglada Varela}, E. and {Antiche}, E. and {Antoja}, T. and {Ant{\'o}n}, S. and {Arcay}, B. and {Bach}, N. and {Baker}, S.~G. and {Balaguer-N{\'u}{\~n}ez}, L. and {Barache}, C. and {Barata}, C. and {Barbier}, A. and {Barblan}, F. and {Barrado y Navascu{\'e}s}, D. and {Barros}, M. and {Barstow}, M.~A. and {Becciani}, U. and {Bellazzini}, M. and {Bello Garc{\'\i}a}, A. and {Belokurov}, V. and {Bendjoya}, P. and {Berihuete}, A. and {Bianchi}, L. and {Bienaym{\'e}}, O. and {Billebaud}, F. and {Blagorodnova}, N. and {Blanco-Cuaresma}, S. and {Boch}, T. and {Bombrun}, A. and {Borrachero}, R. and {Bouquillon}, S. and {Bourda}, G. and {Bouy}, H. and {Bragaglia}, A. and {Breddels}, M.~A. and {Brouillet}, N. and {Br{\"u}semeister}, T. and {Bucciarelli}, B. and {Burgess}, P. and {Burgon}, R. and {Burlacu}, A. and {Busonero}, D. and {Buzzi}, R. and {Caffau}, E. and {Cambras}, J. and {Campbell}, H. and {Cancelliere}, R. and {Cantat-Gaudin}, T. and {Carlucci}, T. and {Carrasco}, J.~M. and {Castellani}, M. and {Charlot}, P. and {Charnas}, J. and {Chiavassa}, A. and {Clotet}, M. and {Cocozza}, G. and {Collins}, R.~S. and {Costigan}, G. and {Crifo}, F. and {Cross}, N.~J.~G. and {Crosta}, M. and {Crowley}, C. and {Dafonte}, C. and {Damerdji}, Y. and {Dapergolas}, A. and {David}, P. and {David}, M. and {De Cat}, P. and {de Felice}, F. and {de Laverny}, P. and {De Luise}, F. and {De March}, R. and {de Martino}, D. and {de Souza}, R. and {Debosscher}, J. and {del Pozo}, E. and {Delbo}, M. and {Delgado}, A. and {Delgado}, H.~E. and {Di Matteo}, P. and {Diakite}, S. and {Distefano}, E. and {Dolding}, C. and {Dos Anjos}, S. and {Drazinos}, P. and {Duran}, J. and {Dzigan}, Y. and {Edvardsson}, B. and {Enke}, H. and {Evans}, N.~W. and {Eynard Bontemps}, G. and {Fabre}, C. and {Fabrizio}, M. and {Faigler}, S. and {Falc{\~a}o}, A.~J. and {Farr{\`a}s Casas}, M. and {Federici}, L. and {Fedorets}, G. and {Fern{\'a}ndez-Hern{\'a}ndez}, J. and {Fernique}, P. and {Fienga}, A. and {Figueras}, F. and {Filippi}, F. and {Findeisen}, K. and {Fonti}, A. and {Fouesneau}, M. and {Fraile}, E. and {Fraser}, M. and {Fuchs}, J. and {Gai}, M. and {Galleti}, S. and {Galluccio}, L. and {Garabato}, D. and {Garc{\'\i}a-Sedano}, F. and {Garofalo}, A. and {Garralda}, N. and {Gavras}, P. and {Gerssen}, J. and {Geyer}, R. and {Gilmore}, G. and {Girona}, S. and {Giuffrida}, G. and {Gomes}, M. and {Gonz{\'a}lez-Marcos}, A. and {Gonz{\'a}lez-N{\'u}{\~n}ez}, J. and {Gonz{\'a}lez-Vidal}, J.~J. and {Granvik}, M. and {Guerrier}, A. and {Guillout}, P. and {Guiraud}, J. and {G{\'u}rpide}, A. and {Guti{\'e}rrez-S{\'a}nchez}, R. and {Guy}, L.~P. and {Haigron}, R. and {Hatzidimitriou}, D. and {Haywood}, M. and {Heiter}, U. and {Helmi}, A. and {Hobbs}, D. and {Hofmann}, W. and {Holl}, B. and {Holland}, G. and {Hunt}, J.~A.~S. and {Hypki}, A. and {Icardi}, V. and {Irwin}, M. and {Jevardat de Fombelle}, G. and {Jofr{\'e}}, P. and {Jonker}, P.~G. and {Jorissen}, A. and {Julbe}, F. and {Karampelas}, A. and {Kochoska}, A. and {Kohley}, R. and {Kolenberg}, K. and {Kontizas}, E. and {Koposov}, S.~E. and {Kordopatis}, G. and {Koubsky}, P. and {Krone-Martins}, A. and {Kudryashova}, M. and {Kull}, I. and {Bachchan}, R.~K. and {Lacoste-Seris}, F. and {Lanza}, A.~F. and {Lavigne}, J. -B. and {Le Poncin-Lafitte}, C. and {Lebreton}, Y. and {Lebzelter}, T. and {Leccia}, S. and {Leclerc}, N. and {Lecoeur-Taibi}, I. and {Lemaitre}, V. and {Lenhardt}, H. and {Leroux}, F. and {Liao}, S. and {Licata}, E. and {Lindstr{\o}m}, H.~E.~P. and {Lister}, T.~A. and {Livanou}, E. and {Lobel}, A. and {L{\"o}ffler}, W. and {L{\'o}pez}, M. and {Lorenz}, D. and {MacDonald}, I. and {Magalh{\~a}es Fernandes}, T. and {Managau}, S. and {Mann}, R.~G. and {Mantelet}, G. and {Marchal}, O. and {Marchant}, J.~M. and {Marconi}, M. and {Marinoni}, S. and {Marrese}, P.~M. and {Marschalk{\'o}}, G. and {Marshall}, D.~J. and {Mart{\'\i}n-Fleitas}, J.~M. and {Martino}, M. and {Mary}, N. and {Matijevi{\v{c}}}, G. and {Mazeh}, T. and {McMillan}, P.~J. and {Messina}, S. and {Michalik}, D. and {Millar}, N.~R. and {Miranda}, B.~M.~H. and {Molina}, D. and {Molinaro}, R. and {Molinaro}, M. and {Moln{\'a}r}, L. and {Moniez}, M. and {Montegriffo}, P. and {Mor}, R. and {Mora}, A. and {Morbidelli}, R. and {Morel}, T. and {Morgenthaler}, S. and {Morris}, D. and {Mulone}, A.~F. and {Muraveva}, T. and {Musella}, I. and {Narbonne}, J. and {Nelemans}, G. and {Nicastro}, L. and {Noval}, L. and {Ord{\'e}novic}, C. and {Ordieres-Mer{\'e}}, J. and {Osborne}, P. and {Pagani}, C. and {Pagano}, I. and {Pailler}, F. and {Palacin}, H. and {Palaversa}, L. and {Parsons}, P. and {Pecoraro}, M. and {Pedrosa}, R. and {Pentik{\"a}inen}, H. and {Pichon}, B. and {Piersimoni}, A.~M. and {Pineau}, F. -X. and {Plachy}, E. and {Plum}, G. and {Poujoulet}, E. and {Pr{\v{s}}a}, A. and {Pulone}, L. and {Ragaini}, S. and {Rago}, S. and {Rambaux}, N. and {Ramos-Lerate}, M. and {Ranalli}, P. and {Rauw}, G. and {Read}, A. and {Regibo}, S. and {Reyl{\'e}}, C. and {Ribeiro}, R.~A. and {Rimoldini}, L. and {Ripepi}, V. and {Riva}, A. and {Rixon}, G. and {Roelens}, M. and {Romero-G{\'o}mez}, M. and {Rowell}, N. and {Royer}, F. and {Ruiz-Dern}, L. and {Sadowski}, G. and {Sagrist{\`a} Sell{\'e}s}, T. and {Sahlmann}, J. and {Salgado}, J. and {Salguero}, E. and {Sarasso}, M. and {Savietto}, H. and {Schultheis}, M. and {Sciacca}, E. and {Segol}, M. and {Segovia}, J.~C. and {Segransan}, D. and {Shih}, I. -C. and {Smareglia}, R. and {Smart}, R.~L. and {Solano}, E. and {Solitro}, F. and {Sordo}, R. and {Soria Nieto}, S. and {Souchay}, J. and {Spagna}, A. and {Spoto}, F. and {Stampa}, U. and {Steele}, I.~A. and {Steidelm{\"u}ller}, H. and {Stephenson}, C.~A. and {Stoev}, H. and {Suess}, F.~F. and {S{\"u}veges}, M. and {Surdej}, J. and {Szabados}, L. and {Szegedi-Elek}, E. and {Tapiador}, D. and {Taris}, F. and {Tauran}, G. and {Taylor}, M.~B. and {Teixeira}, R. and {Terrett}, D. and {Tingley}, B. and {Trager}, S.~C. and {Turon}, C. and {Ulla}, A. and {Utrilla}, E. and {Valentini}, G. and {van Elteren}, A. and {Van Hemelryck}, E. and {van Leeuwen}, M. and {Varadi}, M. and {Vecchiato}, A. and {Veljanoski}, J. and {Via}, T. and {Vicente}, D. and {Vogt}, S. and {Voss}, H. and {Votruba}, V. and {Voutsinas}, S. and {Walmsley}, G. and {Weiler}, M. and {Weingrill}, K. and {Wevers}, T. and {Wyrzykowski}, {\L}. and {Yoldas}, A. and {{\v{Z}}erjal}, M. and {Zucker}, S. and {Zurbach}, C. and {Zwitter}, T. and {Alecu}, A. and {Allen}, M. and {Allende Prieto}, C. and {Amorim}, A. and {Anglada-Escud{\'e}}, G. and {Arsenijevic}, V. and {Azaz}, S. and {Balm}, P. and {Beck}, M. and {Bernstein}, H. -H. and {Bigot}, L. and {Bijaoui}, A. and {Blasco}, C. and {Bonfigli}, M. and {Bono}, G. and {Boudreault}, S. and {Bressan}, A. and {Brown}, S. and {Brunet}, P. -M. and {Bunclark}, P. and {Buonanno}, R. and {Butkevich}, A.~G. and {Carret}, C. and {Carrion}, C. and {Chemin}, L. and {Ch{\'e}reau}, F. and {Corcione}, L. and {Darmigny}, E. and {de Boer}, K.~S. and {de Teodoro}, P. and {de Zeeuw}, P.~T. and {Delle Luche}, C. and {Domingues}, C.~D. and {Dubath}, P. and {Fodor}, F. and {Fr{\'e}zouls}, B. and {Fries}, A. and {Fustes}, D. and {Fyfe}, D. and {Gallardo}, E. and {Gallegos}, J. and {Gardiol}, D. and {Gebran}, M. and {Gomboc}, A. and {G{\'o}mez}, A. and {Grux}, E. and {Gueguen}, A. and {Heyrovsky}, A. and {Hoar}, J. and {Iannicola}, G. and {Isasi Parache}, Y. and {Janotto}, A. -M. and {Joliet}, E. and {Jonckheere}, A. and {Keil}, R. and {Kim}, D. -W. and {Klagyivik}, P. and {Klar}, J. and {Knude}, J. and {Kochukhov}, O. and {Kolka}, I. and {Kos}, J. and {Kutka}, A. and {Lainey}, V. and {LeBouquin}, D. and {Liu}, C. and {Loreggia}, D. and {Makarov}, V.~V. and {Marseille}, M.~G. and {Martayan}, C. and {Martinez-Rubi}, O. and {Massart}, B. and {Meynadier}, F. and {Mignot}, S. and {Munari}, U. and {Nguyen}, A. -T. and {Nordlander}, T. and {Ocvirk}, P. and {O'Flaherty}, K.~S. and {Olias Sanz}, A. and {Ortiz}, P. and {Osorio}, J. and {Oszkiewicz}, D. and {Ouzounis}, A. and {Palmer}, M. and {Park}, P. and {Pasquato}, E. and {Peltzer}, C. and {Peralta}, J. and {P{\'e}turaud}, F. and {Pieniluoma}, T. and {Pigozzi}, E. and {Poels}, J. and {Prat}, G. and {Prod'homme}, T. and {Raison}, F. and {Rebordao}, J.~M. and {Risquez}, D. and {Rocca-Volmerange}, B. and {Rosen}, S. and {Ruiz-Fuertes}, M.~I. and {Russo}, F. and {Sembay}, S. and {Serraller Vizcaino}, I. and {Short}, A. and {Siebert}, A. and {Silva}, H. and {Sinachopoulos}, D. and {Slezak}, E. and {Soffel}, M. and {Sosnowska}, D. and {Strai{\v{z}}ys}, V. and {ter Linden}, M. and {Terrell}, D. and {Theil}, S. and {Tiede}, C. and {Troisi}, L. and {Tsalmantza}, P. and {Tur}, D. and {Vaccari}, M. and {Vachier}, F. and {Valles}, P. and {Van Hamme}, W. and {Veltz}, L. and {Virtanen}, J. and {Wallut}, J. -M. and {Wichmann}, R. and {Wilkinson}, M.~I. and {Ziaeepour}, H. and {Zschocke}, S.},
        title = "{Gaia Data Release 1. Summary of the astrometric, photometric, and survey properties}",
      journal = {\aap},
         year = 2016,
        month = nov,
       volume = {595},
          eid = {A2},
        pages = {A2},
          doi = {10.1051/0004-6361/201629512},
archivePrefix = {arXiv},
       eprint = {1609.04172},
 primaryClass = {astro-ph.IM},
       adsurl = {https://ui.adsabs.harvard.edu/abs/2016A&A...595A...2G}
}

@ARTICLE{2018A&A...616A...1G,
       author = {{Gaia Collaboration} and {Brown}, A.~G.~A. and {Vallenari}, A. and {Prusti}, T. and {de Bruijne}, J.~H.~J. and {Babusiaux}, C. and {Bailer-Jones}, C.~A.~L. and {Biermann}, M. and {Evans}, D.~W. and {Eyer}, L. and {Jansen}, F. and {Jordi}, C. and {Klioner}, S.~A. and {Lammers}, U. and {Lindegren}, L. and {Luri}, X. and {Mignard}, F. and {Panem}, C. and {Pourbaix}, D. and {Randich}, S. and {Sartoretti}, P. and {Siddiqui}, H.~I. and {Soubiran}, C. and {van Leeuwen}, F. and {Walton}, N.~A. and {Arenou}, F. and {Bastian}, U. and {Cropper}, M. and {Drimmel}, R. and {Katz}, D. and {Lattanzi}, M.~G. and {Bakker}, J. and {Cacciari}, C. and {Casta{\~n}eda}, J. and {Chaoul}, L. and {Cheek}, N. and {De Angeli}, F. and {Fabricius}, C. and {Guerra}, R. and {Holl}, B. and {Masana}, E. and {Messineo}, R. and {Mowlavi}, N. and {Nienartowicz}, K. and {Panuzzo}, P. and {Portell}, J. and {Riello}, M. and {Seabroke}, G.~M. and {Tanga}, P. and {Th{\'e}venin}, F. and {Gracia-Abril}, G. and {Comoretto}, G. and {Garcia-Reinaldos}, M. and {Teyssier}, D. and {Altmann}, M. and {Andrae}, R. and {Audard}, M. and {Bellas-Velidis}, I. and {Benson}, K. and {Berthier}, J. and {Blomme}, R. and {Burgess}, P. and {Busso}, G. and {Carry}, B. and {Cellino}, A. and {Clementini}, G. and {Clotet}, M. and {Creevey}, O. and {Davidson}, M. and {De Ridder}, J. and {Delchambre}, L. and {Dell'Oro}, A. and {Ducourant}, C. and {Fern{\'a}ndez-Hern{\'a}ndez}, J. and {Fouesneau}, M. and {Fr{\'e}mat}, Y. and {Galluccio}, L. and {Garc{\'\i}a-Torres}, M. and {Gonz{\'a}lez-N{\'u}{\~n}ez}, J. and {Gonz{\'a}lez-Vidal}, J.~J. and {Gosset}, E. and {Guy}, L.~P. and {Halbwachs}, J. -L. and {Hambly}, N.~C. and {Harrison}, D.~L. and {Hern{\'a}ndez}, J. and {Hestroffer}, D. and {Hodgkin}, S.~T. and {Hutton}, A. and {Jasniewicz}, G. and {Jean-Antoine-Piccolo}, A. and {Jordan}, S. and {Korn}, A.~J. and {Krone-Martins}, A. and {Lanzafame}, A.~C. and {Lebzelter}, T. and {L{\"o}ffler}, W. and {Manteiga}, M. and {Marrese}, P.~M. and {Mart{\'\i}n-Fleitas}, J.~M. and {Moitinho}, A. and {Mora}, A. and {Muinonen}, K. and {Osinde}, J. and {Pancino}, E. and {Pauwels}, T. and {Petit}, J. -M. and {Recio-Blanco}, A. and {Richards}, P.~J. and {Rimoldini}, L. and {Robin}, A.~C. and {Sarro}, L.~M. and {Siopis}, C. and {Smith}, M. and {Sozzetti}, A. and {S{\"u}veges}, M. and {Torra}, J. and {van Reeven}, W. and {Abbas}, U. and {Abreu Aramburu}, A. and {Accart}, S. and {Aerts}, C. and {Altavilla}, G. and {{\'A}lvarez}, M.~A. and {Alvarez}, R. and {Alves}, J. and {Anderson}, R.~I. and {Andrei}, A.~H. and {Anglada Varela}, E. and {Antiche}, E. and {Antoja}, T. and {Arcay}, B. and {Astraatmadja}, T.~L. and {Bach}, N. and {Baker}, S.~G. and {Balaguer-N{\'u}{\~n}ez}, L. and {Balm}, P. and {Barache}, C. and {Barata}, C. and {Barbato}, D. and {Barblan}, F. and {Barklem}, P.~S. and {Barrado}, D. and {Barros}, M. and {Barstow}, M.~A. and {Bartholom{\'e} Mu{\~n}oz}, S. and {Bassilana}, J. -L. and {Becciani}, U. and {Bellazzini}, M. and {Berihuete}, A. and {Bertone}, S. and {Bianchi}, L. and {Bienaym{\'e}}, O. and {Blanco-Cuaresma}, S. and {Boch}, T. and {Boeche}, C. and {Bombrun}, A. and {Borrachero}, R. and {Bossini}, D. and {Bouquillon}, S. and {Bourda}, G. and {Bragaglia}, A. and {Bramante}, L. and {Breddels}, M.~A. and {Bressan}, A. and {Brouillet}, N. and {Br{\"u}semeister}, T. and {Brugaletta}, E. and {Bucciarelli}, B. and {Burlacu}, A. and {Busonero}, D. and {Butkevich}, A.~G. and {Buzzi}, R. and {Caffau}, E. and {Cancelliere}, R. and {Cannizzaro}, G. and {Cantat-Gaudin}, T. and {Carballo}, R. and {Carlucci}, T. and {Carrasco}, J.~M. and {Casamiquela}, L. and {Castellani}, M. and {Castro-Ginard}, A. and {Charlot}, P. and {Chemin}, L. and {Chiavassa}, A. and {Cocozza}, G. and {Costigan}, G. and {Cowell}, S. and {Crifo}, F. and {Crosta}, M. and {Crowley}, C. and {Cuypers}, J. and {Dafonte}, C. and {Damerdji}, Y. and {Dapergolas}, A. and {David}, P. and {David}, M. and {de Laverny}, P. and {De Luise}, F. and {De March}, R. and {de Martino}, D. and {de Souza}, R. and {de Torres}, A. and {Debosscher}, J. and {del Pozo}, E. and {Delbo}, M. and {Delgado}, A. and {Delgado}, H.~E. and {Di Matteo}, P. and {Diakite}, S. and {Diener}, C. and {Distefano}, E. and {Dolding}, C. and {Drazinos}, P. and {Dur{\'a}n}, J. and {Edvardsson}, B. and {Enke}, H. and {Eriksson}, K. and {Esquej}, P. and {Eynard Bontemps}, G. and {Fabre}, C. and {Fabrizio}, M. and {Faigler}, S. and {Falc{\~a}o}, A.~J. and {Farr{\`a}s Casas}, M. and {Federici}, L. and {Fedorets}, G. and {Fernique}, P. and {Figueras}, F. and {Filippi}, F. and {Findeisen}, K. and {Fonti}, A. and {Fraile}, E. and {Fraser}, M. and {Fr{\'e}zouls}, B. and {Gai}, M. and {Galleti}, S. and {Garabato}, D. and {Garc{\'\i}a-Sedano}, F. and {Garofalo}, A. and {Garralda}, N. and {Gavel}, A. and {Gavras}, P. and {Gerssen}, J. and {Geyer}, R. and {Giacobbe}, P. and {Gilmore}, G. and {Girona}, S. and {Giuffrida}, G. and {Glass}, F. and {Gomes}, M. and {Granvik}, M. and {Gueguen}, A. and {Guerrier}, A. and {Guiraud}, J. and {Guti{\'e}rrez-S{\'a}nchez}, R. and {Haigron}, R. and {Hatzidimitriou}, D. and {Hauser}, M. and {Haywood}, M. and {Heiter}, U. and {Helmi}, A. and {Heu}, J. and {Hilger}, T. and {Hobbs}, D. and {Hofmann}, W. and {Holland}, G. and {Huckle}, H.~E. and {Hypki}, A. and {Icardi}, V. and {Jan{\ss}en}, K. and {Jevardat de Fombelle}, G. and {Jonker}, P.~G. and {Juh{\'a}sz}, {\'A}. L. and {Julbe}, F. and {Karampelas}, A. and {Kewley}, A. and {Klar}, J. and {Kochoska}, A. and {Kohley}, R. and {Kolenberg}, K. and {Kontizas}, M. and {Kontizas}, E. and {Koposov}, S.~E. and {Kordopatis}, G. and {Kostrzewa-Rutkowska}, Z. and {Koubsky}, P. and {Lambert}, S. and {Lanza}, A.~F. and {Lasne}, Y. and {Lavigne}, J. -B. and {Le Fustec}, Y. and {Le Poncin-Lafitte}, C. and {Lebreton}, Y. and {Leccia}, S. and {Leclerc}, N. and {Lecoeur-Taibi}, I. and {Lenhardt}, H. and {Leroux}, F. and {Liao}, S. and {Licata}, E. and {Lindstr{\o}m}, H.~E.~P. and {Lister}, T.~A. and {Livanou}, E. and {Lobel}, A. and {L{\'o}pez}, M. and {Managau}, S. and {Mann}, R.~G. and {Mantelet}, G. and {Marchal}, O. and {Marchant}, J.~M. and {Marconi}, M. and {Marinoni}, S. and {Marschalk{\'o}}, G. and {Marshall}, D.~J. and {Martino}, M. and {Marton}, G. and {Mary}, N. and {Massari}, D. and {Matijevi{\v{c}}}, G. and {Mazeh}, T. and {McMillan}, P.~J. and {Messina}, S. and {Michalik}, D. and {Millar}, N.~R. and {Molina}, D. and {Molinaro}, R. and {Moln{\'a}r}, L. and {Montegriffo}, P. and {Mor}, R. and {Morbidelli}, R. and {Morel}, T. and {Morris}, D. and {Mulone}, A.~F. and {Muraveva}, T. and {Musella}, I. and {Nelemans}, G. and {Nicastro}, L. and {Noval}, L. and {O'Mullane}, W. and {Ord{\'e}novic}, C. and {Ord{\'o}{\~n}ez-Blanco}, D. and {Osborne}, P. and {Pagani}, C. and {Pagano}, I. and {Pailler}, F. and {Palacin}, H. and {Palaversa}, L. and {Panahi}, A. and {Pawlak}, M. and {Piersimoni}, A.~M. and {Pineau}, F. -X. and {Plachy}, E. and {Plum}, G. and {Poggio}, E. and {Poujoulet}, E. and {Pr{\v{s}}a}, A. and {Pulone}, L. and {Racero}, E. and {Ragaini}, S. and {Rambaux}, N. and {Ramos-Lerate}, M. and {Regibo}, S. and {Reyl{\'e}}, C. and {Riclet}, F. and {Ripepi}, V. and {Riva}, A. and {Rivard}, A. and {Rixon}, G. and {Roegiers}, T. and {Roelens}, M. and {Romero-G{\'o}mez}, M. and {Rowell}, N. and {Royer}, F. and {Ruiz-Dern}, L. and {Sadowski}, G. and {Sagrist{\`a} Sell{\'e}s}, T. and {Sahlmann}, J. and {Salgado}, J. and {Salguero}, E. and {Sanna}, N. and {Santana-Ros}, T. and {Sarasso}, M. and {Savietto}, H. and {Schultheis}, M. and {Sciacca}, E. and {Segol}, M. and {Segovia}, J.~C. and {S{\'e}gransan}, D. and {Shih}, I. -C. and {Siltala}, L. and {Silva}, A.~F. and {Smart}, R.~L. and {Smith}, K.~W. and {Solano}, E. and {Solitro}, F. and {Sordo}, R. and {Soria Nieto}, S. and {Souchay}, J. and {Spagna}, A. and {Spoto}, F. and {Stampa}, U. and {Steele}, I.~A. and {Steidelm{\"u}ller}, H. and {Stephenson}, C.~A. and {Stoev}, H. and {Suess}, F.~F. and {Surdej}, J. and {Szabados}, L. and {Szegedi-Elek}, E. and {Tapiador}, D. and {Taris}, F. and {Tauran}, G. and {Taylor}, M.~B. and {Teixeira}, R. and {Terrett}, D. and {Teyssandier}, P. and {Thuillot}, W. and {Titarenko}, A. and {Torra Clotet}, F. and {Turon}, C. and {Ulla}, A. and {Utrilla}, E. and {Uzzi}, S. and {Vaillant}, M. and {Valentini}, G. and {Valette}, V. and {van Elteren}, A. and {Van Hemelryck}, E. and {van Leeuwen}, M. and {Vaschetto}, M. and {Vecchiato}, A. and {Veljanoski}, J. and {Viala}, Y. and {Vicente}, D. and {Vogt}, S. and {von Essen}, C. and {Voss}, H. and {Votruba}, V. and {Voutsinas}, S. and {Walmsley}, G. and {Weiler}, M. and {Wertz}, O. and {Wevers}, T. and {Wyrzykowski}, {\L}. and {Yoldas}, A. and {{\v{Z}}erjal}, M. and {Ziaeepour}, H. and {Zorec}, J. and {Zschocke}, S. and {Zucker}, S. and {Zurbach}, C. and {Zwitter}, T.},
        title = "{Gaia Data Release 2. Summary of the contents and survey properties}",
      journal = {\aap},
         year = 2018,
        month = aug,
       volume = {616},
          eid = {A1},
        pages = {A1},
          doi = {10.1051/0004-6361/201833051},
archivePrefix = {arXiv},
       eprint = {1804.09365},
 primaryClass = {astro-ph.GA},
       adsurl = {https://ui.adsabs.harvard.edu/abs/2018A&A...616A...1G}
}

@ARTICLE{Clementini-et-al-2016,
       author = {{Clementini}, G. and {Ripepi}, V. and {Leccia}, S. and {Mowlavi}, N. and {Lecoeur-Taibi}, I. and {Marconi}, M. and {Szabados}, L. and {Eyer}, L. and {Guy}, L.~P. and {Rimoldini}, L. and {Jevardat de Fombelle}, G. and {Holl}, B. and {Busso}, G. and {Charnas}, J. and {Cuypers}, J. and {De Angeli}, F. and {De Ridder}, J. and {Debosscher}, J. and {Evans}, D.~W. and {Klagyivik}, P. and {Musella}, I. and {Nienartowicz}, K. and {Ord{\'o}{\~n}ez}, D. and {Regibo}, S. and {Riello}, M. and {Sarro}, L.~M. and {S{\"u}veges}, M.},
        title = "{Gaia Data Release 1. The Cepheid and RR Lyrae star pipeline and its application to the south ecliptic pole region}",
      journal = {\aap},
         year = 2016,
        month = nov,
       volume = {595},
          eid = {A133},
        pages = {A133},
          doi = {10.1051/0004-6361/201629583},
archivePrefix = {arXiv},
       eprint = {1609.04269},
 primaryClass = {astro-ph.SR},
       adsurl = {https://ui.adsabs.harvard.edu/abs/2016A&A...595A.133C}
}

@ARTICLE{Clementini-et-al-2019,
       author = {{Clementini}, G. and {Ripepi}, V. and {Molinaro}, R. and {Garofalo}, A. and {Muraveva}, T. and {Rimoldini}, L. and {Guy}, L.~P. and {Jevardat de Fombelle}, G. and {Nienartowicz}, K. and {Marchal}, O. and {Audard}, M. and {Holl}, B. and {Leccia}, S. and {Marconi}, M. and {Musella}, I. and {Mowlavi}, N. and {Lecoeur-Taibi}, I. and {Eyer}, L. and {De Ridder}, J. and {Regibo}, S. and {Sarro}, L.~M. and {Szabados}, L. and {Evans}, D.~W. and {Riello}, M.},
        title = "{Gaia Data Release 2. Specific characterisation and validation of all-sky Cepheids and RR Lyrae stars}",
      journal = {\aap},
         year = 2019,
        month = feb,
       volume = {622},
          eid = {A60},
        pages = {A60},
          doi = {10.1051/0004-6361/201833374},
archivePrefix = {arXiv},
       eprint = {1805.02079},
 primaryClass = {astro-ph.SR},
       adsurl = {https://ui.adsabs.harvard.edu/abs/2019A&A...622A..60C}
}

@ARTICLE{2021ApJ...909..200B,
       author = {{Bhardwaj}, Anupam and {Rejkuba}, Marina and {de Grijs}, Richard and {Yang}, Soung-Chul and {Herczeg}, Gregory J. and {Marconi}, Marcella and {Singh}, Harinder P. and {Kanbur}, Shashi and {Ngeow}, Chow-Choong},
        title = "{RR Lyrae Variables in Messier 53: Near-infrared Period-Luminosity Relations and the Calibration Using Gaia Early Data Release 3}",
      journal = {\apj},
         year = 2021,
        month = mar,
       volume = {909},
       number = {2},
          eid = {200},
        pages = {200},
          doi = {10.3847/1538-4357/abdf48},
archivePrefix = {arXiv},
       eprint = {2012.13495},
 primaryClass = {astro-ph.SR},
       adsurl = {https://ui.adsabs.harvard.edu/abs/2021ApJ...909..200B}
}

@ARTICLE{Crestani-et-al-2021,
       author = {{Crestani}, J. and {Braga}, V.~F. and {Fabrizio}, M. and {Bono}, G. and {Sneden}, C. and {Preston}, G. and {Ferraro}, I. and {Iannicola}, G. and {Nonino}, M. and {Fiorentino}, G. and {Th{\'e}venin}, F. and {Lemasle}, B. and {Prudil}, Z. and {Alves-Brito}, A. and {Altavilla}, G. and {Chaboyer}, B. and {Dall'Ora}, M. and {D'Orazi}, V. and {Gilligan}, C. and {Grebel}, E.~K. and {Koch-Hansen}, A.~J. and {Lala}, H. and {Marengo}, M. and {Marinoni}, S. and {Marrese}, P.~M. and {Mart{\'\i}nez-V{\'a}zquez}, C. and {Matsunaga}, N. and {Monelli}, M. and {Mullen}, J.~P. and {Neeley}, J. and {da Silva}, R. and {Stetson}, P.~B. and {Salaris}, M. and {Storm}, J. and {Valenti}, E. and {Zoccali}, M.},
        title = "{On the Use of Field RR Lyrae as Galactic Probes. III. The {\ensuremath{\alpha}}-element Abundances}",
      journal = {\apj},
         year = 2021,
        month = jun,
       volume = {914},
       number = {1},
          eid = {10},
        pages = {10},
          doi = {10.3847/1538-4357/abfa23},
archivePrefix = {arXiv},
       eprint = {2104.08113},
 primaryClass = {astro-ph.GA},
       adsurl = {https://ui.adsabs.harvard.edu/abs/2021ApJ...914...10C}
}

@ARTICLE{Nemec-et-al-2013,
       author = {{Nemec}, James M. and {Cohen}, Judith G. and {Ripepi}, Vincenzo and {Derekas}, Aliz and {Moskalik}, Pawel and {Sesar}, Branimir and {Chadid}, Merieme and {Bruntt}, Hans},
        title = "{Metal Abundances, Radial Velocities, and Other Physical Characteristics for the RR Lyrae Stars in The Kepler Field}",
      journal = {\apj},
         year = 2013,
        month = aug,
       volume = {773},
       number = {2},
          eid = {181},
        pages = {181},
          doi = {10.1088/0004-637X/773/2/181},
archivePrefix = {arXiv},
       eprint = {1307.5820},
 primaryClass = {astro-ph.SR},
       adsurl = {https://ui.adsabs.harvard.edu/abs/2013ApJ...773..181N}
}

@ARTICLE{Rimoldini-2023,
       author = {{Rimoldini}, Lorenzo and {Holl}, Berry and {Gavras}, Panagiotis and {Audard}, Marc and {De Ridder}, Joris and {Mowlavi}, Nami and {Nienartowicz}, Krzysztof and {Jevardat de Fombelle}, Gr{\'e}gory and {Lecoeur-Ta{\"\i}bi}, Isabelle and {Karbevska}, Lea and {Evans}, Dafydd W. and {{\'A}brah{\'a}m}, P{\'e}ter and {Carnerero}, Maria I. and {Clementini}, Gisella and {Distefano}, Elisa and {Garofalo}, Alessia and {Garc{\'\i}a-Lario}, Pedro and {Gomel}, Roy and {Klioner}, Sergei A. and {Kruszy{\'n}ska}, Katarzyna and {Lanzafame}, Alessandro C. and {Lebzelter}, Thomas and {Marton}, G{\'a}bor and {Mazeh}, Tsevi and {Molinaro}, Roberto and {Panahi}, Aviad and {Raiteri}, Claudia M. and {Ripepi}, Vincenzo and {Szabados}, L{\'a}szl{\'o} and {Teyssier}, David and {Trabucchi}, Michele and {Wyrzykowski}, {\L}ukasz and {Zucker}, Shay and {Eyer}, Laurent},
        title = "{Gaia Data Release 3. All-sky classification of 12.4 million variable sources into 25 classes}",
      journal = {\aap},
         year = 2023,
        month = jun,
       volume = {674},
          eid = {A14},
        pages = {A14},
          doi = {10.1051/0004-6361/202245591},
archivePrefix = {arXiv},
       eprint = {2211.17238},
 primaryClass = {astro-ph.GA},
       adsurl = {https://ui.adsabs.harvard.edu/abs/2023A&A...674A..14R}
}

@ARTICLE{1982ApJ...263..835S,
       author = {{Scargle}, J.~D.},
        title = "{Studies in astronomical time series analysis. II. Statistical aspects of spectral analysis of unevenly spaced data.}",
      journal = {\apj},
         year = 1982,
        month = dec,
       volume = {263},
        pages = {835-853},
          doi = {10.1086/160554},
       adsurl = {https://ui.adsabs.harvard.edu/abs/1982ApJ...263..835S}
}

@ARTICLE{Palaversa-et-al-2013,
       author = {{Palaversa}, Lovro and {Ivezi{\'c}}, {\v{Z}}eljko and {Eyer}, Laurent and {Ru{\v{z}}djak}, Domagoj and {Sudar}, Davor and {Galin}, Mario and {Kroflin}, Andrea and {Mesari{\'c}}, Martina and {Munk}, Petra and {Vrbanec}, Dijana and {Bo{\v{z}}i{\'c}}, Hrvoje and {Loebman}, Sarah and {Sesar}, Branimir and {Rimoldini}, Lorenzo and {Hunt-Walker}, Nicholas and {VanderPlas}, Jacob and {Westman}, David and {Stuart}, J. Scott and {Becker}, Andrew C. and {Srdo{\v{c}}}, Gregor and {Wozniak}, Przemyslaw and {Oluseyi}, Hakeem},
        title = "{Exploring the Variable Sky with LINEAR. III. Classification of Periodic Light Curves}",
      journal = {\aj},
         year = 2013,
        month = oct,
       volume = {146},
       number = {4},
          eid = {101},
        pages = {101},
          doi = {10.1088/0004-6256/146/4/101},
archivePrefix = {arXiv},
       eprint = {1308.0357},
 primaryClass = {astro-ph.GA},
       adsurl = {https://ui.adsabs.harvard.edu/abs/2013AJ....146..101P}
}

@ARTICLE{Vivas-et-al-2020,
       author = {{Vivas}, A. Katherina and {Mart{\'\i}nez-V{\'a}zquez}, Clara and {Walker}, Alistair R.},
        title = "{Gaia RR Lyrae Stars in Nearby Ultra-faint Dwarf Satellite Galaxies}",
      journal = {\apjs},
         year = 2020,
        month = mar,
       volume = {247},
       number = {1},
          eid = {35},
        pages = {35},
          doi = {10.3847/1538-4365/ab67c0},
archivePrefix = {arXiv},
       eprint = {2001.01107},
 primaryClass = {astro-ph.GA},
       adsurl = {https://ui.adsabs.harvard.edu/abs/2020ApJS..247...35V}
}

@article{DR2-DPACP-46,
	Adsurl = {https://ui.adsabs.harvard.edu/abs/2018A&A...616A...5C},
	Author = {{Cropper}, M. and {Katz}, D. and {Sartoretti}, P. and {Prusti}, T. and {de Bruijne}, J.~H.~J. and {Chassat}, F. and {Charvet}, P. and {Boyadjian}, J. and {Perryman}, M. and {Sarri}, G. and {Gare}, P. and {Erdmann}, M. and {Munari}, U. and {Zwitter}, T. and {Wilkinson}, M. and {Arenou}, F. and {Vallenari}, A. and {G{\'o}mez}, A. and {Panuzzo}, P. and {Seabroke}, G. and {Allende Prieto}, C. and {Benson}, K. and {Marchal}, O. and {Huckle}, H. and {Smith}, M. and {Dolding}, C. and {Jan{\ss}en}, K. and {Viala}, Y. and {Blomme}, R. and {Baker}, S. and {Boudreault}, S. and {Crifo}, F. and {Soubiran}, C. and {Fr{\'e}mat}, Y. and {Jasniewicz}, G. and {Guerrier}, A. and {Guy}, L.~P. and {Turon}, C. and {Jean-Antoine-Piccolo}, A. and {Th{\'e}venin}, F. and {David}, M. and {Gosset}, E. and {Damerdji}, Y.},
	Doi = {10.1051/0004-6361/201832763},
	Eid = {A5},
	Journal = {\aap},
	Month = aug,
	Pages = {A5},
	Title = {{Gaia Data Release 2. Gaia Radial Velocity Spectrometer}},
	Volume = {616},
	Year = 2018}

@ARTICLE{Riello-2021,
       author = {{Riello}, M. and {De Angeli}, F. and {Evans}, D.~W. and {Montegriffo}, P. and {Carrasco}, J.~M. and {Busso}, G. and {Palaversa}, L. and {Burgess}, P.~W. and {Diener}, C. and {Davidson}, M. and {Rowell}, N. and {Fabricius}, C. and {Jordi}, C. and {Bellazzini}, M. and {Pancino}, E. and {Harrison}, D.~L. and {Cacciari}, C. and {van Leeuwen}, F. and {Hambly}, N.~C. and {Hodgkin}, S.~T. and {Osborne}, P.~J. and {Altavilla}, G. and {Barstow}, M.~A. and {Brown}, A.~G.~A. and {Castellani}, M. and {Cowell}, S. and {De Luise}, F. and {Gilmore}, G. and {Giuffrida}, G. and {Hidalgo}, S. and {Holland}, G. and {Marinoni}, S. and {Pagani}, C. and {Piersimoni}, A.~M. and {Pulone}, L. and {Ragaini}, S. and {Rainer}, M. and {Richards}, P.~J. and {Sanna}, N. and {Walton}, N.~A. and {Weiler}, M. and {Yoldas}, A.},
        title = "{Gaia Early Data Release 3. Photometric content and validation}",
      journal = {\aap},
         year = 2021,
        month = may,
       volume = {649},
          eid = {A3},
        pages = {A3},
          doi = {10.1051/0004-6361/202039587},
archivePrefix = {arXiv},
       eprint = {2012.01916},
 primaryClass = {astro-ph.IM},
       adsurl = {https://ui.adsabs.harvard.edu/abs/2021A&A...649A...3R}
}

@ARTICLE{DR3-DPACP-185,
       author = {{Gaia Collaboration} and {Vallenari}, A. and {Brown}, A.~G.~A. and {Prusti}, T. and {de Bruijne}, J.~H.~J. and {Arenou}, F. and {et al.}},
        title = "{Gaia Data Release 3. Summary of the content and survey properties}",
      journal = {\aap},
         year = 2023,
        month = jun,
       volume = {674},
          eid = {A1},
        pages = {A1},
          doi = {10.1051/0004-6361/202243940},
archivePrefix = {arXiv},
       eprint = {2208.00211},
 primaryClass = {astro-ph.GA},
       adsurl = {https://ui.adsabs.harvard.edu/abs/2023A&A...674A...1G}
}

@ARTICLE{Braga-et-al-2018,
       author = {{Braga}, V.~F. and {Stetson}, P.~B. and {Bono}, G. and {Dall'Ora}, M. and {Ferraro}, I. and {Fiorentino}, G. and {Iannicola}, G. and {Marconi}, M. and {Marengo}, M. and {Monson}, A.~J. and {Neeley}, J. and {Persson}, S.~E. and {Beaton}, R.~L. and {Buonanno}, R. and {Calamida}, A. and {Castellani}, M. and {Di Carlo}, E. and {Fabrizio}, M. and {Freedman}, W.~L. and {Inno}, L. and {Madore}, B.~F. and {Magurno}, D. and {Marchetti}, E. and {Marinoni}, S. and {Marrese}, P. and {Matsunaga}, N. and {Minniti}, D. and {Monelli}, M. and {Nonino}, M. and {Piersimoni}, A.~M. and {Pietrinferni}, A. and {Prada-Moroni}, P. and {Pulone}, L. and {Stellingwerf}, R. and {Tognelli}, E. and {Walker}, A.~R. and {Valenti}, E. and {Zoccali}, M.},
        title = "{On the RR Lyrae Stars in Globulars. V. The Complete Near-infrared (JHK $_{ s }$) Census of {\ensuremath{\omega}} Centauri RR Lyrae Variables}",
      journal = {\aj},
         year = 2018,
        month = mar,
       volume = {155},
       number = {3},
          eid = {137},
        pages = {137},
          doi = {10.3847/1538-3881/aaadab},
archivePrefix = {arXiv},
       eprint = {1802.03578},
 primaryClass = {astro-ph.SR},
       adsurl = {https://ui.adsabs.harvard.edu/abs/2018AJ....155..137B}
}

@ARTICLE{Arellano-et-al-2011,
       author = {{Arellano Ferro}, A. and {Figuera Jaimes}, R. and {Giridhar}, Sunetra and {Bramich}, D.~M. and {Hern{\'a}ndez Santisteban}, J.~V. and {Kuppuswamy}, K.},
        title = "{Exploring the variable stars in the globular cluster NGC 5024 (M53): new RR Lyrae and SX Phoenicis stars*}",
      journal = {\mnras},
         year = 2011,
        month = sep,
       volume = {416},
       number = {3},
        pages = {2265-2284},
          doi = {10.1111/j.1365-2966.2011.19201.x},
archivePrefix = {arXiv},
       eprint = {1106.1880},
 primaryClass = {astro-ph.SR},
       adsurl = {https://ui.adsabs.harvard.edu/abs/2011MNRAS.416.2265A}
}

@ARTICLE{Arellano-et-al-2013,
       author = {{Arellano Ferro}, A. and {Bramich}, D.~M. and {Giridhar}, S. and {Figuera Jaimes}, R. and {Kains}, N. and {Kuppuswamy}, K.},
        title = "{Variable Stars in the Globular Cluster NGC 288: [Fe/H] and Distance}",
      journal = {\actaa},
         year = 2013,
        month = dec,
       volume = {63},
       number = {4},
        pages = {429-451},
archivePrefix = {arXiv},
       eprint = {1401.5476},
 primaryClass = {astro-ph.SR},
       adsurl = {https://ui.adsabs.harvard.edu/abs/2013AcA....63..429A}
}

@ARTICLE{Arellano-et-al-2014,
       author = {{Arellano Ferro}, A. and {Ahumada}, J.~A. and {Calder{\'o}n}, J.~H. and {Kains}, N.},
        title = "{Fourier Decomposition of RR Lyrae light curves and the SX Phe population in the central region of NGC 3201}",
      journal = {\rmxaa},
         year = 2014,
        month = oct,
       volume = {50},
        pages = {307-322},
archivePrefix = {arXiv},
       eprint = {1406.2635},
 primaryClass = {astro-ph.SR},
       adsurl = {https://ui.adsabs.harvard.edu/abs/2014RMxAA..50..307A}
}

@ARTICLE{Benko-et-al-2006,
       author = {{Benk{\H{o}}}, J.~M. and {Bakos}, G. {\'A}. and {Nuspl}, J.},
        title = "{Multicolour CCD photometry of the variable stars in globular cluster M3}",
      journal = {\mnras},
         year = 2006,
        month = nov,
       volume = {372},
       number = {4},
        pages = {1657-1674},
          doi = {10.1111/j.1365-2966.2006.10953.x},
archivePrefix = {arXiv},
       eprint = {astro-ph/0608409},
 primaryClass = {astro-ph},
       adsurl = {https://ui.adsabs.harvard.edu/abs/2006MNRAS.372.1657B}
}

@BOOK{Catelan-2015,
       author = {{Catelan}, M. and {Smith}, H.~A.},
        title = "{Pulsating Stars, Wiley-VCH}", 
         year = 2015,
       adsurl = {https://ui.adsabs.harvard.edu/abs/2015pust.book.....C}
}

@ARTICLE{Contreras-et-al-2010,
       author = {{Contreras}, R. and {Catelan}, M. and {Smith}, H.~A. and {Pritzl}, B.~J. and {Borissova}, J. and {Kuehn}, C.~A.},
        title = "{Time-series Photometry of Globular Clusters: M62 (NGC 6266), the Most RR Lyrae-rich Globular Cluster in the Galaxy?}",
      journal = {\aj},
         year = 2010,
        month = dec,
       volume = {140},
       number = {6},
        pages = {1766-1786},
          doi = {10.1088/0004-6256/140/6/1766},
archivePrefix = {arXiv},
       eprint = {1009.4206},
 primaryClass = {astro-ph.SR},
       adsurl = {https://ui.adsabs.harvard.edu/abs/2010AJ....140.1766C}
}

@ARTICLE{Corwin-et-al-2008,
       author = {{Corwin}, T. Michael and {Borissova}, J. and {Stetson}, Peter B. and {Catelan}, M. and {Smith}, Horace A. and {Kurtev}, R. and {Stephens}, Andrew W.},
        title = "{The Globular Cluster M15. I. Identification, Discovery, and Period Determination of Variable Stars}",
      journal = {\aj},
         year = 2008,
        month = apr,
       volume = {135},
       number = {4},
        pages = {1459-1473},
          doi = {10.1088/0004-6256/135/4/1459},
archivePrefix = {arXiv},
       eprint = {0802.2089},
 primaryClass = {astro-ph},
       adsurl = {https://ui.adsabs.harvard.edu/abs/2008AJ....135.1459C}
}

@ARTICLE{Cuffey-1966,
       author = {{Cuffey}, James},
        title = "{Light curves of three new variables in Messier 53}",
      journal = {\aj},
         year = 1966,
        month = aug,
       volume = {71},
        pages = {514},
          doi = {10.1086/109954},
       adsurl = {https://ui.adsabs.harvard.edu/abs/1966AJ.....71..514C}
}

@ARTICLE{Garofalo-et-al-2013,
       author = {{Garofalo}, Alessia and {Cusano}, Felice and {Clementini}, Gisella and {Ripepi}, Vincenzo and {Dall'Ora}, Massimo and {Moretti}, Maria Ida and {Coppola}, Giuseppina and {Musella}, Ilaria and {Marconi}, Marcella},
        title = "{Variable Stars in the Ultra-faint Dwarf Spheroidal Galaxy Ursa Major I}",
      journal = {\apj},
         year = 2013,
        month = apr,
       volume = {767},
       number = {1},
          eid = {62},
        pages = {62},
          doi = {10.1088/0004-637X/767/1/62},
archivePrefix = {arXiv},
       eprint = {1302.3230},
 primaryClass = {astro-ph.GA},
       adsurl = {https://ui.adsabs.harvard.edu/abs/2013ApJ...767...62G}
}

@ARTICLE{Goranskij-1976,
       author = {{Goranskij}, V.~P.},
        title = "{Period variations of RR Lyrae type variable stars in the globular cluster M53.}",
      journal = {Peremennye Zvezdy Prilozhenie},
         year = 1976,
        month = jan,
       volume = {3},
        pages = {1},
       adsurl = {https://ui.adsabs.harvard.edu/abs/1976PZP.....3....1G}
}

@ARTICLE{Kaluzny-et-al-1997,
       author = {{Kaluzny}, J. and {Krzeminski}, W. and {Nalezyty}, M.},
        title = "{New variable stars in the globular cluster NGC 288}",
      journal = {\aaps},
         year = 1997,
        month = oct,
       volume = {125},
        pages = {337-341},
          doi = {10.1051/aas:1997225},
       adsurl = {https://ui.adsabs.harvard.edu/abs/1997A&AS..125..337K}
}

@ARTICLE{Muraveva-et-al-2020,
       author = {{Muraveva}, Tatiana and {Clementini}, Gisella and {Garofalo}, Alessia and {Cusano}, Felice},
        title = "{A fresh look at the RR Lyrae population in the Draco dwarf spheroidal galaxy with Gaia}",
      journal = {\mnras},
         year = 2020,
        month = dec,
       volume = {499},
       number = {3},
        pages = {4040-4053},
          doi = {10.1093/mnras/staa2984},
archivePrefix = {arXiv},
       eprint = {2009.12191},
 primaryClass = {astro-ph.GA},
       adsurl = {https://ui.adsabs.harvard.edu/abs/2020MNRAS.499.4040M}
}

@ARTICLE{Layden-et-al-2003,
       author = {{Layden}, Andrew C. and {Sarajedini}, Ata},
        title = "{Photometry of the Globular Cluster NGC 3201 and Its Variable Stars}",
      journal = {\aj},
         year = 2003,
        month = jan,
       volume = {125},
       number = {1},
        pages = {208-223},
          doi = {10.1086/344948},
       adsurl = {https://ui.adsabs.harvard.edu/abs/2003AJ....125..208L}
}

@ARTICLE{Martinez-et-al-2016,
       author = {{Mart{\'\i}nez-V{\'a}zquez}, C.~E. and {Stetson}, P.~B. and {Monelli}, M. and {Bernard}, E.~J. and {Fiorentino}, G. and {Gallart}, C. and {Bono}, G. and {Cassisi}, S. and {Dall'Ora}, M. and {Ferraro}, I. and {Iannicola}, G. and {Walker}, A.~R.},
        title = "{Variable stars in Local Group Galaxies - II. Sculptor dSph}",
      journal = {\mnras},
         year = 2016,
        month = nov,
       volume = {462},
       number = {4},
        pages = {4349-4370},
          doi = {10.1093/mnras/stw1895},
archivePrefix = {arXiv},
       eprint = {1607.08518},
 primaryClass = {astro-ph.GA},
       adsurl = {https://ui.adsabs.harvard.edu/abs/2016MNRAS.462.4349M}
}

@ARTICLE{Martinez-et-al-2019,
       author = {{Mart{\'\i}nez-V{\'a}zquez}, C.~E. and {Vivas}, A.~K. and {Gurevich}, M. and {Walker}, A.~R. and {McCarthy}, M. and {Pace}, A.~B. and {Stringer}, K.~M. and {Santiago}, B. and {Hounsell}, R. and {Macri}, L. and {Li}, T.~S. and {Bechtol}, K. and {Riley}, A.~H. and {Kim}, A.~G. and {Simon}, J.~D. and {Drlica-Wagner}, A. and {Nadler}, E.~O. and {Marshall}, J.~L. and {Annis}, J. and {Avila}, S. and {Bertin}, E. and {Brooks}, D. and {Buckley-Geer}, E. and {Burke}, D.~L. and {Carnero Rosell}, A. and {Carrasco Kind}, M. and {da Costa}, L.~N. and {De Vicente}, J. and {Desai}, S. and {Diehl}, H.~T. and {Doel}, P. and {Everett}, S. and {Frieman}, J. and {Garc{\'\i}a-Bellido}, J. and {Gaztanaga}, E. and {Gruen}, D. and {Gruendl}, R.~A. and {Gschwend}, J. and {Gutierrez}, G. and {Hollowood}, D.~L. and {Honscheid}, K. and {James}, D.~J. and {Kuehn}, K. and {Kuropatkin}, N. and {Maia}, M.~A.~G. and {Menanteau}, F. and {Miller}, C.~J. and {Miquel}, R. and {Paz-Chinch{\'o}n}, F. and {Plazas}, A.~A. and {Sanchez}, E. and {Scarpine}, V. and {Serrano}, S. and {Sevilla-Noarbe}, I. and {Smith}, M. and {Soares-Santos}, M. and {Sobreira}, F. and {Swanson}, M.~E.~C. and {Tarle}, G. and {Vikram}, V. and {DES Collaboration}},
        title = "{Search for RR Lyrae stars in DES ultrafaint systems: Grus I, Kim 2, Phoenix II, and Grus II}",
      journal = {\mnras},
         year = 2019,
        month = dec,
       volume = {490},
       number = {2},
        pages = {2183-2199},
          doi = {10.1093/mnras/stz2609},
archivePrefix = {arXiv},
       eprint = {1909.06308},
 primaryClass = {astro-ph.GA},
       adsurl = {https://ui.adsabs.harvard.edu/abs/2019MNRAS.490.2183M}
}

@ARTICLE{Salinas-et-al-2016,
       author = {{Salinas}, R. and {Contreras Ramos}, R. and {Strader}, J. and {Hakala}, P. and {Catelan}, M. and {Peacock}, M.~B. and {Simunovic}, M.},
        title = "{An AO-assisted Variability Study of Four Globular Clusters}",
      journal = {\aj},
         year = 2016,
        month = sep,
       volume = {152},
       number = {3},
          eid = {55},
        pages = {55},
          doi = {10.3847/0004-6256/152/3/55},
archivePrefix = {arXiv},
       eprint = {1605.06517},
 primaryClass = {astro-ph.SR},
       adsurl = {https://ui.adsabs.harvard.edu/abs/2016AJ....152...55S}
}

@ARTICLE{Walker-1998,
       author = {{Walker}, Alistair R.},
        title = "{CCD Photometry of Galactic Globular Clusters. IV. The NGC 1851 RR Lyrae Variables}",
      journal = {\aj},
         year = 1998,
        month = jul,
       volume = {116},
       number = {1},
        pages = {220-236},
          doi = {10.1086/300432},
archivePrefix = {arXiv},
       eprint = {astro-ph/9804339},
 primaryClass = {astro-ph},
       adsurl = {https://ui.adsabs.harvard.edu/abs/1998AJ....116..220W}
}

@ARTICLE{Wlaker-et-al-1996AJ,
       author = {{Walker}, Alistair R. and {Nemec}, James M.},
        title = "{CCD Photometry of Galactic Globular Clusters.III.IC 4499}",
      journal = {\aj},
         year = 1996,
        month = nov,
       volume = {112},
        pages = {2026},
          doi = {10.1086/118161},
       adsurl = {https://ui.adsabs.harvard.edu/abs/1996AJ....112.2026W}
}

@ARTICLE{1992ApJ...396..219C,
       author = {{Cacciari}, C. and {Clementini}, G. and {Fernley}, J.~A.},
        title = "{On the Absolute Magnitude of RR Lyrae Stars: UU Ceti, RV Phoenicis, and W Tucanae}",
      journal = {\apj},
         year = 1992,
        month = sep,
       volume = {396},
        pages = {219},
          doi = {10.1086/171711},
       adsurl = {https://ui.adsabs.harvard.edu/abs/1992ApJ...396..219C}
}

@ARTICLE{1907AN....175..325B,
       author = {{Bla{\v{z}}ko}, S.},
        title = "{Mitteilung {\"u}ber ver{\"a}nderliche Sterne}",
      journal = {Astronomische Nachrichten},
         year = 1907,
        month = aug,
       volume = {175},
        pages = {325},
          doi = {10.1002/asna.19071752002},
       adsurl = {https://ui.adsabs.harvard.edu/abs/1907AN....175..325B}
}

@ARTICLE{2015ApJ...808...50M,
       author = {{Marconi}, M. and {Coppola}, G. and {Bono}, G. and {Braga}, V. and {Pietrinferni}, A. and {Buonanno}, R. and {Castellani}, M. and {Musella}, I. and {Ripepi}, V. and {Stellingwerf}, R.~F.},
        title = "{On a New Theoretical Framework for RR Lyrae Stars. I. The Metallicity Dependence}",
      journal = {\apj},
         year = 2015,
        month = jul,
       volume = {808},
       number = {1},
          eid = {50},
        pages = {50},
          doi = {10.1088/0004-637X/808/1/50},
archivePrefix = {arXiv},
       eprint = {1505.02531},
 primaryClass = {astro-ph.SR},
       adsurl = {https://ui.adsabs.harvard.edu/abs/2015ApJ...808...50M}
}

@ARTICLE{Clementini-2023,
       author = {{Clementini}, G. and {Ripepi}, V. and {Garofalo}, A. and {Molinaro}, R. and {Muraveva}, T. and {Leccia}, S. and {Rimoldini}, L. and {Holl}, B. and {Jevardat de Fombelle}, G. and {Sartoretti}, P. and {Marchal}, O. and {Audard}, M. and {Nienartowicz}, K. and {Andrae}, R. and {Marconi}, M. and {Szabados}, L. and {Evans}, D.~W. and {Lecoeur-Taibi}, I. and {Mowlavi}, N. and {Musella}, I. and {Eyer}, L.},
        title = "{Gaia Data Release 3. Specific processing and validation of all-sky RR Lyrae and Cepheid stars: The RR Lyrae sample}",
      journal = {\aap},
         year = {2023a},
        month = jun,
       volume = {674},
          eid = {A18},
        pages = {A18},
          doi = {10.1051/0004-6361/202243964},
archivePrefix = {arXiv},
       eprint = {2206.06278},
 primaryClass = {astro-ph.SR},
       adsurl = {https://ui.adsabs.harvard.edu/abs/2023A&A...674A..18C}
}

@ARTICLE{Muraveva2025,
       author = {{Muraveva}, T. and {Bellazzini}, M. and {Garofalo}, A. and {Clementini}, G. and {Monti}, L. and {Valentini}, M.~L.},
        title = "{Exploring the Sagittarius stream with RR Lyrae stars from Gaia Data Release 3}",
      journal = {\aap},
         year = 2025,
        month = sep,
       volume = {701},
          eid = {A228},
        pages = {A228},
          doi = {10.1051/0004-6361/202555670},
archivePrefix = {arXiv},
       eprint = {2505.20165},
 primaryClass = {astro-ph.GA},
       adsurl = {https://ui.adsabs.harvard.edu/abs/2025A&A...701A.228M}
}

@article{DR4-DPACP-304,
	author = {{Monti}, L. and {Clementini}, G. and {Garofalo}, A. and  {Muraveva}, T.},
	title = "{CU7 Methodology Paper:  MACCHININOS - MAchine-learning Cascade Classification via HIerarchical Nested INference On variable Stars}",
	year = 2026,
	journal = {in prep.}
}

@ARTICLE{Pietrzynski-2019,
       author = {{Pietrzy{\'n}ski}, G. and {Graczyk}, D. and {Gallenne}, A. and {Gieren}, W. and {Thompson}, I.~B. and {Pilecki}, B. and {Karczmarek}, P. and {G{\'o}rski}, M. and {Suchomska}, K. and {Taormina}, M. and {Zgirski}, B. and {Wielg{\'o}rski}, P. and {Ko{\l}aczkowski}, Z. and {Konorski}, P. and {Villanova}, S. and {Nardetto}, N. and {Kervella}, P. and {Bresolin}, F. and {Kudritzki}, R.~P. and {Storm}, J. and {Smolec}, R. and {Narloch}, W.},
        title = "{A distance to the Large Magellanic Cloud that is precise to one per cent}",
      journal = {\nat},
         year = 2019,
        month = mar,
       volume = {567},
       number = {7747},
        pages = {200-203},
          doi = {10.1038/s41586-019-0999-4},
archivePrefix = {arXiv},
       eprint = {1903.08096},
 primaryClass = {astro-ph.GA},
       adsurl = {https://ui.adsabs.harvard.edu/abs/2019Natur.567..200P}
}

@ARTICLE{Graczyk-2020,
       author = {{Graczyk}, Dariusz and {Pietrzy{\'n}ski}, Grzegorz and {Thompson}, Ian B. and {Gieren}, Wolfgang and {Zgirski}, Bart{\l}omiej and {Villanova}, Sandro and {G{\'o}rski}, Marek and {Wielg{\'o}rski}, Piotr and {Karczmarek}, Paulina and {Narloch}, Weronika and {Pilecki}, Bogumi{\l} and {Taormina}, Monica and {Smolec}, Rados{\l}aw and {Suchomska}, Ksenia and {Gallenne}, Alexandre and {Nardetto}, Nicolas and {Storm}, Jesper and {Kudritzki}, Rolf-Peter and {Ka{\l}uszy{\'n}ski}, Miko{\l}aj and {Pych}, Wojciech},
        title = "{A Distance Determination to the Small Magellanic Cloud with an Accuracy of Better than Two Percent Based on Late-type Eclipsing Binary Stars}",
      journal = {\apj},
         year = 2020,
        month = nov,
       volume = {904},
       number = {1},
          eid = {13},
        pages = {13},
          doi = {10.3847/1538-4357/abbb2b},
archivePrefix = {arXiv},
       eprint = {2010.08754},
 primaryClass = {astro-ph.GA},
       adsurl = {https://ui.adsabs.harvard.edu/abs/2020ApJ...904...13G}
}

@ARTICLE{Huang-2021,
       author = {{Huang}, Yang and {Yuan}, Haibo and {Li}, Chengyuan and {Wolf}, Christian and {Onken}, Christopher A. and {Beers}, Timothy C. and {Casagrande}, Luca and {Mackey}, Dougal and {Da Costa}, Gary S. and {Bland-Hawthorn}, Joss and {Stello}, Dennis and {Nordlander}, Thomas and {Ting}, Yuan-Sen and {Buder}, Sven and {Sharma}, Sanjib and {Liu}, Xiaowei},
        title = "{Milky Way Tomography with the SkyMapper Southern Survey. II. Photometric Recalibration of SMSS DR2}",
      journal = {\apj},
         year = 2021,
        month = feb,
       volume = {907},
       number = {2},
          eid = {68},
        pages = {68},
          doi = {10.3847/1538-4357/abca37},
archivePrefix = {arXiv},
       eprint = {2011.07172},
 primaryClass = {astro-ph.GA},
       adsurl = {https://ui.adsabs.harvard.edu/abs/2021ApJ...907...68H}
}

@ARTICLE{Garofalo-2025,
       author = {{Garofalo}, A. and {Clementini}, G. and {Cusano}, F. and {Muraveva}, T. and {Monti}, L.},
        title = "{Give to Ursa Minor what is Ursa Minor's: An updated census of the RR Lyrae population in the Ursa Minor dwarf galaxy based on Gaia DR3}",
      journal = {\aap},
         year = 2025,
        month = mar,
       volume = {695},
          eid = {A88},
        pages = {A88},
          doi = {10.1051/0004-6361/202452619},
archivePrefix = {arXiv},
       eprint = {2410.12433},
 primaryClass = {astro-ph.GA},
       adsurl = {https://ui.adsabs.harvard.edu/abs/2025A&A...695A..88G}
}

@ARTICLE{Pietrukowicz-2015,
       author = {{Pietrukowicz}, P. and {Koz{\l}owski}, S. and {Skowron}, J. and {Soszy{\'n}ski}, I. and {Udalski}, A. and {Poleski}, R. and {Wyrzykowski}, {\L}. and {Szyma{\'n}ski}, M.~K. and {Pietrzy{\'n}ski}, G. and {Ulaczyk}, K. and et al.},
        title = "{Deciphering the 3D Structure of the Old Galactic Bulge from the OGLE RR Lyrae Stars}",
      journal = {\apj},
         year = 2015,
        month = oct,
       volume = {811},
       number = {2},
          eid = {113},
        pages = {113},
          doi = {10.1088/0004-637X/811/2/113},
archivePrefix = {arXiv},
       eprint = {1412.4121},
 primaryClass = {astro-ph.GA},
       adsurl = {https://ui.adsabs.harvard.edu/abs/2015ApJ...811..113P}
}

@ARTICLE{Cristi-Cambiaso-2026,
       author = {{Cristi-Cambiaso}, N. and {Navarrete}, C. and {Catelan}, M. and {Zoccali}, M. and {Quezada}, C.},
        title = "{A clustering-based search for substructures in the Galactic plane and bulge using RR Lyrae stars as tracers}",
      journal = {\aap},
         year = 2026,
        month = feb,
       volume = {706},
          eid = {A298},
        pages = {A298},
          doi = {10.1051/0004-6361/202556821},
archivePrefix = {arXiv},
       eprint = {2512.23846},
 primaryClass = {astro-ph.GA},
       adsurl = {https://ui.adsabs.harvard.edu/abs/2026A&A...706A.298C}
}

@ARTICLE{Monti-2026,
       author = {{Monti}, Lorenzo and {Muraveva}, Tatiana and {Sheridan}, Brian and {Massari}, Davide and {Garofalo}, Alessia and {Clementini}, Gisella and {Michelucci}, Umberto},
        title = "{CLiMB: A domain-informed novelty detection clustering framework for galactic archaeology and scientific discovery}",
      journal = {Astronomy and Computing},
         year = 2026,
        month = jul,
       volume = {56},
          eid = {101118},
        pages = {101118},
          doi = {10.1016/j.ascom.2026.101118},
       adsurl = {https://ui.adsabs.harvard.edu/abs/2026A&C....5601118M}
}

@article{DR4-DPACP-275,
	author = {{Ripepi}, V. and {Molinaro}, S. and {Clementini}, G. and {Leccia}, S. and {Marconi}, M. and {Garofalo}, A. and {Moln{\'a}r}, L. and {Musella}, I. and {Plachy}, E. and {Sartoretti}, P. and {Szabados}, L. and {Trentin}, E. and {Audard}, M. and {Chaudet}, C. and {Chornay}, N. and {Holl}, B. and {Jevardat de Fombelle}, G. and {Mowlavi}, N. and {Nienartowicz}, K. and {Rimoldini}, L. and {Garc{\'i}a-Lario}, P. and {Gavras}, P. and {Evans}, D.~W. and {Riello}, M. and {Eyer}, L.},
	title = "{Gaia Data Release 4: Specific processing and validation of all-sky RR Lyrae and Cepheid stars - The Cepheid sample}",
	year = 2026,
	  journal = {\aap},
    volume = {accepted}
}
%

\begin{appendix}
\section{Comparison of the \textit{Gaia} DR4 $RV$ curves  of  four  bright  RRL   stars, with  their high-accuracy $RV$ curves from the literature 
~~~~~(see Sect.~\ref{sec:RV-SOS-processing})}
  \begin{figure}[htbp]
   \centering
   \includegraphics[scale=0.35]{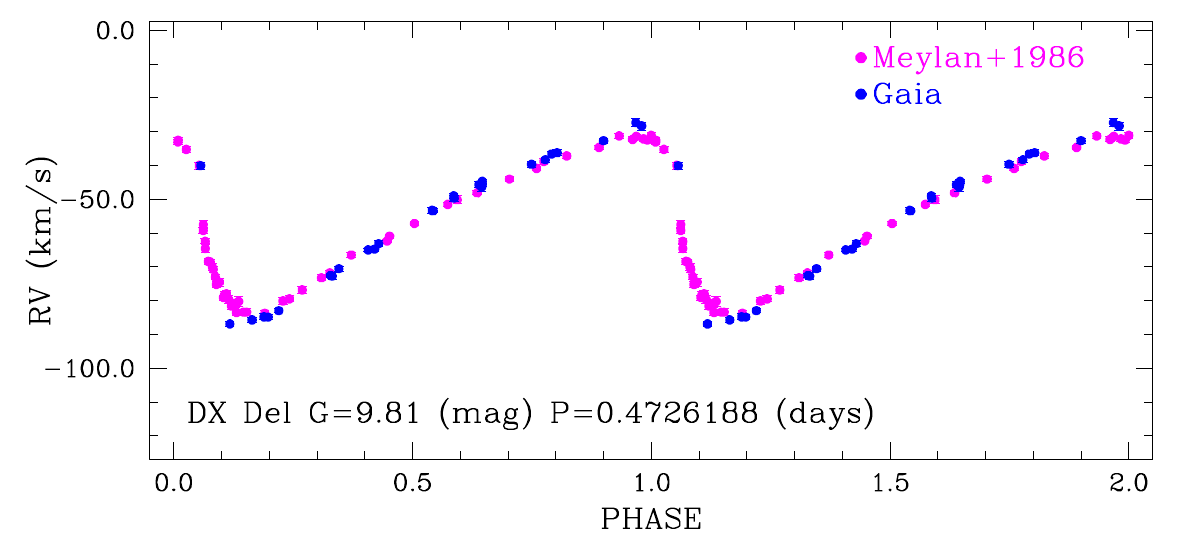}
   \includegraphics[scale=0.35]{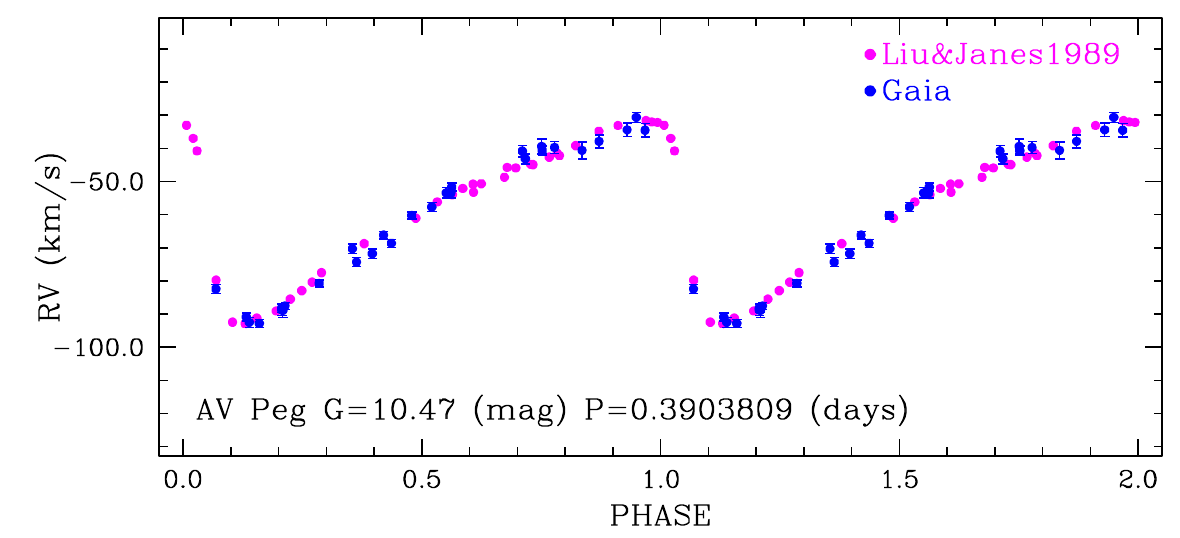}
   \includegraphics[scale=0.34]{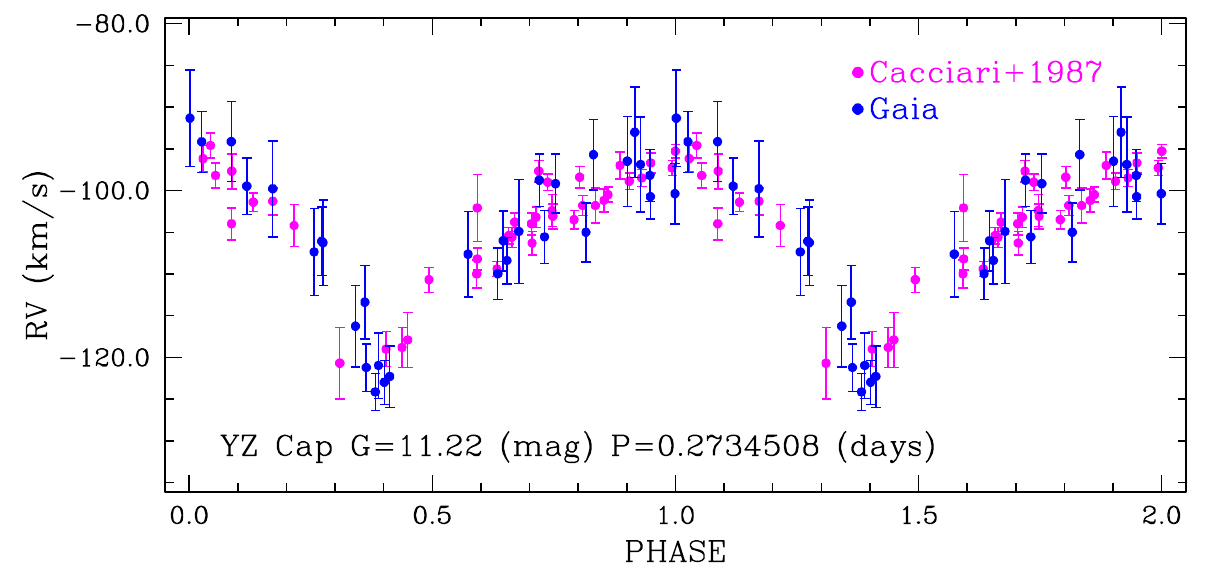}
   \includegraphics[scale=0.36]{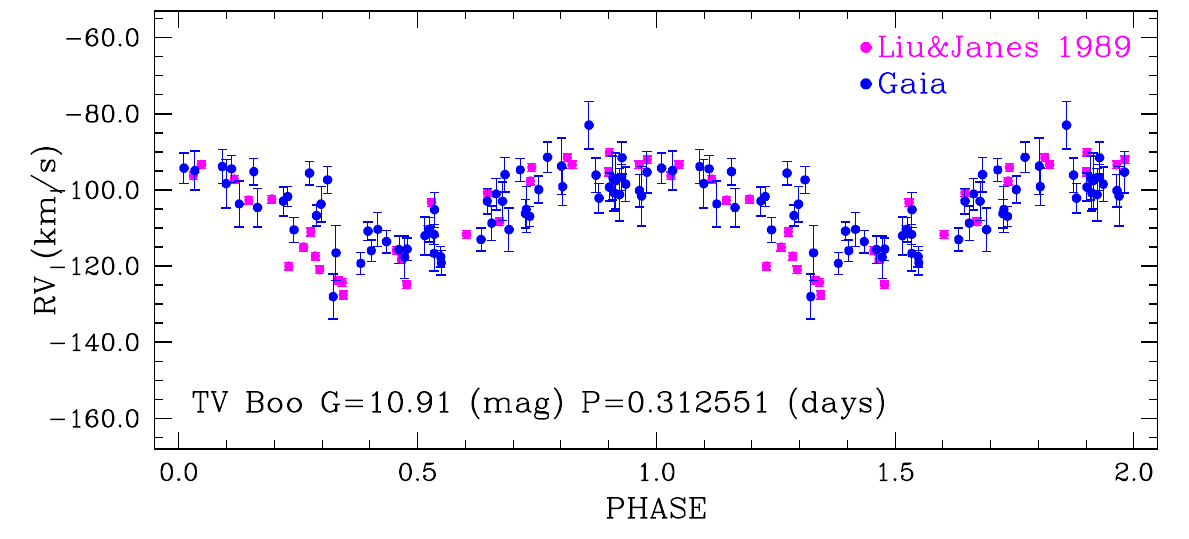}
   \caption{Comparison of the \textit{Gaia} DR4 RVS radial velocities (filled blue circles) with literature $RV$ datasets (filled magenta circles) for, from top to bottom, the fundamental mode RRL star DX~Delphinis (\textit{Gaia} DR4 source\_id 1760981190300823808), AV~Pegasi (1793460115244988800) and the
   RRc stars YZ~Capricorni (\textit{Gaia} DR4 source\_id 6884361748289023488) and TV~Bootes  (1492230556717187456).  
   We also show the pulsation period (as re-derived in our analysis) and the intensity-averaged $G$-band mean magnitude of each star (as derived by the SOS Cep\&RRL pipeline).   
   No shift has been applied to the data.}
    \label{fig:RRlyr-curves-DX-AV}%
    \end{figure}
    \vfill\eject

\section{Light and $RV$ curves of RR Lyr}
\begin{figure}[!htbp]
   \centering
   \includegraphics[scale=0.82]
   {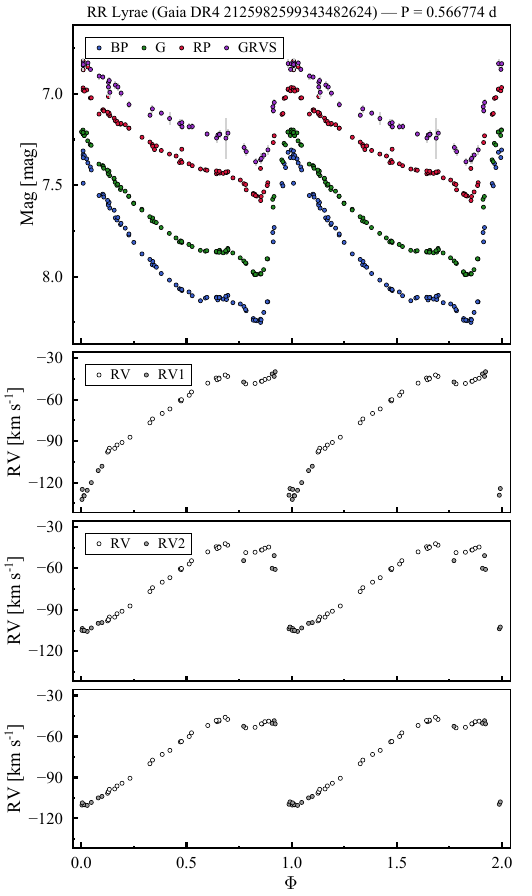}
   \caption{\textit{Gaia} DR4 $G$, $G_\mathrm{BP}$, $G_\mathrm{RP}$ and $G_\mathrm{RVS}$ light and $RV$ curves of RR~Lyr. Three $RV$ panels are shown because 14 RVS spectra of RR~Lyr, covering the phase interval $0.75 \lesssim \Phi \lesssim 1.12$, were flagged as double-lined, with two distinct radial velocities ($RV1$ and $RV2$) measured by the spectroscopic processing pipeline. The third panel from the bottom shows the $RV$ curve obtained by combining the 14 $RV1$ measurements (filled circles) with the single-lined $RV$ values (open circles) covering the rest of the pulsation cycle, whereas the second panel displays the curve obtained when replacing $RV1$ with $RV2$. The two $RV$ curves appear to have significantly different amplitudes; however, this discrepancy is an artifact. As discussed in Sect.~\ref{sec:protoype}, the double-lined detection is spurious, resulting from line-profile variations over the pulsation cycle rather than from a stellar companion. For these 14 transits, one should adopt the radial velocities derived under the single-star hypothesis (\texttt{radial\_velocity\_single} in \texttt{rvs\_epoch\_parameters\_double}), which are computed using a slightly different method \citep[TodCorLight;][]{DR4-DPACP-241}. Although these values (filled circles) are on average $3.6~\mathrm{km\,s^{-1}}$ more negative than the standard epoch $RV$s for the remaining 30 transits (open circles), they yield the clean RR~Lyr $RV$ curve shown in the bottom panel.} 
   \label{fig:RRlyr-curves}%
   \end{figure} 
   \vfill

\section{Trend plots for RRL stars flagged as non-single sources by the \textit{Gaia} DR4 Non-Single-Star (NSS) processing pipeline}

\begin{figure*}[!htbp]
    \centering
    \includegraphics[page=1, scale=0.985]{ 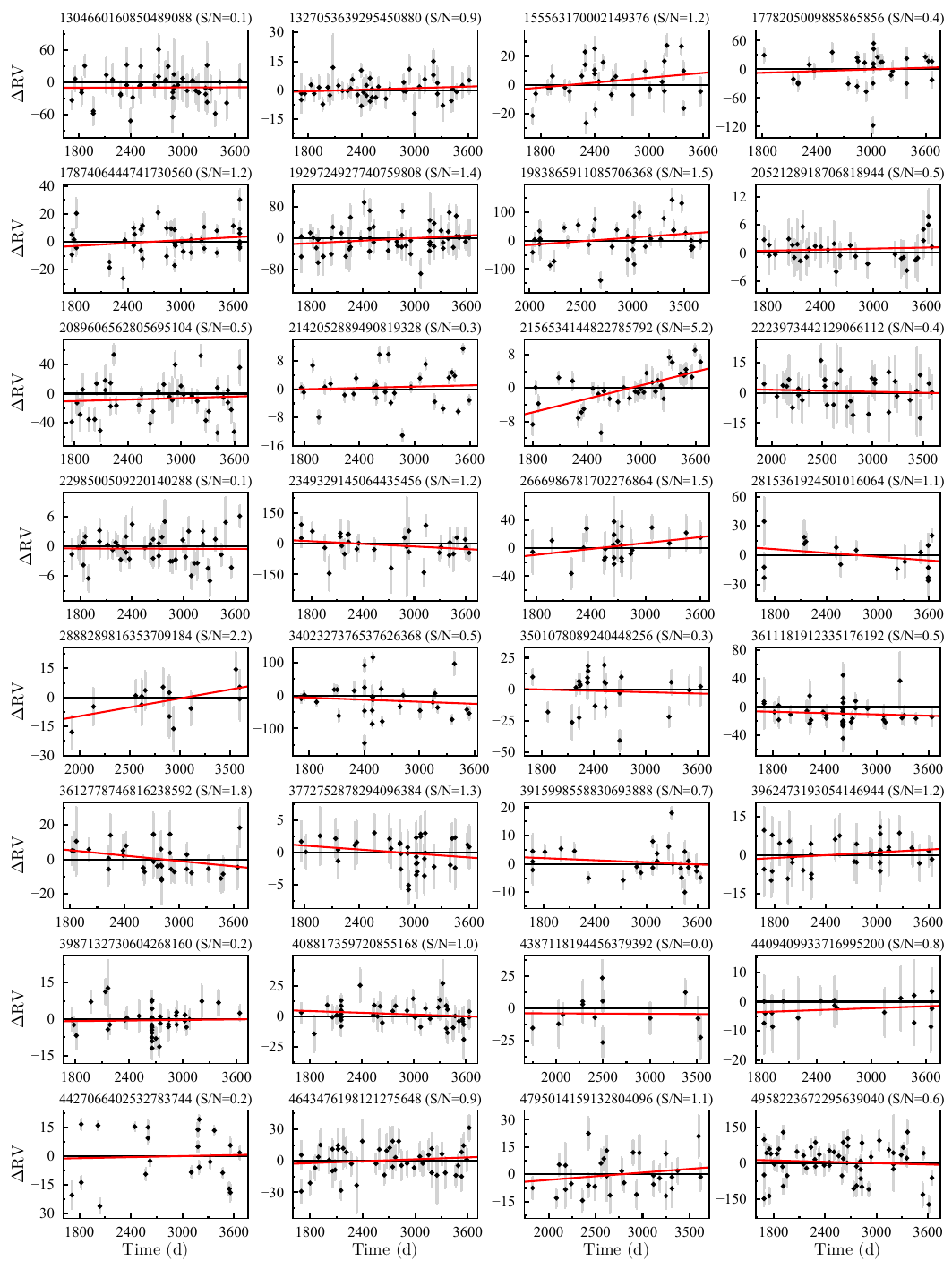}
    \caption{Trend analysis for 32  RRL stars in the DR4 NSS list. In each panel the residuals with respect to the $RV$ curve modelled with a truncated Fourier series with 2 harmonics are plotted against time, with Time=(BJD-2455197.5).  The \textit{Gaia} DR4 source\_id and the S/N ratio (see Sect.~\ref{sec:binarity} for its definitions) of each source are reported in the label at the top of each panel.}\label{fig:trends-32}
\end{figure*}

\begin{figure*}[!htbp]
    \centering
    \includegraphics[page=2, trim=0cm 5.2cm 0.0cm 0cm, clip, scale=0.985]{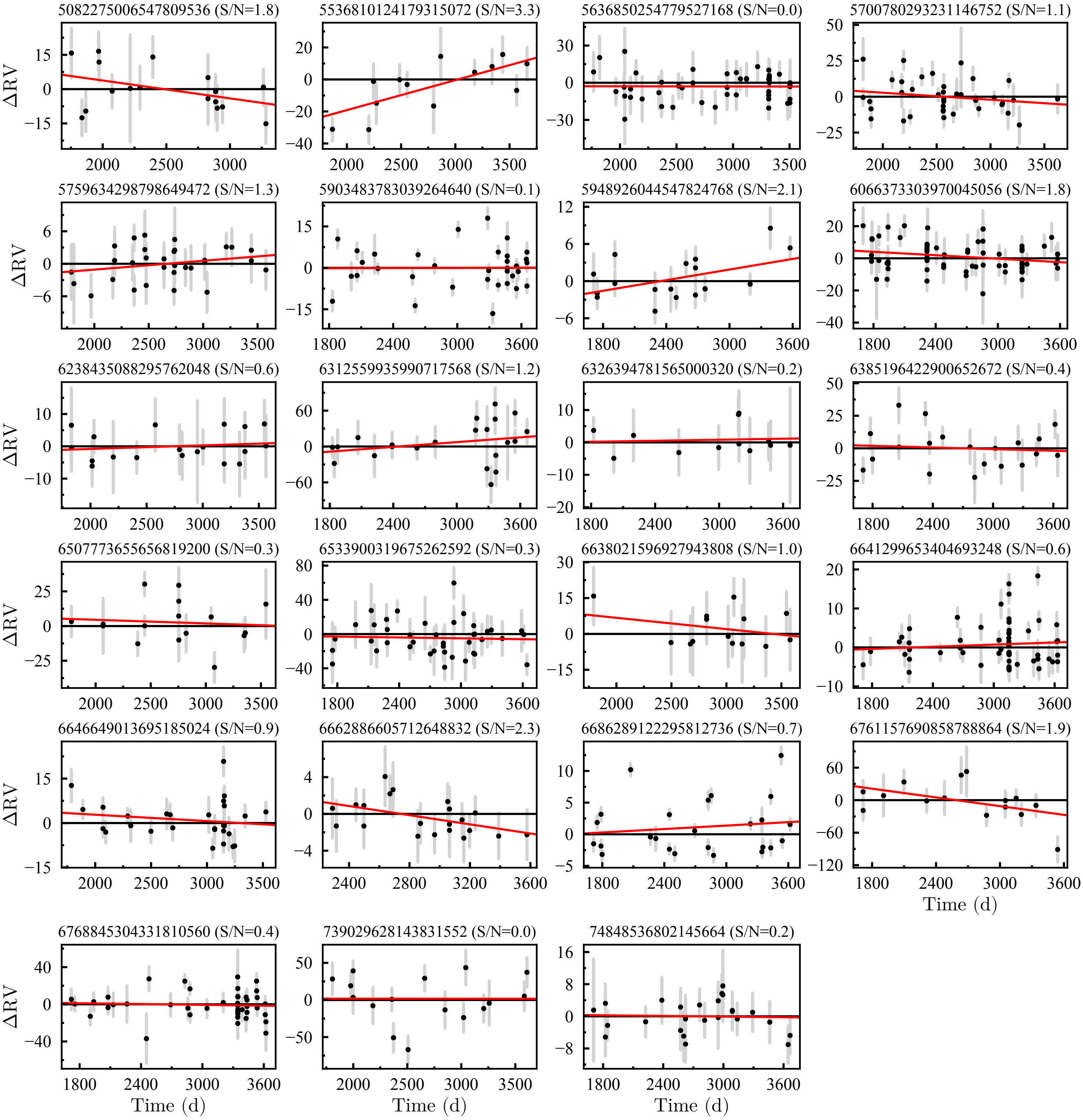}
    \caption{Same as in Fig.~\ref{fig:trends-32} for further 23  RRL stars in the DR4 NSS list.}\label{fig:trends-23}
\end{figure*}
\vfill

\section{Overlaps and other issues}
\subsection{Overlaps between RR~Lyrae stars and Cepheids in DR4}
We provide in Table~\ref{tab:doubleMembership} a list of 364 RRL star candidates in the \textit{Gaia} DR4 \texttt{vari\_rrlyrae} table that overlap with Cepheid candidates in the \texttt{vari\_cepheid} table \citep{DR4-DPACP-275}. 
\begin{table*}[!htbp]
\tiny
\caption{The 364 sources with double membership as RRL stars and Cepheids.}
\label{tab:doubleMembership}
\centering

\begin{tabular}{rrrccccc}
\hline\hline
\noalign{\smallskip}
\texttt{\textit{Gaia} DR4 source\_id} & \texttt{RA (deg)} & \texttt{Dec (deg)} & 
RR Lyrae Type & Blazhko Flag& 
Region & Cepheid Class
\\
\noalign{\smallskip}
\hline
\noalign{\smallskip}
  384178781610162432 & 2.07267 & 41.88309 & RRab  & false &  
  All Sky & ACEP\_1O \\
2308982699026678784 & 3.87269 & $-$35.75562& RRab & false&  
All Sky& RRL\\ 
4630095936181607808 & 6.44312 & $-$82.35349&
RRab & false&  
All Sky & DCEP\_1O2O\\
  4902146616477141120 & 8.65113 & $-$60.84073& RRab & false &
  All Sky & ACEP\_1O &  \\
  4703692983937248384 & 10.22358 & $-$67.60388& RRab & false & All Sky& ACEP\_1O \\
\hline
\end{tabular}
\tablefoot{The RR Lyrae Type can be RRab, RRc, and RRd or aRR68/aRR59 for fundamental, first overtone, and classic or anomalous double-mode pulsators, respectively. The Blazhko flag (Boolean) `True' means that the RRL star branch of the SOS Cep\&RRL pipeline detected the Blazhko effect in the specific object. Only the first five lines are shown to guide the reader as regards the table content. The entire version of the table will be published at CDS (Centre de Données astronomiques de Strasbourg, https://cds.u-strasbg.fr/).}
\end{table*}

\subsection{Lists of RRL stars misclassified in type, with unreliable parameters, and other issues}\label{sec:missclass}
Table~\ref{tab:combined_sample} lists RRL stars with a wrong classification in type in the \texttt{vari\_rrlyrae} table (upper part); with unreliable parallaxes or a wrong location in the HR diagram (middle part); and rejected or false RRL stars (bottom par).\\ 

\begin{table*}[!htbp]
\caption{Comparison between pipeline classification, classification in the literature, and reclassification for selected targets$^{(*)}$.
}
\label{tab:combined_sample}
\centering
\small
\resizebox{\textwidth}{!}{%
\begin{tabular}{r r c c c c c c l c p{3.2cm}}
\hline\hline
\noalign{\smallskip}
\multicolumn{11}{c}{\textbf{RRL stars reclassified}} \\
\noalign{\smallskip}\hline\noalign{\smallskip}
\texttt{\textit{Gaia} DR4 source\_id} & \multicolumn{2}{c}{\texttt{SOS best\_classification}} & \multicolumn{2}{c}{Literature} & \multicolumn{2}{c}{Reclassification} & $\texttt{phi\_rise}$ & \multicolumn{3}{p{6.5cm}}{Notes} \\
\hline\noalign{\smallskip}
5815008831122635520 & \multicolumn{2}{c}{RRc} & \multicolumn{2}{c}{RRab} & \multicolumn{2}{c}{RRab} & 0.206 & \multicolumn{3}{p{6.5cm}}{RW~TrA} \\
524535426630702464  & \multicolumn{2}{c}{RRc} & \multicolumn{2}{c}{RRab} & \multicolumn{2}{c}{RRab} & 0.334 & \multicolumn{3}{p{6.5cm}}{V1057-Cas} \\
6750122648534747392 & \multicolumn{2}{c}{RRc} & \multicolumn{2}{c}{RRL} & \multicolumn{2}{c}{RRab} & 0.259 & \multicolumn{3}{p{6.5cm}}{V4424 Sgr} \\
3430736313165934848& \multicolumn{2}{c}{RRc} & \multicolumn{2}{c}{SB} & \multicolumn{2}{c}{EB?/RRL?} & 0.356 & \multicolumn{3}{p{6.5cm}}{\textit{Gaia} {DR3 Spectroscopic binary$^{(**)}$}}\\
4539434124372063744&\multicolumn{2}{c}{RRc} & \multicolumn{2}{c}{RRL} & \multicolumn{2}{c}{RRab} & 0.249 & \multicolumn{3}{p{6.5cm}}{CN Lyr}\\
169789235561764992& \multicolumn{2}{c}{RRc} & \multicolumn{2}{c}{RRL} & \multicolumn{2}{c}{RRab} & 0.291 & \multicolumn{3}{p{6.5cm}}{ATO J062.7697+32.8699}\\
4150979586882191360& \multicolumn{2}{c}{RRc} & \multicolumn{2}{c}{RRL} & \multicolumn{2}{c}{RRab} & 0.259 & \multicolumn{3}{p{6.5cm}}{ATO J270.9547-11.8099}\\
1860548947533878016 &\multicolumn{2}{c}{RRc} & \multicolumn{2}{c}{RRL} & \multicolumn{2}{c}{RRab} & 0.178 & \multicolumn{3}{p{6.5cm}}{ATO J306.5307+29.9433}\\
2225236750929903616&\multicolumn{2}{c}{RRc} & \multicolumn{2}{c}{RRL} & \multicolumn{2}{c}{RRab} & 0.292 & \multicolumn{3}{p{6.5cm}}{ZTF J224042.25+682250.1}\\
2934307882678436992&\multicolumn{2}{c}{RRc} & \multicolumn{2}{c}{RRL} & \multicolumn{2}{c}{RRab} & 0.272 & \multicolumn{3}{p{6.5cm}}{ATO J107.1821-18.4130}\\
3352538913055092736&\multicolumn{2}{c}{RRc} & \multicolumn{2}{c}{RRL} & \multicolumn{2}{c}{RRab} & 0.295 & \multicolumn{3}{p{6.5cm}}{ATO J101.8732+13.0675}\\
4081044874887484416&\multicolumn{2}{c}{RRc} & \multicolumn{2}{c}{RRL} & \multicolumn{2}{c}{RRab} & 0.327 & \multicolumn{3}{p{6.5cm}}{V1118 Sgr}\\
4088906829722814592&\multicolumn{2}{c}{RRc} & \multicolumn{2}{c}{RRL} & \multicolumn{2}{c}{RRab} & 0.208 & \multicolumn{3}{p{6.5cm}}{ATO J287.7119-15.6476}\\
4090995249027736192&\multicolumn{2}{c}{RRc} & \multicolumn{2}{c}{RRL} & \multicolumn{2}{c}{RRab} & 0.234 & \multicolumn{3}{p{6.5cm}}{V1176 Sgr}\\
4093570885020188416&\multicolumn{2}{c}{RRc} & \multicolumn{2}{c}{RRL} & \multicolumn{2}{c}{RRab} & 0.208 & \multicolumn{3}{p{6.5cm}}{OGLE BLG-RRLYR-61768}\\
4107831452149044864&\multicolumn{2}{c}{RRc} & \multicolumn{2}{c}{RRL} & \multicolumn{2}{c}{RRab} & 0.197 & \multicolumn{3}{p{6.5cm}}{OGLE BLG-RRLYR-45793}\\
4202307229228712832&\multicolumn{2}{c}{RRc} & \multicolumn{2}{c}{RRL} & \multicolumn{2}{c}{RRab} & 0.222 & \multicolumn{3}{p{6.5cm}}{ATO J284.0887-10.4678}\\
4262122341066421888&\multicolumn{2}{c}{RRc} & \multicolumn{2}{c}{RRL} & \multicolumn{2}{c}{RRab} & 0.240 & \multicolumn{3}{p{6.5cm}}{OGLE GD-RRLYR-9825}\\
4320335060841169024&\multicolumn{2}{c}{RRc} & \multicolumn{2}{c}{RRL} & \multicolumn{2}{c}{RRab} & 0.229 & \multicolumn{3}{p{6.5cm}}{ATO J289.1317+14.7556}\\
4517103043233939072&\multicolumn{2}{c}{RRc} & \multicolumn{2}{c}{RRL} & \multicolumn{2}{c}{RRab} & 0.218 & \multicolumn{3}{p{6.5cm}}{ATO J289.6355+21.7893}\\
5522795439740797696&\multicolumn{2}{c}{RRc} & \multicolumn{2}{c}{--} & \multicolumn{2}{c}{~~RRab?} & 0.274 & \multicolumn{3}{p{6.5cm}}{Not in DR3$^{(**)}$}\\
5545448609080597120&\multicolumn{2}{c}{RRc} & \multicolumn{2}{c}{RRL} & \multicolumn{2}{c}{RRab} & 0.222 & \multicolumn{3}{p{6.5cm}}{OGLE GD-RRLYR-580}\\
5858470494235960704&\multicolumn{2}{c}{RRc} & \multicolumn{2}{c}{RRL} & \multicolumn{2}{c}{RRab} & 0.230 & \multicolumn{3}{p{6.5cm}}{OGLE GD-RRLYR-2700}\\
5858821792586610432&\multicolumn{2}{c}{RRc} & \multicolumn{2}{c}{RRL} & \multicolumn{2}{c}{RRab} & 0.312 & \multicolumn{3}{p{6.5cm}}{OGLE GD-RRLYR-2921}\\
5897991585019534080&\multicolumn{2}{c}{RRc} & \multicolumn{2}{c}{RRL} & \multicolumn{2}{c}{RRab} & 0.308 & \multicolumn{3}{p{6.5cm}}{Gaia DR3 5897991585019534080}\\
5937220545051922816&\multicolumn{2}{c}{RRc} & \multicolumn{2}{c}{RRL} & \multicolumn{2}{c}{RRab} & 0.232 & \multicolumn{3}{p{6.5cm}}{OGLE GD-RRLYR-6985}\\
5938370256236696704&\multicolumn{2}{c}{RRc} & \multicolumn{2}{c}{RRL} & \multicolumn{2}{c}{RRab} & 0.234 & \multicolumn{3}{p{6.5cm}}{OGLE GD-RRLYR-7695}\\
4297554691689496192 & \multicolumn{2}{c}{RRc} & \multicolumn{2}{c}{RRab} & \multicolumn{2}{c}{RRab} & 0.203 & \multicolumn{3}{p{6.5cm}}{V1070 Aql} \\
1826975050760883072 & \multicolumn{2}{c}{RRc} & \multicolumn{2}{c}{RRab} & \multicolumn{2}{c}{RRab} & 0.177 & \multicolumn{3}{p{6.5cm}}{HR Vul} \\
\noalign{\smallskip}\hline\noalign{\smallskip}
\multicolumn{11}{c}{\textbf{RR Lyrae stars with parallaxes and parallax-based distances inconsistent with the $PW$-based photometric parallaxes and distances$^{(***)}$}} \\
\noalign{\smallskip}\hline\noalign{\smallskip}
\texttt{\textit{Gaia} DR4 source\_id} & $\varpi$ (mas) & $\sigma_{\varpi}$ (mas) & $d_{\text{phot}}$ (kpc) & $\varpi_{\text{phot}}$ (mas) & $P$ (day) & $\langle G \rangle$ & Amp($G$) &Type & Blazhko Flag & Ref. / Notes \\
\hline\noalign{\smallskip}
{\bf 1348307473938325632} & 0.71682  & 0.01504 & 6.300$\pm$0.663 & 0.159$\pm$0.017 & 0.88107 & 15.22970 & 0.24664 & RRab & true~  & ATLAS [1] \\
5550946579531232896 & 1.76541  & 0.00690 & 2.666$\pm$0.495& 0.375$\pm$0.070 & 0.40803 & 13.62974 & 0.32426 & RRc   & true~  & CRTS [2] \\
{\bf 1385159873885729024} & 0.84002  & 0.01178 &  4.716$\pm$0.280 & 0.212$\pm$0.013 & 0.60350 & 14.57626 & 0.46687 & RRab & false & ATLAS [1], CRTS [3] \\
712395200209614720  & 1.57921  & 0.14869 & {\bf ---} & {\bf ---} & 0.26174 & 18.10030 & 0.73913 & RRab & false & Gaia DR3 \\
6175383628358819200 & 0.35034  & 0.01578 &  6.277$\pm$0.661 & 0.159$\pm$0.017 & 0.33432 & 14.61792 & 0.19676 & RRc   & true~  & ATLAS [1] \\
{\bf 906811877023759616}  & 0.64848  & 0.01848 &  5.769$\pm$0.605 & 0.173$\pm$0.018 & 0.58264 & 14.98048 & 0.45130 & RRab & false & ATLAS [1] (plus others)\\
2921973423796460416 & 1.06062  & 0.05774 &  5.186$\pm$0.546& 0.193$\pm$0.020 & 0.49813 & 17.60021 & 0.22567 & RRc   & false & Star \\
{\bf 5601372652386968960} & 1.92485  & 0.02167 &  4.700$\pm$0.495 & 0.213$\pm$0.022 & 0.66355 & 15.78868 & 0.76624 & RRab & false & Var. Star, ATLAS [1] \\
5665904677742864256 & 0.61668  & 0.04170 &  7.559$\pm$0.795 & 0.132$\pm$0.014 & 0.31312 & 16.76244 & 0.30053 & RRc   & false & RR Lyrae, CRTS [2] \\
5690621046299696512 & 0.26400  & 0.02636 &  14.364$\pm$1.508 & 0.070$\pm$0.007 & 0.72412 & 15.88526 & 0.13740 & RRab & true~  & New in DR4? \\
6148011733063414144 & 10.86905 & 0.00633 &  0.772$\pm$0.081 & 1.295$\pm$0.136 & 0.67823 & 12.30285 & 0.24622 & RRab & false & Var. Star \\
{\bf 6576209355314095744} & 0.54823  & 0.03789 &  8.461$\pm$0.893 & 0.118$\pm$0.012 & 0.42606 & 16.47939 & 0.64060 & RRab & false & RR Lyrae, CRTS [2] \\
\noalign{\smallskip}\hline\noalign{\smallskip}
\multicolumn{11}{c}{\textbf{Rejected sources and `false' RRL stars}} \\
\noalign{\smallskip}\hline\noalign{\smallskip}
\texttt{\textit{Gaia} DR4 source\_id} & Literature~~~~~~~~~~~~~~~~& \multicolumn{4}{c}{\texttt{SOS best\_classification}} & \multicolumn{5}{p{5cm}}{Ref./Notes} \\
\hline\noalign{\smallskip}
     4063441109747065472          & {--}~~~~~~~~~~~~~~~~~~~~~  & \multicolumn{4}{c}  {RRab} & \multicolumn{5}{p{5cm}}{Not in DR3}\\  
4041059755864398592 &OGLE-BLG-RRLYR-2792 &  \multicolumn{4}{c}{RRab} & \multicolumn{5}{p{5cm}}{Binary \citep{2012Natur.484...75P}} \\
\hline
\end{tabular}%
}
\tablefoot{\footnotesize 
$^{(*)}$
$P$, $\langle G \rangle$, $\text{Amp}(G)$,   \texttt{phi\_rise} parameter of the reclassified sample, and Blazhko Flag, 
are from the SOS Cep\&RRL pipeline classification based on \textit{Gaia} DR4 data.\\ 
$^{(**)}$3430736313165934848 is bright ($G\sim$11.2 mag), has sinusoidal light curves with rather small amplitudes, and a parallax-based $G$ absolute  magnitude around 0.8 mag. The star is classified as spectroscopic binary/eclipsing binary in \textit{Gaia} DR3. However, both amplitude ratios and loop in $G$ {\it vs} ($G_{\mathrm{BP}} - G_{\mathrm{RP}}$) colour would suggest the source to be more likely a pulsating star than a binary. 
Similarly, a pulsating-star nature of 5522795439740797696 is possible based on two of the three amplitude ratios and the loop in colour. The slight asymmetry of the light curves, would in case favor an RRab classification. However, owing to the uncertain characteristics and lack of or contrasting literature information on the nature of these two sources we prefer  to esclude them from the clean DR4 SOS RRL catalogue.\\
$^{(***)}$Photometric distances ($d_{\text{phot}}$) and corresponding photometric parallaxes ($\varpi_{\text{phot}}$) for the twelve RRL stars in the middle part of the table were derived from the $PW$ relations \citep{DR4-DPACP-277}. 
The five RRL stars highlighted in boldface are among the sources that neatly trace the HB in Fig.~\ref{fig:HR_diagram} (light blue points),   with absolute $G$ magnitudes inferred from the aforementioned photometric distances.\\
\textbf{References:} 
[1] \citet{2018AJ....156..241H}; 
[2] \citet{2008ATel.1734....1D}; 
[3] \citet{2013ApJ...763...32D}.
}
\end{table*}
\begin{table*}[!htbp]
\tiny
\setlength\tabcolsep{4pt}
\caption{New RRL parameters introduced in the \textit{Gaia} DR4 SOS Cep\&RRL pipeline.}      
\label{table:4aRRL_new}     
\centering                         
\begin{tabular}{p{0.32\textwidth} p{0.63\textwidth}}        
\hline\hline                
\noalign{\smallskip}
Table URL & \texttt{https://gea.esac.esa.int/archive/}\\
Table Name & \texttt{gaiadr4.vari\_rrlyrae}\\
\noalign{\smallskip}
\hline
\noalign{\smallskip}
\multicolumn{2}{c}{\textbf{New physical parameters \& diagnostic flags}}\\
\hline
\noalign{\smallskip}
Stellar mass, $\sigma(\text{Mass})$ & \texttt{mass, mass\_error}\\
 Blazhko effect flag & \texttt{blazhko\_flag}\\
Rise time to maximum light 
& \texttt{phi\_rise}\\
\noalign{\smallskip}
\hline
\noalign{\smallskip}
\multicolumn{2}{c}{\textbf{Data quality \& phase uniformity metrics}}\\
\hline
\noalign{\smallskip}
Light curve quality flags ($G, G_{\mathrm{BP}}, G_{\mathrm{RP}}, G_{\mathrm{RVS}}$) & \texttt{lc\_quality\_flag\_g, lc\_quality\_flag\_bp, lc\_quality\_flag\_rp, lc\_quality\_flag\_grvs}\\
Radial velocity quality flag & \texttt{rv\_quality\_flag}\\
Uniformity Index ($G, G_{\mathrm{BP}}, G_{\mathrm{RP}}, G_{\mathrm{RVS}}, {RV}$) & \texttt{uniformity\_index\_g, uniformity\_index\_bp, uniformity\_index\_rp, uniformity\_index\_grvs, uniformity\_index\_rv}\\
\noalign{\smallskip}
\hline
\noalign{\smallskip}
\multicolumn{2}{c}{\bf $G_\mathrm{RVS}$ \textbf{light curve \& Fourier Decomposition parameters}}
\\
\hline
\noalign{\smallskip}
$N_{\mathrm{obs}}$ ($G_{\mathrm{RVS}}$) & \texttt{num\_clean\_epochs\_grvs}\\
Epoch ${\rm E}(G_{\mathrm{RVS}})$, $\sigma {\rm E}(G_{\mathrm{RVS}})$ & \texttt{epoch\_grvs, epoch\_grvs\_error}\\
$\langle G_{\mathrm{RVS}} \rangle$, $\sigma \langle G_{\mathrm{RVS}} \rangle$ & \texttt{int\_average\_grvs, int\_average\_grvs\_error}\\
$\text{Amp}(G_{\mathrm{RVS}})$, $\sigma [\text{Amp}(G_{\mathrm{RVS}})]$ & \texttt{peak\_to\_peak\_grvs, peak\_to\_peak\_grvs\_error}\\
$G_{\mathrm{RVS}}$ Fourier Parameters ($R_{21}, R_{31}, \phi_{21}, \phi_{31}$) \& errors & \texttt{r21\_grvs, r21\_grvs\_error, r31\_grvs, r31\_grvs\_error, phi21\_grvs, phi21\_grvs\_error, phi31\_grvs, phi31\_grvs\_error}\\
RV Fourier Parameters ($R_{21}, R_{31}, \phi_{21}, \phi_{31}$) \& errors & \texttt{r21\_rv, r21\_rv\_error, r31\_rv, r31\_rv\_error, phi21\_rv, phi21\_rv\_error, phi31\_rv, phi31\_rv\_error}\\
\noalign{\smallskip}
\hline                                
\end{tabular}
\tablefoot{The table lists only the new parameters added for \textit{Gaia} DR4. Standard parameters common to DR3 retain the definitions provided in \citet[][table 12]{Clementini-2023}.}
\end{table*}

\section{Comparison of the \texttt{average\_rv} and \texttt{radial\_velocity\_single} values}\label{sec:comparison-SOS-CU6-RV}
\vfill

 \begin{figure*}[!htbp]
   \centering
 \includegraphics[scale=0.31
 ]{ 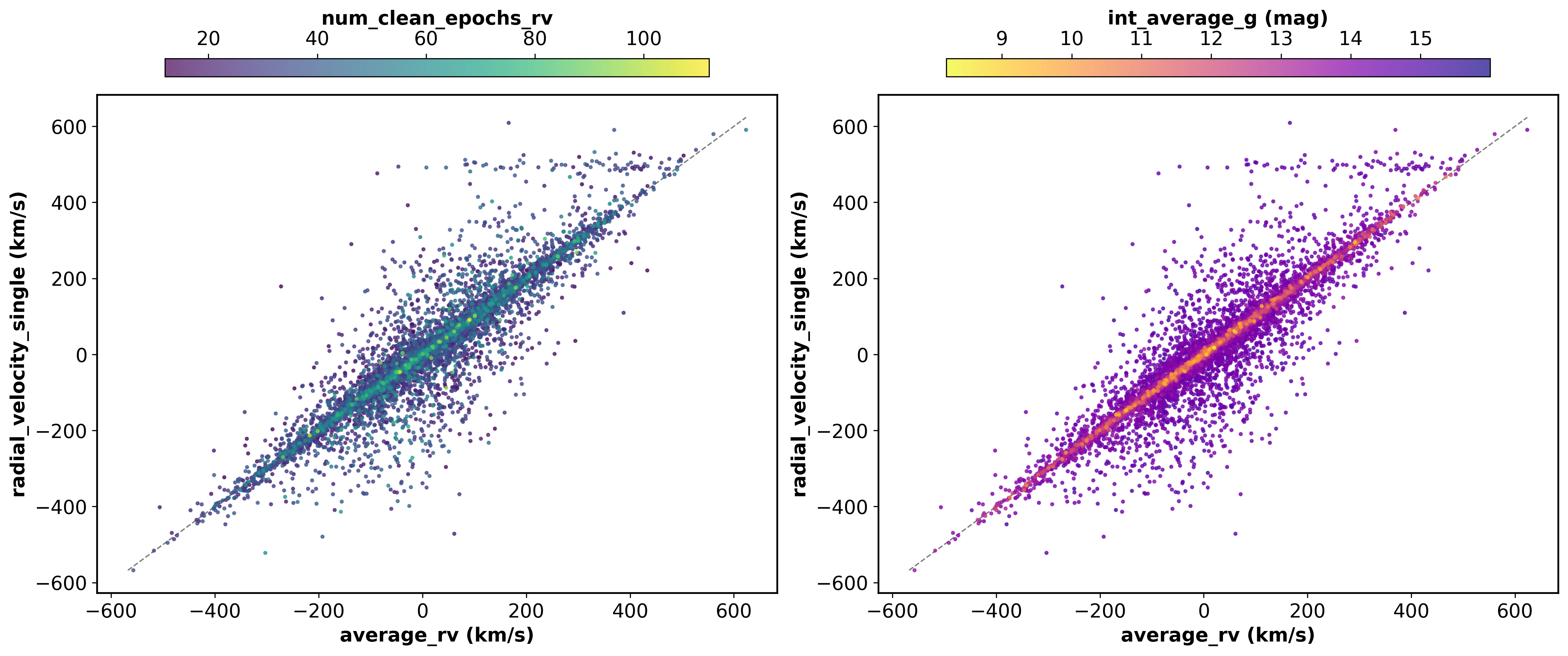}
   \caption{ 
   Comparison of the mean $RV$ values from the SOS Cep\&RRL pipeline (\texttt{average\_rv}) and the \texttt{radial\_velocity\_single} values for the 7278 RR~Lyrae stars with both $RV$ estimates. 
    \textit{Left panel:} Sources colour-coded by the number of clean spectroscopic transits (\texttt{num\_clean\_epochs\_rv}). 
    \textit{Right panel:} Sources colour-coded by the mean intensity-averaged $G$-band magnitude (\texttt{int\_average\_g}). 
    In both panels, a black dashed line shows 
    the 1:1 identity relation.
  }
  \label{fig:rv_colorbars}
    \end{figure*}
 \begin{figure*}[!htbp]
   \centering
 \includegraphics[scale=0.31]{ 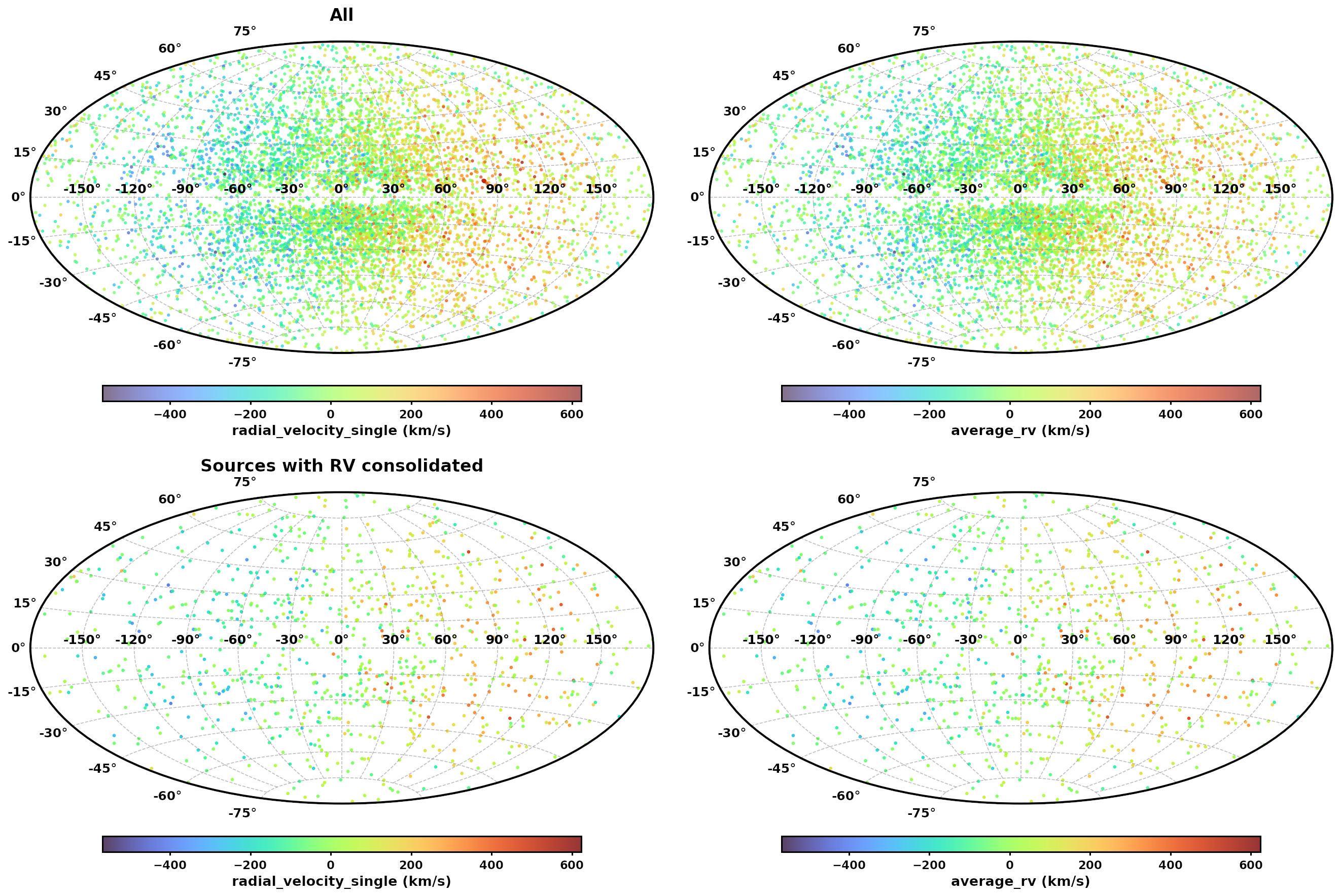}
   \caption{\textit{Top panels:} All-sky $RV$ maps in Galactic coordinates for the $7278$ RRLs with both \texttt{average\_rv} and \texttt{radial\_velocity\_single} measurements available, showing the single-epoch values (\textit{left}) and time-series averaged values (\textit{right}). \textit{Bottom panels:} Same as in the top panels, but for the $950$ (out of $960$) RRLs whose \texttt{average\_rv} measurements were consolidated during the validation process. In all panels, sources are colour-coded according to their $RV$ value, as indicated in the respective colour bars.}
\label{fig:aitoff_rv_comparison_2x2}\label{Fig:RVmapRR}%
    \end{figure*}
 To investigate which parameters  
 affect the scatter and produce the outliers observed when comparing the mean $RV$s 
 derived by the SOS Cep\&RRL pipeline (\texttt{average\_rv}) with those published in the \textit{Gaia}~DR4 \texttt{all\_source\_rvs} table (\texttt{radial\_velocity\_single}) for the $7278$ RRL stars having both measurements, we analyzed specifically the following SOS Cep\&RRL parameters, the number of phase points with valid $RV$ measurements (\texttt{num\_clean\_epochs\_rv}) and the mean intensity-averaged magnitude in the $G$-band (\texttt{int\_average\_g}).
As shown in the left panel of Fig.~\ref{fig:rv_colorbars}, the largest deviations from the 1:1 line are 
mainly associated to the targets with a small 
 number of $RV$ epochs. For poorly sampled time series, the incomplete phase coverage leads to larger uncertainties in the Fourier-modelled $RV$ curve and in the integrated mean $RV$, in turn. 
Conversely, targets with a high number of clean $RV$ transits ($>70\text{--}80$) exhibit a tight alignment along the identity line. Similarly, the right panel of Fig.~\ref{fig:rv_colorbars} shows 
that extreme scatter and major deviations are almost exclusively confined to fainter sources ($G \gtrsim 16.5$~mag), where the lower S/N ratio per epoch inherently degrade the precision of individual spectroscopic measurements. These trends confirm that the statistical discrepancies between the two catalogues are primarily driven by observational limitations, which impair the accuracy of the light-curve modelling within the SOS pipeline. The spatial consistency of these determinations is illustrated in Fig.~\ref{Fig:RVmapRR}, which shows the all-sky $RV$ distributions in Galactic coordinates for both the $7278$ RRL sample  (top panels) and the $950$ out of $960$ RRL stars whose \texttt{average\_rv} have been consolidated  (bottom panels). In all panels, the $RV$ values are consistent with the expected ranges and display the broad dipole pattern typical of Galactic rotation, with excellent agreement between the \texttt{average\_rv} and the \texttt{radial\_velocity\_single} estimations.
\begin{figure*}[!htbp]
   \centering
\includegraphics[scale=0.30]{ 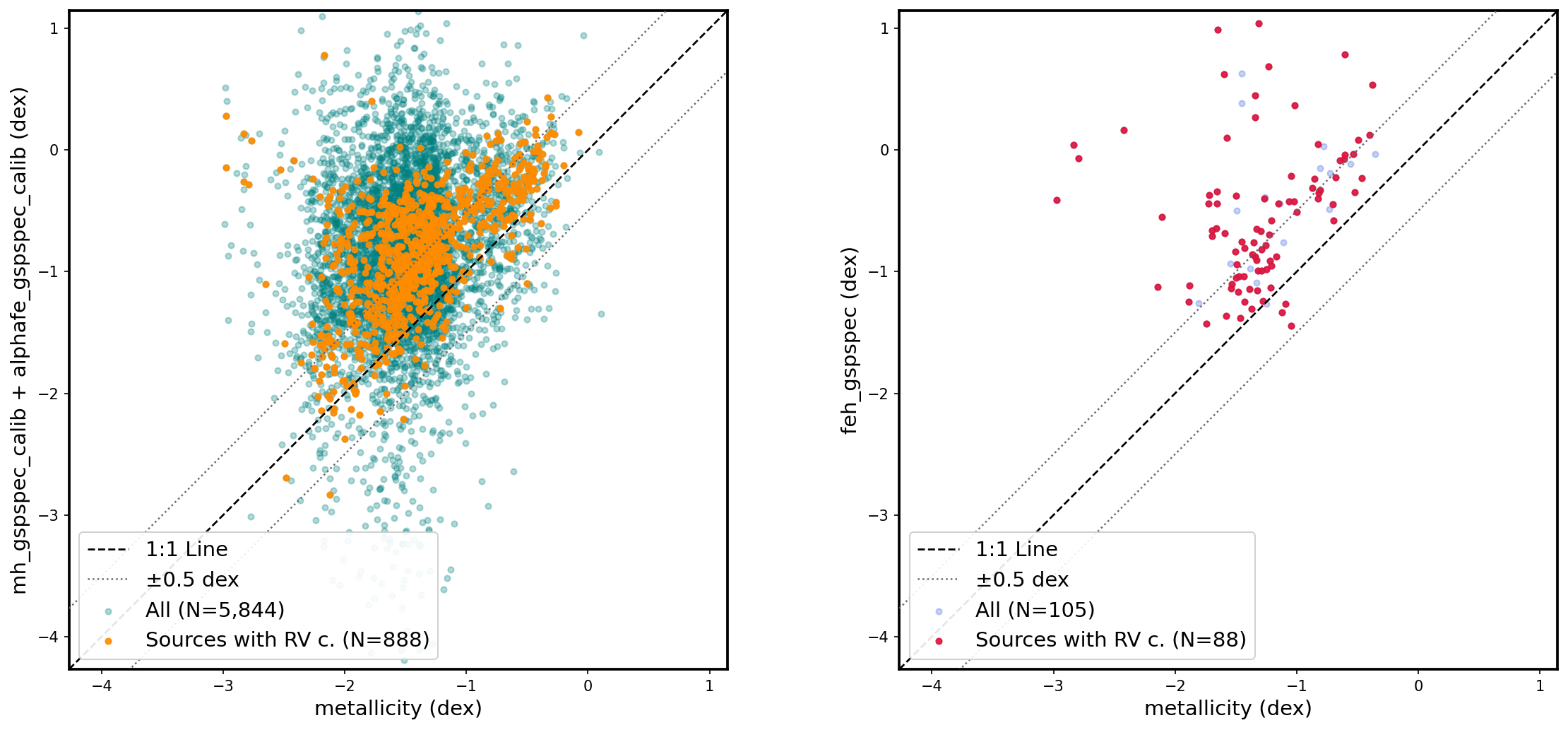}
   \caption{{\it Left panel:} 
   Comparison of the photometric metallicities derived by the SOS Cep\&RRL pipeline (\texttt{metallicity}) and the spectroscopic metal abundances 
   from the \texttt{GSP\_Spec} module. 
    In both panels, the main sample (teal/blue points) is overlaid with the sub-sample of sources with consolidated 
    $RV$ parameters (orange/crimson points). 
    \textit{Left panel:} Calibrated total metallicity corrected for alpha-enrichment ($[\mathrm{M/H}]_{\mathrm{calib}} + [\alpha/\mathrm{Fe}]_{\mathrm{calib}}$) vs. SOS photometric metallicity for 5844 total sources and 888 consolidated sources. 
    \textit{Right panel:} Spectroscopic iron abundance ($[\mathrm{Fe/H}]_{\mathrm{GSP\text{-}Spec}}$) vs. SOS photometric metallicity for 105 total sources and 88 consolidated sources. 
    A solid black line denotes the 1:1 identity relation, whereas gray dotted lines indicate the $\pm0.5$~dex boundaries.
  }
  \label{fig:confronto_gspspec_overlapped}
\end{figure*}
\begin{figure*}[!htbp]
   \centering
 \includegraphics[scale=0.30]{ 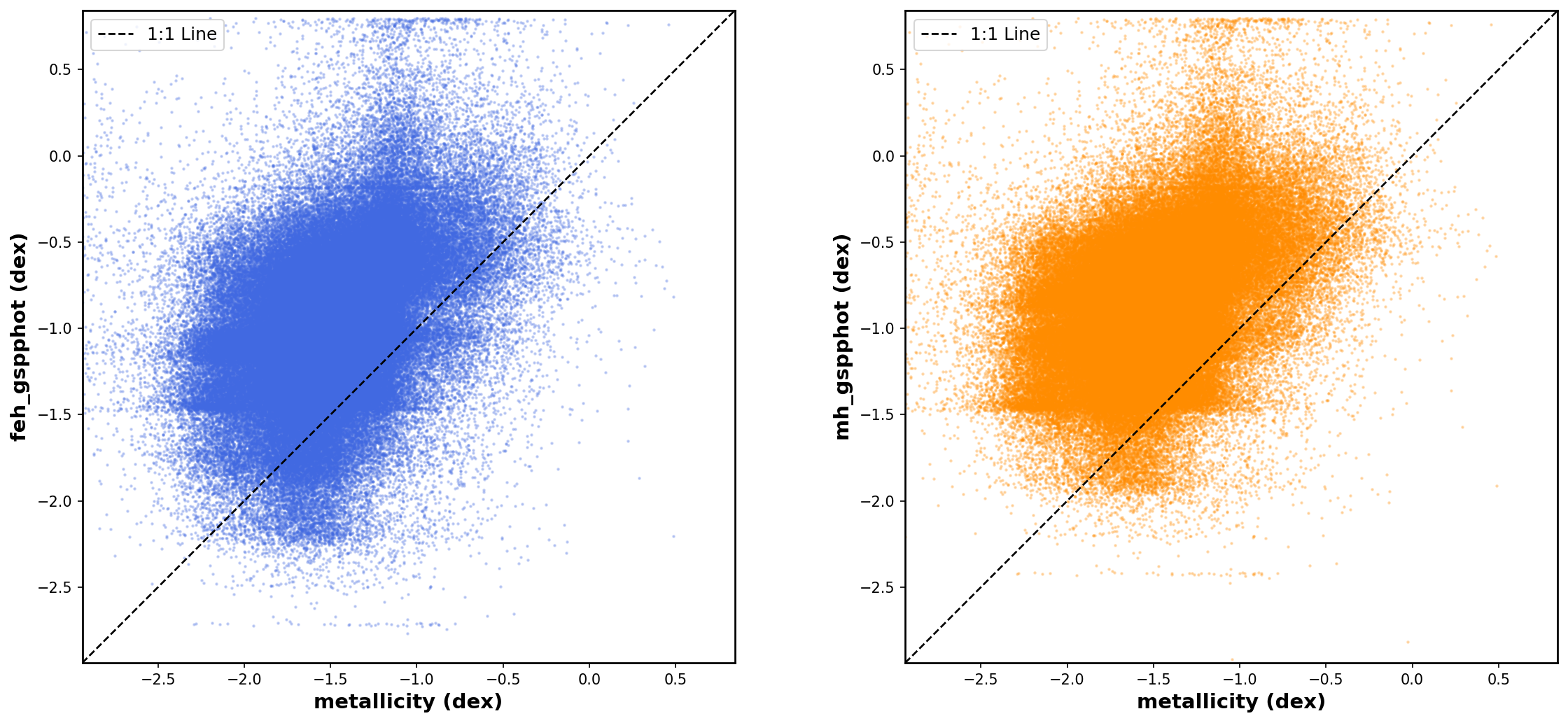}
   \caption{
   Comparison of the SOS Cep\&RRL photometric metallicities (\texttt{metallicity}; $x$-axis) and the \texttt{GSP\_Phot} estimates ($y$-axis) for 
   $181\,381$ RRL stars for which both measurements are available. 
    \textit{Left panel:} Iron abundance (\texttt{feh\_gspphot}). 
    \textit{Right panel:} Total metallicity (\texttt{mh\_gspphot}). 
    The black dashed lines indicate the 1:1 identity relation.
  }
  \label{fig:confronto_gspphot}
\end{figure*}

\subsection{Comparison with GSP\_Spec   
metallicities}\label{Apsis-metallicity}
We have compared the photometric metallicities 
derived by the SOS Cep\&RRL pipeline (\texttt{metallicity}; see Sect.s~\ref{sec:met-single} and ~\ref{sec:sos-met}) with 
the spectroscopic metallicities obtained by the \texttt{gsp\_spec} module of the APSIS pipeline (see Sect.~\ref{sec:s_astro-par}). Of the latter, we considered both the calibrated total metallicity corrected for alpha-enrichment ($[\mathrm{M/H}]_{\mathrm{calib}} + [\alpha/\mathrm{Fe}]_{\mathrm{calib}}$) and the calibrated iron abundance ($[\mathrm{Fe/H}]_{\mathrm{GSP\text{-}Spec}}$).
Figure~\ref{fig:confronto_gspspec_overlapped} shows this comparison for both the entire cross-matched RR~Lyrae sample ($5844$ targets in the left panel, and $105$ in the right panel, out of  
$190\,193$ sources with SOS metallicities) and the sub-sample of sources with consolidated $RV$s 
($888$ targets in the left panel and $88$ in the right panel, out of 
$960$ consolidated sources). In both panels, this  comparison reveals a systematic offset between the SOS photometric metallicities and the \texttt{gsp\_spec} spectroscopic determinations. The bulk of the sources lies systematically above the 1:1 relation (black dashed line), indicating that the photometric metallicities are systematically lower than their spectroscopic counterparts across the entire sample. Furthermore, a substantial scatter is observed in both comparisons, with a significant fraction of targets extending beyond the $\pm 0.5$~dex boundary lines (dotted lines). Crucially, this systematic bias and large dispersion persist even within the consolidated sub-samples (orange and light blue points 
in the left and right panels, respectively).

 \begin{figure*}[!htbp]
   \centering
 \includegraphics[scale=0.30]{ 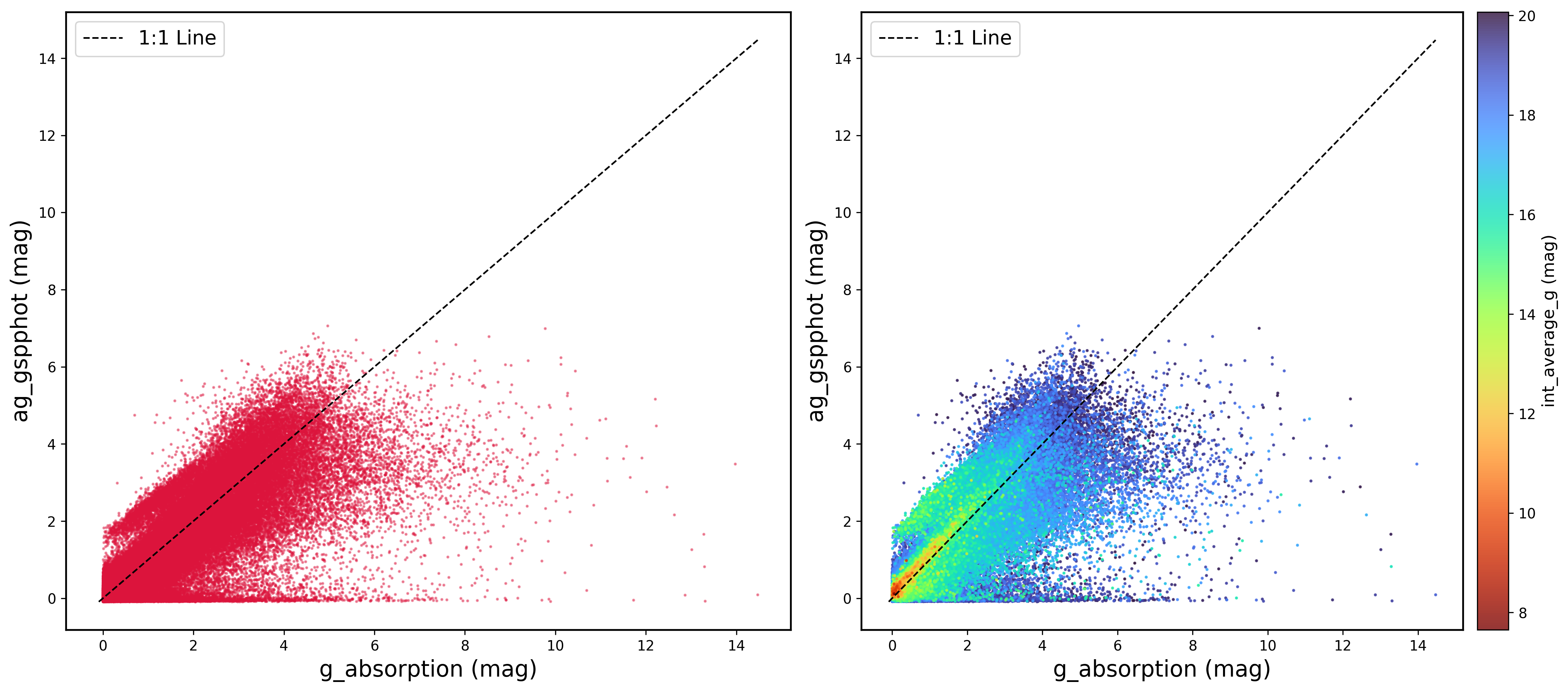}
   \caption{ 
   Comparison of the $G$-band interstellar absorption 
   estimated by the SOS Cep\&RRL pipeline (\texttt{g\_absorption}; $x$-axis) and by the \texttt{GSP\_Phot} module (\texttt{ag\_gspphot}; $y$-axis) for $134\,807$ RRL stars with valid entries in both catalogues. 
    \textit{Left panel:} Scatter plot of the full sample. 
    \textit{Right panel:} Sources colour-coded by their intensity-averaged $G$-band magnitude (\texttt{int\_average\_g}).
    In both panels, a black dashed line indicates the 1:1 identity relation.
  }
  \label{fig:confronto_absorption-cu8cu7}
\end{figure*}

 \begin{figure*}[!htbp]
   \centering
 \includegraphics[scale=0.37]{ 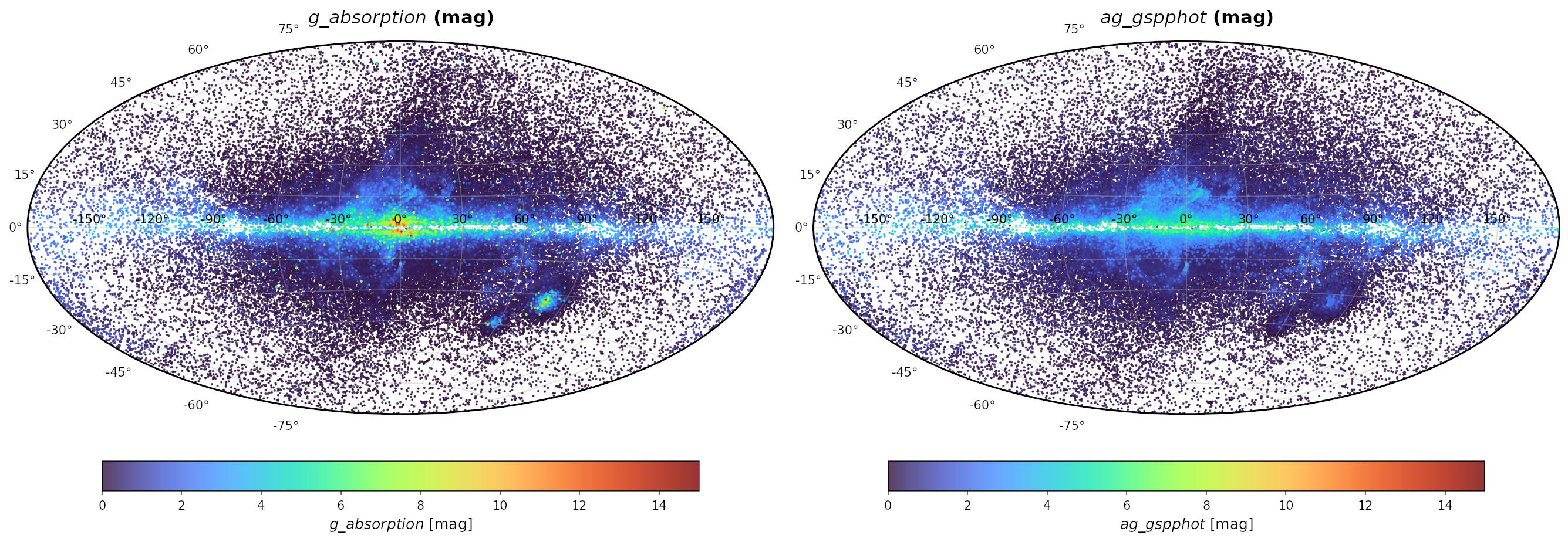}
   \caption{ 
   All-sky distribution in Galactic coordinates of $134\,807$ RR~Lyrae stars colour-coded by $G$-band absorption ($A_G$). 
    \textit{Left panel:} Absorption derived by the SOS Cep\&RRL pipeline (\texttt{g\_absorption}). 
    \textit{Right panel:} Absorption estimated by the \texttt{GSP\_Phot} module (\texttt{ag\_gspphot}). 
    Both panels use a common colour scale ranging from $A_G = 0.0$ to $15.0$~mag.}
\label{fig:cu8-cu7-gabs_cmap}%
 \end{figure*}

\subsection{Absorption and metallicity  values from the \texttt{GSP\_Phot} module of APSIS}\label{c_gphot}
Figure~\ref{fig:confronto_gspphot} shows the comparison of the SOS photometric metallicities (\texttt{metallicity}) and the \texttt{GSP\_Phot}  metallicities from the low-resolution BP/RP (XP) spectra. In both panels, a substantial systematic discrepancy is apparent. The vast majority of the targets lies above the 1:1 identity line (dashed black line), indicating that the SOS photometric metallicities are systematically 
more metal-poor 
than both the iron abundance (\texttt{feh\_gspphot}, left panel) and the overall metallicity (\texttt{mh\_gspphot}, right panel) estimates from \texttt{GSP\_Phot}. Furthermore, both distributions show a broad dispersion and pronounced horizontal features, particularly around $\mathrm{[Fe/H]} \approx -$1.2, $-1.5$~dex in \texttt{GSP\_Phot}. 
Finally, we compared the $G$-band absorption values derived specifically for RRL stars by the SOS Cep\&RRL pipeline (\texttt{g\_absorption}) against the general interstellar absorption estimates produced by the \texttt{GSP\_Phot} module of APSIS (\texttt{ag\_gspphot}). Figure~\ref{fig:confronto_absorption-cu8cu7} shows this comparison for $134\,807$ RRL stars with valid measurements from both pipelines. The two estimates show an overall agreement for low-to-moderate absorption values ($A_G \lesssim 1.0$~mag), with a median difference ($\texttt{ag\_gspphot} - \texttt{g\_absorption}$) of $0.066$~mag. However, a significant scatter ($\sigma = 0.828$~mag) is observed. As highlighted in the right panel, the largest discrepancies and deviations from the 1:1 identity line occur predominantly for fainter targets ($G \gtrsim 16.5$~mag). In this magnitude regime, lower S/N  
ratios in the BP/RP spectra inherently degrade the precision of the \texttt{GSP\_Phot} determinations; at the same time, as already discussed in \citet[Sect.~5.3]{Clementini-2023}, the SOS \texttt{g\_absorption} values also remain susceptible to large uncertainties for faint sources due to noisy $G_{\mathrm{RP}}$ magnitudes.  We mapped the all-sky distribution in Galactic coordinates of the $134\,807$ RR~Lyrae stars to check the spatial consistency 
of the two independent sets of absorption estimates.  
Figure~\ref{fig:cu8-cu7-gabs_cmap} shows the resulting Aitoff projection maps with the $G$-band absorption estimates by the SOS Cep\&RRL pipeline (\texttt{g\_absorption}) in the left panel, and by the \texttt{GSP\_Phot} module (\texttt{ag\_gspphot}) in the  right panel. Both maps clearly trace the morphology of the Galactic plane and dust structures, such as the Galactic Bulge and high-extinction molecular clouds. However, \texttt{g\_absorption} exhibits noticeably higher peak extinction values along the densest regions of the Galactic mid-plane ($|b| \lesssim 2^\circ$), as well as a larger spatial variance across low-extinction high-latitude regions, compared to the smoother estimates produced by the \texttt{GSP\_Phot} module.

\end{appendix}

\end{document}